\documentclass[aap,preprint]{imsart}

\RequirePackage{amsthm,amsmath,amsfonts,amssymb,mathtools,mathrsfs}
\RequirePackage[authoryear]{natbib}
\RequirePackage{graphicx}
\RequirePackage{tikz}
\RequirePackage{float}
\RequirePackage{flafter}
\RequirePackage[section]{placeins}
\RequirePackage{needspace}

\RequirePackage{anyfontsize}
\RequirePackage{booktabs,multirow,rotating}
\RequirePackage[shortlabels]{enumitem}
\RequirePackage{xcolor}
\RequirePackage[colorlinks,citecolor=blue,urlcolor=blue,linkcolor=blue]{hyperref}
\allowdisplaybreaks
\DeclareFontShape{T1}{ptm}{m}{scit}{<->ssub * ptm/m/sc}{}
\DeclareFontShape{T1}{ptm}{b}{scit}{<->ssub * ptm/b/sc}{}

\startlocaldefs
\numberwithin{equation}{section}
\renewcommand{\arraystretch}{1.12}
\hypersetup{bookmarksdepth=2} 
\newcommand{\noteid}{arXiv identifier to be added}
\newcommand{\noteprop}{Proposition~S1}
\newcommand{\coderepo}{\url{https://github.com/spandanghoshal/shpcp}}

\definecolor{shpblue}{HTML}{2166AC}
\definecolor{shpred}{HTML}{D6604D}
\newcommand\whc[1][shpred]{%
  \begin{tikzpicture}%
    \draw[color=#1,fill=#1,thick] circle(0.1);%
  \end{tikzpicture}%
}
\newcommand\blc[1][shpblue]{%
  \begin{tikzpicture}%
    \draw[color=#1,fill=#1,thick] circle(0.1);%
  \end{tikzpicture}%
}

\global\long\def\Xvec{\mathbf{X}}%
\global\long\def\xvec{\mathbf{x}}%
\global\long\def\Yvec{\mathbf{Y}}%
\global\long\def\Zvec{\mathbf{Z}}%
\global\long\def\yvec{\mathbf{y}}%
\global\long\def\zvec{\mathbf{z}}%
\global\long\def\Svec{\mathbf{S}}%
\global\long\def\muvec{\boldsymbol{\mu}}%
\global\long\def\sigvec{\boldsymbol{\Sigma}}%
\global\long\def\Lamvec{\boldsymbol{\Lambda}}%
\global\long\def\thetavec{\boldsymbol{\theta}}%
\global\long\def\Wvec{\mathbf{W}}%
\global\long\def\mvec{\mathbf{m}}%
\global\long\def\gvec{\mathbf{g}}%
\global\long\def\Dvec{\mathbf{D}}%
\global\long\def\pr{\mathbb{P}}%
\global\long\def\E{\mathbb{E}}%
\global\long\def\Var{\mathrm{Var}}%
\global\long\def\Cov{\mathrm{Cov}}%
\global\long\def\Corr{\mathrm{Corr}}%
\global\long\def\tr{\mathrm{tr}}%
\global\long\def\Real{\mathbb{R}}%
\global\long\def\Fdist{F}%
\global\long\def\Gdist{G}%
\global\long\def\Tdel{T_{\delta}}%
\DeclareMathOperator*{\argmin}{arg\,min}

\newcommand{\weak}{\Rightarrow}
\newcommand{\pconv}{\stackrel{\pr}{\longrightarrow}}
\newcommand{\dconv}{\stackrel{d}{\longrightarrow}}

\theoremstyle{plain}
\newtheorem{theorem}{Theorem}[section]
\newtheorem{proposition}[theorem]{Proposition}
\newtheorem{lemma}[theorem]{Lemma}
\newtheorem{corollary}[theorem]{Corollary}

\newtheorem{applem}[theorem]{Lemma}
\newtheorem{appprop}[theorem]{Proposition}
\theoremstyle{definition}
\newtheorem{assumption}[theorem]{Assumption}
\newtheorem{definition}[theorem]{Definition}
\newtheorem{example}[theorem]{Example}
\newtheorem{remark}[theorem]{Remark}

\graphicspath{{figures/}}

\endlocaldefs

\begin{document}

\begin{frontmatter}

\title{Change-Point Detection with the Shortest Hamiltonian Path:
Exact Inference and Optimal Localisation in Any Dimension}
\runtitle{Change-Point Detection with the Shortest Hamiltonian Path}

\begin{aug}
\author[A]{\fnms{Spandan}~\snm{Ghoshal}}
\author[B]{\fnms{Trisha}~\snm{Dawn}}
\author[C]{\fnms{Angshuman}~\snm{Roy}}
\author[A]{\fnms{Anil K.}~\snm{Ghosh}}
\address[A]{Theoretical Statistics and Mathematics Unit, Indian Statistical Institute, Kolkata, India}
\address[B]{University of California, Santa Cruz, USA}
\address[C]{Indian Institute of Technology Tirupati, India}
\end{aug}

\begin{abstract}
We propose a nonparametric method for detecting and locating a change in the distribution of a
sequence of observations, in any dimension, including dimensions far larger than the sample size.
The observations are joined by a shortest Hamiltonian path, the shortest route that visits each of
them once, and a change shows up as a split of the sequence that the path rarely crosses. Because
the path is a line, the null distribution of the test statistic is the same for all data of a given
sample size: $p$-values are exact and need no resampling, and the method also gives a confidence set
for the change-point with exact coverage in finite samples. A single quantity, the purity of the path
at the change-point, governs how well the change is detected and located. It splits into a part that
depends only on the two distributions and a part that depends only on the path, and this tells us which
cheaper orderings can replace the shortest path, among them greedy and 2-opt paths and the order along
a Hilbert curve. In fixed dimension the test is consistent against any change and the change-point is
located with error bounded in probability, which is optimal; in high dimension, with the sample size
fixed, a greedy version of the path detects changes in mean and in scale at the minimax rates. The
method extends to several change-points and to serially dependent data, and is illustrated on
simulated and real data.
\end{abstract}


\pdfsubject{Preprint}

\end{frontmatter}

\section{Introduction}
\label{sec:intro}

Change-point detection is a classical problem in statistics, and it has applications in many
areas, including finance, genomics, network monitoring and climate science
\citep[see][]{yu2020review,chenchu2023}. In a sequence of random vectors
$\Xvec_1,\ldots,\Xvec_n$ in $\Real^{d}$, observed in time order, a time $\tau$ is called a
\emph{change-point} if the distribution of $\Xvec_\tau$ differs from that of $\Xvec_{\tau+1}$.
The aim of change-point analysis is two-fold: ($i$) to decide whether the sequence has any
change-point, and ($ii$) to locate the change-points, if any. In single change-point analysis we
test
\begin{equation}
\label{eq:hyp}
  H_0:\ \Xvec_1,\ldots,\Xvec_n\ \text{are identically distributed}
\end{equation}
against the alternative that $\Xvec_1,\ldots,\Xvec_\tau$ come from a distribution $\Fdist$ and
$\Xvec_{\tau+1},\ldots,\Xvec_n$ from a different distribution $\Gdist$, for some unknown $\tau$, and we
estimate $\tau$ if $H_0$ is rejected. We write $\gamma=\tau/n$ for the \emph{change-fraction}. We
make no parametric assumption on $\Fdist$ and $\Gdist$: the change may be in location, in scale, in
shape or in the dependence between coordinates, and the dimension $d$ may be much larger than $n$.

\FloatBarrier
\subsection{Existing approaches}
\label{sec:literature}

The classical theory, which starts with the cumulative-sum (CUSUM) procedure of \citet{page1954}
\citep[see][]{csorgo1997}, is built for a change in a known feature of the distribution, usually the mean
or the variance. Its multivariate and high-dimensional versions, for the mean
\citep{srivastava1986likelihood,james1987tests,cho2015multiple,jirak2015uniform,wang2018high,enikeeva2019high,liu2021minimax,yu2021finite,wang2022inference}
and for the covariance matrix \citep{avanesov2018change,wang2016high}, have well understood minimax rates
\citep{yu2020review,verzelen2020optimal}, and several change-points are found by penalised search
\citep{killick2012optimal} or by binary segmentation over random intervals \citep{fryzlewicz2014,baranowski2019}.
These methods are efficient when the feature that changes is known, but can miss a change in a feature they
do not look at. In one dimension, rank statistics \citep{pettitt1979,brodsky1993}, scans of the empirical
distribution function \citep{ross2012two} and nonparametric likelihoods
\citep{zou2014nonparametric,haynes2017computationally} detect any change and are exactly distribution-free,
because under $H_0$ the ranks are uniformly distributed. \citet{lungyutfong2015} extend rank statistics to
multivariate data, but in $\Real^{d}$ there is no natural order, and an exactly distribution-free statistic that is
sensitive to every departure from $H_0$ needs a substitute for the sorted line.

In $\Real^{d}$, most nonparametric methods compare the two segments through pairwise distances or kernels: the
energy distance \citep{szekely2013energy} in the E-divisive procedure of \citet{matteson2014nonparametric}, the
maximum mean discrepancy \citep{gretton2012kernel} in kernel scans
\citep{harchaoui2008kernel,li2019scan,arlot2019kernel,garreau2018consistent}, kernel density estimates
\citep{padilla2022}, and Fr\'echet means and variances for data in a metric space \citep{dubey2020frechet}.
The energy distance needs moments and a kernel method needs a kernel and a bandwidth, and in high dimension both
see mainly the means and the marginal variances \citep{zhushao2021interpoint,ramdas2015decreasing}. Graph-based
methods go back to \citet{friedman1979multivariate}, who replaced the sorted line of the run test of
\citet{waldwolfowitz1940} by the minimum spanning tree (MST) of the pooled sample and counted the edges that join
the two samples; tests on nearest neighbour graphs \citep{schilling1986,henze1988} and the cross-match test on the
minimum distance pairing (MDP) of \citet{rosenbaum2005exact} followed
\citep[see][]{henze1999multivariate,bhattacharya2019,chenfriedman2017,mukherjee2022distribution}.
\citet{chen2015graph} turned the edge count into a change-point scan, and generalized, weighted and max-type
scans followed \citep{chuchen2019,song2022asymptotic,nie2021weighted,zhou2022ring,sun2025spanning}; see
\citet{chenchu2023} for a review. Graph-based methods need no moments and apply to any dissimilarity, but in high
dimension a change in scale makes nearest neighbour graphs join the two samples instead of separating them
\citep{sarkar2020graph}, which the generalized edge counts were designed to correct. Among graphs on the pooled
sample, a Hamiltonian path keeps the shape of the line: \citet{biswas2014distribution} built on the shortest
Hamiltonian path, the travelling salesman path without return \citep{beardwood1959shortest}, a two-sample test
that is exactly distribution-free in every dimension and consistent in the high dimension, low sample size setting
\citep[see also][]{biswas2015one}; for its consistency in fixed dimension see \citet{ghoshalghosh2026}. \citet{shi2017consistent}
proposed a change-point test on the same path, calibrated by permutation. Apart from the rank statistics in one
dimension and the cross-match statistic, all of these methods are calibrated by permutation or by asymptotic
approximations, and confidence sets for $\tau$ with exact finite-sample coverage have been obtained only recently,
from conformal $p$-values built on a learned score \citep{dandapanthula2025,bhattacharyya2025}.

Uncertainty about where the change lies has a longer history in one dimension. Suitably centred, the
estimator of a single change-point converges to the maximiser of a two-sided random walk, in parametric models
\citep{hinkley1970} and for estimators built on empirical distribution functions \citep{dumbgen1991}, and this
limit gives asymptotic confidence sets for $\tau$. For several change-points, the multiscale method of
\citet{frick2014} gives confidence statements for exponential families, and the narrowest-significance pursuit
of \citet{fryzlewicz2024} returns intervals each of which contains a change with prescribed probability under
Gaussian noise; seeded intervals \citep{kovacs2023} make such searches fast. These guarantees are asymptotic
or rest on a parametric model, and none of them is exact and distribution-free for multivariate data.

\FloatBarrier
\subsection{Two motivating examples}
\label{sec:motivation}

Two simple examples show what these methods leave open. Each has $n=40$ observations in $\Real^{500}$ and a
change-point at $\tau=20$.

\begin{example}
\label{exa:loc}
$\Xvec_1,\ldots,\Xvec_{20}\stackrel{iid}{\sim}\mathcal N(\mathbf 0,\mathbf I)$ and
$\Xvec_{21},\ldots,\Xvec_{40}\stackrel{iid}{\sim}\mathcal N(0.3\,\mathbf 1,\mathbf I)$, where $\mathbf 1$
is the vector of ones and $\mathbf I$ the identity matrix: a change in location.
\end{example}

\begin{example}
\label{exa:scale}
$\Xvec_1,\ldots,\Xvec_{20}\stackrel{iid}{\sim}\mathcal N(\mathbf 0,\mathbf I)$ and
$\Xvec_{21},\ldots,\Xvec_{40}\stackrel{iid}{\sim}\mathcal N(\mathbf 0,1.3\,\mathbf I)$: a change in scale.
\end{example}

We apply the edge-count scans of \citet{chen2015graph} on the MDP, the MST and the 5-nearest neighbour graph
(NNG). Each scan estimates $\tau$ by the most extreme split and declares a change if it is significant at level
$5\%$. All three detect the change in location (Table \ref{tab:intro-compare}). When only the scale changes, the
MDP and MST scans detect it in at most $7\%$ of the $1000$ data sets, close to the nominal level, and the NNG scan,
which rejects $H_0$ in $982$ of them, places its estimate at least three observations away from $\tau$ every time:
it sees that the sample is heterogeneous, but not where the change is. The reason is geometric. In high dimension
pairwise distances concentrate \citep{hall2005geometric}, and in Example \ref{exa:scale} each of the more spread out
observations after the change is closer to the observations before the change than to the other observations after
it, so graphs built from nearest neighbours join the two groups instead of separating them.

\begin{table}[!htbp]
	\centering
	{\footnotesize
	\begin{tabular}{|c|c c c c c|c c c c c|}
		\hline
		& \multicolumn{5}{c|}{Example \ref{exa:loc} (location)} & \multicolumn{5}{c|}{Example \ref{exa:scale} (scale)} \\
		\hline
		$|\tau-\widehat{\tau}|$ & 0 & 1 & 2 & $\geq 3$ & Total &0 & 1 & 2 & $\geq 3$ & Total\\
		\hline
		MDP & 373 & 169 & 28 & 169 & 739 & 1 & 8 & 0 & 59 & 68\\
		MST & 767 & 150 & 40 & 41 & 998 & 0 & 0 & 0 & 1 & 1\\
		NNG & 909 & 87 & 4 & 0 & 1000 & 0 & 0 & 0 & 982 & 982\\
		\hline
	\end{tabular}}
	\caption{Number of detected changes (``Total'', out of $1000$ data sets) and the localisation
	error among them, at level $5\%$, for the edge-count scans of \citet{chen2015graph} on the
	minimum distance pairing (MDP), the minimum spanning tree (MST) and the 5-nearest neighbour graph
	(NNG), each calibrated with $999$ permutations.}
	\label{tab:intro-compare}
\end{table}

\FloatBarrier
\subsection{Our approach and contributions}
\label{sec:gap}\label{sec:offers}

The examples are an instance of a more general gap. Outside one dimension, no method that detects general changes
is calibrated exactly: a permutation cut-off has to be recomputed for every data set, window or subsequence and is
not valid for serially dependent data, an analytic approximation has no finite-sample guarantee, and the exact
cross-match scan loses the change in scale. Changes in scale and shape in high dimension are detected by the
generalized edge counts, but, as the simulations of Section \ref{sec:simul} show, they are located exactly much less
often than they are detected. Finally, the theory of graph-based scans concerns mainly the null distribution and the
consistency of the test; sharp localisation results exist only for the mean, the covariance or smooth densities in
fixed dimension \citep{verzelen2020optimal,wang2016high,padilla2022}.

In this article we build a change-point method on the shortest Hamiltonian path (SHP), the \emph{SHP scan}, and
develop its theory. At every candidate split the scan reads the labels ``before'' and ``after'' along the path and
counts their runs, as the run test of \citet{waldwolfowitz1940} does on the sorted line (Section \ref{sec:method}).
Two simple facts about the path drive the method. Every Hamiltonian path is a line, so under $H_0$ the labels are
arranged along it completely at random, whatever the data and the dimension, and the null distribution of the scan
depends only on $n$. Every observation on the path has at most two neighbours, so the path cannot attach many
observations after the change to a few observations before it, as the NNG does in Example \ref{exa:scale}; under
the alternative it sorts the labels, for a change in location as well as in scale or shape. How well it sorts them
at the change-point, the \emph{purity} of the path, is the single quantity that governs the theory.

The first fact gives exact inference. The $p$-values need no resampling, shuffling the labels within the two
segments gives a confidence set for $\tau$ with exact coverage for every $n$, $d$ and pair of distributions
(Section \ref{sec:calibration}), and the same null law serves every window of a multiple change-point search,
which gives intervals that contain change-points with exact simultaneous coverage (Section \ref{sec:multi}), and
every subsequence of a dependent series, on which the \emph{interlaced} scan keeps its level (Section
\ref{sec:dependent}). Among the competitors only the MDP edge-count scan has a null law free of the data, and none
gives an exact confidence set. The second fact, through the purity, gives the rest. In fixed dimension the test is
consistent against every change, with no moment or smoothness condition and no kernel to choose, and $\tau$ is
located to within $O_{\pr}(1)$ observations, which is optimal (Section \ref{sec:method}). The purity factorises
into a depth that depends only on the two distributions and a posterior autocorrelation that depends only on the
ordering; the orderings that lose nothing are exactly the \emph{asymptotically local} ones, among them the order
along a Hilbert curve, computed in $O(n\log n)$ operations (Section \ref{sec:paths}). The purity bounds the
localisation error for every $n$, $d$ and pair of distributions, and in fixed dimension it gives the limit law of the
error, Gaussian fluctuations of the purity and a sharp detection boundary for small changes (Section
\ref{sec:localisation}). In high dimension with $n$ fixed, the scan detects and locates a change in mean, and with
the greedy Kruskal-type path a change in scale, at the minimax rate (Section \ref{sec:hdlss}). In Example
\ref{exa:scale} it detects the change in all $1000$ data sets and locates it exactly in $915$ (Section
\ref{sec:backtoexamples}).

The price of using a single path, which has only $n-1$ edges, is paid for small changes: in a smooth parametric
family a change of size $\epsilon$ is detected when $\epsilon\gg n^{-1/4}$, while a method tuned to the parameter
needs only $\epsilon\gg n^{-1/2}$. This is the price of run counts, not of the path: the band scans of Section
\ref{sec:beyond} use more of the path order, remain exact and recover part of the loss. The SHP scan is designed for
the opposite situation: unknown and possibly non-Gaussian distributions, changes in scale or shape, and dimensions
that may exceed the sample size.

The rest of the article is organised as follows. Section \ref{sec:method} defines the SHP scan and the purity,
proves large-sample consistency and gives the exact calibration and confidence set. Section \ref{sec:paths} asks
which orderings can replace the shortest path, Section \ref{sec:localisation} studies localisation and small
changes, Section \ref{sec:hdlss} treats high dimension, Section \ref{sec:multi} several change-points and Section
\ref{sec:dependent} serially dependent data. Section \ref{sec:beyond} collects exact methods that use more of the
path than the run count. Sections \ref{sec:simul} and \ref{sec:realdata} report a simulation study and a real-data
analysis, and Section \ref{sec:conclude} concludes. All proofs are in the Appendix.

\section{The SHP scan}
\label{sec:method}

This section defines the SHP scan, returns to the two examples of Section \ref{sec:motivation},
shows that the scan is consistent against every change in fixed dimension, and shows how it is
calibrated exactly.

\FloatBarrier
\subsection{The shortest Hamiltonian path}
\label{sec:runstat}

A Hamiltonian path is an ordering $(v_1,\ldots,v_n)$ of the observations. Its length is the sum
of the distances between consecutive observations, and the shortest Hamiltonian path is the
ordering of smallest length. Finding it exactly is NP-hard \citep{garey1990computers}, so we
allow two cheaper paths.

\begin{definition}[Admissible paths]
\label{def:paths}
The \emph{Kruskal-type path} \citep{kruskal1956on,biswas2014distribution} adds the pairs of
observations in increasing order of distance, skipping any pair that would close a loop or give
an observation three neighbours, until $n-1$ pairs have been added. A path is \emph{2-optimal} if
reversing any stretch of it does not make it shorter. A path is \emph{admissible} if it is the
Kruskal-type path or a 2-optimal path.
\end{definition}

The exact shortest path is 2-optimal, and so is the output of the 2-opt local search of
\citet{croes1958} and \citet{lin1965}. We recommend the Kruskal-type path, which takes $O(n^{2}\log n)$
operations. Section \ref{sec:paths} shows that the fixed-dimensional theory holds for a much larger class of
orderings, and Section \ref{sec:hdscale} that in high dimension 2-opt should not be added: for a change of
scale the Kruskal-type path attains the minimax rate, while for 2-optimal paths we can prove only a slower
rate, and in simulation 2-opt loses most of the power.

\begin{definition}[Equivariant path rule]
\label{def:equiv}
A rule that builds a path, possibly with some extra randomness, is \emph{equivariant} if relabelling
the observations relabels the path in the same way, in distribution.
\end{definition}

Any algorithm becomes equivariant if it is run on a randomly relabelled copy of the data, and we
always do this. The path may be built from the Euclidean distance or from any other
dissimilarity (Section \ref{sec:distance}).

\FloatBarrier
\subsection{From a two-sample test to a scan}
\label{sec:scan}

The scan is built from a two-sample test. If the change-point were known to be at $t$, the
problem would be to test whether the \emph{early} sample $\{\Xvec_1,\ldots,\Xvec_t\}$ and the
\emph{late} sample $\{\Xvec_{t+1},\ldots,\Xvec_n\}$ come from the same distribution. The
two-sample test of \citet{biswas2014distribution} does this as the run test of
\citet{waldwolfowitz1940} does on the line: it builds the shortest Hamiltonian path through the pooled
sample, reads the sample labels along it, and rejects when there are few runs of equal labels. Few runs mean
that the path visits long stretches of one sample before it moves to the other, so the two samples
occupy different regions. The change-point is unknown, so we compute this two-sample statistic at every
split and take the most extreme one. The path is built once: only the labels change with $t$.

Fix a split $t\in\{1,\ldots,n-1\}$. Mark each observation as ``early'' if its index is at most $t$
and ``late'' otherwise, and read the marks along the path. The number of runs of equal marks is
\begin{equation}
\label{eq:Rdef}
  R_n(t)=1+\sum_{k=1}^{n-1}\bigl|\mathbf 1\{v_k\le t\}-\mathbf 1\{v_{k+1}\le t\}\bigr| ,
\end{equation}
and $C_n(t)=R_n(t)-1$ is the number of path edges that cross from early to late. Under $H_0$,
\begin{equation}
\label{eq:EV}
  \begin{gathered}
  E_n(t)=\E_0R_n(t)=1+e_n(t),\qquad
  e_n(t)=\frac{2t(n-t)}{n},\\
  V_n(t)=\Var_0R_n(t)=\frac{e_n(t)\{e_n(t)-1\}}{n-1},
  \end{gathered}
\end{equation}
so $e_n(t)$ is the number of crossing edges expected by chance. We standardise the run count and
take the most extreme split:
\begin{equation}
\label{eq:Zdef}
  Z_n(t)=\frac{R_n(t)-E_n(t)}{V_n(t)^{1/2}},\qquad
  \Tdel=\min_{t\in\mathcal T_\delta}Z_n(t),\qquad
  \hat\tau_n=\argmin_{t\in\mathcal T_\delta}Z_n(t).
\end{equation}
The search is restricted to $\mathcal T_\delta=\{t:\ n\delta<t<n-n\delta\}$ for a small trimming
fraction $\delta$, such as $0.1$. We reject $H_0$ when $\Tdel$ is small, and estimate the
change-point by $\hat\tau_n$ (the smallest minimiser) and the change-fraction by
$\hat\gamma_n=\hat\tau_n/n$.

\FloatBarrier
\subsection{An illustration}
\label{sec:toy}

\begin{figure}[!htbp]
  \centering
  \includegraphics[width=0.85\textwidth]{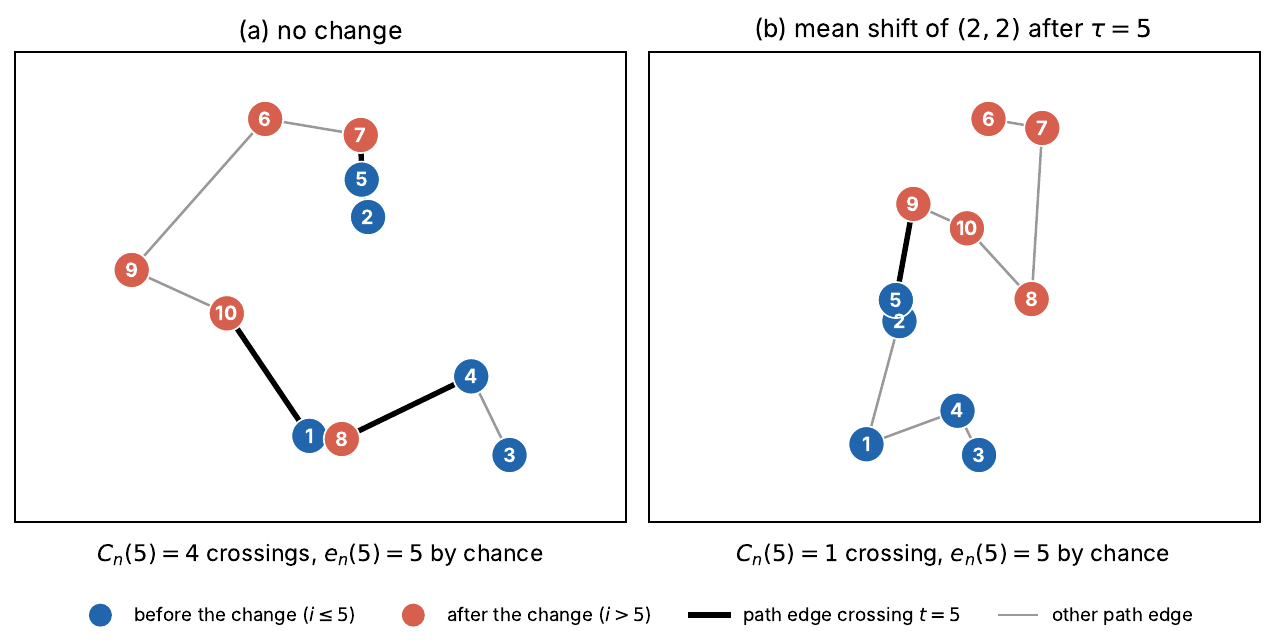}

  \smallskip
  {\footnotesize
  \begin{tabular}{c | c c c | c c c}
    \hline
    & \multicolumn{3}{c|}{(a)} & \multicolumn{3}{c}{(b)}\\
    $t$ & path order & $R_n(t)$ & $Z_n(t)$ & path order & $R_n(t)$ & $Z_n(t)$\\
    & {3 4 ~8 1 10 9 6 7 5 2} &  & & {3 4 1~ 2 5 9 10 8  7 6} &  &\\
    \hline
    1 & \whc \whc \whc \blc \whc \whc \whc \whc \whc \whc & 3 & 0.5000 & \whc \whc \blc \whc \whc \whc \whc \whc \whc \whc & 3 & 0.5000 \\
    2 & \whc \whc \whc \blc \whc \whc \whc \whc \whc \blc & 4 & -0.2261 & \whc \whc \blc \blc \whc \whc \whc \whc \whc \whc & 3 & -1.3568 \\
    3 & \blc \whc \whc \blc \whc \whc \whc \whc \whc \blc & 5 & -0.1637 & \blc \whc \blc \blc \whc \whc \whc \whc \whc \whc & 4 & -0.9820 \\
    4 & \blc \blc \whc \blc \whc \whc \whc \whc \whc \blc & 5 & -0.5620 & \blc \blc \blc \blc \whc \whc \whc \whc \whc \whc & 2 & -2.6693 \\
    5 & \blc \blc \whc \blc \whc \whc \whc \whc \blc \blc & 5 & -0.6708 & \blc \blc \blc \blc \blc \whc \whc \whc \whc \whc & 2 & -2.6833 \\
    6 & \blc \blc \whc \blc \whc \whc \blc \whc \blc \blc & 7 & 0.8429 & \blc \blc \blc \blc \blc \whc \whc \whc \whc \blc & 3 & -1.9668 \\
    7 & \blc \blc \whc \blc \whc \whc \blc \blc \blc \blc & 5 & -0.1637 & \blc \blc \blc \blc \blc \whc \whc \whc \blc \blc & 3 & -1.8003 \\
    8 & \blc \blc \blc \blc \whc \whc \blc \blc \blc \blc & 3 & -1.3568 & \blc \blc \blc \blc \blc \whc \whc \blc \blc \blc & 3 & -1.3568 \\
    9 & \blc \blc \blc \blc \whc \blc \blc \blc \blc \blc & 3 & 0.5000 & \blc \blc \blc \blc \blc \blc \whc \blc \blc \blc & 3 & 0.5000 \\
    \hline
  \end{tabular}}
  \caption{How the scan works. Top: ten points in the plane joined by their Kruskal-type path; (a) no
  change, (b) a mean shift of $(2,2)$ after $\tau=5$. Points are numbered by time and coloured blue
  ($i\le5$) or red ($i>5$); the black edges cross the split $t=5$. Bottom: for each split $t$, the
  marks read along the path (blue: early, $i\le t$; red: late, $i>t$), the number of runs $R_n(t)$ and the
  standardised scan $Z_n(t)$.}
  \label{fig:toy}
\end{figure}

Figure \ref{fig:toy} shows how the scan works on two sequences of ten points in the plane, joined by
their Kruskal-type paths. In both panels the first five points are the same standard normal sample. In
panel (a) the last five points come from the same distribution: there is no change, the path moves back and
forth between early and late observations, and at $t=5$ it crosses the split $C_{10}(5)=4$ times, close to
the $e_{10}(5)=5$ crossings expected by chance. In panel (b) the last five points have mean $(2,2)$. The path
visits the first group and then the second, so at $t=5$ it crosses only once, $R_{10}(5)=2$, and
$Z_{10}(5)=-2.68$ is the minimum of the scan; $\hat\tau_{10}=5$. The table below the plots repeats the
computation at every split: in panel (a) the scan stays between $-1.4$ and $0.8$, in panel (b) it drops
sharply at $t=4$ and $t=5$.

\FloatBarrier
\subsection{Purity: how well the path sorts the two groups}
\label{sec:puritydef}

The run count is easiest to read through the crossing edges. Fix a split $t$ and colour every
observation according to whether it comes before or after $t$. An edge of the path is a
\emph{crossing edge} if its two ends have different colours, and $C_n(t)$ counts these edges. How many
should we expect? If the colours were assigned to the observations at random, each of the $n-1$ edges
would join an early and a late observation with probability $2t(n-t)/\{n(n-1)\}$, so the expected
number of crossing edges is
\[
  (n-1)\cdot\frac{2t(n-t)}{n(n-1)}=\frac{2t(n-t)}{n}=e_n(t),
\]
which is exactly the null mean in \eqref{eq:EV}. A path that has sorted the two groups crosses much
less often than this. The natural measure of sorting is therefore the fraction of chance crossings
that the path avoids.

\begin{definition}[Purity]
\label{def:purity}
The \emph{purity} of the split $t$, and the purity at the change-point, are
\begin{equation}
\label{eq:purity}
  \Pi_n(t)=1-\frac{C_n(t)}{e_n(t)}
  =\frac{e_n(t)-C_n(t)}{e_n(t)},\qquad \Pi_n=\Pi_n(\tau).
\end{equation}
\end{definition}

\begin{figure}[!htbp]
  \centering
  \includegraphics[width=\textwidth]{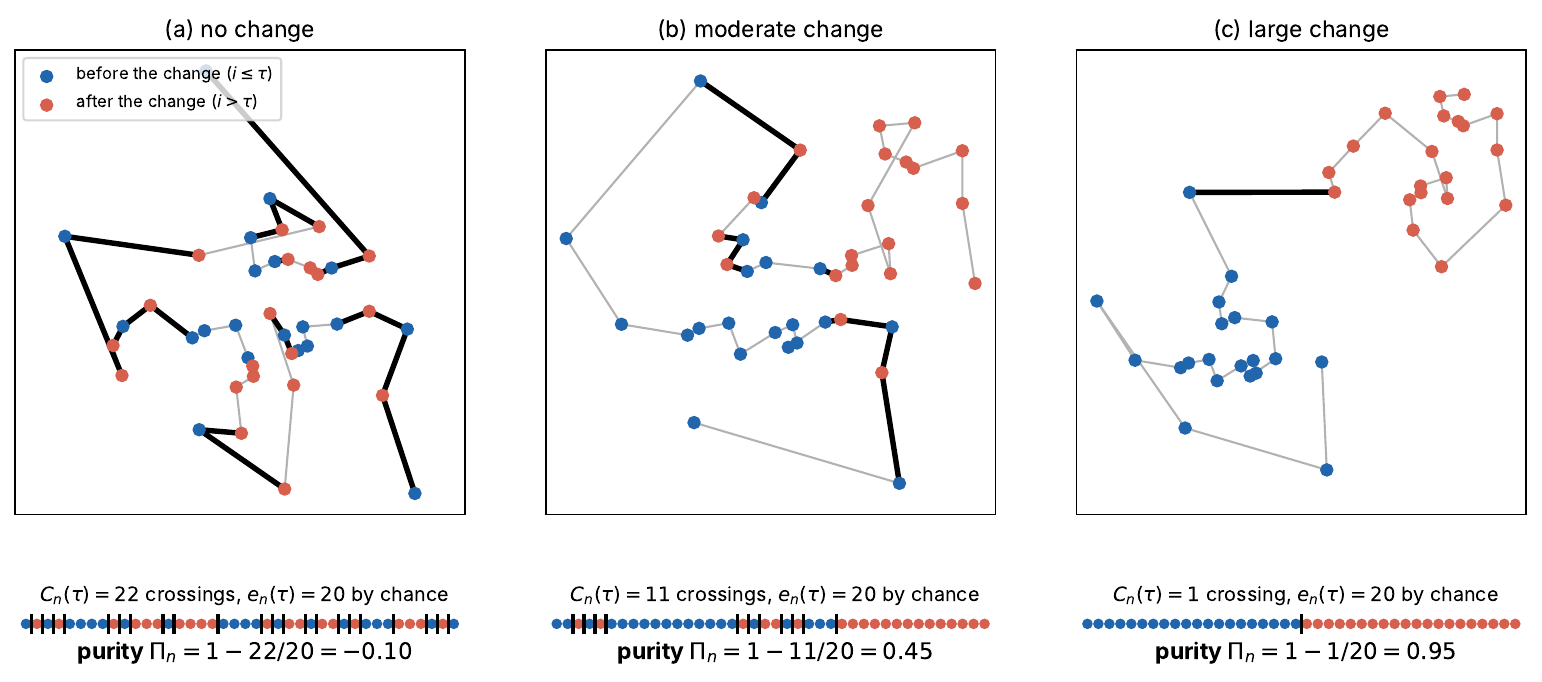}
  \caption{What the purity measures. Top: $n=40$ points in the plane, $20$ before the change
  (blue) and $20$ after it (red), joined by their Kruskal-type path; the edges that cross the change are
  black. The same standard normal sample is used in each panel, with the points after the change
  shifted by $0$, $2.2$ and $6$ units. Bottom: the path read as a line of marks, with a bar at every
  crossing edge. Chance would give $e_n(\tau)=20$ crossings; the purity is the fraction of them the
  path avoids.}
  \label{fig:purityidea}
\end{figure}

The purity has three reference values, illustrated in Figure \ref{fig:purityidea}.
\begin{enumerate}[label=(\roman*),leftmargin=2em]
\item $\Pi_n(t)\approx0$: the path crosses as often as chance, as under $H_0$, where
$\E_0\Pi_n(t)=0$ and the fluctuations are of order $n^{-1/2}$ (panel (a)).
\item $\Pi_n(t)=1-1/e_n(t)\approx1$: the path crosses exactly once, so it visits all the early
observations before all the late ones; this is the largest possible value (panel (c)).
\item $\Pi_n(t)<0$: the path crosses more often than chance, which can happen by chance or when the
two groups are interleaved.
\end{enumerate}
Values in between measure partial sorting: $\Pi_n=0.45$ in panel (b) means that the path avoids
$45\%$ of the crossings that chance would produce.

The scan is simply a purity scan: for every data set,
\begin{equation}
\label{eq:Zpurity}
  Z_n(t)=-(n-1)^{1/2}\,\Pi_n(t)\,\{1-1/e_n(t)\}^{-1/2}
\end{equation}
(Lemma \ref{lem:purity}), and the last factor is $1+O(1/n)$. So $\hat\tau_n$ is essentially the
split of largest purity, and the test rejects when the largest purity is too large to be due to
chance, that is, larger than a multiple of $n^{-1/2}$. The purity at the true change-point, $\Pi_n$,
is the quantity that drives all the theory that follows: the larger it is, the easier the change is
to detect and the more precisely it is located (Section \ref{sec:localisation}).

\paragraph{Notation}
For later reference we collect the main notation. The sample size is $n$, the dimension $d$, the
change-point $\tau$ and the change-fraction $\gamma=\tau/n$; $\Fdist$ and $\Gdist$, with densities $f$ and
$g$ when these exist, are the distributions before and after the change. At a split $t$, $R_n(t)$ is the
number of runs along the path and $C_n(t)=R_n(t)-1$ the number of path edges that cross the split; under
$H_0$ the expected number of crossing edges is $e_n(t)=2t(n-t)/n$, and the purity of the split is
$\Pi_n(t)=1-C_n(t)/e_n(t)$, with $\Pi_n=\Pi_n(\tau)$ the purity at the change-point. We write $Z_n(t)$ for the
standardised scan, $\Tdel$ for the test statistic, $\Psi_{n,\delta}$ for its null distribution function and
$\hat\tau_n$ for the estimated change-point; $\delta$ is the trimming fraction and $\mathcal T_\delta$ the set of
splits searched. The depth $D$ of the change, the limit of $\Pi_n$, is introduced in Section
\ref{sec:depth}, and $s(\vartheta)=\log\{\vartheta/(1-\vartheta)\}$ denotes the logit of a split position
$\vartheta=t/n$.

\FloatBarrier
\subsection{Back to the motivating examples}
\label{sec:backtoexamples}

Table \ref{tab:examples-shp} repeats the experiment of Table \ref{tab:intro-compare} with the SHP
scan and with the other competitors of Section \ref{sec:simdesign}: the generalized and max-type
edge-count scans of \citet{chuchen2019}, which were designed for changes in scale, and the energy and
kernel scans. A third column changes location and scale together ($\mathcal N(0.3\,\mathbf 1,1.3\,\mathbf
I)$ after the change). Every method is calibrated with $999$ permutations; for the SHP scan this only
simulates, once for $n=40$, the distribution-free null of Section \ref{sec:calibration}.

In Example \ref{exa:scale} the SHP scan detects the change in every data set and locates it exactly in
$915$ of them. The generalized and max-type scans on the NNG also detect it every time, but are exact in
only $519$ and $622$ data sets; on the MST they detect it at most $380$ times, and the energy and kernel
scans fewer than $190$ times. When location and scale change together, the scale change works against
the location change: the MST scan detects the change only $10$ times, and the NNG scan places it at least
three observations away in $959$ of its $994$ detections, while the SHP scan is exact in $963$ data sets,
like the energy and kernel scans ($973$). In Example \ref{exa:loc} the order is reversed. Every
coordinate carries the change, and the energy and kernel scans, which use the size of all $\binom n2$
distances, locate it exactly in $964$ data sets, against $909$ for the NNG scan and $780$ for the SHP scan,
which detects it in $966$. This is the price of a single path discussed in Section \ref{sec:offers}.

\begin{table}[!htbp]
	\centering
	{\footnotesize
	\setlength{\tabcolsep}{4pt}
	\begin{tabular}{|l|c c c c c|c c c c c|c c c c c|}
		\hline
		& \multicolumn{5}{c|}{Example \ref{exa:loc} (location)} & \multicolumn{5}{c|}{Example \ref{exa:scale} (scale)} & \multicolumn{5}{c|}{location and scale} \\
		\hline
		$|\tau-\widehat{\tau}|$ & 0 & 1 & 2 & $\geq 3$ & Total &0 & 1 & 2 & $\geq 3$ & Total& 0 & 1 & 2 & $\geq 3$ & Total\\
		\hline
		MDP & 373 & 169 & 28 & 169 & 739 & 1 & 8 & 0 & 59 & 68 & 420 & 152 & 31 & 167 & 770\\
		MST & 767 & 150 & 40 & 41 & 998 & 0 & 0 & 0 & 1 & 1 & 0 & 1 & 3 & 6 & 10\\
		NNG & 909 & 87 & 4 & 0 & 1000 & 0 & 0 & 0 & 982 & 982 & 0 & 3 & 32 & 959 & 994\\
		\hline
		MST, generalized & 576 & 124 & 60 & 133 & 893 & 31 & 18 & 17 & 206 & 272 & 21 & 21 & 15 & 211 & 268\\
		MST, max-type & 606 & 133 & 67 & 122 & 928 & 90 & 31 & 28 & 231 & 380 & 63 & 35 & 28 & 232 & 358\\
		NNG, generalized & 895 & 92 & 10 & 3 & 1000 & 519 & 180 & 88 & 213 & 1000 & 483 & 205 & 101 & 211 & 1000\\
		NNG, max-type & 898 & 91 & 9 & 2 & 1000 & 622 & 157 & 77 & 144 & 1000 & 550 & 171 & 88 & 191 & 1000\\
		\hline
		Energy & 964 & 36 & 0 & 0 & 1000 & 22 & 20 & 29 & 116 & 187 & 973 & 26 & 1 & 0 & 1000\\
		Kernel & 964 & 36 & 0 & 0 & 1000 & 23 & 17 & 30 & 112 & 182 & 973 & 26 & 1 & 0 & 1000\\
		\hline
		SHP & 780 & 65 & 34 & 87 & 966 & 915 & 48 & 8 & 29 & 1000 & 963 & 25 & 8 & 4 & 1000\\
		\hline
	\end{tabular}}
	\caption{Table \ref{tab:intro-compare} with the generalized and max-type edge-count scans
	\citep{chuchen2019}, the energy and kernel scans and the SHP scan added, and a third setting in which
	location and scale change together ($\mathcal N(0.3\,\mathbf 1,1.3\,\mathbf I)$ after the change);
	$n=40$, $d=500$, $\tau=20$, level $5\%$, $999$ permutations, $1000$ data sets.}
	\label{tab:examples-shp}
\end{table}

The reason is visible in the order in which the path visits the observations. In high dimension the
path visits all observations before the change in one block and all observations after it in
another; when the scale changes, it uses three blocks, with the less spread group in the middle
(Figure \ref{fig:blocks} in Section \ref{sec:hdlss}). Either way the path crosses the change at most
twice, so the split at $\tau$ is almost pure. A graph in which an observation can have many neighbours
has no such constraint. Section \ref{sec:hdlss} makes this precise.

\FloatBarrier
\subsection{Large-sample consistency}
\label{sec:consistency}\label{sec:lsc}\label{sec:depth}\label{sec:regimes}

The first property to ask of a nonparametric method is that it detects every change when enough data
are available. Throughout, $d$ is fixed, $0<\delta<\gamma<1-\delta$ and $\tau=\lfloor n\gamma\rfloor$.

\paragraph{The depth of a change}
How pure can the split at $\tau$ be when $n$ is large? Let $f$ and $g$ be the densities before and
after the change, let $m_\gamma=\gamma f+(1-\gamma)g$ be the density of an observation drawn from the
pooled sample, and let
\begin{equation}
\label{eq:pidef}
  \pi(\xvec)=\pi_\gamma(\xvec)=\frac{\gamma f(\xvec)}{m_\gamma(\xvec)}
\end{equation}
be the probability that an observation found at $\xvec$ comes from before the change. In fixed
dimension a short path joins observations that are close to each other. The two ends of an edge at
$\xvec$ then come from different sides of the change with probability about
$2\pi(\xvec)\{1-\pi(\xvec)\}$, while an edge drawn at random crosses with probability
$2\gamma(1-\gamma)$. Averaging over $\xvec$,
\begin{equation}
\label{eq:depthheur}
  \E_{m_\gamma}\bigl[2\pi(\Xvec)\{1-\pi(\Xvec)\}\bigr]
  =2\gamma(1-\gamma)\int\frac{fg}{m_\gamma},
\end{equation}
so a short path avoids the fraction $1-\int fg/m_\gamma$ of the chance crossings.

\begin{figure}[!htbp]
  \centering
  \includegraphics[width=\textwidth]{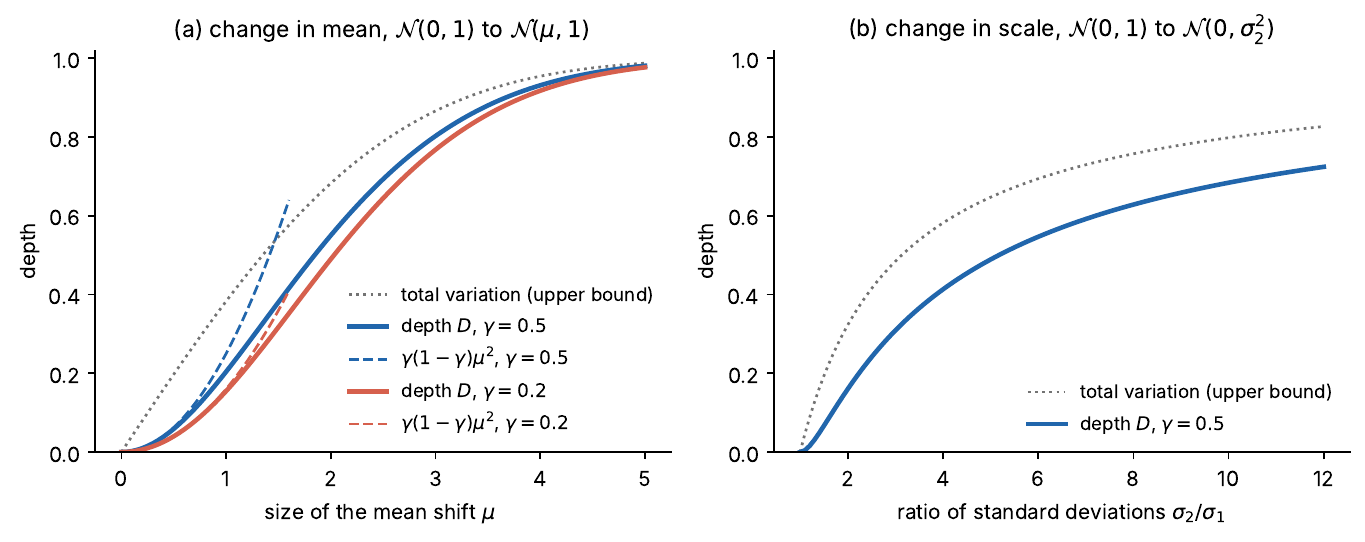}
  \caption{The depth $D$ of Definition \ref{def:depth} for normal distributions. (a) A shift of the
  mean by $\mu$ standard deviations (in any dimension, with identity dispersion, $\mu$ is the length of the shift), for change-fractions $\gamma=0.5$ and $0.2$ (solid). The dashed lines are
  the small-shift approximation $D\approx\gamma(1-\gamma)\mu^{2}$, accurate up to $\mu\approx1$. (b) A
  change of the standard deviation by the factor $\sigma_2/\sigma_1$ in one dimension, $\gamma=0.5$. In both panels the dotted
  line is the total variation distance, an upper bound for $D$ (Proposition \ref{prop:depth}).}
  \label{fig:depth}
\end{figure}

\begin{definition}[Depth]
\label{def:depth}
The \emph{depth} of the change is
\begin{equation}
\label{eq:depthdef}
  D=1-\int\frac{fg}{m_\gamma}
  =\gamma(1-\gamma)\int\frac{(f-g)^{2}}{m_\gamma}
  =\frac{\Var_{m_\gamma}\{\pi(\Xvec)\}}{\gamma(1-\gamma)} .
\end{equation}
\end{definition}
The depth lies between $0$ and $1$. It is $0$ exactly when $\Fdist=\Gdist$ and $1$ exactly
when $\Fdist$ and $\Gdist$ live on disjoint sets, and $D\le\mathrm{TV}(\Fdist,\Gdist)$, the
total variation distance (Proposition \ref{prop:depth}). The last form in \eqref{eq:depthdef} gives a second reading: $D$ is
the fraction of the uncertainty about ``before or after'', measured by the variance $\gamma(1-\gamma)$,
that is removed by knowing where an observation lies. Figure \ref{fig:depth} shows how large $D$ is for
normal distributions. A mean shift of one standard deviation in the middle of the sample gives $D=0.20$, so a
short path avoids a fifth of the chance crossings at the change-point; a shift of two standard deviations
gives $D=0.55$, and doubling the standard deviation gives $D=0.16$. For small shifts $D$ grows like the
square of the shift, which is the origin of the detection boundary $n^{-1/4}$ in Section \ref{sec:small}.

The depth is a known divergence: it is the Henze-Penrose divergence of \citet{berisha2016}, which bounds
the Bayes risk of classifying an observation as ``before'' or ``after''. It is also the limit of the
cross-count of the minimum spanning tree: the Friedman-Rafsky statistic \citep{friedman1979multivariate},
divided by the sample size, tends to $2\gamma(1-\gamma)(1-D)$ \citep{henze1999multivariate}. So in fixed
dimension the path and the minimum spanning tree see the same signal; Remark \ref{rem:tree} shows that
the path has less noise.

\begin{assumption}[Densities]
\label{asm:tail}
$\Fdist$ and $\Gdist$ have densities on $\Real^{d}$.
\end{assumption}

\begin{theorem}[Consistency and optimal localisation in fixed dimension]
\label{thm:fixed}
Let $d$ be fixed, let Assumption \ref{asm:tail} hold with $\Fdist\neq\Gdist$, and let the path be
admissible. As $n\to\infty$:
\begin{enumerate}
\item[(a)] the test is consistent: its power tends to one at every level;
\item[(b)] the change-point is located to within $O_{\pr}(1)$ observations: for every
$r\ge2/D$,
\[
  \limsup_{n\to\infty}\pr\bigl(|\hat\tau_n-\tau|>r\bigr)\le2\Bigl(1+\frac8{D^{2}}\Bigr)
  e^{-D^{2}r/8};
\]
\item[(c)] this rate is optimal: for every estimator $\tilde\tau$ and every $r$, there is a
change-point at which $\pr(|\tilde\tau-\tau|>r)\ge\frac14(\int\sqrt{fg})^{4r+2}$, which is
bounded away from zero unless $\Fdist$ and $\Gdist$ live on disjoint sets.
\end{enumerate}
\end{theorem}

No moment, tail, support or smoothness condition is used. The key step is that the purity at the
change-point converges to the depth, $\Pi_n\to D>0$, because a path in fixed dimension has few long
edges (Proposition \ref{prop:curve}); the bound on their number is taken from \citet{ghoshalghosh2026}. Part (b) then follows from the finite-sample bound of Theorem
\ref{thm:loc} in Section \ref{sec:localisation}, with $\Pi_n$ replaced by its limit $D$. Part (c) shows
that no method can do better than $O_{\pr}(1)$ observations: near the change, finitely many
observations cannot tell $\Fdist$ from $\Gdist$ with certainty.

\begin{figure}[!htbp]
  \centering
  \includegraphics[width=\textwidth]{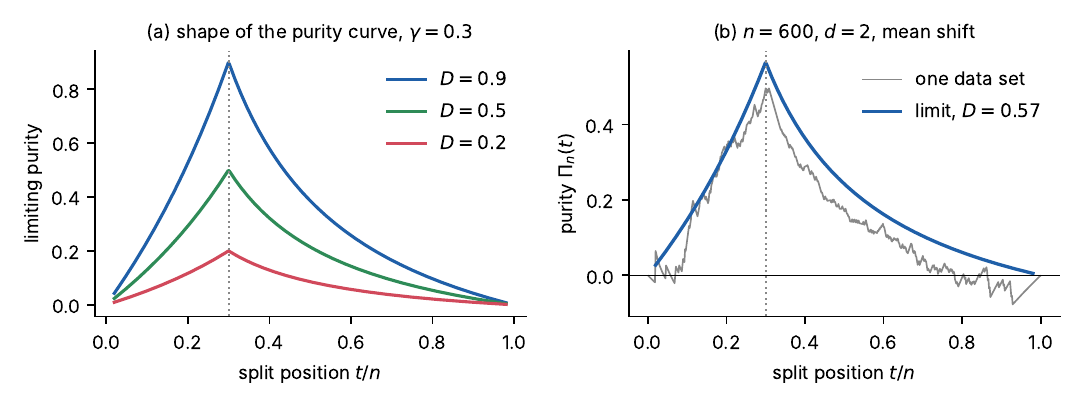}
  \caption{(a) The limiting purity curve $\varpi(\cdot;\gamma)$ for three depths. (b) The
  purity $\Pi_n(t)$ of every split for one data set ($n=600$, $d=2$, a mean shift of $1.5$ in
  each coordinate at $\tau=180$) and its limit.}
  \label{fig:purity}
\end{figure}

\begin{remark}[The purity curve]
\label{rem:curve}
More is true: the purity of every split converges, uniformly, to the curve
\begin{equation}
\label{eq:factor}
  \varpi(\vartheta;\gamma)=D\,\exp\{-|s(\vartheta)-s(\gamma)|\},
  \qquad
  \mathfrak w(\vartheta;\gamma)=-\varpi(\vartheta;\gamma),
\end{equation}
a peak of height $D$ at the change that decays on both sides exactly like the null
correlation of Remark \ref{rem:ou} below (Figure \ref{fig:purity}). The distributions enter only
through the height $D$.
\end{remark}

\begin{remark}[Why a path and not a spanning tree]
\label{rem:tree}\label{sec:why}
Any spanning tree $G$ of the pooled sample, such as the minimum spanning tree, gives a scan of the
same kind: count the edges $C_G(t)$ that cross the split and standardise them over random
relabellings, as in \citet{chen2015graph}. Every spanning tree has $n-1$ edges, so the null mean is
$e_n(t)$ for all of them, but the null variances differ: for every $n\ge4$ and $t$,
\begin{equation}
\label{eq:treevar}
  \Var_0\{C_G(t)\mid G\}-\Var_0\{C_n(t)\}
  =\Bigl\{\sum_{i=1}^{n}(\deg_G i-2)^{2}-2\Bigr\}\,
  \frac{t(n-t)\{(n-2t)^{2}-(n-2)\}}{n(n-1)(n-2)(n-3)}
\end{equation}
(Proposition \ref{prop:tree}). The first factor is zero for a path and positive for every other tree.
In fixed dimension the minimum spanning tree has the same limiting cross-count as the path, so the
two scans see the same signal $D$, but if $n^{-1}\sum_i(\deg_Gi-2)^{2}\to v_G$, then
\[
  \frac{Z_G(\tau)}{\sqrt n}\ \pconv\ -D\Bigl\{1+v_G\,\frac{(1-2\gamma)^{2}}{4\gamma(1-\gamma)}\Bigr\}^{-1/2},
  \qquad\text{while}\qquad \frac{Z_n(\tau)}{\sqrt n}\ \pconv\ -D .
\]
The tree loses a factor that grows with the spread of its degrees and with the distance of the change
from the centre; the minimum spanning tree keeps a positive fraction of its vertices as leaves
\citep{steele1987}, so $v_G>0$ for it.
\end{remark}

\FloatBarrier
\subsection{Exact calibration, \texorpdfstring{$p$}{p}-values and a confidence set}
\label{sec:calibration}\label{sec:exact}

\begin{figure}[!htbp]
  \centering
  \includegraphics[width=\textwidth]{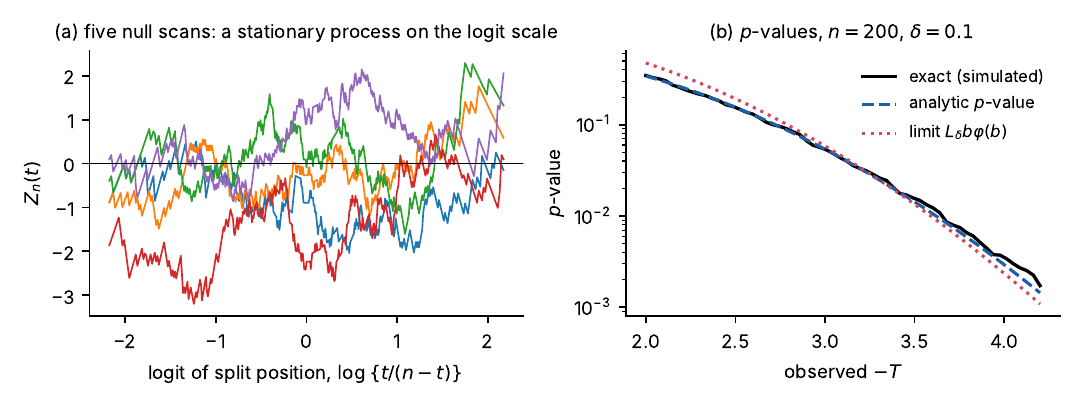}
  \caption{(a) Five null scans $Z_n(t)$, $n=500$, plotted against the logit of the split
  position. (b) The exact null $p$-value of $-\Tdel$ ($n=200$, $\delta=0.1$, from $40\,000$
  random permutations), the approximation \eqref{eq:pvalue} and the leading term
  $L_\delta b\varphi(b)$.}
  \label{fig:null}
\end{figure}

Under $H_0$ the order in which the path visits the observations is a uniformly random permutation
of $\{1,\ldots,n\}$, whatever the distribution, the dimension, the distance and the path rule
(Theorem \ref{thm:null}). The null distribution function $\Psi_{n,\delta}$ of $\Tdel$ therefore
depends only on $n$ and $\delta$, and can be tabulated once by simulating random permutations, at
$O(n)$ cost per replication. Three cut-offs are available.
\begin{enumerate}[label=(\roman*),leftmargin=2em]
\item The exact quantile
\begin{equation}
\label{eq:cutoff}
  c_{n,\delta,\alpha}=\max\{x:\ \Psi_{n,\delta}(x)\le\alpha\},
\end{equation}
simulated from random permutations.
\item An analytic $p$-value. Let $L_\delta=2\log\{(1-\delta)/\delta\}$, the length of the search
range on the logit scale. For an observed $\Tdel=-b$, the $p$-value is approximately
\begin{equation}
\label{eq:pvalue}
  p_n(b)=b^{2}\sum_{t\in\mathcal T_\delta}w_t\,\nu\bigl(b\sqrt{2w_t}\bigr)
  \Bigl\{1-\Phi(b)+\frac{\kappa_t}{6}(b^{2}-1)\varphi(b)\Bigr\},
  \qquad w_t=\frac{n}{t(n-t)},
\end{equation}
where $\Phi$ and $\varphi$ are the standard normal distribution function and density,
$\nu(x)=2x^{-1}\{\Phi(x/2)-\tfrac12\}/\{(x/2)\Phi(x/2)+\varphi(x/2)\}$ corrects for the
discreteness of the splits \citep{siegmund1988,siegmundyakir2007}, and $\kappa_t$ is the exact
skewness of $-Z_n(t)$ (Lemma \ref{lem:thirdmoment}). For large $n$ the sum has a closed form:
\begin{equation}
\label{eq:pvalueclosed}
  p_n(b)\approx L_\delta b^{2}\{1-\Phi(b)\}
  +\frac{1}{\sqrt n}\Bigl[\frac{a_\delta}{6}b^{2}(b^{2}-1)\varphi(b)
  -0.824\,b_\delta\, b^{3}\{1-\Phi(b)\}\Bigr],
\end{equation}
with $a_\delta=2(1-2\delta)/\{\delta(1-\delta)\}-2L_\delta$ and
$b_\delta=4(1-2\delta)/\{\delta(1-\delta)\}^{1/2}$. Here $\sum_tw_t\to L_\delta$, the skewness is
$\kappa_t=n^{-1/2}(1-2\vartheta)^{2}/\{\vartheta(1-\vartheta)\}\{1+O(n^{-1})\}$ with $\vartheta=t/n$, whose
weighted sum gives $a_\delta$, and $\nu(x)\approx e^{-0.583x}$ \citep{siegmundyakir2007}, whose
logarithm summed over the splits gives $-0.583\sqrt2\,b_\delta b/\sqrt n$, with
$b_\delta=\int_\delta^{1-\delta}\{\vartheta(1-\vartheta)\}^{-3/2}d\vartheta$ and $0.583\sqrt2=0.824$. The leading term
is the tail of the limiting Ornstein-Uhlenbeck maximum (Proposition \ref{prop:nulllimit}):
$L_\delta b^{2}\{1-\Phi(b)\}\sim L_\delta\,b\,\varphi(b)$ as $b\to\infty$. For $\delta=0.1$ and $b=3$,
\eqref{eq:pvalueclosed} is within $10\%$ of \eqref{eq:pvalue} for $n\ge500$ and within $5\%$ for $n\ge1000$;
for smaller $n$ we use \eqref{eq:pvalue}.
\item A conservative cut-off that needs no simulation, from the union bound
\begin{equation}
\label{eq:bonf}
  \Psi_{n,\delta}(-x)\le\sum_{t\in\mathcal T_\delta}
  \pr_0\Bigl\{R_n(t)\le E_n(t)-xV_n(t)^{1/2}\Bigr\},
\end{equation}
in which every term is an explicit finite sum (Lemma \ref{lem:runpmf}).
\end{enumerate}
Figure \ref{fig:null}(b) and Table \ref{tab:cutoffs} show that \eqref{eq:pvalue} is accurate from
$n=50$. We recommend $\delta=0.1$ with \eqref{eq:pvalue}, and the exact cut-off when $n<200$; with
$\delta=0.05$ the size of \eqref{eq:pvalue} can reach $0.064$.

\begin{table}[!htbp]
\centering
{\small
\begin{tabular}{@{}rcccccc@{}}
\toprule
& exact & \multicolumn{2}{c}{analytic \eqref{eq:pvalue}} & \multicolumn{2}{c}{conservative \eqref{eq:bonf}} \\
\cmidrule(lr){3-4}\cmidrule(lr){5-6}
$n$ & cut-off & cut-off & size & cut-off & size \\
\midrule
50 & 3.01 & 2.95 & 0.053 & 3.18 & 0.023\\
100 & 2.98 & 3.00 & 0.043 & 3.43 & 0.021\\
200 & 3.03 & 3.03 & 0.051 & 3.60 & 0.013\\
500 & 3.04 & 3.04 & 0.049 & 3.79 & 0.007\\
1000 & 3.04 & 3.04 & 0.050 & 3.95 & 0.004\\
\bottomrule
\end{tabular}}
\caption{Cut-offs for $-\Tdel$ at level $0.05$ with $\delta=0.1$, and their true sizes.}
\label{tab:cutoffs}
\end{table}

\paragraph{A confidence set for the change-point}\label{sec:confset}The same symmetry gives exact inference about where the change is. Fix a candidate
$t\in\mathcal T_\delta$. The path splits its positions into the $t$ positions that carry the
indices $1,\ldots,t$ and the $n-t$ positions that carry the others. Let
\begin{equation}
\label{eq:Sstat}
  S_n(t)=\min_{s\in\mathcal T_\delta}Z_n(s)-Z_n(t)\ \le\ 0,
\end{equation}
which is very negative when some other split is much purer than $t$. A reference law for $S_n(t)$
is obtained by keeping the path and the two sets of positions fixed, and placing the indices
$1,\ldots,t$ on their positions in a uniformly random order and, independently, the indices
$t+1,\ldots,n$ on theirs. Write $S^{\ast}_n(t)$ for the statistic computed after such a shuffle,
$\pr^{\ast}$ for the shuffling probability, and
\begin{equation}
\label{eq:cspvalue}
  p_n(t)=\pr^{\ast}\bigl\{S^{\ast}_n(t)\le S_n(t)\bigr\},\qquad
  \mathcal C_{n,\alpha}=\{t\in\mathcal T_\delta:\ p_n(t)>\alpha\}.
\end{equation}
The path is built once. Each shuffle costs $O(n)$, and in practice $p_n(t)$ is replaced by
$\{1+\#(b\le B:\ S^{\ast b}_n(t)\le S_n(t))\}/(B+1)$ for $B$ independent shuffles. The set
$\mathcal C_{n,\alpha}$ has coverage at least $1-\alpha$ for every $n$, $d$ and pair of
distributions (Theorem \ref{thm:confset}).

\paragraph{Why the calibration is exact} Both constructions rest on one symmetry of the path.

\begin{theorem}[Exact null distribution]
\label{thm:null}
Suppose that under $H_0$ the observations are exchangeable (for instance, independent and identically
distributed), and that the path is built by an equivariant rule. Then for every $n$ the null distribution of
$(\Tdel,\hat\tau_n)$ depends only on $n$, not on the distribution of the data, on $d$, on the distance or on the
path rule. In particular the test that rejects when $\Tdel\le c_{n,\delta,\alpha}$ has size at most $\alpha$ for
every $n$.
\end{theorem}

The reason is that every Hamiltonian path is a line: under $H_0$, relabelling the observations only
shuffles them along the line, so the order in which the path visits them is a uniformly random permutation
(Lemma \ref{lem:uniform}(i)). The null distribution can be simulated from random permutations, at $O(n)$ cost
per replication. Its large-sample form explains the analytic $p$-value \eqref{eq:pvalue}. Recall the search
length $L_\delta=2\log\{(1-\delta)/\delta\}$ on the logit scale.

\begin{proposition}[The null limit]
\label{prop:nulllimit}
Under the conditions of Theorem \ref{thm:null}, as $n\to\infty$, $\Tdel\dconv-\max_{0\le s\le L_\delta}U(s)$, where
$U$ is a stationary Ornstein-Uhlenbeck process with unit variance and correlation $e^{-|s-s'|}$, and
$s(\hat\tau_n/n)-s(\delta)$ converges in distribution to the location of that maximum. As $b\to\infty$,
$\pr\{\max_{0\le s\le L_\delta}U(s)>b\}=L_\delta\,b\,\varphi(b)\{1+o(1)\}$.
\end{proposition}

The confidence set rests on the second half of the same symmetry.

\begin{theorem}[Exact confidence set]
\label{thm:confset}
Let the observations be independent, with $\Xvec_1,\ldots,\Xvec_\tau$ identically distributed and
$\Xvec_{\tau+1},\ldots,\Xvec_n$ identically distributed (the two laws may coincide), let $\tau\in\mathcal T_\delta$, and
let the path be built by an equivariant rule. Then $\pr\{p_n(\tau)\le\alpha\}\le\alpha$ for every
$\alpha\in(0,1)$, so $\pr(\tau\in\mathcal C_{n,\alpha})\ge1-\alpha$ for every $n$, $d$, pair of distributions and
distance. The same holds when $p_n(t)$ is computed from $B$ shuffles.
\end{theorem}

\begin{remark}[Why an Ornstein-Uhlenbeck limit]
\label{rem:ou}
Under $H_0$, the correlation of the run counts at splits $t_1\le t_2$ tends to
$\vartheta_1(1-\vartheta_2)/\{(1-\vartheta_1)\vartheta_2\}=e^{-|s(\vartheta_2)-s(\vartheta_1)|}$,
where $\vartheta_j=t_j/n$ (Lemma \ref{lem:moments}). So, on the logit scale, the null
scan is a stationary process with exponentially decaying correlation (Figure
\ref{fig:null}(a)). In fact, as the split moves, the centred crossing count follows an
exact discrete Ornstein-Uhlenbeck recursion (Lemma \ref{lem:ou}).
\end{remark}

\begin{remark}[Why the confidence set is exact, and how long it is]
\label{rem:confset}
Theorem \ref{thm:confset} uses the second half of the symmetry behind Theorem \ref{thm:null}. If $\tau$ is the true
change-point, relabelling the observations within each segment does not change the law of the
data, so, given which positions of the path carry early indices, the early indices are placed
on them in a uniformly random order, and so are the late ones (Lemma \ref{lem:uniform}(ii)).
The shuffles in \eqref{eq:cspvalue} reproduce exactly this conditional law. Nothing is
assumed about the two distributions, and the path is not rebuilt. The set is also short: a
wrong split $t$ is excluded once $|t-\tau|$ exceeds a multiple of
$\Pi_n^{-2}\log\{1/(\alpha\Pi_n^{2})\}$, except with probability that decays exponentially, and
in fixed dimension $\mathcal C_{n,\alpha}$ contains $O_{\pr}(1)$ splits, the optimal order
(Proposition \ref{prop:cslength}). For comparison, the conformal confidence sets of
\citet{dandapanthula2025} need a score function learned from the data.
\end{remark}

\FloatBarrier
\subsection{Summary of the procedure}
\label{sec:practice}

For a single change-point the method is as follows.
\begin{enumerate}[leftmargin=2em]
\item Compute the pairwise distances and build the Kruskal-type path, after a random relabelling of the
observations; $O(n^{2}\log n)$ operations after the distances. When $n$ is too large to store the distances,
use the Hilbert-curve order of Proposition \ref{prop:members}(ii), $O(nd+n\log n)$ operations.
\item Compute $R_n(t)$, $Z_n(t)$ and the purity for every $t\in\mathcal T_\delta$ with $\delta=0.1$;
$O(n)$ operations, since $R_n(t+1)-R_n(t)$ depends only on the two path neighbours of observation
$t+1$.
\item Compute the $p$-value from \eqref{eq:pvalue}, or the exact cut-off \eqref{eq:cutoff} when
$n<200$, and reject $H_0$ if it is at most $\alpha$.
\item If $H_0$ is rejected, report $\hat\tau_n$ and, if wanted, the confidence set
$\mathcal C_{n,\alpha}$ of \eqref{eq:cspvalue}.
\end{enumerate}
For several change-points use Section \ref{sec:multi}; for serially dependent data, Section
\ref{sec:dependent}. The \textsf{R} package \textsf{shpcp}, which implements all of
these steps, is available at \coderepo; the code for the simulations and data analyses of this article is
available from the authors on request.

\section{Which paths work? Asymptotic locality}
\label{sec:paths}

The shortest Hamiltonian path cannot be computed exactly for large $n$, and Theorem \ref{thm:fixed} was
stated for two approximations, the Kruskal-type path and 2-optimal paths. This raises a natural
question: which orderings of the observations can replace the shortest path, and what does the choice of
ordering cost? This section gives a complete answer in fixed dimension. The path enters the whole
large-sample theory through a single number, and the orderings that lose nothing are exactly those that
are \emph{asymptotically local}: they rarely jump between distant regions of the sample space. The
class is much larger than the two rules of Definition \ref{def:paths}. It contains the nearest-neighbour
tour and, remarkably, the order along a space-filling curve, which needs no distances at all and costs
$O(n\log n)$ operations.

\begin{figure}[!htbp]
  \centering
  \includegraphics[width=\textwidth]{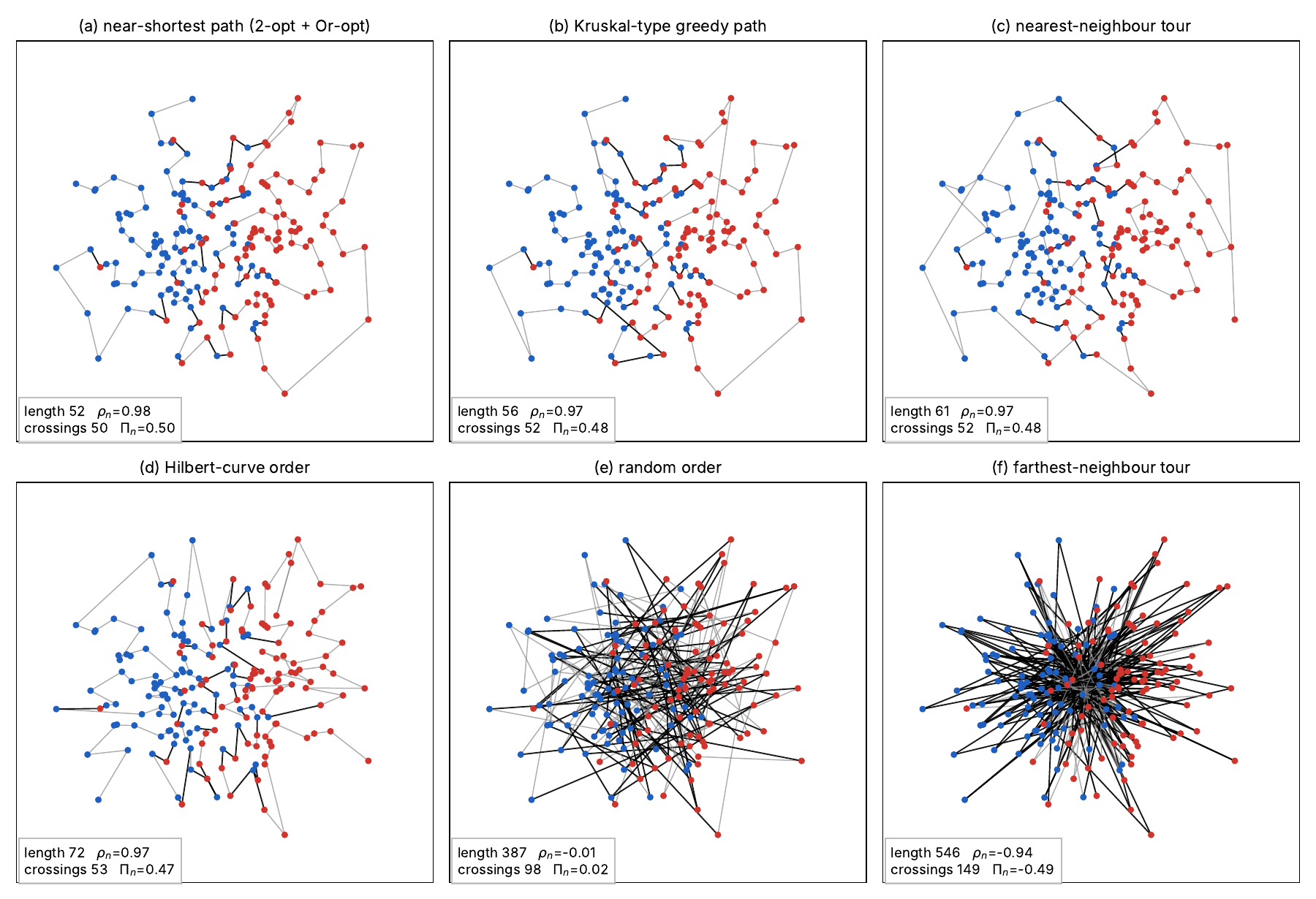}
  \caption{Six orderings of the same sample: $n=200$ points in the plane, $100$ standard normal
  (blue, before the change) and $100$ shifted by $1.6$ in the first coordinate (red, after it). Black edges
  cross the change. Each panel gives the length of the path, its posterior autocorrelation $\rho_n$
  (Definition \ref{def:rho}), the number of crossing edges and the purity $\Pi_n$ at the change-point. Panels
  (a) to (d) are asymptotically local (Definition \ref{def:local}) and have $\rho_n$ close to one; they
  avoid about half of the $e_n(\tau)=100$ chance crossings. The random order (e) has $\rho_n\approx0$ and
  sees nothing; the farthest-neighbour tour (f) has $\rho_n<0$ and makes the change look like the opposite
  of a change.}
  \label{fig:paths}
\end{figure}

Figure \ref{fig:paths} shows six ways of ordering the same $200$ points. The first four look alike at a
glance and, as we shall see, behave alike; the last two do not.

\FloatBarrier
\subsection{One number per path}
\label{sec:rho}

Recall the probability $\pi(\xvec)=\gamma f(\xvec)/m_\gamma(\xvec)$ that an observation found at $\xvec$
comes from before the change \eqref{eq:pidef}, and let $u=\pi-\gamma$ be its centred version.

\begin{definition}[Posterior autocorrelation of a path]
\label{def:rho}
For a path $(v_1,\ldots,v_n)$ through $\Xvec_1,\ldots,\Xvec_n$, let
$\zvec_k=\Xvec_{v_k}$ and
\begin{equation}
\label{eq:rho}
  \rho_n=\frac{\sum_{k=1}^{n-1}u(\zvec_k)\,u(\zvec_{k+1})}{\sum_{i=1}^{n}u(\Xvec_i)^{2}}\in[-1,1].
\end{equation}
\end{definition}

$\rho_n$ is the lag-one autocorrelation of the sequence $\pi(\zvec_1),\pi(\zvec_2),\ldots$ read along the
path: it is close to one when $\pi$ changes slowly as we walk along the path, zero when consecutive
observations are unrelated, and negative when the path keeps jumping between regions where $\pi$ is
high and regions where it is low. It is the roughness of Definition \ref{def:roughness} in units of the
variance of $\pi$: since every inner vertex lies on two edges,
\begin{equation}
\label{eq:rhorough}
  1-\rho_n=\frac{\mathcal R_n+u(\zvec_1)^{2}+u(\zvec_n)^{2}}{2\sum_{i=1}^{n}u(\Xvec_i)^{2}} .
\end{equation}
The next theorem says that $\rho_n$ is all that matters. Write $\varpi_n(\vartheta)=D_n\exp\{-|s(\vartheta)-s(\tau/n)|\}$
for the purity curve of Remark \ref{rem:curve} at sample size $n$, with $D_n$ the depth for $\gamma=\tau/n$.

\begin{theorem}[Path-efficiency factorisation]
\label{thm:factor}
Let the observations be independent, $\Xvec_1,\ldots,\Xvec_\tau\sim\Fdist$ and
$\Xvec_{\tau+1},\ldots,\Xvec_n\sim\Gdist$ with $D_n>0$, and let the path be built by any equivariant rule.
There is a constant $C_\delta$, depending only on $\delta$, such that for every $n$, $d$, pair of
distributions and $\iota\in(0,1)$, with probability at least $1-\iota$,
\begin{equation}
\label{eq:factor2}
  \sup_{t\in\mathcal T_\delta}\bigl|\Pi_n(t)-\rho_n\,\varpi_n(t/n)\bigr|
  \le C_\delta\Bigl\{\frac{\log(n/\iota)}{n}\Bigr\}^{1/2},
\end{equation}
and in particular $|\Pi_n-\rho_nD_n|\le C_\delta\{\log(n/\iota)/n\}^{1/2}$.
\end{theorem}

In words: whatever the rule, the purity curve of the path is the ideal curve $\varpi$ of Remark
\ref{rem:curve}, shrunk by the factor $\rho_n$. The dimension, the distributions and the rule enter only
through $D_n$ and $\rho_n$. The theorem is non-asymptotic and needs no density, moment or smoothness
condition (for general $\Fdist,\Gdist$, $\pi$ is a Radon-Nikodym derivative; if $\pi$ is constant we put $\rho_n=1$). Its proof (Appendix
\ref{app:class}) is the purity decomposition \eqref{eq:decomptau} rewritten with \eqref{eq:rhorough}.

\begin{corollary}[Everything the path does, in fixed dimension]
\label{cor:factor}
Let $\Fdist\ne\Gdist$ be fixed, $\tau=\lfloor n\gamma\rfloor$, and $\rho_n\pconv\rho$.
\begin{enumerate}
\item[(i)] $\Pi_n\pconv D$ if and only if $\rho=1$; in general $\Pi_n\pconv\rho D$.
\item[(ii)] If $\rho>0$ the test is consistent, $\hat\tau_n/n\pconv\gamma$, and Theorem \ref{thm:fixed}(b)
holds with $D$ replaced by $\rho D$. If $\rho<0$ the power tends to zero.
\item[(iii)] In the local experiment of Theorem \ref{thm:local} below, the drift $h$ becomes $\rho h$. So the
relative efficiency at the scale $n^{-1/4}$ of a rule with factor $\rho_A$ with respect to a rule with factor
$\rho_B$, the limiting ratio of the sample sizes that give the same local power, is $(\rho_A/\rho_B)^{2}$, and
all rules with $\rho=1$ are first-order equivalent. (Classical Pitman efficiency, at the scale $n^{-1/2}$, is
zero for every rule; compare \citet{bhattacharya2019}.)
\end{enumerate}
\end{corollary}

\FloatBarrier
\subsection{Asymptotically local orderings}
\label{sec:local}

When is $\rho=1$? Intuitively, when the path rarely jumps over a long distance. For $\lambda>0$ and
$R<\infty$, let
\begin{equation}
\label{eq:Nlong}
  N_n(\lambda,R)=\#\bigl\{k:\ \|\zvec_k-\zvec_{k+1}\|>\lambda,\ \ \|\zvec_k\|\le R,\ \|\zvec_{k+1}\|\le R\bigr\}
\end{equation}
be the number of long edges of the path inside the ball of radius $R$.

\begin{definition}[Asymptotically local rule]
\label{def:local}
An equivariant path rule is \emph{asymptotically local} if, for every probability density $m$ on
$\Real^{d}$ and every $\lambda>0$ and $R<\infty$, when $\Xvec_1,\ldots,\Xvec_n$ are independent with
density $m$,
\[
  \frac{N_n(\lambda,R)}{n}\pconv0 .
\]
\end{definition}

A local rule may have many long edges, and its long edges may be arbitrarily long; what it may not do is
spend a positive fraction of its edges on jumps of a fixed size inside a fixed ball. The next result says
that this is exactly what is needed.

\begin{theorem}[Asymptotic locality is necessary and sufficient]
\label{thm:class}
Let $d$ be fixed. For an equivariant path rule the following are equivalent.
\begin{enumerate}
\item[(a)] The rule is asymptotically local.
\item[(b)] For every pair of densities $f,g$ that are not mutually singular and every
$\gamma\in(0,1)$, with $\tau=\lfloor n\gamma\rfloor$, the purity at the change-point converges to the
depth: $\Pi_n\pconv D$.
\end{enumerate}
Under (a), the conclusions of Theorem \ref{thm:fixed}(a)--(b) and of Remark \ref{rem:curve} hold for the rule
whenever $\Fdist$ and $\Gdist$ are not mutually singular. They hold for every $\Fdist\ne\Gdist$ if, in addition,
$N_n(\lambda,R)/n\to0$ uniformly over all samples for every $\lambda$ and $R$, as for the rules of Proposition
\ref{prop:members}(i)--(ii).
\end{theorem}

So asymptotic locality is the largest class of path rules for which the SHP scan reaches the depth
against every pair of distributions that are not mutually singular. Necessity is shown by building, for any rule that is not local, a pair of densities
whose posterior $\pi$ is a checkerboard on the scale of the long jumps (Appendix \ref{app:class}).

\begin{proposition}[Members of the class]
\label{prop:members}
Each of the following rules, run on a randomly relabelled copy of the data, is asymptotically local.
\begin{enumerate}
\item[(i)] The Kruskal-type path and every 2-optimal path, hence the exact shortest path and every
$k$-opt or Lin-Kernighan local optimum. For these $N_n(\lambda,R)\le C_d(R/\lambda)^{d}$ for every
sample, with no probability involved.
\item[(ii)] \emph{Space-filling curve orders.} Map the data into the unit cube by
\[
  \psi(\xvec)=\{\Phi(x^{(1)}),\ldots,\Phi(x^{(d)})\},
\]
with $\Phi$ the standard normal distribution function, and sort the observations by their position along the Hilbert curve. Then, for every sample,
\[
  N_n(\lambda,R)\le\{c_d/(\lambda\varphi(R))\}^{d},
\]
where $c_d$ depends only on $d$ and
$\varphi$ is the standard normal density. The rule needs no distances and costs $O(nd+n\log n)$
operations.
\item[(iii)] With Definition \ref{def:local} restricted to densities with bounded support: every rule whose
path is at most $\alpha_n$ times longer than the shortest one, with $\alpha_n=o(n^{1/d})$. This includes the nearest-neighbour tour
($\alpha_n=O(\log n)$), insertion heuristics, the doubled minimum spanning tree ($\alpha_n\le4$) and the
Christofides tour ($\alpha_n\le3$).
\end{enumerate}
The random order is not local ($\rho_n\pconv0$, so the scan is inconsistent), and neither is the
farthest-neighbour tour (in Figure \ref{fig:paths}, $\rho_n=-0.94$).
\end{proposition}

\begin{figure}[!htbp]
  \centering
  \includegraphics[width=\textwidth]{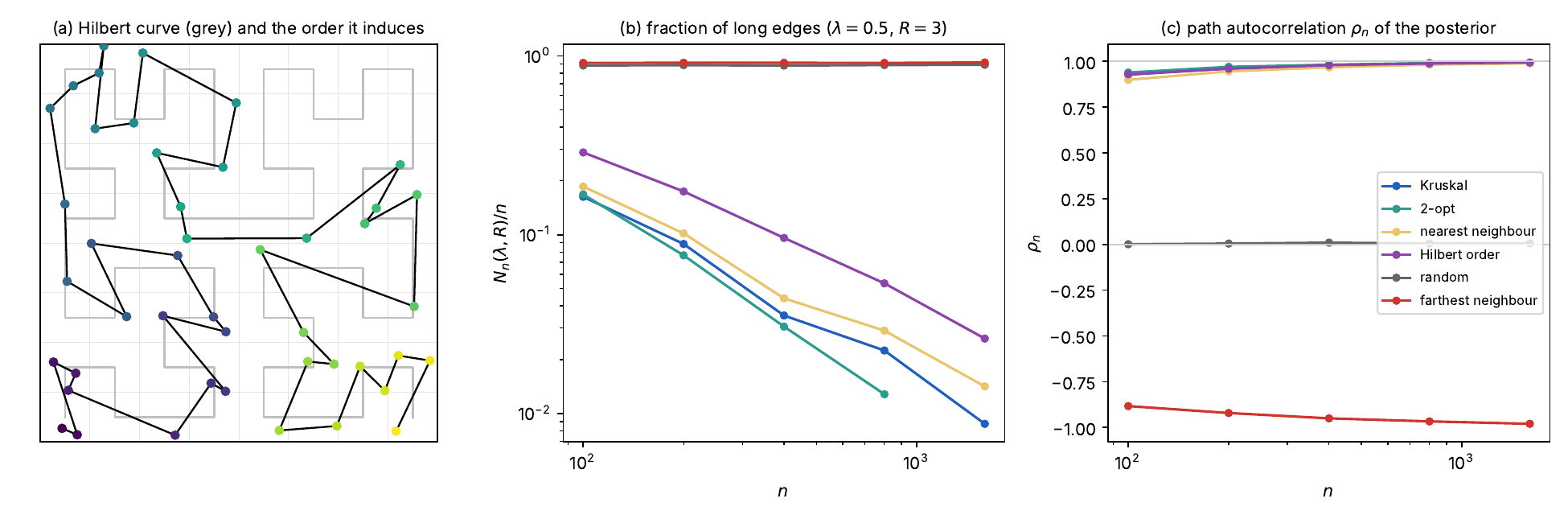}
  \caption{Asymptotic locality. (a) The Hilbert curve of order three (grey) and the order it induces on
  $45$ uniform points (colour from first to last). (b) The fraction $N_n(\lambda,R)/n$ of long edges
  ($\lambda=0.5$, $R=3$) against $n$, for normal data with a mean shift of $1$ at $\tau=n/2$. (c) The
  posterior autocorrelation $\rho_n$. The four local rules have $\rho_n\to1$; the random order has
  $\rho_n\approx0$ and the farthest-neighbour tour $\rho_n\approx-1$.}
  \label{fig:locality}
\end{figure}

The Hilbert curve \citep{sagan1994} is a continuous curve that passes through every point of the unit cube;
sorting points by the time at which the curve visits them keeps nearby points close in the order, because
the curve is H\"older continuous with exponent $1/d$. Figure \ref{fig:locality}(a) shows the curve and the
order it induces; panels (b) and (c) show that the fraction of long edges vanishes, and $\rho_n$ tends to
one, for every local rule, but not for the random and farthest-neighbour orders. Table
\ref{tab:factor} checks Theorem \ref{thm:factor} and Corollary \ref{cor:factor} quantitatively: for every rule
the purity at the change is $\rho_nD$, and the whole purity curve is scaled by $\rho_n$.

\begin{table}[!htbp]
\centering
{\footnotesize\setlength{\tabcolsep}{4pt}
\begin{tabular}{@{}lccccccc@{}}\toprule
& & & & curve & \multicolumn{2}{c}{power} & median\\
Path rule & $\Pi_n(\tau)$ & $\rho_nD$ & $\rho_n$ & ratio & shift $1$ & shift $0.5$ & $|\hat\tau_n-\tau|$\\\midrule
Kruskal-type & 0.203 & 0.197 & 0.988 & 0.93 & 1.00 & 0.30 & 4\\
Hilbert-curve order & 0.203 & 0.197 & 0.988 & 0.99 & 1.00 & 0.38 & 6\\
Nearest-neighbour tour & 0.206 & 0.196 & 0.986 & 0.92 & 1.00 & 0.27 & 6\\
Kruskal, blocks of 4 shuffled & 0.152 & 0.147 & 0.740 & 0.72 & 0.97 & 0.18 & 8\\
Random order & $-0.004$ & $0.000$ & $-0.002$ & $-0.02$ & 0.07 & 0.07 & 342\\
Farthest-neighbour tour & $-0.195$ & $-0.188$ & $-0.945$ & $-0.92$ & 0.00 & 0.02 & 424\\\bottomrule
\end{tabular}}
\caption{Theorem \ref{thm:factor} in simulation: $d=2$, $n=1000$, $\gamma=0.4$, a normal mean shift of
$1$ ($D=0.199$) and of $0.5$ ($D=0.057$), $60$ data sets. ``Curve ratio'' is $\Pi_n(\gamma n/2)/\varpi(\gamma/2)$,
predicted to be $\rho_n$. $\Pi_n(\tau)-\rho_nD$ is within $1.5$ standard errors of zero for every rule. In the
fourth rule the Kruskal path is cut into blocks of four consecutive observations whose order is shuffled,
so a quarter of the edges become random jumps and $\rho_n\approx3/4$. Power of the one-sided scan at level
$0.05$; the last column is for the shift of $1$.}
\label{tab:factor}
\end{table}

\begin{remark}[Choosing a rule]
\label{rem:choose}
In fixed dimension all local rules are first-order equivalent (Corollary \ref{cor:factor}(iii)); they differ
at second order, through the rate at which $\rho_n\to1$, which for smooth $\pi$ is of the order of the
gradient-weighted sum of squared edge lengths: for the rules of Proposition \ref{prop:members}(i), $n^{-1}$ for $d=1$,
$n^{-1}\log n$ for $d=2$ and $n^{-2/d}$ for $d\ge3$.
In high dimension the differences are first order: Section \ref{sec:hdscale} shows that the Kruskal-type
path sees a change of scale at the minimax rate, while every 2-optimal path, the exact shortest path
included, does not. We therefore recommend the Kruskal-type path, and the Hilbert-curve order when $n$ is
so large that the $\binom n2$ distances cannot be stored.
\end{remark}

\section{Localisation: one quantity for every regime}
\label{sec:localisation}\label{sec:purity}

Theorem \ref{thm:fixed} is asymptotic, and it says nothing about high dimension or about changes that
shrink with $n$. This section gives a bound on the localisation error that holds for every $n$, $d$
and pair of distributions, and depends on the data only through the purity $\Pi_n=\Pi_n(\tau)$ at the
change-point. $\Pi_n$ is a random variable, not a parameter: it measures how well this particular path
has sorted the two groups, and it cannot be computed in practice because $\tau$ is unknown. Its
population counterpart is the depth $D$. Splitting the problem this way separates probability from
geometry: Theorem \ref{thm:loc} turns any value of $\Pi_n$ into an error bound, with no assumption on the
distributions, and each regime then only has to say how large $\Pi_n$ is. Since the error is of order
$\Pi_n^{-2}$ observations, the whole story fits in one display:
\begin{equation}
\label{eq:story}
  \renewcommand{\arraystretch}{1.2}
  \begin{array}{lccl}
    \text{regime} & \Pi_n & & |\hat\tau_n-\tau|\\
    \hline
    d\text{ fixed, change of fixed size} & \to D>0 & \Longrightarrow & O_{\pr}(1)\ \text{(Theorem \ref{thm:fixed})}\\
    d\text{ fixed, small change} & \approx D_n\to0 & \Longrightarrow & O_{\pr}(D_n^{-2})\ \text{(Theorem \ref{thm:small})}\\
    d\text{ large} & \approx1 & \Longrightarrow & 0\ \text{with high probability (Theorem \ref{thm:high})}
  \end{array}
\end{equation}

\FloatBarrier
\subsection{Purity controls the error}
\label{sec:loc}

\begin{theorem}[Localisation]
\label{thm:loc}
Let the observations be independent, with $\Xvec_1,\ldots,\Xvec_\tau$ identically distributed
and $\Xvec_{\tau+1},\ldots,\Xvec_n$ identically distributed, and let the path be built by an
equivariant rule. For every $n$, $d$, pair of distributions and distance, whenever
$\tau\in\mathcal T_\delta$ and the purity $\Pi_n$ at the change-point is positive,
\begin{equation}
\label{eq:locsimple}
  \begin{gathered}
  \pr\bigl(|\hat\tau_n-\tau|>r\mid\Pi_n\bigr)
  \le2\Bigl(1+\frac{32}{\Pi_n^{2}}\Bigr)e^{-\Pi_n^{2}r/32}
  +n\,e^{-\Pi_n^{2}\delta n/32}
  \\
  \text{for } r\ge4/\Pi_n \text{ and } n\delta\ge4/\Pi_n .
  \end{gathered}
\end{equation}
\end{theorem}

The data enter only through $\Pi_n$, and the error is of order $1/\Pi_n^{2}$ observations.
The reason is easy to see: moving the split $k$ steps away from $\tau$ adds about $2\Pi_nk$
crossings beyond what chance would give, while random fluctuations are only of order $\sqrt
k$. (The bound holds conditionally on the order in which the path visits the two groups; a
sharper version is \eqref{eq:locbound} in the Appendix.) Figure \ref{fig:loc} shows both
features in simulation. In panel (a) the tail of the error shrinks quickly as the average purity grows.
In panel (b) the same tails are plotted against $\bar\Pi_n^{2}r$, that is, with the error measured in units
of $\bar\Pi_n^{-2}$ observations: the six curves now decay at about the same rate, close to $e^{-\bar\Pi_n^{2}r}$,
as the theorem predicts. The constant $1/32$ in the exponent of \eqref{eq:locsimple} is therefore
conservative by more than an order of magnitude; it is the price of a proof that holds for every $n$,
$d$ and pair of distributions, and is not meant to be sharp. The curves for larger purities start lower because, when the path crosses
the change only a few times, the scan often hits $\tau$ exactly (Remark \ref{rem:highpurity}). The rest of the
paper therefore studies $\Pi_n$.

\begin{figure}[!htbp]
  \centering
  \includegraphics[width=0.95\textwidth]{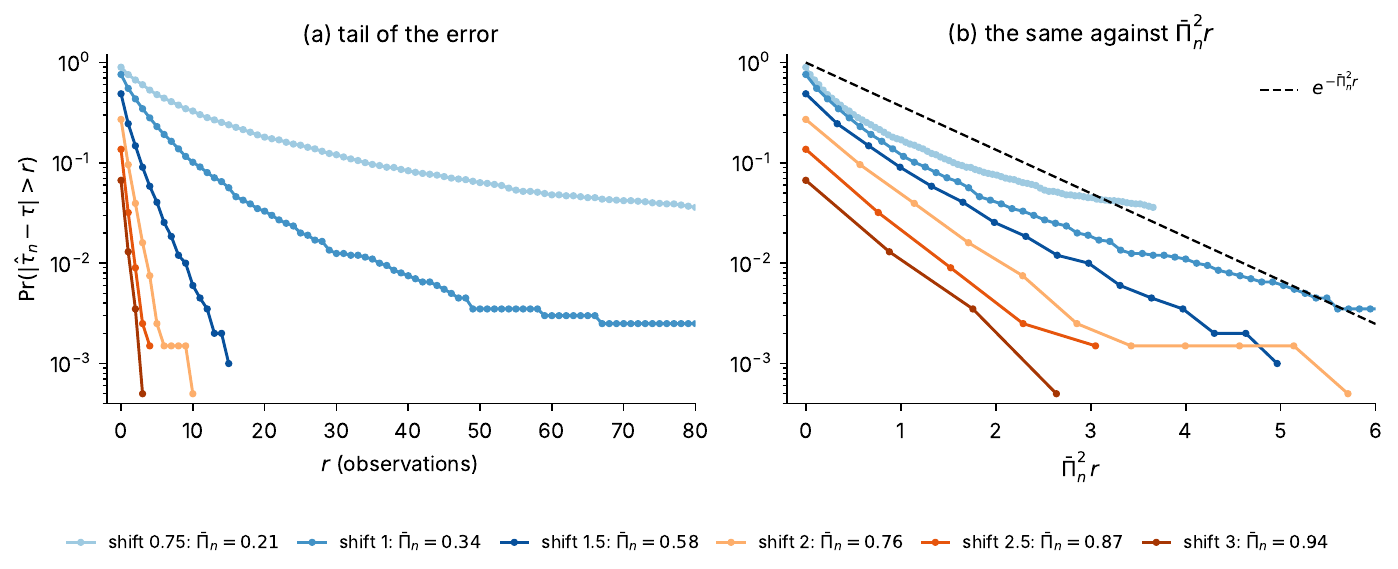}
  \caption{Purity controls the error: $n=400$, $d=2$, $\tau=160$, a mean shift of $c$ in each coordinate
  ($c$ from $0.75$ to $3$), Kruskal-type path, $\delta=0.1$, $2000$ data sets per shift; $\bar\Pi_n$ is the
  average purity at the change-point. (a) The tail probability $\pr(|\hat\tau_n-\tau|>r)$ against $r$, on a
  log scale. (b) The same probabilities against $\bar\Pi_n^{2}r$; the dashed line is $e^{-\bar\Pi_n^{2}r}$. For the
  smallest shift the curve flattens at about $0.04$, the fraction of data sets in which the scan misses
  the change altogether.}
  \label{fig:loc}
\end{figure}

\begin{remark}[Purity close to one]
\label{rem:highpurity}
If the path visits the two groups in at most three blocks, then $\Pi_n\ge1-2/e_n(\tau)$, and a
direct count gives $\pr(|\hat\tau_n-\tau|>r)\le C_rn^{-r-1}+\pr\{R_n(\tau)\ge4\}$ for constants
$C_r$ that depend only on $(r,\gamma,\delta)$ (Proposition \ref{prop:highpurity}). This is the
route to exact recovery in Theorem \ref{thm:high}.
\end{remark}

\paragraph{Where the purity comes from} Let $\gamma=\tau/n$, let $D$ be the depth and $\pi$ the
probability \eqref{eq:pidef}. Heuristic \eqref{eq:depthheur} treats the two ends of every edge as if
they sat at the same point. What it ignores is the change of $\pi$ along an edge.

\begin{definition}[Roughness]
\label{def:roughness}
The \emph{roughness} of the path is
$\mathcal R_n=\sum_{\text{edges }\mathbf{ab}}\{\pi(\mathbf a)-\pi(\mathbf b)\}^{2}$, the sum over its
$n-1$ edges of the squared change of $\pi$ along the edge.
\end{definition}

For every $n$, $d$ and pair of distributions (Lemma \ref{lem:decomp}),
\begin{equation}
\label{eq:decomptau}
  \Pi_n=\underbrace{D}_{\text{depth}}\;-\;\underbrace{\frac{\mathcal R_n}{e_n(\tau)}}_{\text{roughness}}
  \;+\;O_{\pr}\Bigl\{\Bigl(\frac{\log n}{n}\Bigr)^{1/2}\Bigr\},
\end{equation}
and the same holds uniformly over the splits, with the purity curve of Remark \ref{rem:curve} in place
of $D$. The purity is the depth, the best an ideal path can do, minus the roughness, the price of edges
whose two ends have different chances of coming from before the change. There are two ways of making
the roughness small. In fixed dimension edges are short, so $\pi$ varies little along them, the
roughness is $o_{\pr}(n)$ and $\Pi_n\to D$; this is how Theorem \ref{thm:fixed} is proved. In high
dimension the path separates the groups outright, so $\Pi_n$ is close to one whatever the depth
(Section \ref{sec:hdlss}). When the change is small, the first term is of order $D_n\to0$, and the
error, of order $\Pi_n^{-2}$, grows like $D_n^{-2}$ (Section \ref{sec:small}).

\begin{remark}[A non-asymptotic version]
\label{rem:finite}
If $\pi$ is Lipschitz on a ball that carries most of the mass, the roughness of the Kruskal-type path is
at most a constant times $n^{1-2/d}$ for $d\ge3$, and \eqref{eq:decomptau} turns Theorem \ref{thm:loc}
into an unconditional, exponential bound on $\pr(|\hat\tau_n-\tau|>r)$ for every $n$. The dimension then
enters only through a burn-in sample size, after which the path is fine enough for the roughness to be
negligible; for a Gaussian shift it grows like $d^{d/2}$. The explicit constants are not needed for
the rest of the paper, and we leave a sharp treatment to future work.
\end{remark}

\FloatBarrier
\subsection{A change of fixed size: the exact law of the error}
\label{sec:exactlaw}

Theorem \ref{thm:fixed}(b) says that the error $\hat\tau_n-\tau$ stays bounded; its constant $D^{2}/8$ is
crude. The exact limit law is that of the minimiser of a random walk, as for the likelihood estimator of
\citet{hinkley1970}, but with steps that come from counting neighbours along the path. To see the walk,
move the split one step to the right of $\tau$: observation $\tau+1$ changes from ``late'' to ``early'', so
the number of crossing edges changes by $2-2B$, where $B\in\{0,1,2\}$ is the number of its two path
neighbours that are early. In fixed dimension the neighbours sit essentially at the same point $\Yvec$ as
the observation, so given $\Yvec$ each of them is early with probability $\pi(\Yvec)$.

\begin{theorem}[The limit law of the localisation error]
\label{thm:rw}
Let $d$ be fixed, let Assumption \ref{asm:tail} hold with $\Fdist\ne\Gdist$ not mutually singular, let
$\tau=\lfloor n\gamma\rfloor$ with $\delta<\gamma<1-\delta$, and let the path rule be asymptotically local. Let $S$ be the two-sided random walk
with $S(0)=0$,
\[
  S(k)=\sum_{j=1}^{k}\xi^{+}_j,\qquad S(-k)=\sum_{j=1}^{k}\xi^{-}_j\qquad(k\ge1),
\]
with independent steps distributed as
\[
  \xi^{+}=2-2B^{+}-c,\qquad \xi^{-}=2-2B^{-}+c,\qquad c=2(1-2\gamma)(1-D),
\]
where $B^{+}\mid\Yvec\sim\mathrm{Bin}\{2,\pi(\Yvec)\}$ with $\Yvec\sim\Gdist$, and
$B^{-}\mid\Xvec\sim\mathrm{Bin}\{2,1-\pi(\Xvec)\}$ with $\Xvec\sim\Fdist$. Both steps have mean $2D>0$. If $S$
has a unique minimiser $\kappa^{\ast}$ almost surely, which is the case when $c$ is not a rational
number, then
\[
  \hat\tau_n-\tau\ \dconv\ \kappa^{\ast}.
\]
Moreover $\pr(\kappa^{\ast}>r)\le C\rho_+^{\,r}$ and $\pr(\kappa^{\ast}<-r)\le C\rho_-^{\,r}$, with
\[
  \rho_+=\inf_{\lambda>0}e^{-\lambda(2-c)}\,\E_{\Gdist}\bigl\{1-\pi(\Yvec)+\pi(\Yvec)e^{2\lambda}\bigr\}^{2}<1,
\]
and $\rho_-$ defined in the same way with $\Fdist$, $1-\pi$ and $-c$.
\end{theorem}

The limit depends on the distributions only through the law of $\pi$ under $\Fdist$ and under $\Gdist$, and
not on the dimension or on the path rule. Figure \ref{fig:local}(b) compares the limit law with simulation.
The exponential rate is much better than that of Theorem \ref{thm:fixed}(b): for $\mathcal N(0,1)$ against
$\mathcal N(1,1)$ with $\gamma=0.4$, $-\log\rho_+=0.037$, against $D^{2}/8=0.005$. The likelihood estimator,
which knows $f$ and $g$, has rate $-\log\inf_\lambda\int g^{1-\lambda}f^{\lambda}=0.125$ in this example, so the
ratio $\log\rho_+/\log\inf_\lambda\int g^{1-\lambda}f^{\lambda}\approx0.3$ is the efficiency of the localisation;
the band scans of Section \ref{sec:band} narrow the gap in simulation without losing exactness.

\FloatBarrier
\subsection{A change of fixed size: Gaussian fluctuations of the purity}
\label{sec:fclt}

Under $H_0$ the scan is an Ornstein-Uhlenbeck process (Proposition \ref{prop:nulllimit}). Under a fixed
alternative the purity concentrates on the curve $\varpi$, and the next theorem describes how it fluctuates
around it. Write $\bar\gamma=\gamma(1-\gamma)$ and $\mathfrak h(\xvec)=\pi(\xvec)\{1-\pi(\xvec)\}$, and let
$\Xvec\sim m_\gamma$ in the expectations below.

\begin{assumption}[Roughness below the noise]
\label{asm:rough}
$\mathcal R_n=o_{\pr}(\sqrt n)$. By Lemma \ref{lem:rough}(iii) this holds for the rules of Proposition
\ref{prop:members}(i) if $\pi$ is $\kappa_R$-Lipschitz on $\{\|\xvec\|\le R\}$ and, for some $R_n$,
$\kappa_{R_n}^{2}R_n^{2}\varrho_n(d)+\pr(\|\Xvec\|>R_n)=o(n^{-1/2})$; for instance for a change in the
mean or the scale of a normal distribution when $d\le3$.
\end{assumption}

\begin{theorem}[Gaussian fluctuations under a fixed alternative]
\label{thm:fclt}
Let $d$ and $\Fdist\neq\Gdist$ be fixed, not mutually singular, let Assumption \ref{asm:tail} hold,
$\tau=\lfloor n\gamma\rfloor$, and let the path rule be asymptotically local. Then the process
\[
  \mathbb G_n(\vartheta)=\sqrt n\Bigl\{\Pi_n(\lfloor n\vartheta\rfloor)-\varpi(\vartheta)
  +\frac{\mathcal R_n(\lfloor n\vartheta\rfloor)}{e_n(\lfloor n\vartheta\rfloor)}\Bigr\},
  \qquad\vartheta\in[\delta,1-\delta],
\]
converges in finite-dimensional distributions to a centred Gaussian process $\mathbb G$ whose covariance
is given in \eqref{eq:Kfull}; it depends on $\Fdist$ and $\Gdist$ only through the law of $\pi(\Xvec)$, and
under $H_0$ it is the null process of Proposition \ref{prop:nulllimit}. At the change-point,
\begin{gather}
\label{eq:sigmaD}
  \sqrt n\Bigl(\Pi_n-D+\frac{\mathcal R_n}{e_n(\tau)}\Bigr)\ \dconv\ \mathcal N(0,\sigma_D^{2}),\\
  \sigma_D^{2}=\frac{1}{\bar\gamma^{2}}\Bigl[\E \mathfrak h-2\E \mathfrak h^{2}-(\E \mathfrak h)^{2}-\frac{\{\E \mathfrak h(1-\gamma-\pi)\}^{2}}{\bar\gamma}\Bigr],\notag
\end{gather}
with $\mathfrak h$ and $\pi$ evaluated at $\Xvec$. If Assumption \ref{asm:rough} also holds, the roughness terms may be dropped.
\end{theorem}

The three expectations in $\sigma_D^{2}$ are moments of the Bayes posterior $\pi(\Xvec)$; the mean of the
purity depends on the distributions only through $D=1-\E \mathfrak h/\bar\gamma$. Without Assumption \ref{asm:rough} the
roughness is of order $n^{1-2/d}$ for $d\ge3$, which exceeds $\sqrt n$ when $d\ge4$; the same threshold
$d\le3$ appears for the Kozachenko-Leonenko entropy estimator, whose bias is also of order $n^{-2/d}$
\citep{berrett2019}.

\begin{corollary}[Power and a confidence interval for the depth]
\label{cor:alt}
Under Theorem \ref{thm:fclt} and Assumption \ref{asm:rough},
\[
  \Tdel+\sqrt n\,D\ \dconv\ \mathcal N(0,\sigma_D^{2}),\qquad
  \sqrt n\Bigl\{\max_{t\in\mathcal T_\delta}\Pi_n(t)-D\Bigr\}\ \dconv\ \mathcal N(0,\sigma_D^{2}).
\]
So the power at level $\alpha$ is $\Phi\{(\sqrt nD-b_\alpha)/\sigma_D\}+o(1)$, where $-b_\alpha$ is the null
cut-off, and about $\{(b_\alpha+z_{1-\beta}\sigma_D)/D\}^{2}$ observations give power $1-\beta$. With
$c_k=\mathbf 1\{$edge $k$ crosses $\hat\tau_n\}$ and $\ell_k=\mathbf 1\{v_k\le\hat\tau_n\}$ read along the path,
\[
  \widehat{\E \mathfrak h}=\frac{1}{2n}\sum_kc_k,\qquad \widehat{\E \mathfrak h^{2}}=\frac1{4n}\sum_kc_kc_{k+2},\qquad
  \widehat{\E \mathfrak h\pi}=\frac1{2n}\sum_kc_k\ell_{k+2}
\]
are consistent, which gives an estimate $\hat\sigma_D$ and the asymptotic confidence interval
$\max_t\Pi_n(t)\pm z_{1-\alpha/2}\hat\sigma_D/\sqrt n$ for the depth, the Henze-Penrose divergence between the
two segments.
\end{corollary}

\FloatBarrier
\subsection{Small changes}
\label{sec:small}

For a change of fixed size the depth stays away from zero. If the change shrinks as $n$ grows, so
does the depth: for a small change of size $\epsilon$ in a parameter with Fisher information $I$,
$D\approx\gamma(1-\gamma)I\epsilon^{2}$. By Theorem \ref{thm:loc} the error is of order
$\Pi_n^{-2}\approx D^{-2}\asymp\epsilon^{-4}$ observations, while a cumulative-sum statistic designed for
that parameter needs order $\epsilon^{-2}$. The next theorem makes this precise.

For small changes we let the
distributions depend on $n$. The densities before and after the change are
$f_n$ and $g_n$, with depth $D_n$, and $\pi_n=\gamma f_n/(\gamma f_n+(1-\gamma)g_n)$ is the probability
that an observation at a given point comes from before the change.

\begin{assumption}[Regular small change]
\label{asm:small}
There are constants $\kappa_n$ and radii $R_n$ such that $\pi_n$ is $\kappa_n$-Lipschitz on the
ball $\{\|\xvec\|\le R_n\}$ and
\[
  \beta_n=\kappa_n^{2}R_n^{2}\varrho_n(d)+\pr(\|\Xvec\|>R_n)=o(D_n),
\]
where $\Xvec$ is drawn from the pooled distribution and $\varrho_n(1)=n^{-1}$,
$\varrho_n(2)=n^{-1}\log n$ and $\varrho_n(d)=n^{-2/d}$ for $d\ge3$.
\end{assumption}

The assumption says that the density ratio does not oscillate on the scale of the edges of
the path. For a smooth location or scale family with light tails and a change of size
$\epsilon_n$, one can take $\kappa_n\asymp\epsilon_n$ and $R_n\asymp\sqrt{\log n}$; then
$D_n\asymp\epsilon_n^{2}$ and $\beta_n=O(\epsilon_n^{2}n^{-2/d}\log n)=o(D_n)$.

\begin{theorem}[Small changes in fixed dimension]
\label{thm:small}
Let $d$ be fixed, let the path be admissible, and let the densities $f_n$ and $g_n$ depend on $n$,
with depth $D_n\to0$.
\begin{enumerate}
\item[(a)] \emph{No power at the parametric rate.} Let $\{p_\vartheta\}$ be a family of
densities that is differentiable in quadratic mean at $\vartheta_0$, and let $f_n=p_{\vartheta_0}$
and $g_n=p_{\vartheta_0+\mathbf u/\sqrt n}$ for a fixed $\mathbf u$. Then the scan process has the same limit
as under $H_0$, and the power of the test tends to its size.
\item[(b)] \emph{Detection.} Under Assumption \ref{asm:small}, if $\max_{i\le n}|\pi_n(\Xvec_i)-\gamma|\pconv0$ and
$\sqrt n\,D_n\to\infty$, the test is consistent; without the condition on $\pi_n$, $\sqrt n\,D_n/(\log n)^{1/2}\to\infty$
suffices.
\item[(c)] \emph{Exact order and limit law of the error.} Under Assumption \ref{asm:small},
if $\max_{i\le n}|\pi_n(\Xvec_i)-\gamma|\pconv0$ and $nD_n^{2}/\log n\to\infty$, then
$\hat\tau_n-\tau=O_{\pr}(D_n^{-2})$ and
\[
  \frac{D_n^{2}}{2\gamma(1-\gamma)}\,(\hat\tau_n-\tau)\ \weak\ \zeta=
  \operatorname*{argmax}_{u\in\Real}\{B(u)-|u|\},
\]
where $B$ is a two-sided standard Brownian motion with $B(0)=0$.
\end{enumerate}
\end{theorem}

Part (a) holds for every equivariant path rule and every continuous functional of the run
process, in line with the zero Pitman efficiency of edge counts on sparse geometric graphs, the
Hamiltonian path among them \citep{bhattacharya2019}. The reason is that, under $H_0$, the run counts are
asymptotically uncorrelated with the log-likelihood ratio, because every vertex of a path has
two neighbours. Part (b) follows from \eqref{eq:decomptau}: under Assumption \ref{asm:small} the roughness is at
most of order $n\beta_n=o(nD_n)$, and at the change-point the noise is $O_{\pr}(n^{-1/2})$, so
$\Pi_n=D_n+O_{\pr}(\beta_n+n^{-1/2})$. In part
(c) the limit does not depend on $d$, on the distributions, on the distance or on the
admissible path, and the law of $\zeta$ is explicit \citep{yao1987,bhattacharya1976}; the
median of $|\zeta|$ is about $0.37$. The scale $D_n^{-2}$ comes from a random walk: moving the split $k$
steps past $\tau$ adds about $2D_nk$ crossings beyond chance, with fluctuations of variance
$8\gamma(1-\gamma)k$.

For a change of size $\epsilon_n$ in a smooth parametric family with Fisher information $I$,
$D_n=\gamma(1-\gamma)I\epsilon_n^{2}\{1+o(1)\}$, so the test has power tending to one when
$\epsilon_nn^{1/4}\to\infty$ and tending to its size when $\epsilon_n=O(n^{-1/2})$, and
\[
  \epsilon_n^{4}(\hat\tau_n-\tau)\weak\frac{2}{\gamma(1-\gamma)I^{2}}\,\zeta,\qquad\text{while}\qquad
  \epsilon_n^{2}(\hat\tau^{\,\mathrm{CUSUM}}-\tau)\weak\frac4I\,\zeta
\]
for the cumulative-sum estimator in a Gaussian mean change \citep{yao1987}. The two limit laws are
the same up to scale; the scan needs order $\epsilon_n^{-4}$ observations where the
cumulative-sum estimator needs $\epsilon_n^{-2}$. This is the precise price of counting runs
along a single path. Figure \ref{fig:small} confirms both the detection scale and the limit
law. Theorem \ref{thm:local} below shows that the boundary $n^{-1/4}$ is sharp: the power also tends to the
size for $n^{-1/2}\ll\epsilon_n\ll n^{-1/4}$, as Figure \ref{fig:small}(a) suggests.

\begin{figure}[!htbp]
  \centering
  \includegraphics[width=\textwidth]{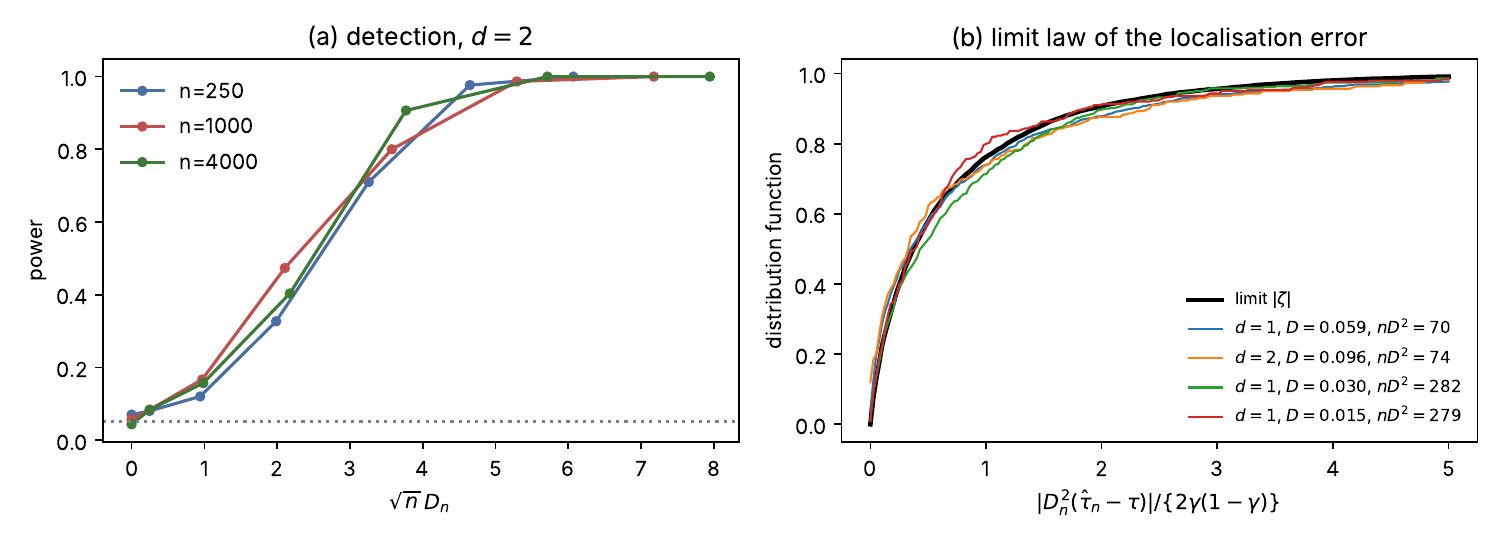}
  \caption{Small changes. (a) Power at level $0.05$ against $\sqrt nD_n$, $d=2$, a mean shift of
  $\epsilon=cn^{-1/4}$ in one coordinate, $300$ data sets per point; the three sample sizes fall on
  one curve. At $\epsilon=h/\sqrt n$ with $n=4000$ the rejection rates are $0.047$, $0.043$ and
  $0.057$ for $h=2,4,8$. (b) Distribution function of $|D_n^{2}(\hat\tau_n-\tau)|/\{2\gamma(1-\gamma)\}$
  against that of $|\zeta|$; $300$ to $1000$ data sets per curve.}
  \label{fig:small}
\end{figure}

\paragraph{The boundary $n^{-1/4}$ is sharp} The next theorem fills the gap between parts (a) and (b) of
Theorem \ref{thm:small}: it describes the scan when $\sqrt nD_n$ converges, and shows that the power tends to
the size for every $n^{-1/2}\ll\epsilon_n\ll n^{-1/4}$.

\begin{theorem}[Local alternatives]
\label{thm:local}
Let $d$ be fixed, $\tau=\lfloor n\gamma\rfloor$, let $f_n,g_n$ depend on $n$ with
$\max_{i\le n}|\pi_n(\Xvec_i)-\gamma|\pconv0$ and $\sqrt nD_n\to h\in[0,\infty)$, and let the path rule be equivariant
with $\rho_n\pconv\rho\in[-1,1]$. On the logit scale $s=s(\vartheta)-s(\delta)\in[0,L_\delta]$,
\[
  -W_n\ \weak\ U(s)+\rho h\,e^{-|s-s_0|},\qquad s_0=s(\gamma)-s(\delta),
\]
where $U$ is the stationary Ornstein-Uhlenbeck process of Proposition \ref{prop:nulllimit}. For an asymptotically local rule
$\rho=1$ as soon as $\mathcal R_n=o_{\pr}(\sqrt n)$, for instance under Assumption \ref{asm:small} with
$\beta_n=o(n^{-1/2})$. Then the power of the level-$\alpha$ test tends to
\begin{equation}
\label{eq:localpower}
  \beta_\delta(h)=\pr\Bigl[\max_{0\le s\le L_\delta}\bigl\{U(s)+he^{-|s-s_0|}\bigr\}>b_\alpha\Bigr],
\end{equation}
which is strictly increasing in $h$ and equals $\alpha$ only at $h=0$. For a change of size $\epsilon_n$ in a
regular parametric family with Fisher information $I$, $\sqrt nD_n\sim\bar\gamma I\epsilon_n^{2}\sqrt n$, so the power
tends to $\alpha$, to a value in $(\alpha,1)$, or to one, according as $\epsilon_nn^{1/4}$ tends to $0$, to a
positive constant, or to infinity.
\end{theorem}

The drift $he^{-|s-s_0|}$ has exactly the shape of the null correlation function. This is not a coincidence,
and it makes the scan optimal in a precise sense.

\begin{remark}[The scan is the likelihood ratio test of its limit experiment]
\label{rem:glr}
The drift is $h$ times $\Cov\{U(s),U(s_0)\}$, so by the Cameron-Martin theorem \citep{bogachev1998} the
law of $U+he^{-|\cdot-s_0|}$ has density $\exp\{hU(s_0)-h^{2}/2\}$ with respect to the law of $U$. For a known
$s_0$ the most powerful test in the limit rejects for large $U(s_0)$; for an unknown $s_0$ the likelihood
ratio maximised over $s_0$ is an increasing function of $\max_sU(s)$, which is the limit of $-\Tdel$. So,
among tests based on the run process, the SHP scan is asymptotically the generalised likelihood ratio test,
and averaging $\exp\{hU(s)\}$ over a prior on $s$ gives the Bayes tests.
\end{remark}

\begin{corollary}[Optimality within the run class]
\label{cor:runclass}
Under the conditions of Theorem \ref{thm:local}:
\begin{enumerate}
\item[(i)] if $h=0$, that is $\sqrt nD_n\to0$, every test that rejects when a continuous functional of the run
process $W_n$ exceeds a cut-off (at which the limit law of the functional has no atom) has asymptotic power
equal to its asymptotic size; and for every $h$ no such
test has asymptotic power above the envelope $1-\Phi(z_{1-\alpha}-h)$;
\item[(ii)] if $h\in(0,\infty)$, no estimator of $\gamma$ that is a continuous functional of $W_n$ is consistent.
\end{enumerate}
\end{corollary}

\begin{figure}[!htbp]
  \centering
  \includegraphics[width=\textwidth]{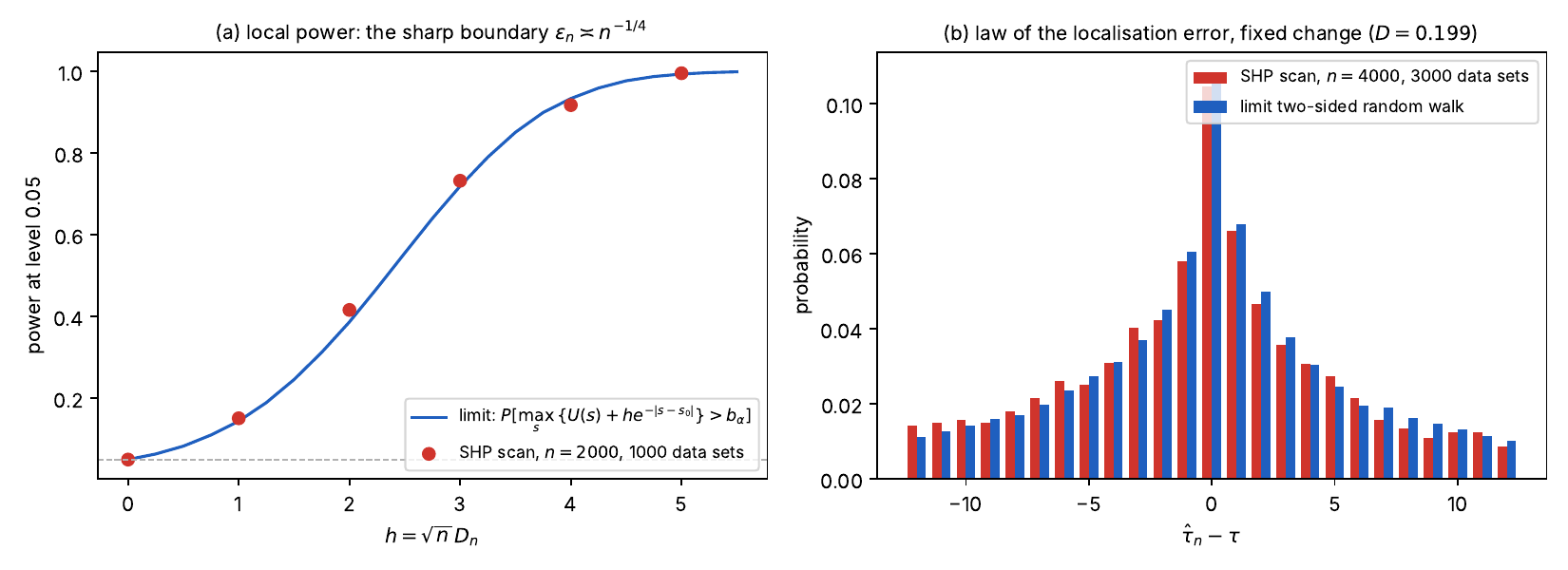}
  \caption{(a) Local power: the limit \eqref{eq:localpower} (line) and the power of the SHP scan
  ($d=1$, $n=2000$, $\gamma=0.4$, normal mean shift $\epsilon_n$ chosen so that $\sqrt nD_n=h$, $1000$ data
  sets per point, exact cut-offs). (b) The law of $\hat\tau_n-\tau$ for a fixed change ($\mathcal N(0,1)$ to
  $\mathcal N(1,1)$, $\gamma=0.4$, $n=4000$, $3000$ data sets) and the limit law of Theorem \ref{thm:rw}
  ($10^{5}$ simulated walks). The probability of exact recovery is $0.105$ in the simulation and $0.108$ in the
  limit; $\pr(|\hat\tau_n-\tau|>10)$ is $0.322$ and $0.307$.}
  \label{fig:local}
\end{figure}

So $n^{-1/4}$ is the detection boundary of the whole class of procedures based on run counts along a single
path, not only of the scan, and the scan attains it with the best possible shape of power function among
tests that do not know $s_0$ (Figure \ref{fig:local}(a)). The class is precise: it consists of continuous
functionals of the run process along one path, built by any equivariant rule. Corollary \ref{cor:runclass} is
not a lower bound for all graph-based methods. Methods that use more of the path, such as rank statistics in
one dimension or the band scans of Section \ref{sec:band}, are not in this class and can do better, and so are
scans built on dense graphs, such as weighted similarity graphs or the complete graph of all $\binom n2$
distances behind the energy and kernel scans; these are not limited to the scale $n^{-1/4}$ (compare the
local power results of \citet{nie2021weighted} for dense similarity graphs). Theorem \ref{thm:local}
and Corollary \ref{cor:runclass} hold in every fixed dimension: in the local regime the Lipschitz constant
$\kappa_n$ is of the order of $\epsilon_n$, so the roughness is $o_{\pr}(\sqrt n)$ for every $d$. The
restriction $d\le3$ enters only the fluctuations under a fixed alternative (Theorem \ref{thm:fclt} and
Corollary \ref{cor:alt}).

\section{High dimension}
\label{sec:hdlss}

We now return to Example \ref{exa:scale}, where $n=40$ and $d=500$. In this regime the depth is not
the right description: the two distributions are nearly singular, and what matters is whether the
path separates the two segments, so that the purity at the change-point is close to one and Remark
\ref{rem:highpurity} gives exact recovery. We consider two regimes: the sample size fixed and
$d\to\infty$, and $n$ and $d$ growing together. The signal-to-noise ratio that decides the outcome
is the same in both.

\FloatBarrier
\subsection{The geometry of the path}
\label{sec:hdgeom}

Write $\muvec_1$, $\sigvec_1$ and $\muvec_2$, $\sigvec_2$ for the mean vectors and dispersion
matrices before and after the change.

\begin{assumption}[Moments]
\label{asm:moments}
The fourth moments of the coordinates are uniformly bounded.
\end{assumption}

\begin{assumption}[Limits]
\label{asm:limits}
As $d\to\infty$, $d^{-1}\|\muvec_1-\muvec_2\|^{2}\to\mu^{2}\ge0$,
$d^{-1}\tr(\sigvec_1)\to\sigma_1^{2}>0$ and $d^{-1}\tr(\sigvec_2)\to\sigma_2^{2}>0$.
\end{assumption}

\begin{assumption}[Weak dependence between coordinates]
\label{asm:wd}
For independent $\Xvec$ and $\Yvec$, each drawn from $\Fdist$ or $\Gdist$,
$\sum_{q\ne r}|\Corr\{(X^{(q)}-Y^{(q)})^{2},(X^{(r)}-Y^{(r)})^{2}\}|=o(d^{2})$.
\end{assumption}

Assumptions \ref{asm:moments} to \ref{asm:wd} are those of \citet{biswas2014distribution},
with absolute values in Assumption \ref{asm:wd}, which are needed (Remark \ref{rem:signedwd}).
For Gaussian data, Assumption \ref{asm:wd} holds exactly when the effective ranks
$\tr(\sigvec_k)/\|\sigvec_k\|_{\mathrm{op}}$ grow (Lemma \ref{lem:effrank}).

\begin{figure}[!htbp]
  \centering
  \includegraphics[width=\textwidth]{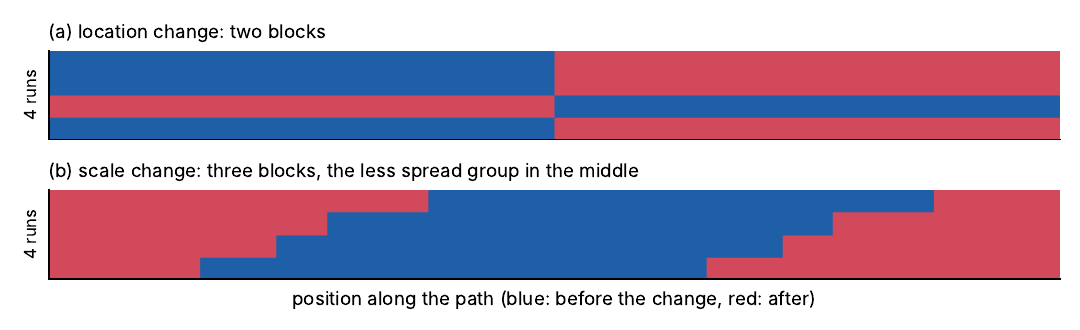}
  \caption{The order in which the path visits the observations in high dimension
  ($n=40$, $d=1000$, $\tau=20$), four data sets each. Blue: before the change; red:
  after. (a) Mean shift of $0.6$ per coordinate: two blocks. (b) Variance doubled after
  the change: three blocks, with the less spread group in the middle.}
  \label{fig:blocks}
\end{figure}

\begin{remark}[How the path sees a change in high dimension]
\label{rem:blocks}
Distances concentrate in high dimension \citep{hall2005geometric}:
$d^{-1/2}\|\Xvec_i-\Xvec_j\|$ tends to
\begin{equation}
\label{eq:abc}
  \mathfrak a=\sqrt2\,\sigma_1,\qquad \mathfrak b=\sqrt2\,\sigma_2,\qquad
  \mathfrak c=(\sigma_1^{2}+\sigma_2^{2}+\mu^{2})^{1/2}
\end{equation}
for two early observations, two late ones, or one of each. If the mean change dominates
($\mu^{2}>|\sigma_1^{2}-\sigma_2^{2}|$), the path visits all early observations in one block
and all late ones in another. If the scale change dominates, it uses three blocks, with the
less spread group in the middle (Proposition \ref{prop:shape}; Figure
\ref{fig:blocks}). Either way the path crosses the change at most twice, so $\Pi_n$ is close to
one, and Remark \ref{rem:highpurity} bounds the error. Because both kinds of change produce
a nearly pure split, the SHP scan does not fail where the other graph-based scans do (Table
\ref{tab:intro-compare}).
\end{remark}

\FloatBarrier
\subsection{Exact recovery}
\label{sec:hdthm}

For the sharpest statements we use sub-Gaussian observations.

\begin{assumption}[Sub-Gaussian observations]
\label{asm:subg}
$\Xvec_i=\muvec_{\mathfrak g(i)}+\sigvec_{\mathfrak g(i)}^{1/2}\Zvec_i$, where
$\mathfrak g(i)=1$ before the change and $2$ after it, and the $\Zvec_i$ are independent with
independent, mean-zero, unit-variance coordinates whose sub-Gaussian norms are at most a
constant $C_{\mathrm{sg}}$.
\end{assumption}

Two quantities measure how sharply distances concentrate. The first is the \emph{effective rank}
$\tr(\mathbf S)/\|\mathbf S\|_{\mathrm{op}}$ of a dispersion matrix $\mathbf S$: if $\mathbf W$ has
dispersion $\mathbf S$, then $\|\mathbf W\|^{2}$ has mean $\tr(\mathbf S)$ and, for Gaussian
$\mathbf W$, standard deviation $\sqrt2\|\mathbf S\|_F\le\{2\tr(\mathbf S)\|\mathbf S\|_{\mathrm{op}}\}^{1/2}$,
so its relative fluctuation is at most $\{2\|\mathbf S\|_{\mathrm{op}}/\tr(\mathbf S)\}^{1/2}$. Let
\begin{equation}
\label{eq:rn}
  r_n=\min\Bigl\{\frac{\tr(\sigvec_1)}{\|\sigvec_1\|_{\mathrm{op}}},\
  \frac{\tr(\sigvec_2)}{\|\sigvec_2\|_{\mathrm{op}}},\
  \frac{\tr(\sigvec_1+\sigvec_2)}{\|\sigvec_1+\sigvec_2\|_{\mathrm{op}}}\Bigr\},
\end{equation}
the smallest of the effective ranks of the dispersion matrices of the differences
$\Xvec_i-\Xvec_j$.

The second quantity concerns a change in mean $\thetavec=\muvec_2-\muvec_1$ with a common dispersion
$\sigvec$. The squared distance between an early and a late observation exceeds that between two
observations on the same side by $\|\thetavec\|^{2}$ on average. The fluctuations come from two
sources: the quadratic part $\|\Xvec_i-\Xvec_j-\E(\Xvec_i-\Xvec_j)\|^{2}$, of standard deviation of order
$\|\sigvec\|_F$, and the cross term $2\thetavec^{\top}(\Xvec_i-\Xvec_j)$, of standard deviation of order
$\|\thetavec\|\|\sigvec\|_{\mathrm{op}}^{1/2}$. Squaring the ratio of the shift to each of these gives the
\emph{signal-to-noise ratio}
\begin{equation}
\label{eq:snr}
  \mathrm{SNR}_n=\min\Bigl\{\frac{\|\thetavec\|^{4}}{\|\sigvec\|_F^{2}},\
  \frac{\|\thetavec\|^{2}}{\|\sigvec\|_{\mathrm{op}}}\Bigr\}.
\end{equation}
Since $\|\sigvec\|_{\mathrm{op}}\le\|\sigvec\|_F$, $\mathrm{SNR}_n\ge\min(s_d^{2},s_d)$ with
$s_d=\|\thetavec\|^{2}/\|\sigvec\|_F$.

\begin{theorem}[Exact recovery in high dimension]
\label{thm:high}
Let the path be 2-optimal and $\min(\tau,n-\tau)\ge2$.
\begin{enumerate}
\item[(a)] \emph{$n$ fixed, $d\to\infty$.} Let Assumptions \ref{asm:moments} to
\ref{asm:wd} hold, and let the means or the scales differ: $\mu^{2}>0$ or $\sigma_1^{2}\ne\sigma_2^{2}$. For
every $r\ge0$ and $n\ge n_r$,
\[
  \limsup_{d\to\infty}\pr\bigl(|\hat\tau_n-\tau|>r\bigr)\le C_r\,n^{-r-1},
\]
with $C_r$ and $n_r$ depending only on $(r,\gamma,\delta)$. The test has power tending to one at every level
$\alpha\ge\alpha_n^{\ast}$, where $\alpha_n^{\ast}$ depends only on $(n,\delta,\tau)$ and is
$0.0046$ for $n=20$ and $1.8\times10^{-4}$ for $n=30$ (with $\delta=0.1$, $\tau=n/2$).
\item[(b)] \emph{A change in mean, any $n$ and $d$.} Let Assumption \ref{asm:subg} hold with
$\sigvec_1=\sigvec_2=\sigvec$. There is $c>0$, depending only on $C_{\mathrm{sg}}$, such that for
every $n$ and $d$
\[
  \pr\{R_n(\tau)\ne2\}\le2n^{2}e^{-c\,\mathrm{SNR}_n}.
\]
Hence, if $n$ is fixed and $\|\thetavec\|^{2}/\|\sigvec\|_F\to\infty$, the conclusions of part (a)
hold; and if $n\to\infty$ with
$\mathrm{SNR}_n/\log n\to\infty$, then $\pr(\hat\tau_n\ne\tau)\to0$ and the test is consistent.
\end{enumerate}
\end{theorem}

Part (a) is the classical high-dimension, low-sample-size regime of \citet{hall2005geometric}: it needs only
moments and weak dependence between coordinates, and covers changes in location, in scale, or both. Part (b)
is non-asymptotic: one exponential bound, in terms of the signal-to-noise ratio \eqref{eq:snr}, covers $n$
fixed and $n$ growing alike.

\FloatBarrier
\subsection{Sample size fixed: a phase transition}
\label{sec:hdfixed}

With $n$ fixed, Theorem \ref{thm:high}(b) says that the path separates the two segments as soon as
$\|\thetavec\|^{2}/\|\sigvec\|_F\to\infty$, which for $\sigvec=\mathbf I$ reads $\|\thetavec\|^{2}\gg\sqrt d$; the
exactly distribution-free test, which does not use $\sigvec$, then detects the change and locates it with the
accuracy of part (a). Below this threshold no test can even detect the change.

\begin{proposition}[A matching lower bound]
\label{prop:hdlower}
Let $n$ be fixed, let Assumption \ref{asm:subg} hold with Gaussian $\Zvec_i$ and $\sigvec_1=\sigvec_2=\sigvec$,
and let $\|\sigvec\|_{\mathrm{op}}/\|\sigvec\|_F\to0$ and $\mathfrak m_d^{2}/\|\sigvec\|_F\to0$ as $d\to\infty$. Then
every level-$\alpha$ test, even one that knows $\tau$ and $\sigvec$, has power at most $\alpha+o(1)$ against
some $\thetavec$ with $\|\thetavec\|\ge\mathfrak m_d$.
\end{proposition}

\begin{figure}[!htbp]
  \centering
  \includegraphics[width=\textwidth]{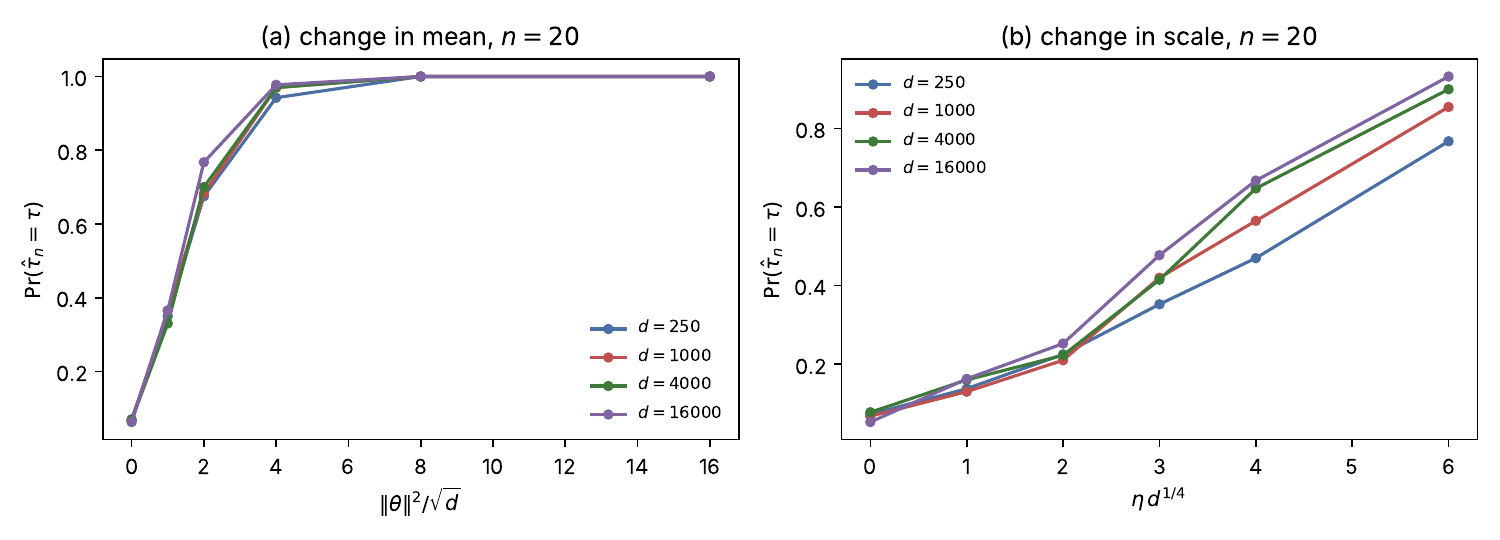}
  \caption{The phase transition of Theorem \ref{thm:high}(b) and Proposition \ref{prop:hdlower}: probability that
  $\hat\tau_n=\tau$ for $n=20$, $\tau=10$, $\sigvec=\mathbf I$ and $d$ from $250$ to
  $16\,000$, $400$ data sets, with the Kruskal-type path improved by 2-opt (a 2-optimal path).
  (a) Change in mean, against $\|\thetavec\|^{2}/\sqrt d$. (b) Change in scale by the factor
  $1+\eta$, against $\eta d^{1/4}$. The Kruskal-type path without 2-opt, whose scale is $\eta\sqrt d$
  (Theorem \ref{thm:greedy}(c)), is shown in Figure \ref{fig:scale}.}

  \label{fig:transition}
\end{figure}

So there is a phase transition at $\|\thetavec\|^{2}\asymp\|\sigvec\|_F$, and the SHP scan attains it. Figure
\ref{fig:transition}(a) shows the recovery probability for $d$ from $250$ to $16\,000$; plotted against
$\|\thetavec\|^{2}/\sqrt d$ the curves coincide. The scan misses $\tau$ by one with probability of order
$1/n$: when the first observation after the change sits at the end of the early block, the splits $\tau$
and $\tau+1$ both have two runs, and the run counts cannot separate them.

\paragraph{Removing the off-by-one} When the mean change dominates, the off-by-one error can be removed with
a tie-break that uses the distances. Let $\check\tau_n$ be the split $t\in\mathcal T_\delta$ with $R_n(t)=2$ whose
crossing edge is the longest, and $\check\tau_n=\hat\tau_n$ if there is no such split.

\begin{proposition}[Exact recovery at the detection threshold]
\label{prop:tiebreak}
Let $n$ be fixed with $\min(\tau,n-\tau)\ge2$ and $\tau\in\mathcal T_\delta$, let the path be 2-optimal or
Kruskal-type, and let Assumptions \ref{asm:moments} to \ref{asm:wd} hold with $\mu^{2}>|\sigma_1^{2}-\sigma_2^{2}|$.
Then $\pr(\check\tau_n=\tau)\to1$ as $d\to\infty$. Conversely, under the conditions of
Proposition \ref{prop:hdlower}, every estimator $\tilde\tau$ satisfies
$\max_{\tau'\in\{\tau,\tau+1\}}\pr_{\tau'}(\tilde\tau\neq\tau')\ge\tfrac12-o(1)$ for some mean shifts
of norm at least $\mathfrak m_d$.
\end{proposition}

So, with $n$ fixed and a change in mean, exact recovery has the same sharp threshold
$\|\thetavec\|^{2}\asymp\|\sigvec\|_F$ as detection, and the SHP scan attains it. The reason is simple: the
crossing edge at $\tau$ joins an early and a late observation, at distance about $\mathfrak c\sqrt d$, while a
competing split $\tau\pm1$ with two runs has its crossing edge inside one of the groups, at distance about
$\mathfrak a\sqrt d$ or $\mathfrak b\sqrt d$, both smaller than $\mathfrak c\sqrt d$ when the mean change dominates.
When the scale change dominates the less spread group sits in the middle of the path and the tie-break does
not apply.

For a change of scale, $\sigvec\mapsto(1+\eta)\sigvec$, the same argument gives exact recovery for a
2-optimal path when
\[
  \eta^{2}\,\frac{\tr(\sigvec)}{\|\sigvec\|_F}\to\infty
\]
(Proposition \ref{prop:scale}), that is $\eta\gg d^{-1/4}$ for $\sigvec=\mathbf I$, while a variance-ratio test
detects $\eta\gg d^{-1/2}$. Section \ref{sec:hdscale} shows that this gap is not a limitation of the method:
the Kruskal-type path detects and locates a change of scale at the minimax rate $\eta\asymp d^{-1/2}$.
Figure \ref{fig:transition}(b) plots the recovery probability of a 2-optimal path against $\eta d^{1/4}$, the scale
of Proposition \ref{prop:scale}; the curves for different $d$ nearly coincide.

\FloatBarrier
\subsection{Changes of scale: why the greedy path is better}
\label{sec:hdscale}

For a pure change of scale, $\sigvec_2=(1+\eta)\sigvec_1$ with equal means, Proposition \ref{prop:scale} gives
exact recovery for a 2-optimal path when $\eta^{2}\tr(\sigvec_1)/\|\sigvec_1\|_F\to\infty$, that is
$\eta\gg d^{-1/4}$ for $\sigvec_1=\mathbf I$. The likelihood ratio needs only $\eta\gg d^{-1/2}$. The greedy
Kruskal-type path closes this gap. The reason is an identity. Write $a_i=\|\Xvec_i\|^{2}$ and $g_{ij}=\langle\Xvec_i,\Xvec_j\rangle$.

\begin{lemma}[Path-length identity]
\label{lem:pathlength}
For every Hamiltonian path $(v_1,\ldots,v_n)$,
\[
  \sum_{k=1}^{n-1}\|\Xvec_{v_k}-\Xvec_{v_{k+1}}\|^{2}
  =2\sum_{i=1}^{n}a_i-a_{v_1}-a_{v_n}-2\sum_{k=1}^{n-1}g_{v_kv_{k+1}} .
\]
\end{lemma}

Every inner vertex lies on two edges, so the squared norms add up to the same total for every path, apart
from the two end-points. Under the squared Euclidean cost the choice between paths with the same end-points
therefore depends only on the inner products $g_{ij}$, $i\ne j$. A change of scale moves the squared norms
$a_i$ by $\eta\tr(\sigvec_1)$, far more than their fluctuations $O(\|\sigvec_1\|_F)$, but it changes the inner
products only through their spread. So the length criterion of the shortest path ignores the strongest signal; for the Euclidean

cost the same happens at first order, since $\|\Xvec_i-\Xvec_j\|$ is to first order a linear function of
$\|\Xvec_i-\Xvec_j\|^{2}$. The greedy path is different: it adds the closest pairs first, and pairs of
observations with small norms are the closest of all.

\begin{theorem}[The Kruskal-type path in high dimension]
\label{thm:greedy}
Let the path be the Kruskal-type path.
\begin{enumerate}
\item[(a)] \emph{$n$ fixed, $d\to\infty$.} Under Assumptions \ref{asm:moments} to \ref{asm:wd}, if $\mu^{2}>0$ or
$\sigma_1^{2}\ne\sigma_2^{2}$, then $\pr\{R_n(\tau)\le3\}\to1$, and the conclusions of Theorem
\ref{thm:high}(a) hold.
\item[(b)] \emph{A change in mean.} Under the conditions of Theorem \ref{thm:high}(b),
$\pr\{R_n(\tau)\ne2\}\le2n^{2}e^{-c\,\mathrm{SNR}_n}$ for every $n$ and $d$.
\item[(c)] \emph{A change of scale.} Let Assumption \ref{asm:subg} hold with $\muvec_1=\muvec_2$ and
$\sigvec_2=(1+\eta)\sigvec_1$, $0<\eta\le1$. There is $c>0$, depending only on $C_{\mathrm{sg}}$, such that
for every $n$ and $d$
\[
  \pr\{R_n(\tau)>3\}\le2n^{2}\exp\Bigl[-c\,\min\Bigl\{\frac{\eta^{2}(\tr\sigvec_1)^{2}}{\|\sigvec_1\|_F^{2}},\
  \frac{\eta\tr\sigvec_1}{\|\sigvec_1\|_{\mathrm{op}}}\Bigr\}\Bigr].
\]
\end{enumerate}
In (c) with $\sigvec_1=\mathbf I$ and $n$ fixed, the change is detected and located as in Theorem
\ref{thm:high}(a) as soon as $\eta\sqrt d\to\infty$; if $\eta\sqrt d\to0$ the Kullback-Leibler divergence
between the laws of the sample with and without the change, $(n-\tau)\tfrac d2\{\eta-\log(1+\eta)\}$, tends to
zero, so no test has nontrivial power. The rate $\eta\asymp d^{-1/2}$ is therefore minimax, and attained by
the exactly calibrated SHP scan with the Kruskal-type path.
\end{theorem}

The proof (Appendix \ref{app:greedy}) is short. If every distance between two early observations is smaller
than every distance involving a late one, the greedy rule joins all early observations into one stretch
before it touches a late observation, and the path reads late--early--late. Part (b) is Theorem \ref{thm:high}(b)
for the Kruskal-type path, and part (a) shows that in the regime of fixed $n$ it does everything a 2-optimal
path does.

\begin{figure}[!htbp]
  \centering
  \includegraphics[width=\textwidth]{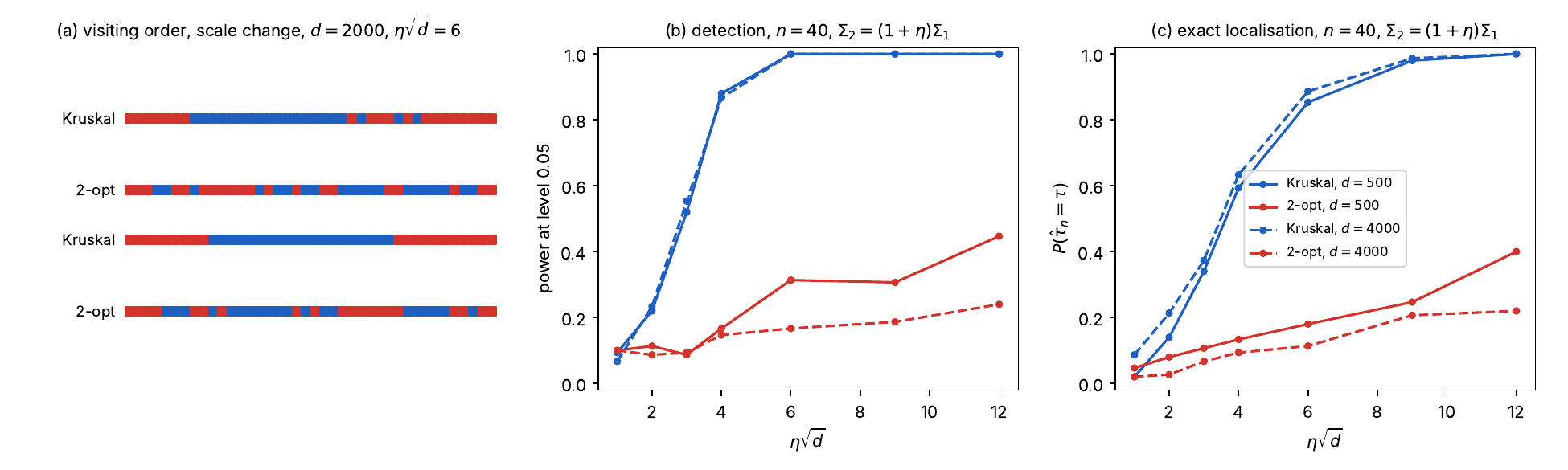}
  \caption{A change of scale, $\sigvec_2=(1+\eta)\mathbf I$, $n=40$, $\tau=20$, $150$ data sets per point,
  exact cut-offs. (a) The order in which two paths visit the observations of two data sets ($d=2000$,
  $\eta\sqrt d=6$): blue before the change, red after it. The Kruskal path keeps the less spread group in one
  block; the 2-opt path breaks it up. (b) Power and (c) probability of exact recovery against $\eta\sqrt d$,
  for $d=500$ (solid) and $d=4000$ (dashed).}
  \label{fig:scale}
\end{figure}

Figure \ref{fig:scale} and Table \ref{tab:paths} show the consequence. For a change of scale the power of the
Kruskal scan depends on $\eta\sqrt d$ alone and reaches one at $\eta\sqrt d\approx6$, whatever $d$; the same
path improved by 2-opt, which brings it closer to the shortest path, has power below $0.5$ at
$\eta\sqrt d=12$, and its power at fixed $\eta\sqrt d$ falls as $d$ grows. In Example \ref{exa:scale} the
Kruskal path locates the change exactly in $90\%$ of the data sets and the 2-opt path in $6\%$. For a change in
location 2-opt helps a little. We therefore recommend the Kruskal-type path without 2-opt; the
vertex-aware path of Section \ref{sec:vertexaware} gets the best of both.

\begin{table}[!htbp]\centering
{\small
\begin{tabular}{@{}lcccc@{}}\toprule
 & Kruskal & Kruskal $+$ 2-opt & vertex-aware, $\lambda=1$ & energy\\\midrule
location (Example \ref{exa:loc}) & 0.98 / 0.78 & 0.99 / 0.86 & 1.00 / 0.87 & 1.00 / 0.99\\
scale (Example \ref{exa:scale}) & 1.00 / 0.90 & 0.27 / 0.06 & 1.00 / 0.95 & 0.40 / 0.01\\
location and scale & 1.00 / 0.98 & 1.00 / 0.90 & 1.00 / 0.99 & 1.00 / 0.96\\\bottomrule
\end{tabular}}
\caption{The motivating examples ($n=40$, $d=500$, $300$ data sets, exact cut-offs): power / probability that
$\hat\tau_n=\tau$, for three path rules, and for the energy scan ($199$ permutations). This is a separate,
smaller experiment from Table \ref{tab:examples-shp}; the Kruskal entries agree with it within Monte Carlo
error (for example $0.90$ here against $0.915$ there for exact recovery in Example \ref{exa:scale}; the
standard error here is about $0.02$).}
\label{tab:paths}
\end{table}

\FloatBarrier
\subsection{Sample size growing}
\label{sec:hdgrow}

Part (b) needs no limits per coordinate, and its bound holds for every $n$ and $d$. For growing $n$ it
gives exact recovery as soon as $\mathrm{SNR}_n\gg\log n$, that is
$\|\thetavec\|^{2}\gg\|\sigvec\|_F(\log n)^{1/2}+\|\sigvec\|_{\mathrm{op}}\log n$. The price of letting
$n$ grow is the factor $\log n$, which pays for a union bound over the $n^{2}$ pairs of observations.
For growing $n$ the minimax rate for a change in mean is smaller than $\|\sigvec\|_F$
\citep{liu2021minimax}, because averaging over observations helps, and the pairwise comparisons of
the path do not gain from $n$; optimality is a statement about the regime of fixed $n$.

\begin{remark}[Changes of mean or scale with $n$ and $d$ growing]
\label{rem:hdgrow}
Theorem \ref{thm:high}(b) covers a change in mean. A change in mean, scale or both can be handled for
growing $n$ at the cost of the per-coordinate limits of Assumption \ref{asm:limits}. Under Assumptions \ref{asm:limits} and \ref{asm:subg}, if $\mu^{2}>0$ or
$\sigma_1^{2}\ne\sigma_2^{2}$, then $\pr(\hat\tau_n\ne\tau)\le C_0/n+2n^{2}e^{-c'r_n}$ for all large $n$, with the
effective rank $r_n$ of \eqref{eq:rn} (Proposition \ref{prop:hdgrow}). So $\tau$ is found exactly once
$r_n\gg\log n$. This holds, for instance, when the eigenvalues of $\sigvec_k$ stay in a fixed interval, as
for an identity or autoregressive dispersion, where it reads $d_n\gg\log n$; it fails for equicorrelated
coordinates, where $r_n$ stays bounded because a common factor does not average out. The rate is not sharp
for small changes, because Assumption \ref{asm:limits} fixes the size of the change per coordinate; for a
change of scale of vanishing size, Theorem \ref{thm:greedy}(c) gives the sharp rate for every $n$ and $d$.
\end{remark}

\FloatBarrier
\subsection{Other dissimilarities, no moments, and networks}
\label{sec:distance}

The path can be built from any measure of dissimilarity. Theorems \ref{thm:null} and
\ref{thm:loc} do not change; only the purity, and so the power, depends on the choice. In
fixed dimension even the limit does not change: for a path built from
$\psi(\|\xvec-\yvec\|_\star)$, with any norm and strictly increasing $\psi$, Theorem \ref{thm:fixed} holds
with the same depth (Proposition \ref{prop:norms}). In high dimension the choice matters.
The Euclidean distance sees the two distributions only through their means and the traces
of their dispersion matrices; if these agree, the Euclidean scan has little power. Following
\citet{sarkar2018some}, we also use
\begin{equation}
\label{eq:phihpsi}
  \mathcal D(\xvec,\yvec)
  =\omega\Bigl(\frac1d\sum_{q=1}^{d}\psi\bigl(|x^{(q)}-y^{(q)}|\bigr)\Bigr),
\end{equation}
for an increasing $\omega$ and a nonnegative $\psi$; the scaled Euclidean and $\ell_1$
distances are special cases. Theorem \ref{thm:high}(a) holds for any dissimilarity whose
values for the three kinds of pairs converge to limits $\mathfrak a_\varrho$, $\mathfrak
c_\varrho$, $\mathfrak b_\varrho$ with
\begin{equation*}
  g_{\ast,\varrho}=2\mathfrak c_\varrho-\mathfrak a_\varrho-\mathfrak b_\varrho>0
\end{equation*}
(Proposition \ref{prop:gendist}). For the scaled $\ell_1$ distance, $g_{\ast,\varrho}$ is the
average over coordinates of the energy distances between the marginals
\citep{szekely2013energy}, so the $\ell_1$ scan detects changes in the marginal distributions
even when the means and variances do not change.

\begin{remark}[No moments, and networks]
\label{rem:bounded}
A bounded dissimilarity concentrates without any moment condition. If the coordinates of each
observation are independent and $\varrho(\xvec,\yvec)=d^{-1}\sum_{q=1}^{d}\psi(|x^{(q)}-y^{(q)}|)$ with
$0\le\psi\le1$, then $\pr\{R_n(\tau)\ge4\}\le n^{2}e^{-d\,g_{\ast,\psi}^{2}/8}$ for every $n$ and $d$, where
$g_{\ast,\psi}$ is the average $\psi$-energy distance between the marginals before and after the change
(Proposition \ref{prop:bounded}). This covers heavy-tailed data such as Cauchy coordinates and, with
$\psi(x)=x$ and the normalised Hamming distance, sequences of networks with independent edges. We do not
pursue these extensions here.
\end{remark}

\section{Several change-points}
\label{sec:multi}\label{sec:multitheory}

Because the null distribution of the scan depends only on the number of observations, a scan on any
stretch of the data that contains no change has a known null distribution, without resampling. This
makes the scan a natural building block for segmentation.

\FloatBarrier
\subsection{The procedure}
\label{sec:multiproc}

Suppose there are $K\ge0$ change-points $0<\tau_1<\cdots<\tau_K<n$. Put $\tau_0=0$ and
$\tau_{K+1}=n$; the observations $\Xvec_i$ with $\tau_{k-1}<i\le\tau_k$ are independent with law
$\Fdist^{(k)}$, consecutive laws differ, and
\[
  \Delta_n=\min_{1\le k\le K+1}(\tau_k-\tau_{k-1})
\]
is the smallest distance between change-points, including the two ends of the sample. We combine the
scan with wild binary segmentation \citep{fryzlewicz2014,baranowski2019}. For a window
$\mathcal I=(s,e]$ of length $m=e-s$, build an admissible path from $\{\Xvec_i:i\in\mathcal I\}$ alone,
and let $T^{(\mathcal I)}$ and $\hat t^{(\mathcal I)}$ be the test statistic and the minimiser of its
scan \eqref{eq:Zdef}. The window is \emph{significant} at level $\alpha_n$ if
$T^{(\mathcal I)}\le c_{m,\delta,\alpha_n}$, the exact cut-off \eqref{eq:cutoff} for sample size $m$.
\begin{enumerate}[leftmargin=2em]
\item Draw $M_n$ windows $\mathcal I_j=(s_j,e_j]$ independently and uniformly from the pairs
$0\le s<e\le n$ with $e-s\ge\ell_n$, independently of the data, and compute the scan on each.
\item $\textsc{Detect}(u,v)$: among the significant windows contained in $(u,v]$, if there are any,
select the shortest, $\mathcal I_{j^\star}$; record $\hat\tau=s_{j^\star}+\hat t^{(j^\star)}$ and call
$\textsc{Detect}(u,s_{j^\star})$ and $\textsc{Detect}(e_{j^\star},v)$. If there are none, stop.
\item Run $\textsc{Detect}(0,n)$, and report the recorded points $\hat\tau_1<\cdots<\hat\tau_{\hat K}$.
\end{enumerate}
Choosing the shortest significant window, as in \citet{baranowski2019}, makes it likely that the
selected window contains a single change-point.

\FloatBarrier
\subsection{Consistency}
\label{sec:multicons}

The key fact is that the null law of the scan is exact on every window. Because the path is rebuilt
on each window from the observations in it, a window that contains no change-point is an i.i.d.\
sample, and its statistic has exactly the null law at its own sample size (Lemma \ref{lem:winnull}).
So the cut-offs need no adjustment for the data, and false detections are controlled by a union
bound alone.

\begin{assumption}[Segmentation]
\label{asm:multi}
$d$, $K$ and the laws $\Fdist^{(1)},\ldots,\Fdist^{(K+1)}$ do not depend on $n$, each law has a
density, $\delta\in(0,1/4)$, and as $n\to\infty$
\begin{enumerate}[label=(\roman*),leftmargin=2em]
\item $\Delta_n\to\infty$, $\ell_n\to\infty$ and $\ell_n=o(\Delta_n)$;
\item $M_n\Delta_n^{2}/n^{2}\to\infty$;
\item $M_n\alpha_n\to0$;
\item $\Delta_n/\log(n/\alpha_n)\to\infty$.
\end{enumerate}
\end{assumption}

Condition (i) lets windows short enough to contain a single change-point be drawn. Condition (ii)
ensures that, for every change-point, some drawn window contains it near its middle and no other
change-point: a single draw hits such a window with probability of order $\Delta_n^{2}/n^{2}$.
Condition (iii) controls false detections over all $M_n$ windows, and condition (iv) lets the true
changes pass the stringent level $\alpha_n$: a window of length $m$ around a change has a $p$-value
that decays like $e^{-cm}$. For instance, with $\Delta_n\asymp n$ one may take $M_n=\log n$ windows,
$\ell_n=\sqrt n$ and $\alpha_n=1/\log^{2}n$.

\begin{theorem}[Consistent segmentation]
\label{thm:multi}
\begin{enumerate}
\item[(a)] \emph{False alarms, exactly.} If $K=0$, the procedure reports no change-point with
probability at least $1-M_n\alpha_n$, for every $n$, $d$ and distribution.
\item[(b)] \emph{Consistency.} Under Assumption \ref{asm:multi}, for every $\varepsilon>0$,
\[
  \pr\Bigl(\hat K=K\ \text{ and }\ \max_{1\le k\le K}|\hat\tau_k-\tau_k|\le\varepsilon\Delta_n\Bigr)
  \ \longrightarrow\ 1 .
\]
\end{enumerate}
\end{theorem}

Part (a) needs no assumption at all: it is the exactness of Theorem \ref{thm:null}, applied to each
window. In part (b) the number of change-points is found exactly, and each is located with relative
error $|\hat\tau_k-\tau_k|/\Delta_n\to0$. The spacing may be much smaller than $n$: with
$\alpha_n=n^{-a}$ for some $a>2$ and $n^{2}/\Delta_n^{2}\ll M_n\ll n^{a}$, conditions (ii) to (iv) hold
as soon as $\Delta_n\gg\log n$. The proof (Appendix \ref{app:multi}) follows each change-point
through the recursion. With probability tending to one, every change-point has a short designated
window, which is significant because its purity is close to the depth of the two adjacent laws; no
change-free window is significant; and the shortest significant window inside any current segment
contains exactly one change-point. The rate $\varepsilon\Delta_n$ is coarser than the $O_{\pr}(1)$ of
Theorem \ref{thm:fixed}. Rescanning each estimated change-point between its two neighbours is a
single-change problem and should restore that rate; we have not written out this step (Section
\ref{sec:conclude}).

\FloatBarrier
\subsection{Exact simultaneous inference}
\label{sec:nsp}

Theorem \ref{thm:multi}(a) controls false alarms when there is no change at all. Because the null law of the scan
depends only on the sample size, much more is available: every stretch of the data gets its own exact test,
without simulation, whatever happens outside it. This gives exact simultaneous statements about \emph{where}
the changes are, in the spirit of the narrowest-significance pursuit of \citet{fryzlewicz2024}.

Let $\mathcal I$ be a family of $M$ intervals fixed in advance, for instance the seeded intervals of
\citet{kovacs2023}. For $I\in\mathcal I$ of length $m$, build a path on the observations in $I$ only, and let
$p_I$ be the exact $p$-value of its scan, $\Psi_{m,\delta}(T^{(I)})$, or the conservative version \eqref{eq:bonf},
which needs no simulation. Report the intervals with $p_I\le\alpha/M$, or any subfamily of them, for instance
the narrowest pairwise disjoint ones.

\begin{theorem}[Exact family-wise guarantee]
\label{thm:nsp}
Let the observations be independent, with any number of change-points, in any dimension or metric space and
with any distributions, and let the path rule be equivariant. With probability at least $1-\alpha$, every
reported interval contains at least one change-point. Consequently, if the reported intervals are pairwise
disjoint, their number is a lower confidence bound for the number of change-points, with exact coverage at
least $1-\alpha$ for every $n$.
\end{theorem}

No Gaussian noise, as in \citet{fryzlewicz2024}, and no exponential family, as for the multiscale method of
\citet{frick2014}, is needed. In a simulation with $n=400$, $d=20$ and three changes (a mean shift of $0.5$
in every coordinate, then a change of scale by the factor $1.5$, then the mean shift back), with $M=91$ seeded
intervals and $\alpha=0.1$, every reported interval contained a change in each of $50$ data sets; on average
$2.54$ of the three changes were captured, with median width $52$, and without changes no interval was
ever reported.

\begin{remark}[Testing a segmentation]
\label{rem:gof}
If a set of candidate change-points contains all true ones, shuffling the indices within each candidate
segment, with the path fixed, reproduces the conditional law of the path order exactly (Lemma
\ref{lem:uniform}(ii)). This gives an exact test of a candidate segmentation and exact confidence sets for each
of several change-points, generalising Theorem \ref{thm:confset}. The candidate set must not depend on the
data used for the test, for instance it can come from a separate sample; for a candidate set chosen from the
same data, such as the output of Section \ref{sec:multiproc}, the guarantee is conditional on a choice made
from the data and is not exact.
\end{remark}

\section{Serially dependent observations}
\label{sec:dependent}\label{sec:deptheory}\label{sec:interlaced}

Everything so far rests on one symmetry: under $H_0$ the observations are exchangeable, so the path
visits them in a uniformly random order. Under serial dependence this symmetry is lost, and in high
dimension it is lost completely. This section shows what goes wrong, and how a simple modification,
the interlaced scan, restores exactness while keeping the localisation guarantees.

\FloatBarrier
\subsection{What goes wrong, and the interlaced scan}
\label{sec:depfail}\label{sec:interlacedscan}

\begin{figure}[!htbp]
  \centering
  \includegraphics[width=\textwidth]{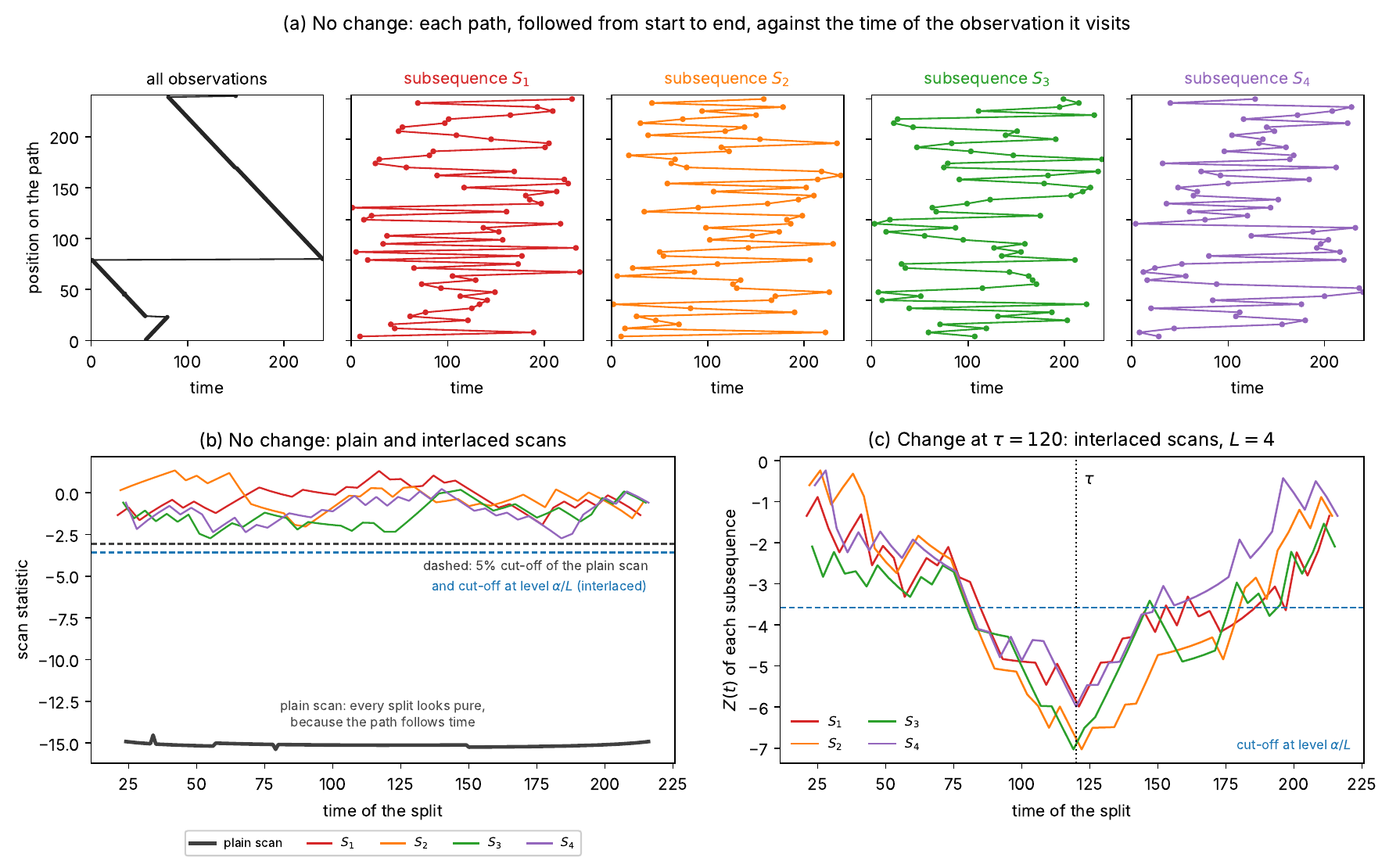}
  \caption{The interlaced scan; each coordinate an AR$(1)$ series with $\phi=0.6$, $d=50$, $n=240$,
  $L=4$. (a) No change: each path drawn by walking along it from one end to the other, plotting the time
  of the observation visited at each step; the path through all observations (black) and the paths through
  the four subsequences $S_1,\ldots,S_4$ of every fourth observation (coloured). (b) No change: the plain scan $Z_n(t)$ (black) with its exact
  $5\%$ cut-off, and the scans of $S_1,\ldots,S_4$ (coloured) with the exact cut-off at level $\alpha/L$. (c) A mean
  shift of $0.6$ per coordinate at $\tau=120$: the scans of the four subsequences $S_1,\ldots,S_4$,
  plotted against the time of the split, with the exact cut-off at level $\alpha/L$.}
  \label{fig:interlaced}
\end{figure}

Under serial dependence, observations that are close in time are close in space, and the path tends
to join them. In high dimension this takes over completely: if the average correlation between
coordinates is largest at lag one, the Kruskal-type path and the shortest path simply follow time order, every split has two runs,
and the test rejects $H_0$ (Proposition \ref{prop:timeorder}; Figure \ref{fig:interlaced}(a), black).
This happens for autoregressions with a positive coefficient and for moving averages, and the column
$L=1$ of Table \ref{tab:interlaced} shows how fast the size deteriorates: for $d=50$ the plain scan
rejects in every data set. The remedy is to compare only observations that are far apart in time.

\begin{definition}[Interlaced scan]
\label{def:interlaced}
Choose a gap $L$. For $o=1,\ldots,L$ let $S_o=(\Xvec_o,\Xvec_{o+L},\Xvec_{o+2L},\ldots)$ be every $L$th
observation starting from the $o$th, of length $N_o$, so that its $j$th element is observed at time
$t_o(j)=o+(j-1)L$. Apply the scan to each $S_o$ separately, with its own path, its own estimate
$\hat k_o$ and its exact $p$-value $\hat p^{(o)}$. Reject $H_0$ if the smallest of the $L$
$p$-values is at most $\alpha/L$ (the \emph{minimum rule}), or if their average
$\bar p=L^{-1}\sum_o\hat p^{(o)}$ is at most $\alpha/2$ (the \emph{averaging rule}). Estimate $\tau$ by
the median of $t_1(\hat k_1),\ldots,t_L(\hat k_L)$, written $\hat\tau_{\mathrm{med}}$, or, in
high dimension, by their maximum $\hat\tau_{\max}$.
\end{definition}

Every subsequence sees the same change, so one may hope that the averaging rule, which uses all of
them, is more powerful than the minimum rule, which pays the factor $L$. The factor two in the averaging
rule is the price of not knowing how the $L$ $p$-values depend on each other
\citep{ruschendorf1982,vovkwang2020}, and in our simulations it makes the averaging rule very
conservative: its size is below $0.02$ in every setting in which the level is controlled, and it is less
powerful than the minimum rule (Section \ref{sec:simdep}). We therefore recommend the minimum rule. The maximum recovers $\tau$ exactly when every subsequence is
right, because $t_o(\hat k_o)$ is then the last time of $S_o$ before the change, and the largest of
these is $\tau$ itself. Table \ref{tab:interlaced} shows that a moderate gap restores the level: $L=2$
for the moving average, as Theorem \ref{thm:dep}(a) predicts, $L=4$ for the weaker autoregression, and
$L=8$ for the GARCH model and for the autoregression with $\phi=0.6$.
The choice of $L$ is discussed after Theorem \ref{thm:dep}.

Figure \ref{fig:interlaced} shows the interlaced scan at work on an AR$(1)$ series with $\phi=0.6$ in
each of $d=50$ coordinates, $n=240$ and $L=4$. Without a change, the path through all observations
follows time in a few long monotone stretches, so every split looks pure and the plain scan rejects at
every split (panels (a) and (b), black). The paths through the four subsequences jump back and forth in
time, as paths through independent observations should, and their scans stay above the cut-off. With a
mean shift at $\tau=120$, all four scans reach their minimum at the change (panel (c)); the four estimates
are $119$, $120$, $121$ and $122$: two equal the last time of their subsequence before the change, and
the other two are one step of their subsequence late.

\begin{table}[!htbp]
\centering
{\small
\begin{tabular}{llcccc@{\hspace{1.5em}}ccc}
\toprule
 & & \multicolumn{4}{c}{minimum rule} & \multicolumn{3}{c}{averaging rule}\\
\cmidrule(lr){3-6}\cmidrule(lr){7-9}
noise & $d$ & $L=1$ & $L=2$ & $L=4$ & $L=8$ & $L=2$ & $L=4$ & $L=8$\\
\midrule
independent & 5 & 0.041 & 0.055 & 0.040 & 0.028 & 0.000 & 0.000 & 0.000\\
 & 50 & 0.045 & 0.045 & 0.043 & 0.026 & 0.002 & 0.000 & 0.000\\
AR$(1)$, $\phi=0.3$ & 5 & 0.168 & 0.046 & 0.045 & 0.024 & 0.002 & 0.000 & 0.000\\
 & 50 & 1.000 & 0.156 & 0.050 & 0.026 & 0.016 & 0.001 & 0.000\\
AR$(1)$, $\phi=0.6$ & 5 & 0.858 & 0.307 & 0.100 & 0.025 & 0.097 & 0.000 & 0.000\\
 & 50 & 1.000 & 1.000 & 0.340 & 0.033 & 1.000 & 0.011 & 0.000\\
MA$(1)$, $\theta=0.8$ & 5 & 0.349 & 0.054 & 0.042 & 0.026 & 0.002 & 0.000 & 0.000\\
 & 50 & 1.000 & 0.052 & 0.031 & 0.024 & 0.001 & 0.000 & 0.000\\
GARCH$(1,1)$ & 5 & 0.182 & 0.119 & 0.078 & 0.030 & 0.008 & 0.000 & 0.000\\
 & 50 & 0.285 & 0.155 & 0.083 & 0.030 & 0.011 & 0.000 & 0.000\\
\bottomrule
\end{tabular}}
\caption{Null rejection rate of the interlaced test at level $0.05$; $n=200$, $1000$ data sets. $L=1$
is the plain scan. For the moving average, $L=2$ is exact by Theorem \ref{thm:dep}(a).}
\label{tab:interlaced}
\end{table}

\FloatBarrier
\subsection{Theory}
\label{sec:deptheoryres}

\paragraph{The model} We allow a general stationary dependence. For a strictly stationary
sequence $\{\Yvec_t\}$, with values in any measurable space, the \emph{$\beta$-mixing coefficient}
$\beta(k)$ is the total variation distance between the joint law of the past
$(\ldots,\Yvec_{-1},\Yvec_0)$ and the future $(\Yvec_k,\Yvec_{k+1},\ldots)$ and the product of their
two laws. It measures how far observations $k$ steps apart are from being independent.

\begin{assumption}[Serial dependence]
\label{asm:dep}
There are a strictly stationary sequence $\{\Yvec_t\}$ with $\beta$-mixing coefficients $\beta(k)$ and
measurable maps $h_1,h_2$ such that $\Xvec_t=h_1(\Yvec_t)$ for $t\le\tau$ and $\Xvec_t=h_2(\Yvec_t)$ for
$t>\tau$; under $H_0$, $h_1=h_2$. We write $\Fdist$ and $\Gdist$ for the laws of $h_1(\Yvec_0)$ and
$h_2(\Yvec_0)$.
\end{assumption}

The assumption covers the usual time series models. If $\Yvec_t=(\xi_{t-m},\ldots,\xi_t)$ for
independent and identically distributed $\xi_t$, then $\beta(k)=0$ for $k>m$; this is the
\emph{$m$-dependent} case, and it contains every moving average of order $m$, linear or not.
Stationary vector ARMA processes whose innovations have a density are $\beta$-mixing with
geometrically decaying coefficients \citep{mokkadem1988}, so a change in mean, in scale or in any
other feature of a series observed with ARMA noise is covered. So are stationary geometrically
ergodic Markov chains, which include many nonlinear autoregressions \citep{doukhan1994,bradley2005},
and GARCH and stochastic volatility models under the conditions of \citet{carrasco2002}. A change in
the dynamics, for instance in the coefficient of an autoregression, is covered by taking
$\Yvec_t=(\Yvec^{(1)}_t,\Yvec^{(2)}_t)$, two stationary processes driven by the same innovations, and
$h_j$ the projection on the $j$th component, whenever this pair is $\beta$-mixing. The model then
assumes that the process is in its stationary regime right after the change.

We study the interlaced scan of Definition \ref{def:interlaced}.
The cost of the remaining dependence is measured by
\begin{equation}
\label{eq:KL}
  \varkappa_o=\mathrm{TV}\Bigl(\mathcal L(S_o),\ \bigotimes_{j\le N_o}\mathcal L\{\Xvec_{t_o(j)}\}\Bigr),
  \qquad K_L=\sum_{o=1}^{L}\varkappa_o ,
\end{equation}
the total variation distance between the law of each subsequence and the law it would have if its
elements were independent. Always $K_L\le n\beta(L)$ \citep[Lemma 4.1]{yu1994}, and $K_L=0$ in the
$m$-dependent case with $L>m$.

\begin{theorem}[Serially dependent data]
\label{thm:dep}
Let Assumption \ref{asm:dep} hold.
\begin{enumerate}
\item[(a)] \emph{Level.} Under $H_0$, for every $n$, $d$ and $L$, the size of the interlaced test is at
most $\alpha+K_L$ with the minimum rule and at most $\alpha+2K_L/L$ with the averaging rule. In the
$m$-dependent case with $L>m$ both rules have level at most $\alpha$, exactly.
\item[(b)] \emph{Fixed dimension.} Let $d$ be fixed, $\tau=\lfloor n\gamma\rfloor$, let $\Fdist\ne\Gdist$ satisfy
Assumption \ref{asm:tail} and let the paths be admissible. Let $L=L_n$ with $L_n/n\to0$ and $\max_o\varkappa_o\to0$ (for
instance $n\beta(L_n)/L_n\to0$). Then the averaging rule is consistent, and for every $r\ge2/D$,
\[
  \limsup_{n\to\infty}\pr\bigl\{|\hat\tau_{\mathrm{med}}-\tau|>(r+1)L_n\bigr\}
  \le4\Bigl(1+\frac8{D^{2}}\Bigr)e^{-D^{2}r/8},
\]
so $\hat\tau_{\mathrm{med}}-\tau=O_{\pr}(L_n)$. If $L$ is fixed, the minimum rule is consistent as well and
$\hat\tau_{\mathrm{med}}-\tau=O_{\pr}(1)$, which is optimal.
\item[(c)] \emph{High dimension.} Let $\Fdist$ and $\Gdist$ satisfy Assumption \ref{asm:subg} with
$\sigvec_1=\sigvec_2=\sigvec$, and let the paths be 2-optimal or Kruskal-type. Then, for all large $n$,
\[
  \pr(\hat\tau_{\max}\ne\tau)\le\sum_{o=1}^{L}\Bigl\{\frac{2C_0}{N_o}+2N_o^{2}e^{-c\,\mathrm{SNR}_n}\Bigr\}+K_L,
\]
with $C_0$ and $c$ as in Proposition \ref{prop:highpurity} and Theorem \ref{thm:high}(b). So if
$L_n^{2}/n\to0$, $\mathrm{SNR}_n/\log n\to\infty$ and $K_{L_n}\to0$, the change-point is found exactly with
probability tending to one, and the averaging rule is consistent.
\end{enumerate}
\end{theorem}

Part (a) holds because each subsequence is, up to the total variation $\varkappa_o$, an independent
sample, to which Theorem \ref{thm:null} applies. Parts (b) and (c) apply Theorems \ref{thm:fixed} and
\ref{thm:high} to each subsequence; the median and the maximum combine the $L$ estimates without a
union bound, so $L$ may grow with $n$. The gap needed is small. If the coordinates of $\{\Yvec_t\}$ are
independent stationary Gaussian AR$(1)$ series with coefficients $|\phi_q|\le\phi<1$, then
\begin{equation}
\label{eq:KLgauss}
  K_L\le\phi^{L}\,(Lnd/2)^{1/2}\qquad\text{whenever }\phi^{2L}\le1/2
\end{equation}
(Lemma \ref{lem:gaussar}), so $L_n=\lceil(1+\epsilon)\log(nd)/\{2\log(1/\phi)\}\rceil$, for any $\epsilon>0$,
makes $K_{L_n}\to0$. The gap grows only logarithmically in $n$ and $d$, and parts (b) and (c) then
locate the change to within $O_{\pr}(\log n)$ time steps in fixed dimension, and exactly in high
dimension. The same holds, with $K_L\le n\beta(L)$, for every geometrically $\beta$-mixing noise, such as
ARMA noise with innovations that have a density.

\begin{remark}[Seasonal data]
\label{rem:seasonal}
Suppose that, under $H_0$, the series is $m$-dependent and periodic with period $s$: the law of
$(\Xvec_t,\ldots,\Xvec_{t+k})$ is unchanged when $t$ is replaced by $t+s$. If $L$ is a multiple of $s$ and
$L>m$, every subsequence $S_o$ contains observations of a single phase, so its elements are independent
and identically distributed, and part (a) holds with $K_L=0$. Seasonality, a common nuisance for
nonparametric change-point methods, is thus handled exactly. If a change affects only some phases,
the minimum rule should be used.
\end{remark}

\section{Beyond the run count: other statistics of the same path}
\label{sec:beyond}

The run count uses only which pairs of observations are adjacent on the path. The path order carries much
more information, and the exactness of the SHP scan extends to all of it. This section collects the
exact methods that follow from it.

\FloatBarrier
\subsection{The transfer principle}
\label{sec:transfer}

\begin{proposition}[Every statistic of the path order is exact]
\label{prop:transfer}
Let the path rule be equivariant, and let $\mathbf r$ be the position vector of the path ($r_i$ is the position of
observation $i$). For every function $\Psi$ of $\mathbf r$, under $H_0$ the law of $\Psi(\mathbf r)$ is the law of $\Psi(\mathbf s)$
for a uniform random permutation $\mathbf s$, whatever the distribution, the dimension, the dissimilarity and the
rule. If the observations are independent with a change at $\tau$, then, given which positions carry indices
at most $\tau$, these indices are arranged on them uniformly at random, and so are the others.
\end{proposition}

This is Lemma \ref{lem:uniform} restated. It means that any statistic of the labels read along the path,
however elaborate, has a null table that depends on $n$ only, and that the within-segment shuffle gives an
exact confidence set for any such statistic.

\FloatBarrier
\subsection{Band scans}
\label{sec:band}

For a bandwidth $b\ge1$, join positions $k$ and $l$ of the path whenever $1\le|k-l|\le b$, and let
$C_{n,b}(t)$ be the number of these $\sum_{j\le b}(n-j)$ pairs whose ends lie on different sides of the split $t$.
For $b=1$ this is the run count. Each observation is now compared with its $2b$ nearest neighbours along the
path, so the band scan is a path-based $k$-nearest-neighbour statistic, and its exact null moments are
explicit: with $|E|=\sum_{j=1}^{b}(n-j)$, $\deg_k$ the number of pairs containing position $k$,
$S_2=\sum_k\deg_k(\deg_k-1)$, $n_1=t$, $n_2=n-t$, and
\[
  p_1=\frac{2n_1n_2}{n(n-1)},\quad p_2=\frac{n_1n_2}{n(n-1)},\quad
  p_3=\frac{4n_1n_2(n_1-1)(n_2-1)}{n(n-1)(n-2)(n-3)},
\]
under $H_0$
\begin{equation}
\label{eq:bandmoments}
  \E_0C_{n,b}(t)=|E|p_1,\qquad
  \Var_0C_{n,b}(t)=|E|p_1+S_2p_2+(|E|^{2}-|E|-S_2)p_3-|E|^{2}p_1^{2}
\end{equation}
(Proposition \ref{prop:bandthm}). For fixed $b$, $\Var_0C_{n,b}(t)=4bn\vartheta^{2}(1-\vartheta)^{2}\{1+o(1)\}$ with
$\vartheta=t/n$. Let $Z_{n,b}(t)$ be the standardised band count. By Proposition \ref{prop:transfer} the null law
of $\min_tZ_{n,b}(t)$ depends only on $(n,b,\delta)$, so the band scan is exact, and so is the adaptive scan
that takes the smallest of the exact $p$-values over $b\in\{1,2,4,8,\ldots\}$.

Each observation is now compared with $2b$ neighbours along the path instead of two, so more of the information in
the path order enters the statistic. The price is roughness: the band compares observations up to $b$ positions apart,
and its roughness is at most $b^{3}$ times that of the path.

\begin{proposition}[Band scans]
\label{prop:bandthm}
(a) For every $n$ and $b$, the null law of $\min_tZ_{n,b}(t)$ depends only on $(n,b,\delta)$, and
\eqref{eq:bandmoments} holds. (b) The bandwidth-$b$ roughness
$\mathcal R_{n,b}=\sum_{j\le b}\sum_k\{\pi(\zvec_k)-\pi(\zvec_{k+j})\}^{2}$ satisfies
$\mathcal R_{n,b}\le b^{3}\mathcal R_n$.
\end{proposition}

Both parts are proved in Appendix \ref{app:methods}.

Table \ref{tab:loc} shows the effect on localisation in one dimension, where the path is the sorted sample. The
band with $b=20$ reduces the mean error from $11.2$ to $3.5$ observations, against $3.0$ for the likelihood
estimator that knows both distributions, while the test stays exactly distribution-free. In the plane
($n=200$, $\tau=80$, a shift of $0.6$ in one coordinate) the power is $0.20$ for $b=1$, $0.37$ for $b=4$, $0.61$
for $b=16$ and $0.57$ for $b=32$, and $0.55$ for the adaptive scan; the energy scan has $0.90$. In the
high-dimensional examples $b=1$ is best, because the path is already nearly two blocks; this is why an adaptive
choice of $b$ matters.

\begin{table}[!htbp]\centering
{\small\setlength{\tabcolsep}{4pt}
\begin{tabular}{@{}lcccc|cccc@{}}\toprule
 & \multicolumn{4}{c|}{$n=2000$} & \multicolumn{4}{c}{$n=8000$}\\
 & $\pr(0)$ & $\pr(\le2)$ & $\pr(>10)$ & $\E|e|$ & $\pr(0)$ & $\pr(\le2)$ & $\pr(>10)$ & $\E|e|$\\\midrule
SHP scan ($b=1$) & .110 & .333 & .320 & 11.2 & .150 & .347 & .307 & 10.6\\
band, $b=5$ & .197 & .530 & .150 & 4.9 & & & & \\
band, $b=20$ & .250 & .597 & .087 & 3.5 & .230 & .640 & .060 & 3.1\\
band, $b=80$ & & & & & .253 & .673 & .057 & 3.0\\
likelihood estimator (knows $f,g$) & .287 & .647 & .067 & 3.0 & .283 & .683 & .050 & 2.8\\
CUSUM of the observations & .290 & .647 & .070 & 3.0 & .280 & .687 & .050 & 2.8\\\bottomrule
\end{tabular}}
\caption{Localisation error $e=\hat\tau-\tau$ in one dimension (the path is the sorted sample),
$\mathcal N(0,1)$ to $\mathcal N(1,1)$, $\gamma=0.4$, $300$ data sets. Band scans approach the
likelihood estimator.}
\label{tab:loc}
\end{table}

\FloatBarrier
\subsection{Exact e-values and combining dissimilarities}
\label{sec:evalue}

Let $M_t(\theta)=\E_0\exp[\theta\{e_n(t)-C_n(t)\}]$, which is computable exactly from the null law of the run count
(Lemma \ref{lem:runpmf}), and for a probability measure $\mathsf Q$ on $(0,\infty)$ let
\[
  \mathcal E_n=\frac{1}{|\mathcal T_\delta|}\sum_{t\in\mathcal T_\delta}\int\frac{\exp[\theta\{e_n(t)-C_n(t)\}]}{M_t(\theta)}\,\mathsf Q(d\theta).
\]
Then $\E_0\mathcal E_n=1$ for every $n$, so $\mathcal E_n$ is an e-value \citep{vovkwang2021,grunwald2024}; the
integrand is the finite-sample analogue of the Bayes test of Remark \ref{rem:glr}. An average of e-values is an
e-value under any dependence, so scans on paths built from several dissimilarities (Euclidean, $\ell_1$, a bounded
one, the vertex-aware one below) can be combined exactly by averaging their e-values, without a Bonferroni
correction and without knowing their joint law. The power of this combination remains to be studied.

\FloatBarrier
\subsection{Vertex-aware paths}
\label{sec:vertexaware}

Lemma \ref{lem:pathlength} suggests putting back the norm information that the shortest path discards. Let
$\bar\Xvec$ be the pooled mean, $r_i=\|\Xvec_i-\bar\Xvec\|$, and build the path from
\[
  \delta_\lambda(\Xvec_i,\Xvec_j)=\|\Xvec_i-\Xvec_j\|+\lambda\,|r_i-r_j|,\qquad\lambda\ge0 ;
\]
in a metric space, replace $\bar\Xvec$ by the medoid. Along any path $\sum_k|r_{v_k}-r_{v_{k+1}}|\ge\max_ir_i-\min_ir_i$,
with equality exactly when $r$ is monotone along the path, so the extra term rewards paths that sort the
observations by their distance to the centre.

\begin{proposition}[Vertex-aware paths]
\label{prop:aug}
(i) The SHP scan built on $\delta_\lambda$ is exact (Theorem \ref{thm:null}), because $\bar\Xvec$ is a symmetric function of
the sample. (ii) Let $n$ be fixed, the change one of scale as in Theorem \ref{thm:greedy}(c), and
$\eta\tr(\sigvec_1)/\|\sigvec_1\|_F\to\infty$. Then for every fixed $\lambda>0$ every path that is 2-optimal for $\delta_\lambda$ has
$\pr\{R_n(\tau)\le3\}\to1$, and the conclusions of Theorem \ref{thm:high}(a) hold.
\end{proposition}

Both parts are proved in Appendix \ref{app:methods}. So with the vertex term a 2-optimal path detects a change of scale at $\eta\asymp d^{-1/2}$ instead of
$d^{-1/4}$. In simulation $\lambda=1$ works well for both kinds of change (Table \ref{tab:paths}).

\Needspace{8\baselineskip}
\section{Simulation study}
\label{sec:simul}

\subsection{Design}
\label{sec:simdesign}

We compare the SHP scan with the following methods, all calibrated at level $5\%$ by permutation
with $B=999$ permutations and the $p$-value $(1+\#\{b:T_b\ge T\})/(B+1)$: the original edge-count
scans of \citet{chen2015graph} on the MST, the 5-NNG and the MDP; the generalized and max-type
edge-count scans of \citet{chuchen2019} on the MST and the 5-NNG; the energy scan of
\citet{matteson2014nonparametric}; and the kernel scan of \citet{harchaoui2008kernel} with a Gaussian
kernel and the median heuristic for the bandwidth. The graphs and the edge-count statistics are those
of the R package \texttt{gSeg}, and the MDP is computed with \texttt{nbpMatching}. The SHP scan uses the
Kruskal-type path, $\delta=0.1$ and the Euclidean distance unless stated otherwise; its null law is
free of the data, so it is simulated once for each $n$. Every method searches the same splits,
$\max(\lfloor n\delta\rfloor,2)\le t\le n-\max(\lfloor n\delta\rfloor,2)$; this differs from $\mathcal T_\delta$ in
\eqref{eq:Zdef} only by the two end-points $t=n\delta$ and $t=n-n\delta$ when $n\delta$ is an integer, and the
exact cut-offs are computed for the set actually searched. We report the power, the size on data sets
without a change, and the proportion of data sets in which the change is detected and located
exactly. The \textsf{R} package \textsf{shpcp} (\coderepo) gives the same path, statistic, estimate
and null law as the code used here.

\FloatBarrier
\subsection{A single change-point}
\label{sec:simsingle}

We use the following examples, with $(n,d)=(40,250)$ or $(100,500)$, and $\tau\in\{n/4,n/2,3n/4\}$;
there are $1000$ data sets for each $\tau$ when $n=40$ and $500$ when $n=100$, and as many data sets
without a change. The first $\tau$ observations come from $\Fdist$ and the rest from $\Gdist$.
\begin{itemize}[leftmargin=1.4em]
\item \emph{Example 1}: Gaussian, dispersion $((0.9^{|i-j|}))$, mean $\mathbf 0$ changing to $\mathbf 1$.
\item \emph{Example 2}: Gaussian, mean $\mathbf 0$, dispersion $((0.9^{|i-j|}))$ multiplied by $3$.
\item \emph{Example 3}: the multivariate skew-normal distribution of \citet{azzalini1996multivariate} with
location $\mathbf 0$, dispersion $\mathbf I$ and shape $0.1\,\mathbf 1$, changing to $\mathcal N(\mathbf 0,
\mathbf I)$: a very weak change of asymmetry.
\item \emph{Example 4}: uniform on the cube $[-1,1]^{d}$, changing to uniform on the sphere whose ball has
the volume of the cube.
\item \emph{Examples 5 and 6}: standard Gaussian against, respectively, standardised $\chi^{2}_{1}$ and
standardised uniform coordinates; the mean and the dispersion matrix do not change, so the Euclidean
distance cannot separate the two distributions.
\item \emph{Example 7}: $\mathcal N(\mathbf 0,\mathbf I)$ changing to $\mathcal N(\mathbf 0,1.69\,\mathbf I)$.
\item \emph{Example 8}: $\mathcal N(\mathbf 0,\mathbf I)$ changing to a Gaussian with dispersion
$((0.5^{|i-j|}))$: only the correlation changes.
\item \emph{Example 9}: $\mathcal N(\mathbf 0,\mathbf I)$ changing to a mean shift of $1$ in $5\%$ of the
coordinates: a sparse change in mean.
\item \emph{Example 10}: standard Gaussian against standardised $t_5$ coordinates.
\end{itemize}

\begin{table}[!htbp]
\centering
{\footnotesize
\setlength{\tabcolsep}{4.5pt}
\begin{tabular}{@{}lcccccccccc@{}}
\toprule
 & & & & \multicolumn{2}{c}{MST} & & \multicolumn{2}{c}{NNG} & & \\
\cmidrule(lr){5-6}\cmidrule(lr){8-9}
Ex. & SHP & MDP & MST & gen. & max & NNG & gen. & max & Energy & Kernel\\
\midrule
\multicolumn{11}{@{}l}{\emph{$n=40$, $d=250$}}\\
1 & \textbf{1.00} & 0.92 & 0.99 & 0.96 & 0.97 & \textbf{1.00} & \textbf{1.00} & \textbf{1.00} & \textbf{1.00} & \textbf{1.00}\\
2 & \textbf{1.00} & 0.31 & 0.03 & 0.63 & 0.67 & 0.82 & 0.83 & 0.92 & 0.75 & 0.73\\
3 & 0.05 & 0.05 & 0.04 & 0.05 & 0.05 & 0.05 & 0.05 & 0.05 & 0.05 & 0.05\\
4 & \textbf{1.00} & 0.08 & 0.02 & 0.75 & 0.80 & 0.85 & \textbf{1.00} & \textbf{1.00} & 0.15 & 0.15\\
5 & 0.13 & 0.06 & 0.03 & 0.10 & 0.10 & 0.08 & \textbf{0.20} & 0.17 & 0.05 & 0.05\\
6 & 0.05 & 0.04 & 0.05 & 0.05 & 0.06 & 0.05 & 0.06 & 0.07 & 0.05 & 0.06\\
7 & \textbf{1.00} & 0.14 & 0.01 & 0.42 & 0.49 & 0.80 & 0.75 & 0.82 & 0.64 & 0.65\\
8 & \textbf{0.12} & 0.11 & 0.11 & 0.09 & 0.09 & 0.10 & 0.08 & 0.09 & 0.07 & 0.07\\
9 & 0.26 & 0.19 & 0.30 & 0.15 & 0.17 & 0.53 & 0.47 & 0.51 & \textbf{0.87} & \textbf{0.87}\\
10 & 0.06 & 0.04 & 0.04 & 0.08 & 0.07 & 0.06 & 0.08 & 0.09 & 0.05 & 0.05\\
\addlinespace
\multicolumn{11}{@{}l}{\emph{$n=100$, $d=500$}}\\
1 & \textbf{1.00} & \textbf{1.00} & \textbf{1.00} & \textbf{1.00} & \textbf{1.00} & \textbf{1.00} & \textbf{1.00} & \textbf{1.00} & \textbf{1.00} & \textbf{1.00}\\
2 & \textbf{1.00} & 0.96 & 0.15 & 0.83 & 0.91 & \textbf{1.00} & \textbf{1.00} & \textbf{1.00} & \textbf{1.00} & \textbf{1.00}\\
3 & 0.06 & 0.05 & 0.05 & 0.05 & 0.05 & 0.06 & 0.05 & 0.06 & 0.07 & 0.06\\
4 & \textbf{1.00} & 0.16 & 0.54 & \textbf{1.00} & \textbf{1.00} & \textbf{1.00} & \textbf{1.00} & \textbf{1.00} & 0.95 & 0.94\\
5 & 0.35 & 0.10 & 0.03 & 0.17 & 0.21 & 0.25 & 0.40 & \textbf{0.45} & 0.06 & 0.05\\
6 & 0.06 & 0.06 & 0.05 & \textbf{0.12} & 0.10 & 0.07 & \textbf{0.11} & 0.11 & 0.06 & 0.06\\
7 & \textbf{1.00} & 0.63 & 0.04 & 0.65 & 0.69 & \textbf{1.00} & 0.88 & 0.97 & \textbf{1.00} & \textbf{1.00}\\
8 & \textbf{0.43} & 0.33 & 0.29 & 0.22 & 0.23 & 0.40 & 0.27 & 0.28 & 0.08 & 0.08\\
9 & 0.96 & 0.82 & 0.89 & 0.78 & 0.83 & 0.99 & \textbf{1.00} & \textbf{1.00} & \textbf{1.00} & \textbf{1.00}\\
10 & 0.09 & 0.06 & 0.04 & 0.12 & 0.14 & 0.14 & 0.20 & \textbf{0.20} & 0.05 & 0.06\\
\bottomrule
\end{tabular}}
\caption{Single change-point: power at level $5\%$, averaged over $\tau\in\{n/4,n/2,3n/4\}$; the largest
value in each row (if above $0.1$) in bold.}
\label{tab:simcompare}
\end{table}

\begin{table}[!htbp]
\centering
{\footnotesize
\setlength{\tabcolsep}{4.5pt}
\begin{tabular}{@{}lcccccccccc@{}}
\toprule
 & & & & \multicolumn{2}{c}{MST} & & \multicolumn{2}{c}{NNG} & & \\
\cmidrule(lr){5-6}\cmidrule(lr){8-9}
Ex. & SHP & MDP & MST & gen. & max & NNG & gen. & max & Energy & Kernel\\
\midrule
\multicolumn{11}{@{}l}{\emph{$n=40$, $d=250$}}\\
1 & 0.79 & 0.57 & 0.75 & 0.72 & 0.72 & 0.64 & 0.88 & 0.88 & \textbf{0.92} & \textbf{0.92}\\
2 & \textbf{0.86} & 0.09 & 0.00 & 0.26 & 0.37 & 0.18 & 0.53 & 0.64 & 0.42 & 0.46\\
3 & 0.00 & 0.00 & 0.00 & 0.00 & 0.00 & 0.00 & 0.00 & 0.00 & 0.00 & 0.00\\
4 & 0.91 & 0.00 & 0.00 & 0.41 & 0.55 & 0.28 & 0.93 & \textbf{0.95} & 0.02 & 0.02\\
5 & 0.02 & 0.00 & 0.00 & 0.00 & 0.00 & 0.00 & 0.02 & 0.02 & 0.00 & 0.00\\
6 & 0.00 & 0.00 & 0.00 & 0.00 & 0.00 & 0.00 & 0.00 & 0.00 & 0.00 & 0.00\\
7 & \textbf{0.93} & 0.02 & 0.00 & 0.12 & 0.20 & 0.17 & 0.43 & 0.55 & 0.30 & 0.31\\
8 & 0.02 & 0.01 & 0.02 & 0.00 & 0.00 & 0.01 & 0.00 & 0.00 & 0.00 & 0.00\\
9 & 0.07 & 0.03 & 0.08 & 0.02 & 0.03 & 0.18 & 0.19 & 0.21 & \textbf{0.50} & \textbf{0.49}\\
10 & 0.00 & 0.00 & 0.00 & 0.00 & 0.00 & 0.00 & 0.00 & 0.00 & 0.00 & 0.00\\
\addlinespace
\multicolumn{11}{@{}l}{\emph{$n=100$, $d=500$}}\\
1 & 0.95 & 0.90 & 0.83 & 0.93 & 0.93 & 0.54 & 0.96 & 0.96 & \textbf{0.99} & \textbf{0.99}\\
2 & \textbf{0.98} & 0.47 & 0.00 & 0.34 & 0.46 & 0.13 & 0.49 & 0.60 & 0.93 & 0.91\\
3 & 0.00 & 0.00 & 0.00 & 0.00 & 0.00 & 0.00 & 0.00 & 0.00 & 0.00 & 0.00\\
4 & \textbf{0.98} & 0.01 & 0.00 & 0.57 & 0.68 & 0.28 & 0.92 & 0.93 & 0.37 & 0.38\\
5 & 0.06 & 0.00 & 0.00 & 0.00 & 0.01 & 0.00 & 0.03 & 0.04 & 0.00 & 0.00\\
6 & 0.00 & 0.00 & 0.00 & 0.01 & 0.00 & 0.00 & 0.00 & 0.00 & 0.00 & 0.00\\
7 & \textbf{0.98} & 0.16 & 0.00 & 0.18 & 0.24 & 0.11 & 0.38 & 0.46 & 0.87 & 0.87\\
8 & 0.08 & 0.03 & 0.02 & 0.02 & 0.01 & 0.04 & 0.03 & 0.03 & 0.00 & 0.00\\
9 & 0.49 & 0.29 & 0.26 & 0.28 & 0.29 & 0.35 & 0.66 & 0.65 & \textbf{0.91} & \textbf{0.91}\\
10 & 0.00 & 0.00 & 0.00 & 0.01 & 0.00 & 0.00 & 0.01 & 0.02 & 0.00 & 0.00\\
\bottomrule
\end{tabular}}
\caption{Single change-point: proportion of data sets in which the change is detected at level $5\%$ and
$\hat\tau=\tau$, averaged over $\tau\in\{n/4,n/2,3n/4\}$.}
\label{tab:simloc}
\end{table}

All methods keep the level: over the $20$ settings the rejection rates on data without a change lie
between $0.026$ and $0.074$, within Monte Carlo error, and between $0.030$ and $0.066$ for the SHP scan,
which is slightly conservative at $n=40$ because the scan of a path takes few distinct values. Tables
\ref{tab:simcompare} and \ref{tab:simloc} show three groups of examples.

\emph{Changes in scale or support} (Examples 2, 4 and 7). The SHP scan has power $1.00$ for both sample
sizes and locates the change exactly in $86$ to $98\%$ of the data sets. The original MST scan has
almost no power, and the MDP scan little at $n=40$ ($0.08$ to $0.31$). The generalized and max-type scans detect the change but locate it less often; in
Example 7 with $n=40$ the max-type NNG scan is exact in $55\%$ of the data sets, against $93\%$ for the
SHP scan. The energy and kernel scans miss the change from the cube to the sphere (power $0.15$ at
$n=40$) and, at $n=100$, locate it exactly in fewer than $40\%$ of the data sets. The localisation of the
competitors also depends on where the change is: in Example 2 with $n=40$ the original NNG scan is never
exact for $\tau=10$ or $20$ but exact in $54\%$ of the data sets for $\tau=30$, while the SHP scan is exact
in $81$ to $96\%$ for all three.

\emph{Changes in mean} (Examples 1 and 9). When every coordinate shifts, all methods detect the change,
and the energy and kernel scans locate it most often ($92\%$ at $n=40$, against $79\%$ for the SHP scan).
When only $5\%$ of the coordinates shift, the energy and kernel scans are clearly the best: power $0.87$
against $0.26$ at $n=40$, and exact location in $91\%$ against $49\%$ of the data sets at $n=100$. These
scans use the size of all $\binom n2$ distances, and a sparse shift changes every distance across the
change by a small amount that averages out over many pairs; the path sees only which observations are
nearest to each other, and it pays the price of Section \ref{sec:small}.

\emph{Changes in shape that keep the first two moments} (Examples 3, 5, 6, 8 and 10). With the Euclidean
distance every method has low power, as Section \ref{sec:hdlss} predicts. The scans on the NNG have some
power at $n=100$ in Examples 5 and 10 ($0.45$ and $0.20$ for the max-type scan, against $0.35$ and $0.09$
for the SHP scan), and in Example 8 the SHP scan is the most powerful ($0.43$). Example 3 is beyond every
method: the rejection rates are at the nominal level. For these examples the remedy is the distance, as
the next table shows.

\FloatBarrier
\subsection{The choice of the distance}
\label{sec:simdist}

Table \ref{tab:sim} shows the SHP scan with three distances: $\ell_2$, $\ell_1$ and $\mathcal D$ of
\eqref{eq:phihpsi} with $\omega(x)=x$ and $\psi(x)=1-e^{-x}$, with $n=40$, $d=250$, $\tau\in\{10,20,30\}$
and $1000$ data sets per setting. On data without a change the rejection rates are between $0.028$ and
$0.054$ for every distance.
\begin{table}[!htbp]
\centering
\caption{Number of data sets (out of $1000$) with $\hat\tau=\tau$ and, after the slash, with a detected
change at level $5\%$, averaged over $\tau\in\{10,20,30\}$; SHP scan, $n=40$, $d=250$.}
\label{tab:sim}
\smallskip
{\footnotesize
\begin{tabular}{@{}lccc@{\hspace{2em}}lccc@{}}
\toprule
Ex. & $\ell_2$ & $\ell_1$ & $\mathcal D$ & Ex. & $\ell_2$ & $\ell_1$ & $\mathcal D$\\
\midrule
1 & 798/994 & 788/992 & 763/986 & 6 & 2/50 & 15/115 & 86/296\\
2 & 860/1000 & 856/1000 & 823/1000 & 7 & 935/1000 & 924/1000 & 845/1000\\
3 & 0/41 & 1/39 & 1/43 & 8 & 16/108 & 9/94 & 5/62\\
4 & 903/1000 & 918/1000 & 922/1000 & 9 & 71/259 & 51/214 & 20/119\\
5 & 22/133 & 907/1000 & 949/1000 & 10 & 4/60 & 15/120 & 106/363\\
\bottomrule
\end{tabular}}
\end{table}

The results agree with the theory. In Examples 1, 2, 4 and 7 the change affects the first two moments;
all three distances detect it almost always and locate it exactly in $76$ to $94\%$ of the data sets. In
Example 5 the Euclidean scan detects the change in only $13\%$ of the data sets, as expected, while
$\ell_1$ and $\mathcal D$ detect it every time and locate it exactly in $91$ and $95\%$. Examples 6 and 10
are harder, but $\mathcal D$ raises the detection rate from about $5\%$ to $30$ and $36\%$. The Euclidean
distance remains the best for the change in correlation and for the sparse change in mean (Examples 8
and 9), and Example 3, a change of skewness of order $10^{-5}$ per coordinate, is beyond all three.

\FloatBarrier
\subsection{Several change-points}
\label{sec:simmulti}

We take $n=200$, $d=100$ and change-points at $50$, $100$ and $150$, with the segments drawn
alternately from $\Fdist$ and $\Gdist$ of Examples 1, 2, 4, 7 and 9, and $200$ data sets per example,
plus $200$ data sets without a change for the false-alarm rate. We compare two versions of wild
binary segmentation with the SHP scan. The first is the procedure of Section \ref{sec:multiproc} with
$M_n=100$ windows of length at least $\ell_n=40$, on a grid of multiples of $10$, at level
$\alpha_n=0.05/M_n$, with exact cut-offs from a null table of $9999$ draws for each length. The second
draws $50$ random intervals with at least $20$ observations on each side, tests each one by permutation
with $499$ permutations, adjusts the $p$-values by the procedure of \citet{benjamini1995}, and prunes
every accepted change-point that is no longer significant on the stretch between its neighbours. The
second version is run with the SHP scan, the energy scan and the original edge-count scan on the
3-NNG; the 3-NNG, rather than the 5-NNG of Section \ref{sec:simsingle}, is the default of the
implementation of this procedure, and we report it as run.

\begin{table}[!htbp]
\centering
{\footnotesize
\begin{tabular}{@{}llcccccc@{}}
\toprule
Ex. & Method & $\hat K$ & $\hat K=3$ & Hausdorff & ARI & False alarm & Time (s)\\
\midrule
1 & SHP, Section \ref{sec:multi} & 2.67 & 0.69 & 18.0 & 0.87 & 0.030 & 1.3\\
 & SHP, BH & 2.98 & 0.97 & 4.1 & 0.94 & 0.000 & 1.6\\
 & 3-NNG, BH & 3.02 & 0.98 & 1.9 & 0.97 & 0.000 & 52.4\\
 & Energy, BH & 3.00 & 1.00 & 1.0 & 0.98 & 0.010 & 16.5\\
\addlinespace
2 & SHP, Section \ref{sec:multi} & 2.96 & 0.96 & 3.5 & 0.96 & 0.025 & 1.2\\
 & SHP, BH & 3.00 & 0.98 & 2.3 & 0.97 & 0.000 & 0.8\\
 & 3-NNG, BH & 2.96 & 0.92 & 14.6 & 0.81 & 0.000 & 51.3\\
 & Energy, BH & 2.54 & 0.79 & 17.7 & 0.78 & 0.010 & 16.0\\
\addlinespace
4 & SHP, Section \ref{sec:multi} & 2.90 & 0.89 & 7.4 & 0.94 & 0.045 & 1.2\\
 & SHP, BH & 3.02 & 0.98 & 2.1 & 0.97 & 0.000 & 0.8\\
 & 3-NNG, BH & 2.92 & 0.93 & 16.4 & 0.79 & 0.000 & 54.0\\
 & Energy, BH & 0.03 & 0.00 & 82.2 & 0.01 & 0.005 & 15.4\\
\addlinespace
7 & SHP, Section \ref{sec:multi} & 2.99 & 0.99 & 1.7 & 0.98 & 0.030 & 1.2\\
 & SHP, BH & 3.01 & 0.99 & 1.4 & 0.98 & 0.000 & 0.8\\
 & 3-NNG, BH & 0.95 & 0.19 & 67.1 & 0.27 & 0.010 & 50.4\\
 & Energy, BH & 2.54 & 0.74 & 23.9 & 0.78 & 0.000 & 16.4\\
\addlinespace
9 & SHP, Section \ref{sec:multi} & 0.20 & 0.00 & 87.1 & 0.06 & 0.055 & 1.2\\
 & SHP, BH & 0.02 & 0.00 & 92.5 & 0.01 & 0.000 & 0.7\\
 & 3-NNG, BH & 0.96 & 0.29 & 21.1 & 0.29 & 0.000 & 51.2\\
 & Energy, BH & 2.99 & 0.96 & 4.8 & 0.94 & 0.000 & 16.3\\
\bottomrule
\end{tabular}}
\caption{Several change-points, $n=200$, $d=100$, change-points $50,100,150$, $200$ data sets: mean number
of change-points found, proportion with the right number, Hausdorff distance (over data sets with at least
one estimate), adjusted Rand index, false-alarm rate on data without a change, and time per data set.
``Section \ref{sec:multi}'': the procedure of Section \ref{sec:multiproc}; ``BH'': random intervals with
the Benjamini--Hochberg adjustment and pruning.}
\label{tab:simmulti}
\end{table}

Table \ref{tab:simmulti} repeats the single change-point picture. With the second version, the SHP scan
finds the right number of change-points in $97$ to $99\%$ of the data sets in Examples 1, 2, 4 and 7, with
Hausdorff distance between $1.4$ and $4.1$, and it is $10$ to $70$ times faster than the other scans,
because its null law needs no permutations. The 3-NNG scan fails for the change in scale of Example 7,
and the energy scan misses the change from the cube to the sphere. For the sparse change in mean (Example
9) the SHP scan finds almost nothing, while the energy scan finds all three change-points in $96\%$ of the
data sets. The procedure of Section \ref{sec:multiproc} is as good as the second version for changes in
scale (Examples 2 and 7), but its Bonferroni level $\alpha/M_n$ makes it more conservative for the change in
mean (the right number in $69\%$ of the data sets in Example 1, against $97\%$). Its false-alarm rate is
between $0.025$ and $0.055$, close to the nominal $0.05$, while pruning brings that of the second version
to almost $0$.

\FloatBarrier
\subsection{Serially dependent data}
\label{sec:simdep}

Table \ref{tab:interlaced} shows the size of the plain and the interlaced scans. For
the power we take $n=200$, $\tau=60$ and the same noise models, with a change in mean of $0.6$ per
coordinate when $d=5$ and $0.3$ when $d=50$, or a change in scale that multiplies the variance by $2$
when $d=5$ and by $1.5$ when $d=50$. Table \ref{tab:deppower} shows the power of the interlaced scan with
the minimum rule.

\begin{table}[!htbp]
\centering
{\small
\begin{tabular}{llcccccc}
\toprule
 & & \multicolumn{3}{c}{change in mean} & \multicolumn{3}{c}{change in scale}\\
\cmidrule(lr){3-5}\cmidrule(lr){6-8}
noise & $d$ & $L=2$ & $L=4$ & $L=8$ & $L=2$ & $L=4$ & $L=8$\\
\midrule
independent & 5 & 0.56 & 0.33 & 0.08 & 0.23 & 0.14 & 0.04\\
 & 50 & 0.62 & 0.29 & 0.05 & 0.93 & 0.68 & 0.11\\
AR$(1)$, $\phi=0.3$ & 5 & 0.62 & 0.32 & 0.09 & 0.28 & 0.15 & 0.03\\
 & 50 & 0.81 & 0.29 & 0.07 & 0.97 & 0.70 & 0.12\\
AR$(1)$, $\phi=0.6$ & 5 & 0.84 & 0.40 & 0.09 & 0.57 & 0.20 & 0.02\\
 & 50 & 1.00 & 0.76 & 0.08 & 1.00 & 0.93 & 0.13\\
MA$(1)$, $\theta=0.8$ & 5 & 0.54 & 0.30 & 0.08 & 0.21 & 0.12 & 0.02\\
 & 50 & 0.59 & 0.28 & 0.06 & 0.92 & 0.65 & 0.12\\
GARCH$(1,1)$ & 5 & 0.70 & 0.38 & 0.10 & 0.32 & 0.18 & 0.03\\
 & 50 & 0.78 & 0.40 & 0.07 & 0.94 & 0.73 & 0.12\\
\bottomrule
\end{tabular}}
\caption{Power of the interlaced scan (minimum rule) at level $0.05$; $n=200$, $\tau=60$, $1000$ data sets.
Entries for which Table \ref{tab:interlaced} shows a size well above $0.05$ are not valid powers.}
\label{tab:deppower}
\end{table}

For independent data the plain scan has power $0.84$ and $0.91$ against the change in mean, and $0.36$ and
$0.99$ against the change in scale, for $d=5$ and $50$. Interlacing divides the sample: with $L=8$ each
subsequence has $25$ observations and is tested at level $\alpha/8$, and the power falls to between $0.02$
and $0.13$ for every noise model. The gap should therefore be the smallest one that controls the level:
$L=2$ for the moving average, where the power at $d=50$ is $0.59$ for the change in mean and $0.92$ for
the change in scale, and $L=4$ for the autoregression with $\phi=0.3$, where it is $0.29$ and $0.70$. The
GARCH model and the autoregression with $\phi=0.6$ need $L=8$, a gap that a sample of $200$ cannot afford, as the factor $L$ in Theorem \ref{thm:dep} predicts. At these signal sizes
the subsequence estimates are rarely all exact: the median $\hat\tau_{\mathrm{med}}$ is within $L$ of $\tau$
in $9$ to $43\%$ of the data sets for $L=4$, and $\hat\tau_{\max}$ is exact in at most $6\%$. The averaging
rule is less powerful than the minimum rule in every valid setting.

\FloatBarrier
\subsection{Computing time}
\label{sec:simtime}

Table \ref{tab:timing} gives the time of one complete analysis of one data set on one core: distances,
graph or path, scan and $p$-value, with $B=999$ permutations for every method, for $n$ from $50$ to $1000$ and
$d\in\{10,500\}$ (a mean change at $n/2$; median of three runs). For the SHP scan we report the first call for
a new $n$, which simulates the distribution-free null once, and later calls, which reuse it, as in practice. The
times were measured with \textsf{R} 4.4.2 on a Windows laptop (\textsf{gSeg} 1.0, \textsf{ade4} 1.7-24,
\textsf{nbpMatching} 1.5.6).

The SHP scan is the fastest method in every setting. Once its null law is stored, one analysis takes at
most $0.25$\,s for $d=10$ and $1.9$\,s for $d=500$, and even the first call for a new $n$ takes at most
$2.3$\,s. The other methods recompute their statistic for each of the $999$ permutations: at $n=1000$ the
edge-count scans take $6$ to $22$\,s, and the energy and kernel scans, which use all $\binom n2$ distances,
$27$ to $32$\,s, that is $15$ to $130$ times longer than the SHP scan. For the SHP scan the cost is dominated
by the distances and the path, so it grows with $d$; for the permutation-calibrated methods it is dominated
by the permutations and hardly depends on $d$.

\begin{table}[!htbp]
\centering
\caption{Computing time in seconds for one analysis with $B=999$ permutations (median of three runs, one core).
SHP$^{\ast}$: first call for a new $n$, including the simulation of the null law; SHP: later calls. ``g/m'':
the generalized and max-type scans, computed together.}
\label{tab:timing}
\smallskip
{\footnotesize\setlength{\tabcolsep}{4pt}
\begin{tabular}{@{}rrccccccccc@{}}
\toprule
$n$ & $d$ & SHP$^{\ast}$ & SHP & MDP & MST & 5-NNG & MST g/m & 5-NNG g/m & Energy & Kernel\\
\midrule
50 & 10 & 0.09 & $<0.01$ & 0.40 & 0.45 & 0.57 & 1.33 & 1.47 & 0.18 & 0.20\\
100 & 10 & 0.10 & $<0.01$ & 0.68 & 0.77 & 1.02 & 2.16 & 2.47 & 0.48 & 0.48\\
200 & 10 & 0.16 & 0.02 & 1.30 & 1.38 & 2.00 & 3.92 & 4.51 & 1.22 & 1.16\\
500 & 10 & 0.28 & 0.06 & 3.14 & 3.34 & 5.16 & 9.08 & 10.66 & 7.00 & 7.63\\
1000 & 10 & 0.64 & 0.25 & 6.73 & 5.73 & 12.02 & 17.32 & 22.03 & 27.31 & 31.75\\
\midrule
50 & 500 & 0.10 & 0.02 & 0.41 & 0.44 & 0.59 & 1.28 & 1.42 & 0.17 & 0.19\\
100 & 500 & 0.12 & 0.01 & 0.69 & 0.75 & 1.03 & 2.17 & 2.46 & 0.50 & 0.49\\
200 & 500 & 0.20 & 0.07 & 1.30 & 1.37 & 1.98 & 3.83 & 4.48 & 1.23 & 1.25\\
500 & 500 & 0.66 & 0.45 & 3.55 & 3.51 & 5.52 & 9.15 & 11.05 & 7.23 & 7.25\\
1000 & 500 & 2.25 & 1.85 & 8.47 & 8.24 & 11.81 & 18.77 & 22.47 & 28.81 & 27.27\\
\bottomrule
\end{tabular}}
\end{table}

\section{Real data analysis}
\label{sec:realdata}

We apply the method to two problems: finding where machine-written text takes over, and finding where the
microbial community of the surface ocean changes.

\FloatBarrier
\subsection{Detecting machine-generated text}
\label{sec:llm}

The HC3 corpus \citep{guo2023hc3} contains answers to the same questions written by people and by ChatGPT.
We build streams of answers in which the kind of author changes, and ask where. We use the finance and the
computer-science (\texttt{wiki\_csai}) questions, since in some other domains the human answers are stored in
a tokenised form that would give them away by their spacing, and answers of $60$ to $300$ words. Every answer
in a stream replies to a different question, so the author is the only systematic change. Each answer is
described in one of three ways: by about $340$ stylometric features (frequencies of function words and
punctuation, lengths of words and sentences) or by $500$ character $n$-gram TF--IDF features, both standardised
within the stream, or by its embedding under the text-embedding model Qwen3-Embedding-0.6B
\citep{zhang2025qwen3}, a vector of length one in $1024$ dimensions, used without standardisation (so the
Euclidean distance is a monotone function of the cosine distance). The streams are the same for the three
representations. All methods are as in Section \ref{sec:simul}.

\begin{figure}[!htbp]
  \centering
  \includegraphics[width=\textwidth]{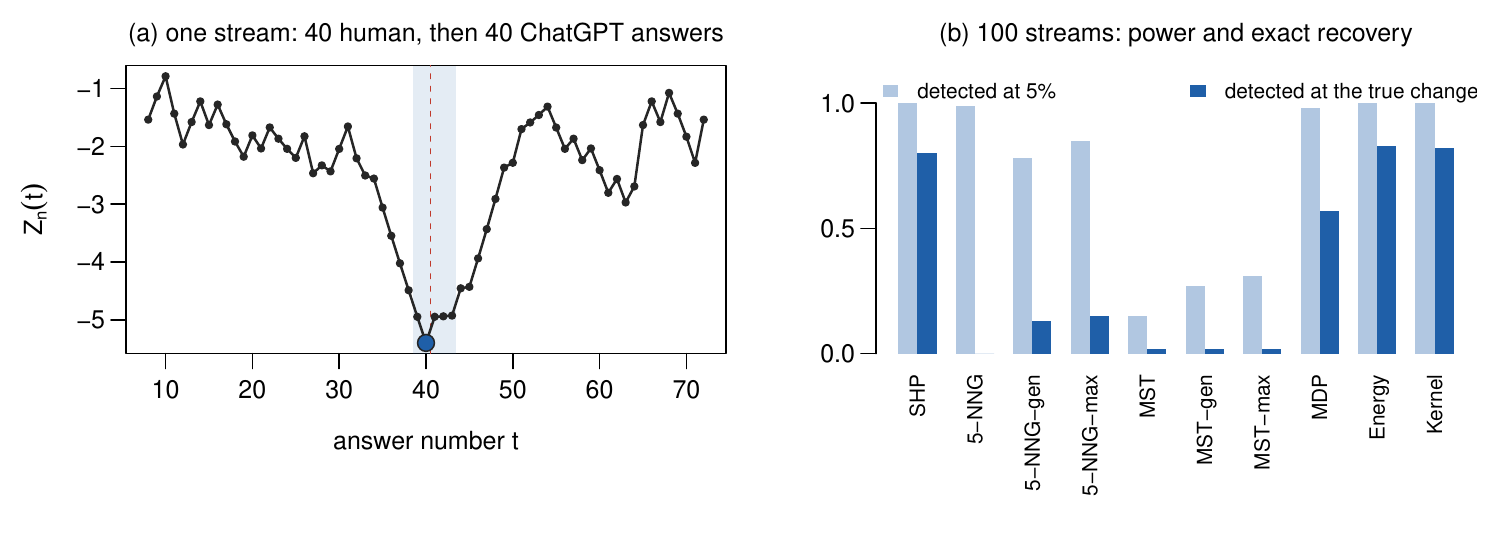}
  \caption{HC3, finance questions, stylometric features. (a) The scan $Z_n(t)$ for one stream, with the true
  change (dashed) and the $95\%$ confidence set (shaded). (b) One change: proportion of $100$ streams in which
  each method detects a change, and detects it at the true position.}
  \label{fig:hc3}
\end{figure}

\paragraph{One change} Each stream has $40$ human answers followed by $40$ ChatGPT answers. Table
\ref{tab:hc3single} summarises $100$ random streams per setting; $100$ streams of $80$ human answers give
the size, which for the SHP scan is between $0.02$ and $0.05$. Figure \ref{fig:hc3} shows one stream: the SHP
scan finds the change exactly ($p=3\times10^{-5}$, purity $0.60$), with $95\%$ confidence set
$\{39,\ldots,43\}$. Over the $100$ streams the confidence set of \eqref{eq:cspvalue} covers the change in
$90$ to $95\%$ of the cases; its mean size is $4$ and $12$ splits for the finance questions and about $34$ for
computer science, where the change is much harder to see.

\begin{table}[!htbp]
\centering
\caption{HC3, one change at $40$ of $80$ answers: percentage of $100$ streams with a change detected at level
$5\%$ and, after the slash, detected exactly at $40$.}
\label{tab:hc3single}
\smallskip
{\small
\begin{tabular}{@{}lcccccc@{}}
\toprule
& \multicolumn{3}{c}{finance} & \multicolumn{3}{c}{computer science}\\
\cmidrule(lr){2-4}\cmidrule(lr){5-7}
Method & stylometric & TF--IDF & Qwen & stylometric & TF--IDF & Qwen\\
\midrule
SHP & 100/80 & 99/70 & 100/81 & 71/33 & 68/23 & 100/79\\
5-NNG & 99/0 & 100/77 & 100/75 & 94/13 & 87/29 & 100/80\\
5-NNG, generalized & 78/13 & 100/61 & 100/72 & 69/16 & 70/18 & 100/73\\
5-NNG, max-type & 85/15 & 100/61 & 100/71 & 61/14 & 76/17 & 100/73\\
MST & 15/2 & 97/55 & 100/67 & 49/7 & 60/17 & 100/69\\
MST, generalized & 27/2 & 88/36 & 100/54 & 16/1 & 30/1 & 100/57\\
MST, max-type & 31/2 & 95/37 & 100/53 & 19/2 & 29/2 & 100/55\\
MDP & 98/57 & 90/40 & 80/42 & 52/12 & 41/11 & 94/44\\
Energy & 100/83 & 100/68 & 100/87 & 100/52 & 98/40 & 100/90\\
Kernel & 100/82 & 100/68 & 100/87 & 100/56 & 99/39 & 100/90\\
\bottomrule
\end{tabular}}
\end{table}

For the finance questions the SHP scan is as accurate as the energy and kernel scans, and with stylometric
features it is far more accurate than the other graph-based scans ($80\%$ exact recovery against at most
$57\%$). The comparison is different for computer science: there the energy and kernel scans are clearly the
best, and the 5-NNG scan detects the change more often than the SHP scan. This agrees with Section
\ref{sec:simul}: a single path uses few edges, and loses power when the change is weak.

With the Qwen embeddings the change is much easier to see, for computer science as well: every method except
the MDP scan detects it in every stream. The SHP scan finds it exactly in $81$ and $79\%$ of the streams, close
to the energy and kernel scans ($87$ and $90\%$) and level with or ahead of the other graph-based scans; its
size is $0.05$, and its confidence set covers the change in $99$ and $97\%$ of the streams with mean size $10$
and $6$.

\paragraph{A changed interval} When ChatGPT answers are inserted between two blocks of human answers, the
alternative is a changed interval $(t_1,t_2]$, the second alternative of \citet{chen2015graph}. For the SHP and
the other graph-based scans the two groups are the observations inside and outside the interval; the edge count
is standardised as for a single split, maximised over intervals of length between $n\delta$ and $n(1-\delta)$
and calibrated by $999$ permutations, and the energy and kernel scans are extended in the same way. We take
$100$ streams for each of two designs, and $100$ streams of $120$ human answers for the size, which is between
$0.02$ and $0.05$ for the SHP scan. Table \ref{tab:hc3multi} gives the results.

\begin{table}[!htbp]
\centering
\caption{HC3, a changed interval: percentage of $100$ streams with a change detected at level $5\%$ and, after
the slash, detected with both end points within two answers of the truth.}
\label{tab:hc3multi}
\smallskip
{\small
\begin{tabular}{@{}lcccccc@{}}
\toprule
& \multicolumn{3}{c}{finance} & \multicolumn{3}{c}{computer science}\\
\cmidrule(lr){2-4}\cmidrule(lr){5-7}
Method & stylometric & TF--IDF & Qwen & stylometric & TF--IDF & Qwen\\
\midrule
\multicolumn{7}{@{}l}{\emph{$40$ human, $40$ ChatGPT, $40$ human}}\\
SHP & 100/75 & 97/64 & 100/67 & 57/17 & 54/20 & 99/85\\
5-NNG & 96/0 & 100/3 & 100/87 & 81/0 & 83/13 & 100/78\\
5-NNG, weighted & 84/27 & 100/80 & 100/84 & 94/48 & 74/28 & 100/93\\
MST & 17/0 & 98/32 & 100/79 & 49/0 & 54/14 & 100/80\\
MST, weighted & 25/0 & 94/49 & 97/62 & 39/5 & 24/7 & 99/68\\
MDP & 91/58 & 68/22 & 70/26 & 36/8 & 23/3 & 74/29\\
Energy & 100/100 & 100/85 & 100/97 & 100/80 & 99/70 & 100/100\\
Kernel & 100/100 & 100/86 & 100/97 & 100/77 & 99/69 & 100/100\\
\midrule
\multicolumn{7}{@{}l}{\emph{$50$ human, $20$ ChatGPT, $50$ human}}\\
SHP & 97/67 & 73/38 & 97/63 & 35/5 & 38/16 & 98/74\\
5-NNG & 77/0 & 60/0 & 100/65 & 33/0 & 19/0 & 100/61\\
5-NNG, weighted & 99/64 & 92/57 & 97/63 & 70/35 & 20/10 & 100/81\\
MST & 23/0 & 41/2 & 95/56 & 11/0 & 16/0 & 93/50\\
MST, weighted & 54/16 & 74/27 & 65/28 & 41/16 & 16/3 & 72/40\\
MDP & 78/42 & 49/25 & 49/23 & 20/5 & 19/4 & 63/30\\
Energy & 100/98 & 100/85 & 100/96 & 95/76 & 69/44 & 100/99\\
Kernel & 100/98 & 100/85 & 100/96 & 92/71 & 71/44 & 100/99\\
\bottomrule
\end{tabular}}
\end{table}

The energy and kernel scans are the most accurate throughout. Among the graph-based scans the SHP scan is the
best for finance with stylometric features in the $40/40/40$ design, and level with the weighted 5-NNG scan in
the $50/20/50$ design; with TF--IDF features and for computer science the weighted 5-NNG scan is mostly more
accurate. The original edge-count scans on the 5-NNG and the MST often reject but rarely recover the interval. With the Qwen embeddings the SHP scan detects the interval in
$97$ to $100\%$ of the streams, with size $0.02$ and $0.03$, but the energy and kernel scans recover it more
often, and the 5-NNG scans are about as accurate as the SHP scan; here the energy and kernel scans are
somewhat liberal, with size $0.09$ and $0.08$ for the finance questions.

The procedure of Section \ref{sec:multiproc}, which does not assume that there are only two
change-points, returns exactly two in $76$, $12$, $48$, $0$, $2$ and $60\%$ of $50$ streams of the first
design (columns of Table \ref{tab:hc3multi}) and in $44$, $6$, $40$, $0$, $0$ and $34\%$ of the second; with
the Benjamini--Hochberg adjustment the figures are $98$, $60$, $76$, $10$, $4$, $96$ and $88$, $28$, $60$, $0$,
$2$, $70\%$. The exact guarantee of Theorem \ref{thm:nsp} holds as stated: in $96$ to $100\%$ of the streams
every reported interval contains a change, though in the hard settings there are few such intervals.

\paragraph{Changes of author and of topic} A stream can also change because its subject changes. We take
$30$ human, $30$ ChatGPT and $30$ human answers to finance questions, followed by $30$ human answers to
computer-science questions, all to different questions (design A), so that the author changes after answers
$30$ and $60$ and the topic after answer $90$. In design B the last block is again human answers to finance
questions, so nothing changes at $90$, and $100$ streams of $120$ human finance answers give the null. Each
stream is analysed with the procedure of Section \ref{sec:multiproc} and by wild binary segmentation (WBS)
with the Benjamini--Hochberg adjustment (BH), with the Qwen embeddings and with the stylometric features
(TF--IDF features are fitted within one domain and have no common scale across the two topics); a change
counts as found if one is reported within three answers of it. Table \ref{tab:hc3four} gives the results for
$100$ streams of each design. With the Qwen embeddings every method finds the change of topic. No method
reports a change at $90$ in design B, where two blocks of human answers on the same topic meet, and none
reports a change in more than $5\%$ of the null streams. So the methods detect a change of topic between two
blocks of human answers; they do not detect, and do not claim to detect, a change from one group of human
authors to another. The two changes of author are harder to find with four blocks than in Table
\ref{tab:hc3multi}. With the Qwen embeddings the SHP scan finds both in $42$ and $47\%$ of the streams, against
$92$ to $97\%$ for the 5-NNG and energy scans; with stylometric features it finds both in $63$ and $64\%$, against
$24$ and $27\%$ for the 5-NNG scan and almost never for the MST scan, while the energy scan finds every change.
The procedure of Section \ref{sec:multiproc} is conservative here: it finds the change of topic but seldom the
changes of author.

\begin{table}[!htbp]
\centering
\caption{HC3, four blocks of $30$ answers. Design A: human, ChatGPT and human answers to finance questions,
then human answers to computer-science questions; design B: the last block is also human answers to finance
questions. Percentage of $100$ streams in which both changes of author ($30$, $60$) are found and, after the
slash, a change is reported at $90$ (a change of topic in A, no change in B); null: percentage of $100$
streams of $120$ human answers with any change reported.}
\label{tab:hc3four}
\smallskip
{\small
\begin{tabular}{@{}lcccccc@{}}
\toprule
& \multicolumn{3}{c}{Qwen} & \multicolumn{3}{c}{stylometric}\\
\cmidrule(lr){2-4}\cmidrule(lr){5-7}
Procedure & A & B & null & A & B & null\\
\midrule
SHP, Section \ref{sec:multiproc} & 0/97 & 0/0 & 5 & 8/60 & 7/0 & 5\\
SHP, WBS + BH & 42/100 & 47/0 & 0 & 63/83 & 64/0 & 0\\
5-NNG, WBS + BH & 92/100 & 97/1 & 1 & 24/60 & 27/0 & 0\\
MST, WBS + BH & 66/100 & 76/0 & 0 & 0/26 & 1/0 & 0\\
Energy, WBS + BH & 95/100 & 97/0 & 3 & 100/100 & 100/0 & 0\\
\bottomrule
\end{tabular}}
\end{table}

\FloatBarrier
\subsection{Marine phytoplankton across ocean provinces}
\label{sec:realdata2}

Ecologists divide the ocean into biogeographic provinces \citep{longhurst2007}, and a natural question is
whether the microbial community changes where the province boundary is drawn. We use the Global rRNA
Universal Metabarcoding of Plankton database \citep[GRUMP, version 1.3.5;][]{mcnichol2025grump}, which gives
the relative abundance of amplicon sequence variants (ASVs) in sea-water samples. At every station of a
cruise we take the shallowest sample, keep the ASVs of phytoplankton (cyanobacteria and the plastids of
eukaryotic algae), and normalise the counts to proportions. The stations, ordered by latitude, are the
observations. On the Gradients~2 cruise along $158^\circ$W in the North Pacific there are $n=17$
stations and $d=989$ ASVs; the first $8$ stations ($21$ to $34^\circ$N) lie in the North Pacific
subtropical gyre and the other $9$ ($34.5$ to $41.4^\circ$N) in the North Pacific polar front province.
On the Atlantic Meridional Transect AMT-19 we take the contiguous section through the South Atlantic gyre
($11$ stations), the western tropical Atlantic ($6$) and the North Atlantic tropical gyre ($7$), so
$n=24$, $d=872$ and the province boundaries fall after stations $11$ and $17$. Here $d\gg n$, and most
coordinates are zero at most stations. The shallowest sample is at $12$ to $15$\,m at every Gradients~2
station and at $0$ to $6$\,m at every AMT-19 station, so the depth cut-off plays no role.

All methods are those of Section~\ref{sec:simul}, with the Euclidean distance on the proportions. Here every
method searches the splits $\lfloor n\delta\rfloor+2\le t\le n-\lfloor n\delta\rfloor-2$
with $\delta=0.1$, the range of the \textsf{R} implementation used for the real data; for $n=17$ this is
$3\le t\le14$.
 The
$p$-values of the SHP scan come from $2\times10^{5}$ random permutations, and those of the competitors
from $9999$ permutations.

\begin{figure}[!htbp]
  \centering
  \includegraphics[width=\textwidth]{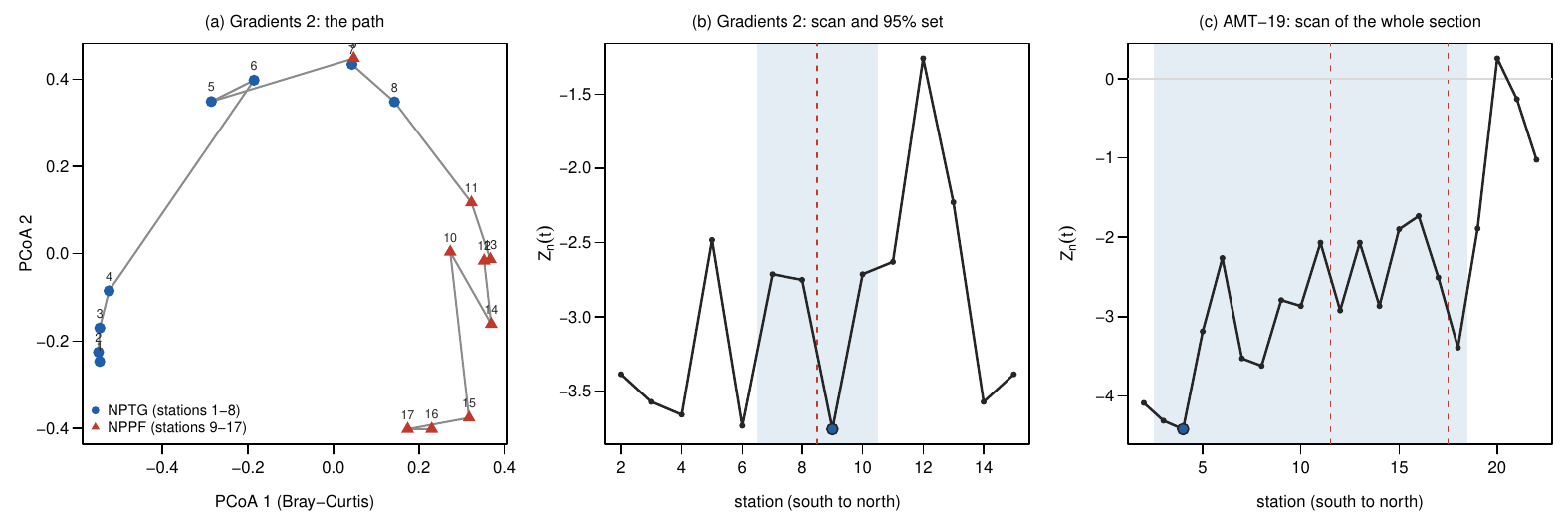}
  \caption{Phytoplankton along two cruises. (a) Gradients 2: principal-coordinate map (Bray--Curtis) of the
  $17$ stations with the Kruskal-type path (grey); circles: subtropical gyre, triangles: polar front.
  (b) The scan $Z_n(t)$, its minimiser (filled circle), the province boundary (dashed) and the $95\%$
  confidence set (shaded). (c) The same for the whole AMT-19 section, with the two province boundaries.}
  \label{fig:ocean}
\end{figure}

\paragraph{One boundary: Gradients 2}
Table~\ref{tab:ocean} and Figure~\ref{fig:ocean} give the results. The SHP scan rejects the null
hypothesis with $p=1.8\times10^{-4}$ and puts the change after station $9$, one station north of the
province boundary, with purity $\Pi_n(\hat\tau_n)=0.88$. The confidence set of
\eqref{eq:cspvalue} is $\{7,8,9,10\}$ and contains the boundary; since a province boundary is a
climatological line rather than a property of one cruise, a disagreement of one station is within its own
uncertainty. Figure~\ref{fig:ocean}(a) shows why: on a principal-coordinate map of the stations the path
visits the gyre stations first and the polar-front stations afterwards. The $\ell_1$ distance (on
proportions, twice the Bray--Curtis dissimilarity) and the Euclidean distance after the Hellinger
transformation $x\mapsto\sqrt x$, the usual choices in ecology, give the same path and the same result.

The original edge-count scans on the $5$-NNG and the MST also locate the change near the boundary
(after stations $8$ and $9$). The generalized and max-type scans, the energy scan and the kernel scan all
reject, but they put the change after station $4$: the four southernmost stations
($21$ to $29.6^\circ$N) form a tight group of their own (Figure~\ref{fig:ocean}(a)), and these
statistics, which weigh differences in spread, pick out that group. The MDP scan does not reject
($p=0.12$).

\begin{table}[!htbp]
\centering
\caption{Gradients 2 ($n=17$, $d=989$, province boundary after station $8$): estimated change-point and
permutation $p$-value. The SHP rows also give the $95\%$ confidence set \eqref{eq:cspvalue}.}
\label{tab:ocean}
\smallskip
{\small
\begin{tabular}{@{}lccc@{\hspace{2.5em}}lcc@{}}
\toprule
Method & $\hat\tau$ & $p$ & set & Method & $\hat\tau$ & $p$\\
\midrule
SHP, $\ell_2$ & 9 & $1.8\times10^{-4}$ & $\{7,\ldots,10\}$ & MST & 9 & 0.002\\
SHP, $\ell_1$ & 9 & $1.8\times10^{-4}$ & $\{7,\ldots,10\}$ & MST, generalized & 4 & 0.003\\
SHP, Hellinger & 9 & $1.8\times10^{-4}$ & $\{7,\ldots,10\}$ & MST, max-type & 4 & 0.002\\
5-NNG & 8 & 0.002 & & MDP & -- & 0.116\\
5-NNG, generalized & 4 & 0.002 & & Energy & 4 & $<0.001$\\
5-NNG, max-type & 4 & 0.002 & & Kernel & 4 & $<0.001$\\
\bottomrule
\end{tabular}}
\end{table}

\paragraph{Two boundaries: AMT-19}
This section is harder: the second and third provinces have only $6$ and $7$ stations. The SHP scan of the
whole section rejects ($p=3.9\times10^{-4}$) but puts the change after station $4$, inside the South
Atlantic gyre (Figure~\ref{fig:ocean}(c)); its confidence set is $\{3,4,5,6,18\}$. With the seeded
intervals of \citet{kovacs2023} of length at least $10$ (the whole section and three windows of $12$
stations), the procedure of Section~\ref{sec:multiproc} at level $0.05/4$ finds one change-point, after
station $7$, and Theorem~\ref{thm:nsp} gives one interval, stations $1$ to $12$, that contains a change
with probability at least $0.95$. The windows $(6,18]$ and $(12,24]$ are far from significant
($p=0.47$): twelve stations are too few for the scan to see the boundaries at $11$ and $17$ at this level.
For comparison, the energy scan, run as wild binary segmentation with the Benjamini--Hochberg adjustment of
Section~\ref{sec:simmulti} over $20$ random seeds, finds $\{7,18\}$ for $19$ of the $20$ seeds; with the same
procedure the SHP scan finds $8$ or $7$ alone. Neither finds the boundary between the South Atlantic gyre and
the western tropical Atlantic after station $11$. On this transect the community changes most within the South
Atlantic gyre, between $31$ and $16^\circ$S, and near the boundary of the two northern provinces, and the first
of these changes is the one both scans detect.

\paragraph{Summary} The two applications agree with the simulations. When the change is clear, as for the
finance questions and on the Gradients~2 transect, the SHP scan is comparable to the energy and kernel scans
(on Gradients~2 it is closer to the province boundary than they are), and with stylometric features it is the
most accurate graph-based scan for the finance questions in all three designs. When the change is weak, as
for the computer-science questions and on AMT-19, the energy and kernel scans are better. A richer
representation helps every method: with the Qwen embeddings the change from human to ChatGPT answers is clear
in both domains, and the SHP scan is again close to the energy and kernel scans for one change. In every case the
SHP scan also gives an exact $p$-value and a confidence set for the change-point with exact coverage.

\section{Concluding remarks}
\label{sec:conclude}

The shortest Hamiltonian path turns a change-point problem in any dimension into a problem about
marks on a line, an idea that goes back to the two-sample run test of \citet{biswas2014distribution}.
Because every path is a line, the marks are randomly arranged under $H_0$, and the test is exact;
because they are also randomly arranged within each segment, so is the confidence set for $\tau$
(Theorem \ref{thm:null}). Because a short path joins nearby points, the marks are sorted under the
alternative, and how well they are sorted at the change, the purity $\Pi_n$, controls the localisation
error (Theorem \ref{thm:loc}). The purity is the depth of the change times the posterior autocorrelation of
the path, $\Pi_n\approx\rho_nD$ (Theorem \ref{thm:factor}), and the orderings with $\rho_n\to1$ are exactly the
asymptotically local ones (Theorem \ref{thm:class}), a class that includes the shortest path, its greedy and
2-opt approximations, the nearest-neighbour tour and the Hilbert-curve order. Every other result is a statement about $\Pi_n$ in one regime. For any $n$ and $d$, the probability that
the localisation error exceeds $r$ is at most of order $e^{-\Pi_n^{2}r/32}$ (Theorem \ref{thm:loc}). In
fixed dimension $\Pi_n\to D>0$, so $\hat\tau_n-\tau=O_{\pr}(1)$, which is optimal, and in fact
$\hat\tau_n-\tau\dconv\kappa^{\ast}$, the minimiser of a random walk (Theorems \ref{thm:fixed} and
\ref{thm:rw}). The purity has Gaussian fluctuations, $\sqrt n(\Pi_n-D)\dconv\mathcal N(0,\sigma_D^{2})$,
which give the power approximation $\Phi\{(\sqrt nD-b_\alpha)/\sigma_D\}$ and a confidence interval for $D$
(Theorem \ref{thm:fclt}). Under local alternatives with $\sqrt nD_n\to h$ we have $\sqrt n\Pi_n\approx h$ and
the power tends to $\beta_\delta(h)$, so the detection boundary is $\epsilon_n\asymp n^{-1/4}$, and this
boundary is sharp among procedures based on run counts (Theorem \ref{thm:local}). For small changes,
$D_n\to0$, we have $\Pi_n/D_n\to1$ and $D_n^{2}(\hat\tau_n-\tau)\weak2\gamma(1-\gamma)\zeta$ (Theorem
\ref{thm:small}). In high dimension with $n$ fixed, $\Pi_n\ge1-2/e_n(\tau)$ and a localisation error beyond
$r$ has probability of order at most $n^{-r-1}$ (Theorems \ref{thm:high} and \ref{thm:greedy}). For a change
in mean and any $n$, $\Pi_n=1-1/e_n(\tau)$ with probability at least $1-2n^{2}e^{-c\,\mathrm{SNR}_n}$; with $n$
fixed the change is detected if and only if $\|\thetavec\|^{2}/\|\sigvec\|_F\to\infty$, which is the minimax
rate, and $\tau$ is recovered exactly at the same threshold (Theorem \ref{thm:high}(b) and Propositions
\ref{prop:hdlower} and \ref{prop:tiebreak}). For a change of scale, the Kruskal-type path detects the change if and only if
$\eta\sqrt d\to\infty$, again the minimax rate (Theorem \ref{thm:greedy}(c)). When $n$ and $d$ both grow,
$\pr(\hat\tau_n\ne\tau)\le C_0/n+2n^{2}e^{-c'r_n}$ (Remark \ref{rem:hdgrow}). Under serial dependence each
subsequence of the interlaced scan inherits these guarantees (Theorem \ref{thm:dep}).

\paragraph{Relation to existing work}
The asymptotic theory of run counts on geometric graphs starts with \citet{henze1999multivariate}, who
showed that the cross-count of the minimum spanning tree, divided by the sample size, converges to a
multiple of one minus the Henze-Penrose divergence. The same limit holds for stabilising graphs
\citep[Proposition 2.1]{bhattacharya2020} and, by \citet{ariascastro2016}, for every graph of bounded
degree whose edges are of the order of the nearest-neighbour distance $n^{-1/d}$. These are sufficient
conditions for particular graphs. For path orderings, Theorem \ref{thm:factor} gives a
non-asymptotic approximation of the purity, and Theorem \ref{thm:class} shows that
the weaker requirement of asymptotic locality, which allows a vanishing fraction of arbitrarily long
edges, is sufficient and also necessary. The bound on the number of long edges used in fixed dimension is from
\citet{ghoshalghosh2026}. Ordering the data along a space-filling curve and applying a univariate
rank test was proposed for the two-sample problem by \citet{heuchenne2022}; the locality of the Hilbert
order is the property behind the space-filling-curve heuristic for the travelling salesman problem
\citep{platzman1989}. Our contribution here is that the run count along this order reaches the depth
against every change.

\citet{bhattacharya2019} showed that tests based on edge counts of sparse geometric graphs, the
Hamiltonian path among them, have zero Pitman efficiency, and
\citet{bhattacharya2020} found that the test based on the $K$-nearest-neighbour graph has detection
threshold $n^{-1/4}$ for smooth parametric alternatives in dimension $d\le8$, and a
distribution-dependent threshold for $d\ge9$. Theorem \ref{thm:local}
is the change-point analogue of the first of these results for path orderings, in every fixed dimension.
The new ingredients are that the limit is a whole process, an Ornstein-Uhlenbeck process with drift
$\rho he^{-|s-s_0|}$, which identifies the scan as the generalised likelihood ratio test of its limit
experiment, and that the bound of Corollary \ref{cor:runclass} applies to every procedure based on run
counts along a single path, not only to the scan. For graph-based change-point scans the existing theory
gives null approximations, consistency and rates \citep{chen2015graph,chuchen2019,nie2021weighted}; local
power has been derived for dense similarity graphs \citep{nie2021weighted,wu2026multigraph}, while for the
minimum spanning tree and nearest-neighbour graphs \citet{wu2026multigraph} note that power at the scale
$n^{-1/2}$ is trivial and study only alternatives under which the statistic diverges. A two-sided random
walk as the limit of a change-point estimator goes back to \citet{hinkley1970} in parametric models and to
\citet{dumbgen1991} for estimators based on empirical distribution functions; we did not find such a law,
or a central limit theorem for the purity under a fixed alternative, for graph-based estimators. The
latter is the change-point and path counterpart of the central limit theorem of
\citet[Section 3]{bhattacharya2020} for stabilising graphs under general alternatives.

In high dimension, the consistency of the Hamiltonian-path test against changes of scale when $n$ is
fixed is due to \citet{biswas2014distribution}, and the poor behaviour of tests based on Euclidean
distances against changes of scale was noted by \citet{chenfriedman2017} and \citet{sarkar2020graph}.
To our knowledge, the observation that the rule used to build the path decides the rate, $\eta\asymp
d^{-1/2}$ for the Kruskal-type path (Theorem \ref{thm:greedy}) against $\eta\gg d^{-1/4}$, the best we can
prove for 2-optimal paths (Proposition \ref{prop:scale}), is new. Finally, the simultaneous intervals of
Section \ref{sec:nsp} combine the narrowest-significance idea of \citet{fryzlewicz2024} and the seeded
intervals of \citet{kovacs2023} with the exact null law of the run count, and the e-values of Section
\ref{sec:beyond} are the standard calibration of an exact $p$-value \citep{vovkwang2021}.

\paragraph{Limitations} The guarantees are strongest for changes of fixed size. A single path uses only $n-1$ of
the $\binom n2$ distances, so for small changes the depth is of second order: the run count detects a change of
size $\epsilon_n$ only when $\epsilon_n\gg n^{-1/4}$, and no procedure based on run counts along a path can do better
(Corollary \ref{cor:runclass}), while a method tuned to the feature that changes needs only $\epsilon_n\gg n^{-1/2}$.
In simulation the band scans of Section \ref{sec:band} recover part of this loss without giving up exactness. In the simulations,
the energy and kernel scans locate a change in mean more often, and they are much more powerful when only a few
coordinates change. When $n$ grows in high dimension the pairwise comparisons of the path gain little from
averaging over observations, so the condition $\mathrm{SNR}_n\gg\log n$ of Theorem \ref{thm:high}(b) is far from the
minimax rate for growing $n$ \citep{liu2021minimax}. Under serial dependence, exactness is kept by interlacing, at the cost of a factor $L$ in sample size.

\paragraph{Open questions} Is
$\eta\asymp d^{-1/4}$ the exact boundary of 2-optimal paths for a change of scale? For several change-points,
re-scanning each estimated change between its neighbours should give the single-change rates for each of them,
where Theorem \ref{thm:multi} gives only $\varepsilon\Delta_n$; for dependent data it remains to choose the gap $L$
from the data.

\begin{acks}[Use of AI tools]
The method and the main ideas of this article are the authors' own. The authors used Claude (Anthropic),
an AI assistant, to help organise the code, produce figures, survey the literature, and formalise and edit
the text and the written arguments. All content was checked by the authors, who take full responsibility
for it.
\end{acks}

\clearpage
\appendix
\section*{Proofs and further results}
\addcontentsline{toc}{section}{Appendix}
\label{app}
\setcounter{section}{0}

\paragraph{Four ideas} Every proof in this Appendix rests on one or more of four ideas.
\begin{enumerate}
\item[(I)] \emph{Exchangeability} (Lemma \ref{lem:uniform}). The path depends on the observations only
through their pairwise dissimilarities, so relabelling the observations only shuffles them along the path.
Under $H_0$ the visiting order is therefore a uniform permutation, whatever the data and whatever the
admissible path; under the alternative the two groups are shuffled separately. This gives exact calibration
(Theorems \ref{thm:null} and \ref{thm:confset}) and the conditional calculations behind every localisation
bound (Theorem \ref{thm:loc}).
\item[(II)] \emph{Purity is depth minus roughness} (Lemma \ref{lem:decomp}). For every $n$, $d$ and split,
the purity equals the purity curve $\varpi$, which is fixed by the depth, minus a \emph{roughness} term,
which measures how much the probability of being ``before the change'' varies along the edges of the path,
up to noise of order $n^{-1/2}$. The roughness is small when the path has few long edges. Both admissible
paths have this property: the Kruskal-type path by Lemma \ref{lem:greedy} and a 2-optimal path by Lemma
\ref{lem:twoopt}, with constants depending only on $d$. Hence the roughness vanishes in fixed dimension
(Theorem \ref{thm:fixed}), it is controlled by smoothness for small changes (Theorem \ref{thm:small}), and a
sharp form of the same estimate characterises the paths that work (Theorems \ref{thm:factor} and
\ref{thm:class}).
\item[(III)] \emph{Bands and blocks in high dimension.} When $d$ is large the scaled distances concentrate
around three values, one within each group and one between them (Lemma \ref{lem:bands}). Then both admissible
paths visit the two groups in a few blocks: a 2-optimal path crosses between the groups at most twice
(Lemma \ref{lem:exchange}), and the Kruskal-type path keeps a group whose internal distances are the smallest
in one consecutive block, and both groups when each is tight (Lemma \ref{lem:greedyblock}). A few blocks give exact recovery (Proposition \ref{prop:highpurity}), which
yields Theorem \ref{thm:high} for 2-optimal paths and Theorem \ref{thm:greedy} for the Kruskal-type path.
\item[(IV)] \emph{Time stamps} (Appendix \ref{app:limit}). Giving each observation an independent uniform
time stamp turns the change-point design into independent marks along the path, conditioned on one count.
This gives the limits under local and fixed alternatives (Theorems \ref{thm:local}, \ref{thm:rw} and
\ref{thm:fclt}).
\end{enumerate}
Each result is stated and proved before it is used. Results stated only in the Appendix are
numbered by appendix section (Lemma A.1, Proposition A.2, and so on). Appendices
\ref{app:part1} to \ref{app:part7} contain everything needed for the main theorems of Sections
\ref{sec:method} to \ref{sec:dependent}, in order. Appendices \ref{app:class} to \ref{app:methods} prove the
results on path rules, limits under alternatives, the Kruskal-type path in high dimension, and simultaneous
inference and band scans. Appendix \ref{app:part8} collects the complementary results of Sections
\ref{sec:distance} and \ref{sec:multitheory}, and some remarks.

In more detail, Theorems \ref{thm:null} and \ref{thm:confset} are proved in Appendix \ref{app:part2}, from
exchangeability (Lemma \ref{lem:uniform}), applied within the segments for Theorem \ref{thm:confset}, and
Proposition \ref{prop:nulllimit} from the null moments and the process limit (Lemmas \ref{lem:moments},
\ref{lem:tight} and \ref{lem:fidi}, the former through the recursion of Lemma \ref{lem:ou}). Theorem \ref{thm:loc} (Appendix \ref{app:part3}) uses exchangeability
within groups and the concentration inequality of Lemma \ref{lem:permconc}. Theorem \ref{thm:fixed}
(Appendix \ref{app:part4}) combines the purity decomposition and the roughness bound (Lemmas
\ref{lem:decomp} and \ref{lem:rough}, the latter through the long-edge bounds of Lemmas \ref{lem:greedy} and
\ref{lem:twoopt}) with Theorem \ref{thm:loc}. Theorem \ref{thm:high} (Appendix \ref{app:part5}) rests on the
concentration of distances (Lemma \ref{lem:bands}), the exchange lemma (Lemma \ref{lem:exchange}) and
Proposition \ref{prop:highpurity}. Theorem \ref{thm:small} (Appendix \ref{app:part6}) uses the purity
decomposition, a maximal inequality (Lemma \ref{lem:maximal}) and the process limit. Theorem \ref{thm:dep}
(Appendix \ref{app:part7}) follows from the total variation transfer \eqref{eq:tvtransfer}, the averaging of
$p$-values, Theorems \ref{thm:fixed}, \ref{thm:high} and \ref{thm:greedy} applied to each subsequence, and
Lemma \ref{lem:gaussar}. Theorems \ref{thm:factor} and \ref{thm:class} and Proposition \ref{prop:members}
(Appendix \ref{app:class}) use the purity decomposition, a comparison of the change-point design with
independent sampling (Lemma \ref{lem:tilt}), checkerboard posteriors and a bound on long edges inside a ball
(Lemma \ref{lem:greedyin}). Theorems \ref{thm:local}, \ref{thm:rw} and \ref{thm:fclt} and Corollaries
\ref{cor:runclass} and \ref{cor:alt} (Appendix \ref{app:limit}) use time stamps, a joint central limit
theorem and conditioning on the count (Lemmas \ref{lem:jointclt} and \ref{lem:condition}), the
Cameron--Martin theorem and conditional Bernoulli marginals. Theorem \ref{thm:greedy} and Proposition
\ref{prop:tiebreak} (Appendix \ref{app:greedy}) rest on the bands, the greedy block lemma (Lemma
\ref{lem:greedyblock}), the Hanson--Wright inequality and Lemma \ref{lem:gausslb}. Finally, Theorem
\ref{thm:nsp} and Propositions \ref{prop:bandthm} and \ref{prop:aug} (Appendix \ref{app:methods}) use the
exact null law on subsamples, the exact moments of the band statistics and a 2-opt exchange argument.

\section{Notation and tools}
\label{app:part1}

\paragraph{Paths and positions} A Hamiltonian path is $\Svec=(v_1,\ldots,v_n)$, where $v_k$ is
the observation in position $k$. Its \emph{position vector} $\mathbf r=(r_1,\ldots,r_n)$ is
defined by $v_{r_i}=i$. At a split $t$ the \emph{label} of position $k$ is
$L_k(t)=\mathbf 1\{v_k\le t\}$, so that, by \eqref{eq:Rdef},
\[
  R_n(t)=1+\sum_{k<n}|L_k(t)-L_{k+1}(t)| .
\]
For a permutation $\sigma$ of $\{1,\ldots,n\}$, $\sigma^{-1}(\Svec)=(\sigma^{-1}(v_1),\ldots,\sigma^{-1}(v_n))$.

\paragraph{Path rules} A path rule is a map $\Svec=\Phi(\xvec,\mathbf U)$ from a configuration
$\xvec=(\xvec_1,\ldots,\xvec_n)$ and an independent randomisation $\mathbf U$ to a Hamiltonian
path. With $\xvec^{\sigma}=(\xvec_{\sigma(1)},\ldots,\xvec_{\sigma(n)})$, Definition \ref{def:equiv}
reads
\[
  \Phi(\xvec^{\sigma},\mathbf U)\overset d=\sigma^{-1}\{\Phi(\xvec,\mathbf U)\}
  \qquad\text{for every }\xvec\text{ and }\sigma .
\]

\paragraph{The change-point model} Under the alternative $\Xvec_1,\ldots,\Xvec_\tau\sim\Fdist$
(density $f$) and $\Xvec_{\tau+1},\ldots,\Xvec_n\sim\Gdist$ (density $g$). Positions carrying an
index at most $\tau$ are \emph{$F$-slots}, the others \emph{$G$-slots}, and
$\xi=(\xi_1,\ldots,\xi_n)$, $\xi_k=\mathbf 1\{v_k\le\tau\}$, is the \emph{slot pattern}. The purity
at the change-point depends on $\xi$ alone:
\[
  \Pi_n=1-\frac1{e_n(\tau)}\sum_{k<n}|\xi_k-\xi_{k+1}| .
\]
For $\gamma\in(0,1)$, $m_\gamma=\gamma f+(1-\gamma)g$, $M_\gamma=\gamma\Fdist+(1-\gamma)\Gdist$,
$\pi_\gamma=\gamma f/m_\gamma$, and
\[
  \chi^{2}_\gamma=\chi^{2}_\gamma(\Fdist,\Gdist)=\int\frac{(f-g)^{2}}{m_\gamma},
  \qquad D=\gamma(1-\gamma)\chi^{2}_\gamma
\]
by \eqref{eq:depthdef}.

\paragraph{The scan} $W_n(\vartheta)=Z_n(\lfloor n\vartheta\rfloor)$ for
$\vartheta\in[\delta,1-\delta]$, $\hat\gamma_n=\hat\tau_n/n$, and $\hat p_n=\Psi_{n,\delta}(\Tdel)$
is the exact $p$-value. Reversing the order of the observations maps $i\mapsto n+1-i$,
$\tau\mapsto n-\tau$, $t\mapsto n-t$, exchanges the two groups, maps $\mathcal T_\delta$ onto
itself, and leaves $C_n$, $e_n$, $\Pi_n$ and $Z_n$ unchanged up to $t\mapsto n-t$. By this
\emph{reversal symmetry}, statements about splits on both sides of $\tau$ reduce to one side.

\paragraph{Concentration} Run counts are functions of random permutations, random subsets or
conditional Bernoulli vectors. Three inequalities are used throughout.

\begin{applem}[Concentration]
\label{lem:permconc}\label{lem:subsetconc}
\begin{enumerate}
\item[(i)] \emph{Random permutations.} Let $\mathfrak s$ be a uniform permutation of $\{1,\ldots,m\}$,
viewed as the arrangement $(\mathfrak s(1),\ldots,\mathfrak s(m))$, and let $f$ change by at most $c$ when two
entries exchange positions. Then, for $s>0$, $\pr\{f(\mathfrak s)-\E f(\mathfrak s)\ge s\}\le\exp\{-2s^{2}/(mc^{2})\}$,
and the same holds for the lower tail.
\item[(ii)] \emph{Random subsets.} Let $S$ be a uniform $k$-subset of a set $V$ with $m$ elements,
and let $f$ change by at most $c$ when one element of $S$ is replaced by one outside it. Then, for
$s>0$, $\pr\{f(S)-\E f(S)\le-s\}\le\exp[-2s^{2}/\{\min(k,m-k)c^{2}\}]$, and the same holds for the
upper tail.
\item[(iii)] \emph{Conditional Bernoulli vectors.} Let $\xi\in\{0,1\}^{n}$ have independent
coordinates conditioned on $\sum_k\xi_k=\tau$, and let $\Phi(\xi)$ change by at most $b$ when two
coordinates are exchanged. Then $\pr\{|\Phi-\E\Phi|\ge x\}\le2\exp\{-x^{2}/(8b^{2}n)\}$.
\end{enumerate}
\end{applem}

\begin{proof}
For (i), let $\mathcal F_k=\sigma\{\mathfrak s(1),\ldots,\mathfrak s(k)\}$ and $M_k=\E\{f(\mathfrak s)\mid\mathcal F_k\}$,
so $M_0=\E f(\mathfrak s)$ and $M_m=f(\mathfrak s)$. Fix $\mathfrak s(1),\ldots,\mathfrak s(k-1)$ and two admissible values $a,b$
of $\mathfrak s(k)$. Exchanging the entries $a$ and $b$ is a bijection between the uniformly weighted
completions with $\mathfrak s(k)=a$ and those with $\mathfrak s(k)=b$, and changes $f$ by at most $c$. Hence
\[
  \bigl|\E\{f(\mathfrak s)\mid\mathcal F_{k-1},\mathfrak s(k)=a\}-\E\{f(\mathfrak s)\mid\mathcal F_{k-1},\mathfrak s(k)=b\}\bigr|\le c,
\]
so $M_k-M_{k-1}$ lies, given $\mathcal F_{k-1}$, in an interval of length $c$. The
Hoeffding--Azuma inequality over $m$ increments gives (i) \citep{mcdiarmid1989}.

For (ii), let $S=\{\mathfrak s(1),\ldots,\mathfrak s(k)\}$ for a uniform arrangement $\mathfrak s$ of $V$ and
$N_j=\E\{f(S)\mid\mathfrak s(1),\ldots,\mathfrak s(j)\}$, $0\le j\le k$. The exchange of $a=\mathfrak s(j)$ with another
value $b$ either leaves $S$ unchanged (if $b$ is among the first $k$ entries) or replaces $a$ by
$b$ in $S$; either way $f$ moves by at most $c$. As in (i), $N_j-N_{j-1}$ lies in an interval of
length $c$, and Hoeffding--Azuma over $k$ increments gives the bound with $k$. Applying the same
argument to the uniform $(m-k)$-subset $V\setminus S$ gives it with $m-k$.

For (iii), a product measure conditioned on its sum is strongly Rayleigh
\citep{borcea2009negative}, and the bound is \citet[Theorem 3.1]{pemantle2014concentration}.
\end{proof}

\paragraph{Exchangeability} The next lemma is idea (I). Write $\zvec=(\zvec_1,\ldots,\zvec_n)$,
$\zvec_k=\Xvec_{v_k}$, for the locations in the order in which the path visits them.

\begin{applem}[Exchangeability]
\label{lem:uniform}\label{lem:design}\label{lem:cb}
Let the path be built by an equivariant rule.
\begin{enumerate}
\item[(i)] \emph{Null.} If $\Xvec_1,\ldots,\Xvec_n$ are exchangeable, the position vector $\mathbf r$ is a
uniformly distributed permutation of $\{1,\ldots,n\}$, independent of $\zvec$. Consequently
the joint null law of $\{R_n(t)\}_t$, $\Tdel$ and $\hat\tau_n$ depends only on $n$.
\item[(ii)] \emph{Within groups.} If $\Xvec_1,\ldots,\Xvec_\tau$ are exchangeable,
$\Xvec_{\tau+1},\ldots,\Xvec_n$ are exchangeable, and the two groups are independent, then,
conditionally on the slot pattern $\xi$, the indices $1,\ldots,\tau$ are placed on the
$F$-slots in a uniformly random order, the indices $\tau+1,\ldots,n$ on the $G$-slots in a
uniformly random order, and the two orders are independent.
\item[(iii)] \emph{Given the locations.} Under the change-point model with densities $f$ and
$g$, the slot pattern has, given $\zvec$, the conditional Bernoulli law
$\pr(\xi=x\mid\zvec)\propto\prod_k\{f(\zvec_k)/g(\zvec_k)\}^{x_k}\mathbf 1\{\sum_kx_k=\tau\}$.
\end{enumerate}
\end{applem}

\begin{proof}
Let $\sigma$ be a permutation and $\Xvec^{\sigma}=(\Xvec_{\sigma(1)},\ldots,\Xvec_{\sigma(n)})$.
The $k$th vertex of $\sigma^{-1}(\Svec)$ is $\sigma^{-1}(v_k)$, which equals $i$ if and only if
$k=r_{\sigma(i)}$. Hence
\begin{equation}
\label{eq:rhosigma}
  \mathbf r\{\sigma^{-1}(\Svec)\}=\mathbf r\circ\sigma .
\end{equation}
Since $\mathbf U$ is independent of the data, equivariance integrates to
$\Phi(\Xvec^{\sigma},\mathbf U)\overset d=\sigma^{-1}\{\Phi(\Xvec,\mathbf U)\}$, so by
\eqref{eq:rhosigma} the position vector computed from $\Xvec^\sigma$ has the law of $\mathbf r\circ\sigma$.

For (i), exchangeability gives $(\Xvec^{\sigma},\mathbf U)\overset d=(\Xvec,\mathbf U)$, so the
position vector computed from $\Xvec^\sigma$ also has the law of $\mathbf r$. Relabelling does not move
the visited locations, so
\begin{equation}
\label{eq:rhoinv}
  (\zvec,\mathbf r\circ\sigma)\overset d=(\zvec,\mathbf r)\qquad\text{for every permutation }\sigma .
\end{equation}
For any two permutations $\mathbf s,\mathbf s'$ there is a $\sigma$ with $\mathbf s\circ\sigma=\mathbf s'$, so
$\pr(\mathbf r=\mathbf s)=\pr(\mathbf r=\mathbf s')$ and $\mathbf r$ is uniform. Taking $\sigma$ uniform and independent of
$(\zvec,\mathbf r)$ in \eqref{eq:rhoinv}, $\mathbf r\circ\sigma$ is uniform given $\zvec$, so $\mathbf r$ is
independent of $\zvec$. Finally $L_k(t)=\mathbf 1\{k\in\{r_1,\ldots,r_t\}\}$, so by
\eqref{eq:Rdef} the process $\{R_n(t)\}_t$, and with it $\Tdel$ and $\hat\tau_n$, is a fixed
function of $\mathbf r$, whose law depends on $n$ alone.

For (ii), let $\Sigma$ be the permutations that map $\{1,\ldots,\tau\}$ onto itself. For
$\sigma\in\Sigma$, $\Xvec^\sigma\overset d=\Xvec$, so the argument of (i) gives $\mathbf r\circ\sigma\overset
d=\mathbf r$. Moreover $\sigma^{-1}(v_k)\le\tau$ if and only if $v_k\le\tau$, so $\sigma^{-1}(\Svec)$ has
the same slot pattern as $\Svec$. Hence
\[
  (\xi,\mathbf r\circ\sigma)\overset d=(\xi,\mathbf r),\qquad\sigma\in\Sigma .
\]
Given $\xi$, $\mathbf r$ is a pair of bijections, $\{1,\ldots,\tau\}\to\{k:\xi_k=1\}$ and
$\{\tau+1,\ldots,n\}\to\{k:\xi_k=0\}$. The group $\Sigma$ acts freely and transitively on such
pairs, and a law invariant under such an action is uniform. This is (ii).

For (iii), the labelled sample has density $\prod_{i\le\tau}f(\xvec_i)\prod_{i>\tau}g(\xvec_i)$.
By equivariance the path depends on the labels only through relabelling, so, given the visited
locations $\zvec$, the $F$-indices occupy the positions $\{k:x_k=1\}$ with probability
\begin{align*}
  \pr(\xi=x\mid\zvec)&\propto\prod_kf(\zvec_k)^{x_k}g(\zvec_k)^{1-x_k}\,\mathbf 1\Bigl\{\sum_kx_k=\tau\Bigr\}\\
  &\propto\prod_k\Bigl\{\frac{f(\zvec_k)}{g(\zvec_k)}\Bigr\}^{x_k}\mathbf 1\Bigl\{\sum_kx_k=\tau\Bigr\}.
\end{align*}
\end{proof}

\paragraph{Deterministic facts about the scan} The next two lemmas use no probability.

\begin{applem}[Purity identity and increments]
\label{lem:purity}
For every data set:
\begin{enumerate}
\item[(i)] $Z_n(t)=-(n-1)^{1/2}\,\Pi_n(t)\,\{1-1/e_n(t)\}^{-1/2}$ for every $t$, and
$\{1-1/e_n(t)\}^{-1/2}=1+O(n^{-1})$ uniformly on $\mathcal T_\delta$;
\item[(ii)] $R_n$ changes by at most two when the split moves by one, and there are
constants $C_\delta<\infty$ and $n_\delta$ such that, for $n\ge n_\delta$,
\begin{equation}
\label{eq:lip}
  \bigl|W_n(\vartheta_2)-W_n(\vartheta_1)\bigr|\le C_\delta\sqrt n\,
  \bigl(|\vartheta_2-\vartheta_1|+n^{-1}\bigr)
  \qquad\text{for all }\vartheta_1,\vartheta_2\in[\delta,1-\delta].
\end{equation}
\end{enumerate}
\end{applem}

\begin{proof}
Write $e=e_n(t)$. By \eqref{eq:EV}, $R_n(t)-E_n(t)=C_n(t)-e=-e\,\Pi_n(t)$, so
\[
  Z_n(t)=\frac{-e\,\Pi_n(t)}{\{e(e-1)/(n-1)\}^{1/2}}
  =-(n-1)^{1/2}\,\Pi_n(t)\Bigl(\frac{e}{e-1}\Bigr)^{1/2}.
\]
For $n\ge3$, $e\ge2(n-1)/n>1$; on $\mathcal T_\delta$, $e\ge2n\delta(1-\delta)\{1+O(n^{-1})\}$. This
is (i).

For (ii), moving the split from $t$ to $t+1$ relabels one observation, which lies on at most two
edges, so $|R_n(t+1)-R_n(t)|\le2$. With $t_j=\lfloor n\vartheta_j\rfloor$, $\vartheta_1<\vartheta_2$,
\[
  |R_n(t_2)-R_n(t_1)|\le2(t_2-t_1)\le2n(\vartheta_2-\vartheta_1)+2,
\]
and by \eqref{eq:EV} the same holds for $E_n$. Since $V_n(t)/n$ is a smooth function of $t/n$,
bounded below on $[\delta,1-\delta]$,
\[
  V_n(t)^{1/2}\ge\delta(1-\delta)\sqrt n,\qquad
  \bigl|V_n(t_2)^{-1/2}-V_n(t_1)^{-1/2}\bigr|\le C_\delta n^{-1/2}\bigl(|\vartheta_2-\vartheta_1|+n^{-1}\bigr).
\]
Now
\begin{align*}
  W_n(\vartheta_2)-W_n(\vartheta_1)
  &=\frac{\{R_n(t_2)-R_n(t_1)\}-\{E_n(t_2)-E_n(t_1)\}}{V_n(t_2)^{1/2}}\\
  &\qquad+\{R_n(t_1)-E_n(t_1)\}\bigl\{V_n(t_2)^{-1/2}-V_n(t_1)^{-1/2}\bigr\}.
\end{align*}
The first term is at most $\{4n(\vartheta_2-\vartheta_1)+4\}/\{\delta(1-\delta)\sqrt n\}$, and
$|R_n(t_1)-E_n(t_1)|\le n$ in the second. This gives \eqref{eq:lip}.
\end{proof}

The second lemma compares standardised run counts at different splits. For $t\in(0,n)$,
$s\in(1,n-1)$ and an integer $C\ge2$, let
\[
  \mathcal R(t\mid s,C)=\max\left\{R\in\mathbb Z:\
  \frac{R-E_n(t)}{V_n(t)^{1/2}}\le\frac{C-E_n(s)}{V_n(s)^{1/2}}\right\},
\]
the largest run count at split $t$ whose standardised value does not exceed that of $C$ runs at
split $s$.

\begin{applem}[Monotonicity and bounds]
\label{lem:mono}
Let $k_0\ge2$ be a fixed integer.
\begin{enumerate}
\item[(i)] $t\mapsto\{k_0-E_n(t)\}/V_n(t)^{1/2}$ is symmetric about $n/2$ and
strictly decreasing on $(1,n/2)$.
\item[(ii)] For every $\delta\in(0,1/2)$ and all large $n$,
$\{k_0-E_n(t)\}/V_n(t)^{1/2}\le-\sqrt n/4$ for all $t\in\mathcal T_\delta$.
\item[(iii)] For fixed $\vartheta,\upsilon\in(0,1)$ and $C\ge2$, the real number
\[
  E_n(t)+\{C-E_n(s)\}\{V_n(t)/V_n(s)\}^{1/2},
\]
of which
$\mathcal R(t\mid s,C)$ is the integer part, satisfies, with
$t=\lfloor\vartheta n\rfloor$ and any $s=s_n$ with $s_n/n\to\upsilon$ (for instance
$s=\lfloor\upsilon n\rfloor$),
\[
  E_n(t)+\{C-E_n(s)\}\Bigl\{\frac{V_n(t)}{V_n(s)}\Bigr\}^{1/2}
  \longrightarrow\tfrac32+\bigl(C-\tfrac32\bigr)
  \frac{\vartheta(1-\vartheta)}{\upsilon(1-\upsilon)},
\]
uniformly in $\vartheta$ over compact subsets of $(0,1)$. In particular there is
a constant $\bar R_{\upsilon,C}$ with
$\mathcal R(t\mid s_n,C)\le\bar R_{\upsilon,C}$ for all
$t\in\mathcal T_\delta$ and all large $n$, and there is
$\bar\vartheta\in(\upsilon,(1+\upsilon)/2)$ with
$\mathcal R(t\mid s_n,C)\le C$ for
$s_n\le t\le\lfloor\bar\vartheta n\rfloor$ and all large $n$.
\end{enumerate}
\end{applem}

\begin{proof}
With $A_t=e_n(t)=2t(n-t)/n$, \eqref{eq:EV} reads
\begin{equation}
\label{eq:EVA}
  E_n(t)=1+A_t,\qquad V_n(t)=\frac{A_t(A_t-1)}{n-1}.
\end{equation}
Both depend on $t$ through $A_t$ only, and $A_t$ is symmetric about $n/2$ and increasing on
$(0,n/2)$. This gives the symmetry in (i). For the monotonicity put $x=t(n-t)$, so $A_t=2x/n$, and
\[
  \mathcal Q(x)=\frac{k_0-1-2x/n}{\mathcal V(x)^{1/2}},
  \qquad
  \mathcal V(x)=\frac{2x(2x-n)}{n^{2}(n-1)},\qquad
  \mathcal V'(x)=\frac{8x-2n}{n^{2}(n-1)} .
\]
For $n\ge4$ and $1<t<n-1$, $x>n/2$. The numerator of $\mathcal Q$ turns negative, so a sign
argument is not enough and we differentiate:
\[
  \mathcal Q'(x)=-\mathcal V(x)^{-3/2}\,
  \Bigl\{\tfrac2n\,\mathcal V(x)+\tfrac12\bigl(k_0-1-\tfrac{2x}{n}\bigr)\mathcal V'(x)\Bigr\}.
\]
Multiplying the braces by $n^{3}(n-1)>0$,
\begin{align*}
  &4x(2x-n)+\{n(k_0-1)-2x\}(4x-n)\\
  &=(8x^{2}-4nx)+\{4(k_0-1)nx-(k_0-1)n^{2}-8x^{2}+2nx\}\\
  &=(4k_0-6)\,nx-(k_0-1)\,n^{2},
\end{align*}
which is positive for $x>n(k_0-1)/(4k_0-6)$. Since $(k_0-1)/(4k_0-6)\le1/2$ for $k_0\ge2$,
$\mathcal Q'<0$ on $(n/2,\infty)$. This proves (i).

For (ii), let $t_n=\lfloor n\delta\rfloor$. Every $t\in\mathcal T_\delta$ has
$t(n-t)>t_n(n-t_n)>n/2$, so by (i) it suffices to bound the value at $t_n$. There
$A_{t_n}\asymp n$ and $V_n(t_n)^{1/2}=A_{t_n}\{1+O(n^{-1})\}/\sqrt n$, so
\[
  \frac{k_0-E_n(t_n)}{V_n(t_n)^{1/2}}
  =\frac{(k_0-1-A_{t_n})\sqrt n}{A_{t_n}}\{1+O(n^{-1})\}
  =-\sqrt n+O(n^{-1/2})\le-\frac{\sqrt n}4
\]
for large $n$.

For (iii), write $A=A_t$, $B=A_s$, both of exact order $n$. By \eqref{eq:EVA} the quantity is
\[
  Q_n=1+A+(C-1-B)\Bigl\{\frac{A(A-1)}{B(B-1)}\Bigr\}^{1/2}.
\]
Since $A(A-1)=(A-\tfrac12)^{2}-\tfrac14$, the square root is
$\{(A-\tfrac12)/(B-\tfrac12)\}\{1+O(n^{-2})\}$, and $C-1-B=O(n)$, so
\[
  Q_n=1+A+\Bigl\{\bigl(C-\tfrac32\bigr)-\bigl(B-\tfrac12\bigr)\Bigr\}\frac{A-\frac12}{B-\frac12}+O(n^{-1})
  =\tfrac32+\Bigl(C-\tfrac32\Bigr)\frac{A-\frac12}{B-\frac12}+O(n^{-1}).
\]
As $(A-\tfrac12)/(B-\tfrac12)\to\vartheta(1-\vartheta)/\{\upsilon(1-\upsilon)\}$ uniformly on compacts,
the limit follows. It is largest at $\vartheta=1/2$, which gives $\bar R_{\upsilon,C}$. The limit
equals $C$ at $\vartheta=\upsilon$ and is continuous, so for some
$\bar\vartheta\in(\upsilon,(1+\upsilon)/2)$ it is below $C+\tfrac12$ on $[\upsilon,\bar\vartheta]$. By uniform
convergence $Q_n<C+1$ for $s_n\le t\le\lfloor\bar\vartheta n\rfloor$ and large $n$, so its integer part is
at most $C$.
\end{proof}

\section{The null distribution}
\label{app:part2}

Throughout, $H_0$ holds and, by Lemma \ref{lem:uniform}(i), the path visits the indices in a
uniformly random order. No distributional assumption is used and $d$ plays no role.

\paragraph{Exact moments and distribution} For $1\le t_1\le t_2\le n-1$,
\begin{equation}
\label{eq:cov}
  \Cov\{R_n(t_1),R_n(t_2)\}
  =\frac{2t_1(n-t_2)\{2t_1(n-t_2)-n\}}{n^{2}(n-1)} .
\end{equation}

\begin{applem}[Null moments]
\label{lem:moments}
Under $H_0$, the mean and variance of $R_n(t)$ are given by \eqref{eq:EV}, the
covariance by \eqref{eq:cov}, and if $t_1/n\to\vartheta_1\le\vartheta_2\leftarrow t_2/n$,
\begin{equation}
\label{eq:corr}
  \Corr\{R_n(t_1),R_n(t_2)\}\longrightarrow
  \frac{\vartheta_1(1-\vartheta_2)}{(1-\vartheta_1)\vartheta_2}
  =\exp\{-|s(\vartheta_2)-s(\vartheta_1)|\}.
\end{equation}
\end{applem}

\begin{proof}
Let $I_k(t)=|L_k(t)-L_{k+1}(t)|$, so $R_n(t)=1+\sum_{k<n}I_k(t)$. The pair $(v_k,v_{k+1})$ is a
uniform ordered pair of distinct indices, and $2t(n-t)$ of the $n(n-1)$ pairs are cut at $t$.
Hence
\begin{equation}
\label{eq:p}
  \E I_k(t)=\frac{2t(n-t)}{n(n-1)}=:p_t ,\quad E_n(t)=1+(n-1)p_t=1+\frac{2t(n-t)}n .
\end{equation}

Fix $t_1\le t_2$ and split the indices into
\begin{gather*}
  A=\{1,\ldots,t_1\},\quad B=\{t_1+1,\ldots,t_2\},\quad C=\{t_2+1,\ldots,n\},\\
  a=t_1,\ b=t_2-t_1,\ c=n-t_2 .
\end{gather*}
An edge is cut at $t_1$ if exactly one endpoint is in $A$, and at $t_2$ if exactly one endpoint is
in $C$. The probability $P_{kk'}=\E\{I_k(t_1)I_{k'}(t_2)\}$ depends only on how the two edges
meet:
\[
  P_{kk'}=
  \begin{cases}
    \dfrac{2ac}{(n)_2}, & k=k',\\[2ex]
    \dfrac{ac(n+2b-2)}{(n)_3}, & |k-k'|=1,\\[2ex]
    \dfrac{4ac\{b(a+b-2)+(c-1)(a+b-1)\}}{(n)_4}, & |k-k'|\ge2,
  \end{cases}
\]
where $(x)_j=x(x-1)\cdots(x-j+1)$.
For $k=k'$ one endpoint is in $A$ and the other in $C$. For $k'=k+1$, with path-ordered vertices
$(w_1,w_2,w_3)$, we need exactly one of $w_1,w_2$ in $A$ and exactly one of $w_2,w_3$ in $C$;
counting by the class of $w_2$,
\[
  \underbrace{ac(b+c-1)}_{w_2\in A}+\underbrace{abc}_{w_2\in B}+\underbrace{ac(a+b-1)}_{w_2\in C}=ac(n+2b-2),
\]
and $k'=k-1$ is the same after reading the triple backwards. For disjoint edges the first is
$A$--$B$ ($2ab$ ways, then $2c(a+b-2)$ for the second) or $A$--$C$ ($2ac$ ways, then
$2(c-1)(a+b-1)$).

There are $n-1$ diagonal, $2(n-2)$ adjacent and $(n-2)(n-3)$ disjoint ordered pairs of edges.
Cancelling these counts against the falling factorials (so that nothing vanishes for small $n$),
\begin{align*}
  \sum_{k,k'}P_{kk'}
  &=\frac{2ac\bigl\{(n-1)+(n+2b-2)+2b(a+b-2)+2(c-1)(a+b-1)\bigr\}}{n(n-1)}\\
  &=\frac{2ac\{2(n-a)(n-c)-2b-1\}}{n(n-1)},
\end{align*}
using $n=a+b+c$. Since $(n-1)^{2}p_{t_1}p_{t_2}=4ac(n-a)(n-c)/n^{2}$,
\[
  \Cov\{R_n(t_1),R_n(t_2)\}=\frac{2ac\{2(n-a)(n-c)-n(2b+1)\}}{n^{2}(n-1)}
  =\frac{2ac(2ac-n)}{n^{2}(n-1)},
\]
because $2(b+c)(a+b)-(a+b+c)(2b+1)=2ac-n$. This is \eqref{eq:cov}; $t_1=t_2$ ($b=0$) gives
$V_n(t)$ in \eqref{eq:EV}.

For \eqref{eq:corr}, divide numerator and denominator of the correlation by $n^{4}$; the terms
$n/n^{2}$ vanish and
\[
  \Corr\{R_n(t_1),R_n(t_2)\}\to
  \frac{\{2\vartheta_1(1-\vartheta_2)\}^{2}}{2\vartheta_1(1-\vartheta_1)\,2\vartheta_2(1-\vartheta_2)}
  =\frac{\vartheta_1(1-\vartheta_2)}{(1-\vartheta_1)\vartheta_2}
  =e^{s(\vartheta_1)-s(\vartheta_2)} .
\]
\end{proof}

\begin{applem}[Exact null distribution of the run count]
\label{lem:runpmf}
Under $H_0$, for $1\le t\le n-1$ and $j\ge1$,
\begin{gather*}
  \pr_0\{R_n(t)=2j\}=\frac{2\binom{t-1}{j-1}\binom{n-t-1}{j-1}}{\binom nt},\\
  \pr_0\{R_n(t)=2j+1\}=\frac{\binom{t-1}{j}\binom{n-t-1}{j-1}+\binom{t-1}{j-1}\binom{n-t-1}{j}}{\binom nt}.
\end{gather*}
\end{applem}

\begin{proof}
By Lemma \ref{lem:uniform}(i), $(L_1(t),\ldots,L_n(t))$ is a uniform arrangement of $t$ ones and
$n-t$ zeros. There are $\binom{t-1}{j-1}$ ways to cut $t$ ones into $j$ non-empty runs. Then $2j$
runs means $j$ runs of each label, starting with either; $2j+1$ runs means $j+1$ runs of one label
and $j$ of the other \citep{waldwolfowitz1940}.
\end{proof}

\begin{applem}[Third moment]
\label{lem:thirdmoment}
Under $H_0$, for $1\le t\le n-1$ and $n\ge3$,
$\E\{R_n(t)-E_n(t)\}^{3}=-2t(n-t)(n-2t)^{2}\{4t(n-t)-3n\}/\{n^{3}(n-1)(n-2)\}$. The
skewness of $-Z_n(t)$ is
$\kappa_t=2t(n-t)(n-2t)^{2}\{4t(n-t)-3n\}/\{n^{3}(n-1)(n-2)V_n(t)^{3/2}\}$.
\end{applem}

\begin{proof}
Let $u=n-t$, $N=n-1$, $S=R_n(t)-1=\sum_{k\le N}I_k$ and $x=tu$. Then
\[
  \E\{R_n(t)-E_n(t)\}^{3}=\E S^{3}-3\,\E S^{2}\,\E S+2(\E S)^{3}.
\]
A set of edges is cut exactly when the labels alternate along each stretch of path the edges
form. Counting labellings,
\[
\begin{array}{lll}
  \text{one edge:} & p=\dfrac{2tu}{(n)_2}, & \\[2ex]
  \text{two adjacent:} & q_1=\dfrac{t(u)_2+u(t)_2}{(n)_3}=\dfrac{tu}{(n)_2}, &
  \text{two disjoint:}\ q_2=\dfrac{4(t)_2(u)_2}{(n)_4},\\[2ex]
  \text{three consecutive:} & r_1=\dfrac{2(t)_2(u)_2}{(n)_4}, &
  \text{adjacent}+\text{one:}\ r_2=\dfrac{2(t)_2(u)_2(n-4)}{(n)_5},\\[2ex]
  \text{three disjoint:} & r_3=\dfrac{8(t)_3(u)_3}{(n)_6}. &
\end{array}
\]
There are $N-1$ adjacent and $\binom N2-(N-1)=(n-2)(n-3)/2$ disjoint pairs; among triples, $N-2$
are consecutive, $(N-2)(N-3)$ contain exactly one adjacent pair, and $\binom{N-2}3$ none. Hence
\begin{align*}
  \E S&=Np,\qquad
  \E S^{2}=Np+2(N-1)q_1+(n-2)(n-3)q_2,\\
  \E S^{3}&=Np+6(N-1)q_1+3(n-2)(n-3)q_2\\
  &\quad+6(N-2)r_1+6(N-2)(N-3)r_2+6\tbinom{N-2}{3}r_3 .
\end{align*}
With $(t)_2(u)_2=x(x-n+1)$ and $(t)_3(u)_3=x(x-n+1)\{x-2(n-2)\}$ (as $t+u=n$), the counts cancel
the falling factorials and
\[
  \E S=\frac{2x}{n},\qquad
  \E S^{2}=\frac{2x(2x-1)}{n(n-1)},\qquad
  \E S^{3}=\frac{2x(4x^{2}-10x+3n)}{n(n-1)(n-2)} .
\]
Therefore
\begin{align*}
  &\frac{n^{3}(n-1)(n-2)}{2x}\E\{R_n(t)-E_n(t)\}^{3}\\
  &\qquad=n^{2}(4x^{2}-10x+3n)-6nx(n-2)(2x-1)+8x^{2}(n-1)(n-2).
\end{align*}
The coefficients of $x^{2}$, $x$ and $1$ are $16$, $-4n(n+3)$ and $3n^{3}$, so the right side is
\[
  16x^{2}-4n(n+3)x+3n^{3}=-(n^{2}-4x)(4x-3n)=-(n-2t)^{2}\{4t(n-t)-3n\}.
\]
(The formula agrees in exact arithmetic with Lemma \ref{lem:runpmf} for $3\le n\le59$.) For the
skewness, uniformly on $\mathcal T_\delta$, $4t(n-t)-3n=4t(n-t)\{1+O(n^{-1})\}$ and
$V_n(t)=4t^{2}(n-t)^{2}n^{-3}\{1+O(n^{-1})\}$, so
\[
  \kappa_t=\frac{8t^{2}(n-t)^{2}(n-2t)^{2}n^{-5}}{8t^{3}(n-t)^{3}n^{-9/2}}\{1+O(n^{-1})\}
  =\frac{(n-2t)^{2}}{n^{1/2}\,t(n-t)}\{1+O(n^{-1})\}.
\]
\end{proof}

\paragraph{The process limit} We prove weak convergence of $W_n$ in $D[\delta,1-\delta]$ by
finite-dimensional convergence and tightness. Fix $\delta\le\vartheta_1<\cdots<\vartheta_p\le1-\delta$,
$t_j=\lfloor n\vartheta_j\rfloor$.

\begin{applem}[Tightness]
\label{lem:tight}
Under $H_0$ there are constants $C_\delta<\infty$ and $n_\delta$ such that, for all
$\vartheta_1\le\vartheta_2$ in $[\delta,1-\delta]$ and all $n\ge n_\delta$,
\begin{equation}
\label{eq:fourth}
  \E\bigl|W_n(\vartheta_2)-W_n(\vartheta_1)\bigr|^{4}
  \;\le\;C_\delta\,
  \Bigl(\frac{\lfloor n\vartheta_2\rfloor-\lfloor n\vartheta_1\rfloor}{n}\Bigr)^{2},
\end{equation}
and consequently, for all $\vartheta_1\le\vartheta\le\vartheta_2$ in
$[\delta,1-\delta]$,
\begin{equation}
\label{eq:product}
  \E\Bigl[\bigl|W_n(\vartheta)-W_n(\vartheta_1)\bigr|^{2}
          \bigl|W_n(\vartheta_2)-W_n(\vartheta)\bigr|^{2}\Bigr]
  \;\le\;4C_\delta\,(\vartheta_2-\vartheta_1)^{2}.
\end{equation}
\end{applem}

The grid on the right of \eqref{eq:fourth} is needed: $W_n$ is a step function, so for
$\vartheta_1<\vartheta_2$ straddling one jump the left side is of order $n^{-2}$ while
$(\vartheta_2-\vartheta_1)^{2}$ can be arbitrarily small. In the product form \eqref{eq:product}
one factor vanishes for such pairs.

\begin{proof}
Let $t_j=\lfloor n\vartheta_j\rfloor$ and $u=t_2-t_1\ge1$ (for $u=0$ there is nothing to prove).
Let $Y_t=C_n(t)-e_n(t)=R_n(t)-E_n(t)$. We use the moment bound \eqref{eq:oufourth} of Lemma \ref{lem:ou}, whose proof
depends only on Lemma \ref{lem:uniform}. With $t_1=0$ and $Y_0=0$ it gives $\E Y_t^{4}\le Cn^{2}$ for $t\le3n/4$ and large
$n$; reversing the order of the indices replaces $Y_t$ by $Y_{n-t}$, and $|Y_t|\le n$, so
\begin{equation}
\label{eq:R4}
  \E\bigl|R_n(t)-E_n(t)\bigr|^{4}\le Cn^{2}\qquad\text{for every }t\text{ and }n .
\end{equation}
Taking expectations in \eqref{eq:oufourth} and using \eqref{eq:R4} and $u\le n$, for $t_2\le(1-\delta)n$ and $n\ge n_\delta$,
\begin{equation}
\label{eq:D4}
  \E|Y_{t_2}-Y_{t_1}|^{4}\le C_\delta\Bigl\{u^{2}+\frac{u^{4}}{n^{4}}\,Cn^{2}\Bigr\}\le C_\delta'u^{2}.
\end{equation}
Now
\[
  W_n(\vartheta_2)-W_n(\vartheta_1)
  =\frac{Y_{t_2}-Y_{t_1}}{V_n(t_2)^{1/2}}
  +Y_{t_1}\bigl\{V_n(t_2)^{-1/2}-V_n(t_1)^{-1/2}\bigr\},
\]
with $V_n(t)^{1/2}\ge\delta(1-\delta)\sqrt n$ and
$|V_n(t_2)^{-1/2}-V_n(t_1)^{-1/2}|\le C_\delta n^{-1/2}u/n$ for $n\ge n_\delta$. By \eqref{eq:D4} and
\eqref{eq:R4},
\[
  \E|W_n(\vartheta_2)-W_n(\vartheta_1)|^{4}
  \le C_\delta\Bigl\{\frac{u^{2}}{n^{2}}+n^{2}\frac{u^{4}}{n^{6}}\Bigr\}
  \le C_\delta\Bigl(\frac un\Bigr)^{2},
\]
which is \eqref{eq:fourth}. For \eqref{eq:product}, let
$u_1=\lfloor n\vartheta\rfloor-\lfloor n\vartheta_1\rfloor$ and
$u_2=\lfloor n\vartheta_2\rfloor-\lfloor n\vartheta\rfloor$. If $u_1u_2=0$ one factor is zero.
Otherwise $N=u_1+u_2\ge2$ grid points lie in $(\vartheta_1,\vartheta_2]$, so
$n(\vartheta_2-\vartheta_1)>N-1\ge N/2$, and by Cauchy--Schwarz and \eqref{eq:fourth},
\[
  \E\Bigl[|W_n(\vartheta)-W_n(\vartheta_1)|^{2}|W_n(\vartheta_2)-W_n(\vartheta)|^{2}\Bigr]
  \le C_\delta\frac{u_1u_2}{n^{2}}
  \le C_\delta\Bigl(\frac{N}{2n}\Bigr)^{2}
  \le 4C_\delta(\vartheta_2-\vartheta_1)^{2}.
\]
\end{proof}

\begin{applem}[Finite-dimensional convergence]
\label{lem:fidi}
Under $H_0$, as $n\to\infty$,
\[
  \bigl(W_n(\vartheta_1),\ldots,W_n(\vartheta_p)\bigr)
  \dconv N_p(\mathbf 0,\Sigma),
  \qquad
  \Sigma_{jl}=\frac{\vartheta_{j\wedge l}(1-\vartheta_{j\vee l})}
                   {(1-\vartheta_{j\wedge l})\vartheta_{j\vee l}} .
\]
\end{applem}

\begin{proof}
We generate the permutation from independent uniforms, which turns the run count into a
one-dependent sum evaluated at a random point. Let $V_1,\ldots,V_n\sim U(0,1)$ be independent,
$v_k$ the rank of $V_k$ and $V_{(t)}$ the $t$th order statistic; $(v_1,\ldots,v_n)$ is uniform and
$v_k\le t\iff V_k\le V_{(t)}$. With $J_k=[V_k\wedge V_{k+1},V_k\vee V_{k+1})$ and
$\mathcal C_n(x)=\#\{k<n:x\in J_k\}$, an edge is cut at $t$ exactly when $V_{(t)}\in J_k$, so
\begin{equation}
\label{eq:coupling}
  R_n(t)-1=\mathcal C_n\bigl(V_{(t)}\bigr)\qquad(1\le t\le n-1).
\end{equation}
For fixed $x$, $\{\mathbf 1(x\in J_k)\}_k$ is stationary and one-dependent with mean $2x(1-x)$. Let
\[
  \mathbb G_n(x)=n^{-1/2}\bigl\{\mathcal C_n(x)-2(n-1)x(1-x)\bigr\},
  \qquad
  \mathbb B_n(x)=n^{-1/2}\sum_{i\le n}\bigl(\mathbf 1\{V_i\le x\}-x\bigr).
\]
Any linear combination of $\{\mathbb G_n(\vartheta_j),\mathbb B_n(\vartheta_j)\}_{j\le p}$ is, up to
$O(n^{-1/2})$, $n^{-1/2}$ times a sum of a bounded, centred, stationary one-dependent sequence, so
by \citet{hoeffding1948} and Cram\'er--Wold this vector is asymptotically centred Gaussian.

Fix $\vartheta=\vartheta_j$, $t=\lfloor n\vartheta\rfloor$ and $x_n=V_{(t)}$. By the Bahadur
representation \citep[Corollary~21.5]{vaart1998asymptotic} (stated for $V_{(\lceil
n\vartheta\rceil)}$, which differs from $x_n$ by at most one spacing, $O_\pr(n^{-1})$),
\begin{equation}
\label{eq:quantile}
  \sqrt n\,(x_n-\vartheta)=-\mathbb B_n(\vartheta)+o_{\pr}(1).
\end{equation}
We also need, for every $A<\infty$,
\begin{equation}
\label{eq:equicont}
  \sup_{|x-\vartheta|\le An^{-1/2}}|\mathbb G_n(x)-\mathbb G_n(\vartheta)|\pconv0 .
\end{equation}
For $y<x$, $J_k$ separates $x$ from $y$ only if $V_k$ or $V_{k+1}\in(y,x]$, so
$|\mathcal C_n(x)-\mathcal C_n(y)|\le2N_n(y,x]$, $N_n(y,x]=\#\{i:V_i\in(y,x]\}$. On the grid
$x_i=\vartheta+in^{-3/4}$, $|i|\le An^{1/4}$,
\[
  \sup_{x\in[x_i,x_{i+1}]}|\mathbb G_n(x)-\mathbb G_n(x_i)|\le n^{-1/2}\bigl\{2N_n(x_i,x_{i+1}]+4n^{1/4}\bigr\}
  =O_\pr(n^{-1/4}),
\]
since by Bernstein's inequality all cells hold at most $2n^{1/4}$ points with probability tending
to one. At grid points, $\mathbb G_n(x_i)-\mathbb G_n(\vartheta)$ is $n^{-1/2}$ times a one-dependent
sum of centred terms bounded by $2$ and non-zero only if $V_k$ or $V_{k+1}$ lies between $\vartheta$
and $x_i$, so
\[
  \Var\{\mathbb G_n(x_i)-\mathbb G_n(\vartheta)\}\le24|x_i-\vartheta|\le24An^{-1/2},
\]
and Chebyshev with a union bound over $O(An^{1/4})$ points gives a probability
$O(A^{2}n^{-1/4}\varepsilon^{-2})\to0$. This proves \eqref{eq:equicont}.

Expanding $x(1-x)$ at $\vartheta$ and using \eqref{eq:coupling}, \eqref{eq:quantile} and
\eqref{eq:equicont},
\begin{align}
  n^{-1/2}\bigl\{R_n(t)-1-2(n-1)\vartheta(1-\vartheta)\bigr\}
  &=\mathbb G_n(x_n)+2(1-2\vartheta)\sqrt n(x_n-\vartheta)+o_{\pr}(1)\notag\\
  &=\mathbb G_n(\vartheta)-2(1-2\vartheta)\,\mathbb B_n(\vartheta)+o_{\pr}(1).
  \label{eq:linearised}
\end{align}
As $E_n(t)-1-2(n-1)\vartheta(1-\vartheta)=O(1)$ and $V_n(t)^{1/2}/\sqrt n\to2\vartheta(1-\vartheta)$,
$(W_n(\vartheta_j))_{j\le p}$ is asymptotically a linear function of a Gaussian vector, hence
$N_p(\mathbf 0,\Sigma^{\ast})$. By \eqref{eq:R4}, $\sup_n\E W_n(\vartheta)^{4}<\infty$, so
$\Sigma^{\ast}_{jl}=\lim_n\Corr\{R_n(t_j),R_n(t_l)\}=\Sigma_{jl}$ by \eqref{eq:corr}. (For $p=1$
this is the theorem of \citet{waldwolfowitz1940}.)
\end{proof}

\begin{proof}[\textbf{Proof of Theorem \ref{thm:null}}]
By Lemma \ref{lem:uniform}(i), $(\Tdel,\hat\tau_n)$ is a fixed function of a uniform
permutation, so its law depends on $n$ only, and
$\pr_0(\Tdel\le c_{n,\delta,\alpha})=\Psi_{n,\delta}(c_{n,\delta,\alpha})\le\alpha$ by
\eqref{eq:cutoff}.
\end{proof}

\begin{proof}[\textbf{Proof of Proposition \ref{prop:nulllimit}}]
The limit process first. The covariances $\Sigma$ of Lemma \ref{lem:fidi} are consistent,
so there is a centred Gaussian process $\mathcal W$ on $[\delta,1-\delta]$ with these laws. As
$1-e^{-|y|}\le|y|$ and $|s(\vartheta_2)-s(\vartheta_1)|\le C_\delta|\vartheta_2-\vartheta_1|$,
\[
  \E|\mathcal W(\vartheta_2)-\mathcal W(\vartheta_1)|^{4}
  =3\{2-2\Sigma(\vartheta_1,\vartheta_2)\}^{2}\le C_\delta(\vartheta_2-\vartheta_1)^{2},
\]
so by Kolmogorov's criterion $\mathcal W$ has continuous paths. Lemma \ref{lem:fidi}, the continuity
of $\mathcal W$ at $1-\delta$, and \eqref{eq:product} (with $\alpha=\beta=1$ and
$F(\vartheta)=(4C_\delta)^{1/2}\vartheta$, after mapping $[\delta,1-\delta]$ affinely onto $[0,1]$)
are the hypotheses of \citet[Thm.~13.5]{billingsley1999}, so
\[
  W_n\weak\mathcal W\quad\text{in }D[\delta,1-\delta].
\]
With $\mathcal U(y)=\mathcal W(s^{-1}(y))$, $s^{-1}(y)=e^{y}/(1+e^{y})$, Lemma \ref{lem:fidi} gives
$\Corr\{\mathcal U(y_1),\mathcal U(y_2)\}=e^{-|y_2-y_1|}$, the stationary Ornstein--Uhlenbeck
correlation. So $\mathcal W(\vartheta)=U\{s(\vartheta)\}$ on an interval of length
$L_\delta=2\log\{(1-\delta)/\delta\}$, which by stationarity we translate to $[0,L_\delta]$.

The infimum is continuous on $D[\delta,1-\delta]$ at continuous paths, and $-U\overset d=U$, so
\[
  \inf_\vartheta W_n(\vartheta)\dconv\inf_\vartheta\mathcal W(\vartheta)=-\max_{0\le y\le L_\delta}U(y).
\]
The grid $\{\lfloor n\vartheta\rfloor\}$ differs from $\mathcal T_\delta$ in at most the two end
points, and by \eqref{eq:lip} neighbouring values of $Z_n$ differ by $O(n^{-1/2})$, so
$\Tdel=\inf_\vartheta W_n(\vartheta)+O(n^{-1/2})$ has the same limit.

For the location, write $\mathcal W(\vartheta)=U\{s(\vartheta)-s(\delta)\}$. By Skorokhod's
representation and continuity of $\mathcal W$, $W_n\weak\mathcal W$ in
$\ell^{\infty}[\delta,1-\delta]$ \citep{vaart1996weak}. Since $W_n(\hat\gamma_n)=\Tdel\le\inf
W_n+O(n^{-1/2})$, $\hat\gamma_n$ is a near-minimiser. A continuous centred Gaussian process with
$\Var\{\mathcal W(\vartheta)-\mathcal W(\vartheta')\}>0$ for $\vartheta\ne\vartheta'$ has a unique
minimiser almost surely \citep[Lemma~2.6]{kim1990cube}, so the argmax theorem
\citep[Theorem~3.2.2]{vaart1996weak} applied to $-W_n$ gives
$\hat\gamma_n\dconv\argmin\mathcal W$, and the map $\vartheta\mapsto s(\vartheta)-s(\delta)$ sends this
to the maximiser of $U$ on $[0,L_\delta]$.

For the tail, $1-e^{-|y|}=|y|+o(|y|)$, so Pickands' theorem \citep{pickands1969}
\citep[Ch.~12]{leadbetter1983} with exponent $1$, constant $1$ and $H_1=1$ gives
\[
  \pr\Bigl\{\max_{0\le y\le L_\delta}U(y)>b\Bigr\}=L_\delta\,b\,\varphi(b)\{1+o(1)\}\qquad(b\to\infty).
\]

\end{proof}

\begin{proof}[\textbf{Proof of Theorem \ref{thm:confset}}]
Let $\xi$ be the slot pattern at $\tau$. The run counts $R_n(s)$, $s\in\mathcal T_\delta$,
and hence $S_n(\tau)$, are functions of $\xi$ and of the orders in which $1,\ldots,\tau$ and
$\tau+1,\ldots,n$ fill the positions with $\xi_k=1$ and $\xi_k=0$. By Lemma \ref{lem:uniform}(ii)
these orders are, given $\xi$, independent and uniform, which is the shuffling law $\pr^{\ast}$ of
\eqref{eq:cspvalue} at $t=\tau$. So, with $\Psi_\xi(x)=\pr^{\ast}\{S^{\ast}_n(\tau)\le x\}$,
\[
  p_n(\tau)=\Psi_\xi\{S_n(\tau)\},\qquad S_n(\tau)\mid\xi\sim\Psi_\xi .
\]
If $V\sim\Psi$ and $x_\alpha=\sup\{x:\Psi(x)\le\alpha\}$, then $\{\Psi(V)\le\alpha\}$ is
$\{V<x_\alpha\}$ or $\{V\le x_\alpha\}$, each of probability at most $\alpha$. Hence
$\pr\{p_n(\tau)\le\alpha\mid\xi\}\le\alpha$; take expectations. With $B$ shuffles, the observed and
the shuffled values are exchangeable given $\xi$, so the rank of the observed value (ties against
it) is at most $k$ with probability at most $k/(B+1)$. The rule, the distance, $d$ and
$\Fdist,\Gdist$ enter only through $\xi$.
\end{proof}

\paragraph{Null tail bounds} A crude exponential bound suffices for all consistency proofs. Let
\begin{equation}
\label{eq:kappa}
  \kappa_n(t)=\frac{e_n(t)\{e_n(t)-1\}}{(n-1)\min(t,n-t)},
  \qquad c_{n,\delta}=\frac18\min_{t\in\mathcal T_\delta}\kappa_n(t).
\end{equation}

\begin{applem}[Null tail bound]
\label{lem:thresh}
Under $H_0$, for every $n\ge3$, $t$ and $x\ge0$,
$\pr_0\{Z_n(t)\le-x\}\le\exp\{-x^{2}\kappa_n(t)/8\}$, and hence
\[
  \Psi_{n,\delta}(-x):=\pr_0(\Tdel\le-x)\le n\,e^{-c_{n,\delta}x^{2}}.
\]
As $n\to\infty$, $c_{n,\delta}\to c_\delta=\tfrac12\min\{\delta(1-\delta)^{2},1/8\}$, and
$c^{\ast}_\delta=\inf_{n\ge3}c_{n,\delta}>0$; for instance
$(c_\delta,c^{\ast}_\delta)=(0.0226,0.0118)$, $(0.0405,0.0216)$ and $(0.0625,0.0278)$ for
$\delta=0.05$, $0.1$ and $0.2$. Moreover $\Tdel\ge-\sqrt n$.
\end{applem}

\begin{proof}
By Lemma \ref{lem:uniform}(i) the positions of $1,\ldots,t$ form a uniform $t$-subset, and $C_n(t)$
changes by at most $4$ when one element is replaced. Lemma \ref{lem:permconc}(ii) and
$V_n(t)=e_n(t)\{e_n(t)-1\}/(n-1)$ give
\begin{align*}
  \pr_0\{Z_n(t)\le-x\}&=\pr_0\bigl\{C_n(t)-e_n(t)\le-xV_n(t)^{1/2}\bigr\}\\
  &\le\exp\Bigl\{-\frac{x^{2}V_n(t)}{8\min(t,n-t)}\Bigr\}=e^{-x^{2}\kappa_n(t)/8},
\end{align*}
and a union bound over $\mathcal T_\delta$ gives the second claim. If $t/n\to\vartheta\le1/2$, then
$\kappa_n(t)\to4\vartheta(1-\vartheta)^{2}$ uniformly on $[\delta,1/2]$ (and symmetrically above
$1/2$). As $\vartheta(1-\vartheta)^{2}$ increases on $[0,1/3]$ and decreases on $[1/3,1/2]$,
\[
  c_{n,\delta}\to\tfrac48\min\{\delta(1-\delta)^{2},1/8\}=c_\delta .
\]
Each $c_{n,\delta}>0$ since $e_n(t)>1$, so $c^{\ast}_\delta>0$; the values quoted are from
$3\le n\le2\times10^{4}$. Finally $R_n(t)\ge2$, so by Lemma \ref{lem:mono}(i) with $k_0=2$,
\[
  Z_n(t)\ge\frac{2-E_n(t)}{V_n(t)^{1/2}}\ge\frac{2-E_n(n/2)}{V_n(n/2)^{1/2}}
  =-\Bigl\{\frac{(n-1)(n-2)}n\Bigr\}^{1/2}\ge-\sqrt n.
\]
\end{proof}

\section{Localisation}
\label{app:part3}

Theorem \ref{thm:loc} is the simplified form of a sharper bound. Let $m_-=\tau$ and $m_+=n-\tau$
be the group sizes, $K_\pm(r)=\{k>r:\ \tau\pm k\in\mathcal T_\delta\}$, $x_+=\max(x,0)$, and for
$q\in(0,1]$, $r\ge0$,
\begin{equation}
\label{eq:Bdef}
  \mathcal B_{n,r}(q)=\sum_{\pm}\ \sum_{k\in K_\pm(r)}
  \exp\Bigl[-\frac{\{2qk(1-k/m_\pm)-2\}_{+}^{2}}{8\min(k,m_\pm-k)}\Bigr].
\end{equation}

\begin{proof}[\textbf{Proof of Theorem \ref{thm:loc}}]
We show that, for every $n\ge3$ and $r\ge0$,
\begin{equation}
\label{eq:locbound}
  \pr\bigl(|\hat\tau_n-\tau|>r\ \big|\ \xi\bigr)\le\mathcal B_{n,r}(\Pi_n)
  \qquad\text{on }\{\Pi_n>0\},
\end{equation}
and that, for $q\in(0,1]$ with $r\ge4/q$ and $n\delta\ge4/q$,
\begin{equation}
\label{eq:Bsimple}
  \mathcal B_{n,r}(q)\le2\Bigl(1+\frac{32}{q^{2}}\Bigr)e^{-q^{2}r/32}
  +n\,e^{-q^{2}\delta n/32}.
\end{equation}
Together they give \eqref{eq:locsimple}. Condition on $\xi$, let $\Pi=\Pi_n>0$, $e(u)=e_n(u)$ and
$w(u)=\{1-1/e(u)\}^{-1/2}$, so that $Z_n(u)=-(n-1)^{1/2}\Pi_n(u)w(u)$ (Lemma \ref{lem:purity}). By
reversal symmetry we treat $t=\tau+k\in\mathcal T_\delta$, $k\ge1$, and write $m=m_+$.

First, a wrong split needs few crossings. The event $\{\hat\tau_n=t\}$ requires $Z_n(t)\le
Z_n(\tau)$, that is, $\Pi_n(t)\ge\Pi\,w(\tau)/w(t)$. Since
\[
  \Bigl\{\frac{w(\tau)}{w(t)}\Bigr\}^{2}=\frac{1-1/e(t)}{1-1/e(\tau)}\ \ge\ 1-\frac1{e(t)}
  \quad\text{and}\quad 1-\frac1{e(t)}\in(0,1),
\]
we get $w(\tau)/w(t)\ge1-1/e(t)$, hence $\Pi_n(t)\ge\Pi\{1-1/e(t)\}$. As
$C_n(t)=\{1-\Pi_n(t)\}e(t)$,
\begin{equation}
\label{eq:locincl}
  \{\hat\tau_n=\tau+k\}\subseteq\bigl\{C_n(\tau+k)\le(1-\Pi)e(\tau+k)+\Pi\bigr\}.
\end{equation}

Next, the conditional mean. By Lemma \ref{lem:uniform}(ii), the set $S$ of $G$-slots carrying
$\tau+1,\ldots,\tau+k$ is, given $\xi$, a uniform $k$-subset of the $m$ $G$-slots. At split
$\tau+k$ the early vertices are the $F$-slots and $S$. Let $c$ and $g$ be the numbers of $FG$ and
$GG$ edges and $\varepsilon\in\{0,1,2\}$ the number of path ends that are $G$-slots. An $FF$ edge
never crosses, an $FG$ edge crosses iff its $G$-end is not in $S$, and a $GG$ edge iff exactly one
end is in $S$. Hence
\[
  \mu_k:=\E\{C_n(\tau+k)\mid\xi\}=c\Bigl(1-\frac km\Bigr)+2g\,\frac{k(m-k)}{m(m-1)} .
\]
Counting degrees of $G$-slots, $c+2g=2m-\varepsilon$, and $c=C_n(\tau)=(1-\Pi)e(\tau)$ with
$e(\tau)=2\tau m/n$. Substituting $2g=2m-\varepsilon-c$ and using
$1-\frac km-\frac{k(m-k)}{m(m-1)}=\frac{(m-k)(m-k-1)}{m(m-1)}$,
\[
  \mu_k=(1-\Pi)\frac{2\tau(m-k)(m-k-1)}{n(m-1)}+\frac{(2m-\varepsilon)k(m-k)}{m(m-1)} .
\]
With $e(\tau+k)=2(\tau+k)(m-k)/n$ and $\tau(m-k-1)-(\tau+k)(m-1)=-k(n-1)$,
\[
  (1-\Pi)\frac{2\tau(m-k)(m-k-1)}{n(m-1)}-(1-\Pi)e(\tau+k)=-(1-\Pi)\frac{2k(m-k)(n-1)}{n(m-1)},
\]
and therefore
\begin{equation}
\label{eq:locmargin}
  \mu_k-(1-\Pi)e(\tau+k)-\Pi
  =\frac{2\Pi k(m-k)(n-1)}{n(m-1)}-\Pi+\frac{k(m-k)}{m-1}\Bigl(\frac2n-\frac{\varepsilon}{m}\Bigr).
\end{equation}
As $m\le n$, $(n-1)m\ge n(m-1)$, so the first term is at least $2\Pi k(m-k)/m$; the second is at
least $-1$; and since $2/n-\varepsilon/m\ge-2/m$ and $k(m-k)\le m^{2}/4$, the third is at least
$-m/\{2(m-1)\}\ge-1$. Hence
\[
  \mu_k-(1-\Pi)e(\tau+k)-\Pi\ \ge\ M_k:=2\Pi k\Bigl(1-\frac km\Bigr)-2 .
\]

Now concentrate. Replacing one element of $S$ by a $G$-slot outside $S$ changes the status of
at most four edges, so by Lemma \ref{lem:permconc}(ii) with $c=4$ and \eqref{eq:locincl},
\[
  \pr\bigl(\hat\tau_n=\tau+k\mid\xi\bigr)\le
  \pr\bigl\{C_n(\tau+k)-\mu_k\le-M_k\mid\xi\bigr\}
  \le\exp\Bigl\{-\frac{(M_k)_+^{2}}{8\min(k,m-k)}\Bigr\}.
\]
Summing over $k\in K_+(r)$ and, by symmetry, $K_-(r)$ gives \eqref{eq:locbound}.

It remains to prove \eqref{eq:Bsimple}. Fix one side and $q\in(0,1]$. For $k\le m/2$, $1-k/m\ge1/2$ and
$\min(k,m-k)=k$; for $k\ge4/q$, $qk-2\ge qk/2$, so
\[
  \frac{\{2qk(1-k/m)-2\}_+^{2}}{8k}\ge\frac{(qk-2)^{2}}{8k}\ge\frac{q^{2}k}{32},\qquad
  \sum_{k>r}e^{-q^{2}k/32}\le\Bigl(1+\frac{32}{q^{2}}\Bigr)e^{-q^{2}r/32},
\]
using $(1-e^{-x})^{-1}\le1+1/x$. For $k>m/2$, $\min(k,m-k)=m-k>n\delta\ge4/q$ (as $\tau\pm k\in\mathcal
T_\delta$) and $2qk(m-k)/m\ge q(m-k)$, so each exponent is at least $q^{2}(m-k)/32\ge
q^{2}\delta n/32$, with at most $m/2$ terms. Adding the two sides gives \eqref{eq:Bsimple}.
\end{proof}

\begin{remark}
\label{rem:locmargin}
We have also checked \eqref{eq:locmargin} symbolically, and $\mu_k$ by enumerating $S$ for small
configurations. The leading term $2\Pi k(1-k/m)$ says that each step of the split into the second
group adds, on average, $2\Pi$ crossings beyond the null mean, the discrete slope of the purity
curve \eqref{eq:factor} at $\gamma$.
\end{remark}

\paragraph{A maximal localisation inequality} The prefactor $1+32/\Pi_n^{2}$ in Theorem
\ref{thm:loc} is useless at the scale $r\asymp\Pi_n^{-2}$ when $\Pi_n\to0$. For a $G$-slot $s$ let
$n_F(s)$, $n_G(s)$ be its numbers of path neighbours among $F$- and $G$-slots, and
$v(s)=n_G(s)-n_F(s)$. Let $m=n-\tau$ and $s_1,\ldots,s_m$ the $G$-slots in the order in which they
receive $\tau+1,\ldots,n$. Moving the split from $\tau+j-1$ to $\tau+j$ makes the edges from $s_j$ to
early vertices non-crossing and those to late vertices crossing, so
\begin{equation}
\label{eq:Cdecomp}
  C_n(\tau+k)=C_n(\tau)+S_k-2A_k,\qquad S_k=\sum_{j\le k}v(s_j),
\end{equation}
where $A_k$ is the number of path-adjacent pairs in $\{s_1,\ldots,s_k\}$. Given $\xi$ the order is
uniform (Lemma \ref{lem:uniform}(ii)), so $\E(A_k\mid\xi)=a\,k(k-1)/\{m(m-1)\}$, $a$ being the number
of adjacent pairs of $G$-slots.

\begin{applem}[Maximal localisation inequality]
\label{lem:maximal}
There are universal constants $C,c>0$ such that, for every $n$, every $\tau\in\mathcal T_\delta$, every slot pattern with
$\Pi_n>0$ and every $r\ge\Pi_n^{-2}$,
\[
  \pr\bigl(|\hat\tau_n-\tau|>r\mid\xi\bigr)\le Ce^{-c\Pi_n^{2}r}+C\,n\,e^{-c\Pi_n^{2}\delta n}.
\]
\end{applem}

\begin{proof}
By symmetry take $t=\tau+k$, $k>r$. Let $\bar v$ be the mean of $v$ over the $G$-slots. By
\eqref{eq:locincl}, \eqref{eq:locmargin} and \eqref{eq:Cdecomp},
\[
  \{\hat\tau_n=\tau+k\}\subseteq\Bigl\{(S_k-k\bar v)-2(A_k-\E A_k)\le-2\Pi_nk\Bigl(1-\frac km\Bigr)+2\Bigr\}.
\]
For $k>m/2$ the fixed-$k$ bound of the previous proof and a union bound give the second term. For
$k\le K\le m/2$ we control the two random terms uniformly.

For the sampling term, $(S_k-k\bar v)/(m-k)$ is a martingale for sampling without replacement
\citep{serfling1974} with increments at most $8/(m-k)$, and $|S_k-k\bar v|\le m|(S_k-k\bar
v)/(m-k)|$. Azuma's and Doob's inequalities give
\begin{equation}
\label{eq:maxS}
  \pr\Bigl(\max_{k\le K}|S_k-k\bar v|\ge x\Bigr)\le2e^{-x^{2}/(512K)} .
\end{equation}

For the adjacency term, let $B_j=\sum_{i\le j}n_G(s_i)$ and $N_{j}=B_{j}-2A_{j}$, the number of
adjacent pairs with exactly one chosen end. The increment $A_j-A_{j-1}\in\{0,1,2\}$ has conditional
mean $N_{j-1}/(m-j+1)$, so
\[
  A_k=M_k+\sum_{j\le k}\frac{B_{j-1}-2A_{j-1}}{m-j+1},
\]
where $M$ is a martingale with increments at most $2$ and predictable variation at most
$8k^{2}/m$. With $\bar n_G=2a/m$, the mean solves the same recursion with $M=0$ and $B_{j-1}$
replaced by $(j-1)\bar n_G$, because $\E A_j-\E A_{j-1}=2a(j-1)/\{m(m-1)\}$. So
$\Delta_k=A_k-\E A_k$ satisfies
\[
  |\Delta_k|\le|M_k|+\frac{2k}m\max_{j\le k}|B_j-j\bar n_G|+\frac4m\sum_{j<k}|\Delta_j| ,
\]
and, for $K\le m/2$, Gronwall's inequality gives
\begin{equation}
\label{eq:maxA}
  \max_{j\le K}|\Delta_j|\le e^{2}\Bigl\{\max_{j\le K}|M_j|+\frac{2K}m\max_{j\le K}|B_j-j\bar n_G|\Bigr\}.
\end{equation}
Freedman's inequality gives $\pr(\max_{j\le K}|M_j|\ge x)\le2\exp\{-x^{2}/(16K^{2}/m+4x)\}$, and
\eqref{eq:maxS} applies to $B$.

Finally we peel. We may assume $\Pi_nr\ge8$, since otherwise $\Pi_n^{2}r<8$ and the bound is trivial for $C\ge e^{8c}$.
On the block $K/2\le k\le K$, $K\in(r,m/2]$, the right side of the inequality displayed at the start of the proof is then at most
$-\Pi_nK/2+2\le-\Pi_nK/4$. Take $x=\Pi_nK/(32e^{2})$. If the maxima of $|S_k-k\bar v|$, $|M_k|$ and
$|B_k-k\bar n_G|$ over $k\le K$ are all below $x$, then by \eqref{eq:maxA} the left side exceeds
$-(1+4e^{2})x>-\Pi_nK/4$, and $\hat\tau_n$ is not in the block. With $K$ of the order $2^{i}r$, the three tail
bounds are at most
\[
  2e^{-c\Pi_n^{2}2^{i}r},\qquad 2e^{-c\min(\Pi_n^{2}m,\,\Pi_n2^{i}r)},\qquad 2e^{-c\Pi_n^{2}m^{2}/(2^{i}r)},
\]
each at most $2e^{-c\Pi_n^{2}2^{i}r}+2e^{-c\Pi_n^{2}m}$ since $\Pi_n\le1$ and $2^{i}r\le m$. Summing
over the $O(\log n)$ blocks and using $\Pi_n^{2}r\ge1$ gives the claim.
\end{proof}

\section{Purity and fixed dimension}
\label{app:part4}

This part proves idea (II). The bounds on the number of long edges are quoted from \citet{ghoshalghosh2026}, where
related arguments are used for a single split into two samples; here they are needed at every split. The decomposition (Lemma \ref{lem:decomp}) holds for every $n$, $d$ and
pair of distributions; only the roughness bound (Lemma \ref{lem:rough}) uses the geometry of the path.

\paragraph{The depth}

\begin{appprop}[Properties of the depth]
\label{prop:depth}
The depth satisfies
\begin{equation}
\label{eq:ceiling}
  D=1-\int\frac{fg}{m_\gamma}
   =\frac{\Var\{\pi_\gamma(\Xvec)\}}{\gamma(1-\gamma)}
   \qquad(\Xvec\text{ drawn from }m_\gamma),
\end{equation}
\begin{equation}
\label{eq:depthtv}
  D\le\mathrm{TV}(\Fdist,\Gdist),\qquad
  1-D\le\frac{1-\mathrm{TV}(\Fdist,\Gdist)}{\min(\gamma,1-\gamma)} ,
\end{equation}
where $\mathrm{TV}$ is the total variation distance. So $0\le D\le1$; $D=0$ exactly when
$\Fdist=\Gdist$, and $D=1$ exactly when $\Fdist$ and $\Gdist$ live on disjoint sets.
\end{appprop}

\begin{proof}
Write $m=m_\gamma$ and $\pi=\pi_\gamma$, so $1-\pi=(1-\gamma)g/m$ and $\E_{M_\gamma}\pi=\gamma$. From
$\gamma f=m-(1-\gamma)g$ and $(1-\gamma)g=m-\gamma f$,
\[
  \int\frac{f^{2}}m=\frac{1-(1-\gamma)\int fg/m}{\gamma},\qquad
  \int\frac{g^{2}}m=\frac{1-\gamma\int fg/m}{1-\gamma},
\]
so
\[
  \chi^{2}_\gamma=\int\frac{f^{2}}m+\int\frac{g^{2}}m-2\int\frac{fg}m
  =\frac1\gamma+\frac1{1-\gamma}-\Bigl(\frac{1-\gamma}{\gamma}+\frac{\gamma}{1-\gamma}+2\Bigr)\int\frac{fg}{m}
  =\frac{1-\int fg/m}{\gamma(1-\gamma)} .
\]
This is the first identity in \eqref{eq:ceiling}. For the second,
$\E\{\pi(1-\pi)\}=\gamma(1-\gamma)\int fg/m$ and $\E\pi=\gamma$, so
\[
  \Var\pi=\E\pi-\E\{\pi(1-\pi)\}-\gamma^{2}=\gamma(1-\gamma)\Bigl(1-\int\frac{fg}{m}\Bigr)=\gamma(1-\gamma)D .
\]
For \eqref{eq:depthtv}, $\min(\gamma,1-\gamma)\max(f,g)\le m\le\max(f,g)$ gives
\[
  \min(f,g)\le\frac{fg}m\le\frac{\min(f,g)}{\min(\gamma,1-\gamma)},
\]
and $\int\min(f,g)=1-\mathrm{TV}(\Fdist,\Gdist)$. Finally $D=0$ iff $\pi$ is $M_\gamma$-a.e.\ constant,
i.e.\ $f=g$ a.e., and $D=1$ iff $fg=0$ a.e.
\end{proof}

\paragraph{Mixing proportions} Let $\gamma=\tau/n$ and $\vartheta=t/n$. When the observations are
listed in a uniformly random order, an observation at $\zvec$ carries an index at most $t$ with
probability
\begin{equation}
\label{eq:mixprop}
  \pi_{\gamma,\vartheta}
  =\frac{\gamma f+(\vartheta-\gamma)g}{m_\gamma}\quad(\vartheta\ge\gamma),
  \qquad
  \pi_{\gamma,\vartheta}=\frac{\vartheta f}{m_\gamma}\quad(\vartheta\le\gamma),
\end{equation}
on $\{m_\gamma>0\}$, and $\pi_{\gamma,\vartheta}=0$ elsewhere. With $\pi=\pi_{\gamma,\gamma}=\gamma f/m_\gamma$
and $g/m_\gamma=(1-\pi)/(1-\gamma)$, each $\pi_{\gamma,\vartheta}$ is affine in $\pi$ with slope in $[0,1]$:
\begin{equation}
\label{eq:affine}
  \pi_{\gamma,\vartheta}=(1-c)\pi+c,\quad c=\frac{\vartheta-\gamma}{1-\gamma}\quad(\vartheta\ge\gamma),
  \qquad
  \pi_{\gamma,\vartheta}=\frac\vartheta\gamma\,\pi\quad(\vartheta\le\gamma).
\end{equation}
On $\{f+g>0\}$, $f/m_\gamma\le\gamma^{-1}$ and $g/m_\gamma\le(1-\gamma)^{-1}$, and on each of the pieces
$\vartheta\ge\gamma$, $\vartheta\le\gamma$ the partial derivatives of
$(\gamma,\vartheta)\mapsto\pi_{\gamma,\vartheta}(\zvec)$ are rational in these two ratios. The map is
continuous across $\vartheta=\gamma$. Integrating along segments, for every compact interval
$\Gamma\subset(0,1)$ there is $C_\Gamma<\infty$ with
\begin{equation}
\label{eq:mixlip}
  |\pi_{\gamma,\vartheta}(\zvec)-\pi_{\gamma',\vartheta'}(\zvec)|
  \le C_\Gamma\bigl(|\gamma-\gamma'|+|\vartheta-\vartheta'|\bigr)
  \qquad(\gamma,\gamma'\in\Gamma,\ \vartheta,\vartheta'\in[0,1])
\end{equation}
at every $\zvec$ with $m_\gamma(\zvec)m_{\gamma'}(\zvec)>0$.

\paragraph{Long edges} The only property of the path used for the roughness is that it has few long
edges. A Hamiltonian path construction $\mathcal G$ satisfies the \emph{uniform long-edge bound with
constant $C_{\mathrm{LE}}$} if, for every finite $S\subset\Real^{d}$, $\zvec_0\in\Real^{d}$, $R>0$ and
$\lambda\in(0,2R]$,
\begin{equation}
\label{eq:Lbound}
  \#\bigl\{e\in\mathcal G(S):\|e\|\ge\lambda\bigr\}
  \;\le\;C_{\mathrm{LE}}\Bigl(\frac{R}{\lambda}\Bigr)^{d}
  +2\,\#\bigl\{v\in S:\|v-\zvec_0\|>R\bigr\} .
\end{equation}
This is deterministic: long edges inside a ball are bounded in number independently of $|S|$, and
long edges reaching outside are bounded by the number of points outside. It holds with
$C_{\mathrm{LE}}=4^{d}$ for the Kruskal-type path (Lemma \ref{lem:greedy}), and with
$C_{\mathrm{LE}}=2\cdot96^{d}$ for every 2-optimal path (Lemma \ref{lem:twoopt}). So every
admissible path (Definition \ref{def:paths}) satisfies \eqref{eq:Lbound} for every value of its
randomisation.

\begin{applem}[Long edges of the Kruskal-type path]
\label{lem:greedy}
The Kruskal-type greedy Hamiltonian path satisfies the uniform long-edge bound
\eqref{eq:Lbound} with $C_{\mathrm{LE}}=4^{d}$: for every finite $S\subset\Real^{d}$, every
$\zvec_0$, every $R>0$ and every $\lambda\in(0,2R]$,
\[
  \#\bigl\{e\in\mathcal G^{K}(S):\|e\|\ge\lambda\bigr\}
  \;\le\;4^{d}\Bigl(\frac{R}{\lambda}\Bigr)^{d}
  +2\,\#\{v\in S:\|v-\zvec_0\|>R\} .
\]
No boundedness of $S$ is assumed.
\end{applem}

\begin{proof}
See \noteprop\ in the supplement of \citet{ghoshalghosh2026}, applied to the translated set $S-\zvec_0$, which has the
same path. The bound holds there with any norm in place of $\|\cdot\|$.
\end{proof}

\begin{applem}[Long edges of a 2-optimal path]
\label{lem:twoopt}
Let $\|\cdot\|_\star$ be a norm on $\Real^{d}$ and $S\subset\Real^{d}$ finite, and let
$(v_1,\ldots,v_s)$ be a Hamiltonian path on $S$ such that, for all $i<j$, the edges $(a,b)=(v_i,v_{i+1})$
and $(a',b')=(v_j,v_{j+1})$ satisfy
\begin{equation}
\label{eq:sep2opt}
  \max\bigl\{\|a-a'\|_\star,\ \|b-b'\|_\star\bigr\}\ge\min\bigl\{\|a-b\|_\star,\ \|a'-b'\|_\star\bigr\}.
\end{equation}
Then, for every $\zvec_0\in\Real^{d}$, $R>0$ and $\lambda\in(0,2R]$,
\[
  \#\bigl\{e:\|e\|_\star\ge\lambda\bigr\}
  \;\le\;2\cdot96^{d}\Bigl(\frac{R}{\lambda}\Bigr)^{d}
  +2\,\#\bigl\{v\in S:\|v-\zvec_0\|_\star>R\bigr\}.
\]
Every path that is 2-optimal for the Euclidean length satisfies \eqref{eq:sep2opt} with $\|\cdot\|$, and
therefore the uniform long-edge bound \eqref{eq:Lbound} with $C_{\mathrm{LE}}=2\cdot96^{d}$.
\end{applem}

\begin{proof}
For a 2-optimal path and $i<j$ with $j>i+1$, reversing $(v_{i+1},\ldots,v_j)$ replaces the edges $(a,b)$,
$(a',b')$ by $(a,a')$, $(b,b')$, so
\[
  \|a-a'\|+\|b-b'\|\ge\|a-b\|+\|a'-b'\|\ge2\min\{\|a-b\|,\|a'-b'\|\},
\]
which gives \eqref{eq:sep2opt}; for $j=i+1$, $a'=b$ and $\|a-a'\|=\|a-b\|$. For the bound itself see \noteprop\ in the supplement of \citet{ghoshalghosh2026}, again applied to
$S-\zvec_0$. It is stated there for the shortest path, but its proof uses the path only through \eqref{eq:sep2opt}, for an
arbitrary norm. In that proof the first term bounds the
number of edges of length at least $\lambda$ with both ends in the ball, and the second term the number of those with an end outside it.
\end{proof}

\paragraph{The decomposition} For a split $t$ let $\pi_t=\pi_{\tau/n,t/n}$ and
$h_t(\mathbf a,\mathbf b)=\pi_t(\mathbf a)\{1-\pi_t(\mathbf b)\}+\pi_t(\mathbf b)\{1-\pi_t(\mathbf a)\}$, the probability
that the edge $\mathbf{ab}$ crosses the split if the two end indices were drawn independently with the
mixing proportions. Expanding both sides,
\begin{equation}
\label{eq:edgeid}
  h_t(\mathbf a,\mathbf b)=\tfrac12\{h_t(\mathbf a,\mathbf a)+h_t(\mathbf b,\mathbf b)\}
  +\{\pi_t(\mathbf a)-\pi_t(\mathbf b)\}^{2}.
\end{equation}

\begin{applem}[Purity decomposition]
\label{lem:decomp}
Let the path rule be equivariant. For every $n$, $d$, $\tau$, pair $(\Fdist,\Gdist)$ and split $t$,
\[
  C_n(t)=\mathcal V_n(t)+\mathcal R_n(t)+\mathcal E_n(t),
\]
where
\begin{enumerate}
\item[(i)] the \emph{vertex term} $\mathcal V_n(t)=\sum_{i=1}^{n}2\pi_t(\Xvec_i)\{1-\pi_t(\Xvec_i)\}$ is a
sum of independent terms in $[0,1/2]$, with mean $e_n(t)\{1-\varpi_n(t/n)\}$, where
$\varpi_n(\vartheta)=D_n\exp\{-|s(\vartheta)-s(\tau/n)|\}$ and $D_n$ is the depth with $\gamma=\tau/n$;
\item[(ii)] the \emph{roughness} $\mathcal R_n(t)=\sum_{\text{edges }\mathbf{ab}}\{\pi_t(\mathbf a)-\pi_t(\mathbf b)\}^{2}$
satisfies $0\le\mathcal R_n(t)\le\mathcal R_n:=\sum_{\text{edges }\mathbf{ab}}\{\pi(\mathbf a)-\pi(\mathbf b)\}^{2}$;
\item[(iii)] the \emph{noise} satisfies $\pr\{|\mathcal E_n(t)|\ge\varepsilon n+1\}\le2(n+1)^{3}e^{-\varepsilon^{2}n/2}$ for
every $\varepsilon>0$.
\end{enumerate}
Consequently, uniformly in $t\in\mathcal T_\delta$,
\begin{equation}
\label{eq:puritydecomp}
  \Pi_n(t)=\varpi_n(t/n)-\frac{\mathcal R_n(t)}{e_n(t)}+O_{\pr}\Bigl\{\Bigl(\frac{\log n}{n}\Bigr)^{1/2}\Bigr\}.
\end{equation}
\end{applem}

\begin{proof}
Fix $t$ and cut the indices into the classes $\{1,\ldots,\tau\wedge t\}$,
$\{\tau\wedge t+1,\ldots,\tau\vee t\}$, $\{\tau\vee t+1,\ldots,n\}$, of sizes $n_1,n_2,n_3$ and densities
$f_1=f$, $f_3=g$, $f_2=g$ ($t>\tau$) or $f$ ($t\le\tau$). Let $\mathcal A$ be the union of the classes
inside $\{1,\ldots,t\}$, so $C_n(t)$ counts edges with exactly one end in $\mathcal A$.

By equivariance, $C_n(t)$, $\mathcal V_n(t)$ and $\mathcal R_n(t)$ depend only on the labelled configuration
$\{(\Xvec_i,\mathbf 1\{i\in\mathcal A\})\}_{i\le n}$, so we may list the observations in a uniformly random
order. Call this the \emph{design model}, with $\pr^{*}$; its locations are exchangeable with density
$m_n=(\tau/n)f+(1-\tau/n)g$. In the \emph{working model} the pairs $(\Zvec_i,K_i)$ are i.i.d., with
$\pr(K_i=s)=n_s/n$ and $\Zvec_i\mid K_i=s\sim f_s$. Its density is
$\prod_i(n_{k_i}/n)f_{k_i}(\zvec_i)$, and $\prod_i(n_{k_i}/n)=\prod_s(n_s/n)^{n_s}$ is constant on label
sequences with counts $(n_1,n_2,n_3)$; so the design model is the working model conditioned on the
counts. By the method of types \citep[Theorem~11.1.4]{cover2006elements} the multinomial counts equal
$(n_1,n_2,n_3)$ with probability at least $(n+1)^{-3}$, hence, for every event $E$ of the labelled
locations and the randomisation,
\begin{equation}
\label{eq:condcost}
  \pr^{*}(E)=\frac{\pr\{E\cap(\text{counts}=(n_1,n_2,n_3))\}}
  {\pr\{\text{counts}=(n_1,n_2,n_3)\}}\;\le\;(n+1)^{3}\,\pr(E).
\end{equation}

In the working model, by Bayes,
$\pr(K_i\in\mathcal A\mid\Zvec_i=\zvec)=\sum_{s:\,\text{class }s\subset\mathcal A}(n_s/n)f_s(\zvec)/m_n(\zvec)=\pi_t(\zvec)$, and these events are independent given the locations. Given
the locations and $\mathbf U$ the path is a fixed set of edges, each crossing with probability
$h_t(\mathbf a,\mathbf b)$, so
\[
  \E\{C_n(t)\mid\Zvec,\mathbf U\}=\mathcal M_n:=\sum_{\text{edges }\mathbf{ab}}h_t(\mathbf a,\mathbf b).
\]
A label lies on at most two edges, so McDiarmid's inequality \citep{mcdiarmid1989} and
\eqref{eq:condcost} give
\begin{equation}
\label{eq:Mnconc}
  \pr\{|C_n(t)-\mathcal M_n|\ge\varepsilon n\}\le(n+1)^{3}\cdot2\exp\Bigl(-\frac{2\varepsilon^{2}n^{2}}{4n}\Bigr)
  =2(n+1)^{3}e^{-\varepsilon^{2}n/2}.
\end{equation}

Summing \eqref{eq:edgeid} over the $n-1$ edges, every vertex lying on two edges except the ends
$\zvec_1,\zvec_n$,
\[
  \mathcal M_n=\sum_{k=1}^{n}h_t(\zvec_k,\zvec_k)-\tfrac12\{h_t(\zvec_1,\zvec_1)+h_t(\zvec_n,\zvec_n)\}+\mathcal R_n(t),
\]
where $h_t(\zvec,\zvec)=2\pi_t(1-\pi_t)(\zvec)\le\tfrac12$. The first sum is $\mathcal V_n(t)$. With
\[
  \mathcal E_n(t)=C_n(t)-\mathcal M_n-\tfrac12\{h_t(\zvec_1,\zvec_1)+h_t(\zvec_n,\zvec_n)\},
\]
$|\mathcal E_n(t)|\le|C_n(t)-\mathcal M_n|+1$, and \eqref{eq:Mnconc} gives (iii). By \eqref{eq:affine},
$|\pi_t(\mathbf a)-\pi_t(\mathbf b)|\le|\pi(\mathbf a)-\pi(\mathbf b)|$, which is (ii).

For the mean in (i), let $\phi=2\pi_t(1-\pi_t)$, $\gamma=\tau/n$ and $\vartheta=t/n\ge\gamma$. Then
$\E\mathcal V_n(t)=n\int\phi\,m_\gamma$, and $\pi_tm_\gamma=\gamma f+(\vartheta-\gamma)g$,
$(1-\pi_t)m_\gamma=(1-\vartheta)g$, so
\[
  \int\phi\,m_\gamma=2(1-\vartheta)\Bigl\{\gamma\int\frac{fg}{m_\gamma}+(\vartheta-\gamma)\int\frac{g^{2}}{m_\gamma}\Bigr\}.
\]
By \eqref{eq:ceiling} $\int fg/m_\gamma=1-D_n$, and $\gamma\int fg/m_\gamma+(1-\gamma)\int g^{2}/m_\gamma=\int g=1$
gives $\int g^{2}/m_\gamma=\{1-\gamma(1-D_n)\}/(1-\gamma)$. Substituting,
\[
  \int\phi\,m_\gamma=2\vartheta(1-\vartheta)\Bigl\{1-D_n\frac{\gamma(1-\vartheta)}{\vartheta(1-\gamma)}\Bigr\}
  =2\vartheta(1-\vartheta)\{1-\varpi_n(\vartheta)\},
\]
since $\gamma(1-\vartheta)/\{\vartheta(1-\gamma)\}=e^{-\{s(\vartheta)-s(\gamma)\}}$. As $e_n(t)=2n\vartheta(1-\vartheta)$
this is (i); $\vartheta\le\gamma$ follows by reversal symmetry.

For \eqref{eq:puritydecomp}, $\phi$ is a quadratic in $\pi$ with coefficients bounded uniformly in $t$
by \eqref{eq:affine}, so
\[
  \sup_t|\mathcal V_n(t)-\E\mathcal V_n(t)|\le C\Bigl\{\Bigl|\sum_i(\pi-\E\pi)(\Xvec_i)\Bigr|
  +\Bigl|\sum_i(\pi^{2}-\E\pi^{2})(\Xvec_i)\Bigr|\Bigr\}=O_{\pr}(\sqrt n).
\]
By (iii) with $\varepsilon=4(\log n/n)^{1/2}$ and a union bound over $n$ splits,
$\max_t|\mathcal E_n(t)|=O_{\pr}\{(n\log n)^{1/2}\}$. Divide $C_n(t)=\mathcal V_n(t)+\mathcal R_n(t)+\mathcal E_n(t)$ by
$e_n(t)\ge2\delta(1-\delta)n$ and use $\Pi_n(t)=1-C_n(t)/e_n(t)$.
\end{proof}

\paragraph{The roughness} An edge contributes only if its ends have different mixing proportions. In
fixed dimension most edges are short, so this is rare.

\begin{applem}[Roughness]
\label{lem:rough}
Let the path satisfy \eqref{eq:Lbound} with constant $C_{\mathrm{LE}}$.
\begin{enumerate}
\item[(i)] For every $R>0$, $\lambda\in(0,2R]$ and function $u:\Real^{d}\to[0,1]$ with modulus of
continuity $\omega_u$,
\[
  \mathcal R_n\le6\sum_{i=1}^{n}(\pi-u)^{2}(\Xvec_i)+3n\,\omega_u(\lambda)^{2}
  +3C_{\mathrm{LE}}(R/\lambda)^{d}+6\,\#\{i:\|\Xvec_i\|>R\}.
\]
\item[(ii)] If $d$, $\Fdist$ and $\Gdist$ are fixed and $\Gamma\subset(0,1)$ is a compact interval,
then $\sup_{\tau/n\in\Gamma}\pr(\mathcal R_n>\varepsilon n)\to0$ for every $\varepsilon>0$.
\item[(iii)] If $\pi$ is $\kappa$-Lipschitz on $\{\|\xvec\|\le R\}$, then
$\mathcal R_n\le C_d\kappa^{2}R^{2}n\varrho_n(d)+4\#\{i:\|\Xvec_i\|>R\}$, with $\varrho_n$ as in
Assumption \ref{asm:small} and $C_d$ depending only on $d$ and $C_{\mathrm{LE}}$.
\end{enumerate}
\end{applem}

\begin{proof}
For (i), for each edge $\mathbf{ab}$,
\[
  \{\pi(\mathbf a)-\pi(\mathbf b)\}^{2}\le3(\pi-u)^{2}(\mathbf a)+3\{u(\mathbf a)-u(\mathbf b)\}^{2}+3(\pi-u)^{2}(\mathbf b).
\]
Each vertex lies on at most two edges, so the outer terms sum to at most $6\sum_i(\pi-u)^{2}(\Xvec_i)$.
The middle term is at most $\omega_u(\lambda)^{2}$ if $\|\mathbf a-\mathbf b\|<\lambda$ and at most $1$
otherwise, and by \eqref{eq:Lbound} with $\zvec_0=\mathbf 0$ at most
$C_{\mathrm{LE}}(R/\lambda)^{d}+2\#\{i:\|\Xvec_i\|>R\}$ edges have length at least $\lambda$.

For (ii), write $\pi_\gamma=\gamma f/m_\gamma$, so $\pi=\pi_{\tau/n}$, and
$\bar p_R=\Fdist(\|\Xvec\|>R)+\Gdist(\|\Xvec\|>R)$. Fix $\eta>0$ and a finite $\eta$-net $\{\gamma_0\}$ of
$\Gamma$; by \eqref{eq:mixlip}, $|\pi_\gamma-\pi_{\gamma_0}|\le C_\Gamma\eta$ for $|\gamma-\gamma_0|\le\eta$. Since
continuous functions with compact support are dense in $L^{2}(m_{\gamma_0})$, pick uniformly
continuous $u_{\gamma_0}:\Real^{d}\to[0,1]$ with $\int(\pi_{\gamma_0}-u_{\gamma_0})^{2}m_{\gamma_0}<\eta$. With
$\gamma_0$ nearest to $\tau/n$, $u=u_{\gamma_0}$, and $|m_{\tau/n}-m_{\gamma_0}|\le\eta(f+g)$,
\[
  (\pi-u)^{2}\le2C_\Gamma^{2}\eta^{2}+2(\pi_{\gamma_0}-u)^{2},\qquad
  \E\sum_i(\pi_{\gamma_0}-u)^{2}(\Xvec_i)=n\int(\pi_{\gamma_0}-u)^{2}m_{\tau/n}\le3n\eta .
\]
Taking expectations in (i),
\[
  \frac{\E\mathcal R_n}n\le12C_\Gamma^{2}\eta^{2}+36\eta+3\max_{\gamma_0}\omega_{u_{\gamma_0}}(\lambda)^{2}
  +\frac{3C_{\mathrm{LE}}(R/\lambda)^{d}}n+6\bar p_R .
\]
Choose $R$ with $\bar p_R\le\eta$, then $\lambda$ with $\max_{\gamma_0}\omega_{u_{\gamma_0}}(\lambda)^{2}\le\eta$. For
large $n$ the bound is $O(\eta)$ uniformly over $\tau/n\in\Gamma$, and Markov's inequality gives (ii).

For (iii), let $N_R=\#\{i:\|\Xvec_i\|>R\}$ and $B_R=\{\|\xvec\|\le R\}$. Edges leaving $B_R$ number at
most $2N_R$ and contribute at most one each; an edge $e\subset B_R$ contributes at most
$\min(1,\kappa^{2}\|e\|^{2})$. Writing $\min(1,\kappa^{2}\ell^{2})=\int_0^{\ell\wedge\kappa^{-1}}2\kappa^{2}\lambda\,d\lambda$ for an edge of
length $\ell$ and using \eqref{eq:Lbound}, with $N(\lambda)\le\min\{n,C_{\mathrm{LE}}(R/\lambda)^{d}\}+2N_R$,
\[
  \sum_{e\subset B_R}\min(1,\kappa^{2}\|e\|^{2})\le\int_0^{2R}2\kappa^{2}\lambda\min\Bigl\{n,C_{\mathrm{LE}}\Bigl(\frac R\lambda\Bigr)^{d}\Bigr\}d\lambda+2N_R .
\]
Splitting at $\lambda_0=R(C_{\mathrm{LE}}/n)^{1/d}$, the integral is
\[
  \kappa^{2}n\lambda_0^{2}+2\kappa^{2}C_{\mathrm{LE}}R^{d}\int_{\lambda_0}^{2R}\lambda^{1-d}d\lambda
  =\begin{cases}O(\kappa^{2}R^{2}), & d=1,\\ O(\kappa^{2}R^{2}\log n), & d=2,\\ O(\kappa^{2}R^{2}n^{1-2/d}), & d\ge3,\end{cases}
\]
that is, $C_d\kappa^{2}R^{2}n\varrho_n(d)$.
\end{proof}

\paragraph{The purity curve}

\begin{appprop}[Purity curve]
\label{prop:curve}
Under Assumption \ref{asm:tail}, if $\Fdist\neq\Gdist$, $\tau/n\to\gamma\in(\delta,1-\delta)$
and the path is admissible, then
\begin{equation}
\label{eq:unif}
  \sup_{\vartheta\in[\delta,1-\delta]}
  \Bigl|\frac{W_n(\vartheta)}{\sqrt n}-\mathfrak w(\vartheta;\gamma)\Bigr|\pconv0,
  \qquad
  \sup_{\vartheta\in[\delta,1-\delta]}
  \bigl|\Pi_n(\lfloor n\vartheta\rfloor)-\varpi(\vartheta;\gamma)\bigr|\pconv0,
\end{equation}
and in particular the purity at the change-point converges to the depth,
\begin{equation}
\label{eq:depth}
  \Pi_n\pconv D>0 .
\end{equation}
Moreover $\hat\gamma_n\pconv\gamma$, and the exact $p$-value satisfies $\hat p_n\pconv0$.
\end{appprop}

\begin{proof}
By Lemma \ref{lem:decomp} and $e_n(t)\ge2\delta(1-\delta)n$ on $\mathcal T_\delta$,
\[
  \sup_{t\in\mathcal T_\delta}|\Pi_n(t)-\varpi_n(t/n)|\le\frac{\mathcal R_n}{2\delta(1-\delta)n}+o_{\pr}(1)=o_\pr(1),
\]
by Lemma \ref{lem:rough}(ii), since admissible paths satisfy \eqref{eq:Lbound}. By dominated
convergence ($fg/m_\gamma\le\min(f,g)/\min(\gamma,1-\gamma)$), $\gamma\mapsto D_\gamma$ is continuous, so
$\varpi_n\to\varpi(\cdot\,;\gamma)$ uniformly. This is the second part of \eqref{eq:unif}; at $t=\tau$ it
is \eqref{eq:depth}, and $D>0$ by Proposition \ref{prop:depth}. By Lemma \ref{lem:purity}(i),
$W_n(\vartheta)/\sqrt n=-\Pi_n(\lfloor n\vartheta\rfloor)\{1+O(n^{-1})\}$ and $\mathfrak w=-\varpi$, which is the first
part.

Let $G_n=W_n/\sqrt n$ and $\mathfrak w=\mathfrak w(\cdot\,;\gamma)$. By \eqref{eq:factor}, $\mathfrak w$ decreases strictly on
$[\delta,\gamma]$, increases strictly on $[\gamma,1-\delta]$, and $\mathfrak w(\gamma)=-D$. For $t\in\mathcal T_\delta$,
$t/n\in(\delta,1-\delta)$ and $Z_n(t)=\sqrt nG_n(t/n)$; for large $n$, $t_\gamma=\lfloor n\gamma\rfloor\in
\mathcal T_\delta$ and $G_n(t_\gamma/n)=G_n(\gamma)$. Fix $\varepsilon>0$ with
$[\gamma-\varepsilon,\gamma+\varepsilon]\subset(\delta,1-\delta)$ and
\[
  \mathfrak d(\varepsilon)=\min\{\mathfrak w(\gamma-\varepsilon),\mathfrak w(\gamma+\varepsilon)\}-\mathfrak w(\gamma)>0 .
\]
On the event $\sup_\vartheta|G_n-\mathfrak w|<\mathfrak d(\varepsilon)/2$, whose probability tends to one, every
$|\vartheta-\gamma|\ge\varepsilon$ has
\[
  G_n(\vartheta)>\mathfrak w(\vartheta)-\tfrac12\mathfrak d(\varepsilon)\ge \mathfrak w(\gamma)+\tfrac12\mathfrak d(\varepsilon)>G_n(\gamma),
\]
so every minimiser of $Z_n$ over $\mathcal T_\delta$ satisfies $|\hat\gamma_n-\gamma|<\varepsilon$. On
$\sup_\vartheta|G_n-\mathfrak w|<D/2$, $\Tdel\le\sqrt nG_n(\gamma)<-\sqrt nD/2$, and Lemma \ref{lem:thresh} gives
$\hat p_n\le n\exp(-c^{\ast}_\delta nD^{2}/4)\to0$.
\end{proof}

\paragraph{A lower bound}

\begin{applem}[Two-point lower bound]
\label{lem:lecam}
Let $\Fdist\neq\Gdist$ be fixed and $\tau_0+2r+1\le n-1$. For every estimator $\tilde\tau$,
\[
  \max_{\tau\in\{\tau_0,\ \tau_0+2r+1\}}\pr_\tau\bigl(|\tilde\tau-\tau|>r\bigr)
  \ge\frac14\Bigl(\int\sqrt{fg}\Bigr)^{4r+2}.
\]
\end{applem}

\begin{proof}
Let $P_0,P_1$ be the laws with change-points $\tau_0$ and $\tau_0+2r+1$. They differ only in the
$2r+1$ observations $\tau_0+1,\ldots,\tau_0+2r+1$, which are $\Gdist$ under $P_0$ and $\Fdist$ under
$P_1$. The events $A=\{|\tilde\tau-\tau_0|\le r\}$ and $B=\{|\tilde\tau-\tau_0-2r-1|\le r\}$ are disjoint,
so
\[
  P_0(A^{c})+P_1(B^{c})\ge1-\mathrm{TV}(P_0,P_1)\ge\tfrac12\Bigl(\int\sqrt{p_0p_1}\Bigr)^{2}
  =\tfrac12\Bigl(\int\sqrt{fg}\Bigr)^{2(2r+1)},
\]
by \citet[Lemma 2.3]{tsybakov2009} and multiplicativity of the Bhattacharyya coefficient. The larger
error is at least half of the left side.
\end{proof}

\begin{proof}[\textbf{Proof of Theorem \ref{thm:fixed}, parts (a) to (c)}]
For (a), $\hat p_n\pconv0$ by Proposition \ref{prop:curve}.

For (b), let $\mathcal B_{\infty,r}(q)=2\sum_{k>r}\exp[-(2qk-2)_+^{2}/(8k)]$. Each term of
$\mathcal B_{n,r}(q)$ is non-increasing in $q$, so for $q_0\in(0,D)$, \eqref{eq:locbound} gives
\[
  \pr\bigl(|\hat\tau_n-\tau|>r\bigr)\le\mathcal B_{n,r}(q_0)+\pr(\Pi_n<q_0),
\]
and $\pr(\Pi_n<q_0)\to0$ by \eqref{eq:depth}. As $m_\pm\to\infty$, the $k$th term of
$\mathcal B_{n,r}(q_0)$ tends to $\exp\{-(2q_0k-2)_+^{2}/(8k)\}$; terms with $4/q_0\le k\le m_\pm/2$ are at
most $e^{-q_0^{2}k/32}$, and those with $k>m_\pm/2$ sum to at most $ne^{-q_0^{2}\delta n/32}\to0$, as in
the proof of \eqref{eq:Bsimple}. By dominated convergence,
$\limsup_n\mathcal B_{n,r}(q_0)\le\mathcal B_{\infty,r}(q_0)$, and letting $q_0\uparrow D$ (the series
converges uniformly on compacts of $(0,1]$),
\[
  \limsup_n\pr\bigl(|\hat\tau_n-\tau|>r\bigr)\le\mathcal B_{\infty,r}(D).
\]
For $k\ge2/D$, $2Dk-2\ge Dk$, so for $r\ge2/D$
\[
  \mathcal B_{\infty,r}(D)\le2\sum_{k>r}e^{-D^{2}k/8}\le2\Bigl(1+\frac8{D^{2}}\Bigr)e^{-D^{2}r/8}\to0
  \qquad(r\to\infty),
\]
which is $\hat\tau_n-\tau=O_{\pr}(1)$.

For (c), apply Lemma \ref{lem:lecam} with $\tau_0=\lfloor n\gamma\rfloor$. One of $\tau_0$, $\tau_0+2r+1$
has $\pr(|\tilde\tau-\tau|>r)\ge\frac14(\int\sqrt{fg})^{4r+2}$, which is positive unless $fg=0$ a.e.
\end{proof}

\section{High dimension}
\label{app:part5}

This part proves idea (III) for 2-optimal paths and Theorem \ref{thm:high}. In all three regimes the route is
the same: distances concentrate around three band values (Lemma \ref{lem:bands}); then a 2-optimal path visits
the groups in at most three blocks (Lemma \ref{lem:exchange}); and three blocks give exact recovery
(Proposition \ref{prop:highpurity}). The same route, with the greedy block lemma (Lemma \ref{lem:greedyblock})
in place of the exchange lemma, gives Theorem \ref{thm:greedy} for the Kruskal-type path in Appendix
\ref{app:greedy}.

\paragraph{Bands} For Proposition \ref{prop:hdgrow} we use the finite-$d$ versions of
\eqref{eq:abc},
\begin{equation}
\label{eq:abcn}
  \mathfrak a_n^{2}=\tfrac{2}{d_n}\tr(\sigvec_1),\quad
  \mathfrak b_n^{2}=\tfrac{2}{d_n}\tr(\sigvec_2),\quad
  \mathfrak c_n^{2}=\tfrac{1}{d_n}\bigl(\tr\sigvec_1+\tr\sigvec_2+\|\muvec_1-\muvec_2\|^{2}\bigr),
\end{equation}
$g_{\ast,n}=2\mathfrak c_n-\mathfrak a_n-\mathfrak b_n$, and
$\Lambda_n=\max_{i<j}|d_n^{-1/2}\|\Xvec_i-\Xvec_j\|-\theta_{ij}|$, where $\theta_{ij}$ is
$\mathfrak a_n$, $\mathfrak b_n$ or $\mathfrak c_n$ according to the pair. The gaps $g_1=\mathfrak c_n-\mathfrak a_n$,
$g_2=\mathfrak c_n-\mathfrak b_n$, $g_\ast=g_1+g_2$ are computed from these. By Assumption
\ref{asm:limits} they converge to the gaps of Section \ref{sec:hdlss}, with limiting $g_\ast>0$, so
constants depending on them can be chosen free of $n$. For part (b) we use raw distances, with bands
$\omega_a^{2}=\omega_b^{2}=2\tr\sigvec$ within groups and $\omega_c^{2}=2\tr\sigvec+\|\thetavec\|^{2}$ across.

\begin{applem}[Concentration of distances]
\label{lem:bands}\label{lem:hw}\label{lem:snr}
\begin{enumerate}
\item[(i)] \emph{$n$ fixed.} Under Assumptions \ref{asm:moments} to \ref{asm:wd}, as $d\to\infty$,
$d^{-1}\|\Xvec_i-\Xvec_j\|^{2}$ converges in probability to $2\sigma_1^{2}=\mathfrak a^{2}$,
$\sigma_1^{2}+\sigma_2^{2}+\mu^{2}=\mathfrak c^{2}$ or $2\sigma_2^{2}=\mathfrak b^{2}$, according as $i,j\le\tau$,
$i\le\tau<j$ or $\tau<i,j$, simultaneously over the pairs.
\item[(ii)] \emph{$n$ growing.} Under Assumptions \ref{asm:limits} and \ref{asm:subg} there is
$c>0$, depending only on $C_{\mathrm{sg}}$ and the limits in Assumption \ref{asm:limits}, such that for
every $\epsilon\in(0,1]$, $n\ge2$ and all large $d$,
\[
  \pr\Bigl[\max_{i<j}\bigl|d_n^{-1}\|\Xvec_i-\Xvec_j\|^{2}
  -d_n^{-1}\E\|\Xvec_i-\Xvec_j\|^{2}\bigr|>\epsilon\Bigr]\le4\binom n2e^{-c\,r_n\epsilon^{2}} .
\]
In particular, if $r_n/\log n\to\infty$, then $\Lambda_n=O_{\pr}\{(\log n/r_n)^{1/2}\}$.
\item[(iii)] \emph{Signal-to-noise scale.} Let Assumption \ref{asm:subg} hold with
$\sigvec_1=\sigvec_2=\sigvec$, let $g_1=\omega_c-\omega_a$, let $\omega_{ij}$ be the band of the pair
$(i,j)$, and let $\mathrm{SNR}_n$ be as in \eqref{eq:snr}. There is $c>0$, depending only on
$C_{\mathrm{sg}}$, such that for every $n\ge2$, $d$ and integer $k\ge1$,
\[
  \pr\Bigl\{\max_{i<j}\bigl|\|\Xvec_i-\Xvec_j\|-\omega_{ij}\bigr|\ge\frac{g_1}{2k}\Bigr\}
  \le2n^{2}\exp\bigl(-c\,k^{-4}\,\mathrm{SNR}_n\bigr).
\]
\end{enumerate}
\end{applem}

\begin{proof}
For (i), fix $i<j$ and let $W_q=X_i^{(q)}-X_j^{(q)}$, so $d^{-1}\|\Xvec_i-\Xvec_j\|^{2}=d^{-1}\sum_qW_q^{2}$.
By independence,
\[
  \frac1d\E\|\Xvec_i-\Xvec_j\|^{2}
  =\frac1d\tr(\sigvec_i)+\frac1d\tr(\sigvec_j)+\frac1d\|\muvec_i-\muvec_j\|^{2},
\]
with $(\muvec_i,\sigvec_i)$ the mean and dispersion of the group of $i$, and this tends to the stated
limit by Assumption \ref{asm:limits}. By Assumption \ref{asm:moments}, $\Var(W_q^{2})\le C$, so
\[
  \Var\Bigl(\frac1d\sum_qW_q^{2}\Bigr)\le\frac Cd+\frac C{d^{2}}\sum_{q\ne r}|\Corr(W_q^{2},W_r^{2})|=o(1)
\]
by Assumption \ref{asm:wd} (this is where absolute values are needed; see Remark \ref{rem:signedwd}).
Chebyshev's inequality and a union bound over the $\binom n2$ pairs give (i).

For (ii), fix $i<j$, $\Lamvec=\Lamvec_{ij}$ and $\boldsymbol\Delta=\muvec_{\mathfrak g(i)}-\muvec_{\mathfrak g(j)}$. Under
Assumption \ref{asm:subg},
\[
  \Xvec_i-\Xvec_j=\boldsymbol\Delta+\mathbf A\mathbf W,\qquad
  \mathbf W=\begin{pmatrix}\Zvec_i\\ \Zvec_j\end{pmatrix},\qquad
  \mathbf A=\bigl[\sigvec_{\mathfrak g(i)}^{1/2}\ \ -\sigvec_{\mathfrak g(j)}^{1/2}\bigr],\qquad
  \mathbf A\mathbf A^{\top}=\Lamvec,
\]
with $\mathbf W$ having independent, centred, unit-variance coordinates of sub-Gaussian norm at most
$C_{\mathrm{sg}}$. With $\mathbf B=\mathbf A^{\top}\mathbf A$, which has the same non-zero eigenvalues as $\Lamvec$,
\[
  \|\Xvec_i-\Xvec_j\|^{2}-\E\|\Xvec_i-\Xvec_j\|^{2}=Q+\ell,\qquad
  Q=\mathbf W^{\top}\mathbf B\mathbf W-\E\mathbf W^{\top}\mathbf B\mathbf W,\quad
  \ell=2\boldsymbol\Delta^{\top}\mathbf A\mathbf W .
\]
By Hanson--Wright \citep[Thm.~1.1]{rudelson2013}, and since $\ell$ is sub-Gaussian with
$\|\ell\|_{\psi_2}^{2}\le CC_{\mathrm{sg}}^{2}\|\Lamvec\|_{\mathrm{op}}\|\boldsymbol\Delta\|^{2}$ and
$\|\boldsymbol\Delta\|^{2}=O(d)$,
\begin{gather*}
  \pr(|Q|>s)\le2\exp\Bigl[-c_0\min\Bigl\{\frac{s^{2}}{C_{\mathrm{sg}}^{4}\|\Lamvec\|_F^{2}},
  \frac{s}{C_{\mathrm{sg}}^{2}\|\Lamvec\|_{\mathrm{op}}}\Bigr\}\Bigr],\\
  \pr(|\ell|>s)\le2\exp\Bigl\{-\frac{c_0s^{2}}{C_{\mathrm{sg}}^{2}\|\Lamvec\|_{\mathrm{op}}d}\Bigr\}.
\end{gather*}
Take $s=d\epsilon/2$. By Assumption \ref{asm:limits}, $c_\Lambda d\le\tr\Lamvec\le c_\Lambda^{-1}d$ for some
$c_\Lambda>0$. Let $\mathfrak r=\tr\Lamvec/\|\Lamvec\|_{\mathrm{op}}\ge r_n$ (by \eqref{eq:rn}); then
$\|\Lamvec\|_F^{2}\le\|\Lamvec\|_{\mathrm{op}}\tr\Lamvec=(\tr\Lamvec)^{2}/\mathfrak r$, and, using $\epsilon\le1$,
\begin{gather*}
  \frac{s^{2}}{C_{\mathrm{sg}}^{4}\|\Lamvec\|_F^{2}}\ge\frac{c_\Lambda^{2}\epsilon^{2}\mathfrak r}{4C_{\mathrm{sg}}^{4}},\qquad
  \frac{s^{2}}{C_{\mathrm{sg}}^{2}\|\Lamvec\|_{\mathrm{op}}d}\ge\frac{c_\Lambda\epsilon^{2}\mathfrak r}{4C_{\mathrm{sg}}^{2}},\\
  \frac{s}{C_{\mathrm{sg}}^{2}\|\Lamvec\|_{\mathrm{op}}}=\frac{d\epsilon\mathfrak r}{2C_{\mathrm{sg}}^{2}\tr\Lamvec}
  \ge\frac{c_\Lambda\epsilon^{2}\mathfrak r}{2C_{\mathrm{sg}}^{2}}.
\end{gather*}
So $\pr(|Q+\ell|>d\epsilon)\le4e^{-c\epsilon^{2}r_n}$ for each pair, and a union bound gives the
inequality. With $\epsilon=A(\log n/r_n)^{1/2}\le1$ the bound is $\le2n^{2-cA^{2}}\to0$ for large $A$.
Finally, with $x=d_n^{-1/2}\|\Xvec_i-\Xvec_j\|$, $\theta=\theta_{ij}$, and $\theta^{2}=d_n^{-1}\E\|\Xvec_i-\Xvec_j\|^{2}$ by
\eqref{eq:abcn},
\[
  |x-\theta|=\frac{|x^{2}-\theta^{2}|}{x+\theta}\le\frac{|x^{2}-\theta^{2}|}{\mathfrak m},\qquad
  \mathfrak m=\inf_{n\ge n_0}\min(\mathfrak a_n,\mathfrak b_n,\mathfrak c_n)>0,
\]
so $\Lambda_n=O_{\pr}\{(\log n/r_n)^{1/2}\}$.

For (iii), let $T=\omega_a^{2}=2\tr\sigvec$ and $x=\|\thetavec\|^{2}/T$, so $\omega_c^{2}=T(1+x)$ and
$g_1=T^{1/2}\{(1+x)^{1/2}-1\}$. For $u,\omega\ge0$, $|u-\omega|\le|u^{2}-\omega^{2}|/\omega$ and
$|u-\omega|\le|u^{2}-\omega^{2}|^{1/2}$. We claim
\begin{equation}
\label{eq:sqtodist}
  \bigl|\|\Wvec\|^{2}-\omega^{2}\bigr|\le\frac{\|\thetavec\|^{2}}{25k^{2}},\ \ \omega\in\{\omega_a,\omega_c\}
  \quad\Longrightarrow\quad\bigl|\|\Wvec\|-\omega\bigr|<\frac{g_1}{2k}.
\end{equation}
If $x\le1$, $(1+x)^{1/2}-1\ge x/(1+\sqrt2)$, and the first inequality with $\omega\ge T^{1/2}$ gives
\[
  \bigl|\|\Wvec\|-\omega\bigr|\le\frac{T^{1/2}x}{25k^{2}}<\frac{T^{1/2}x}{2(1+\sqrt2)k}\le\frac{g_1}{2k}.
\]
If $x>1$, $(1+x)^{1/2}-1\ge x^{1/2}/(1+\sqrt2)$, and the second inequality gives
\[
  \bigl|\|\Wvec\|-\omega\bigr|\le\frac{T^{1/2}x^{1/2}}{5k}<\frac{T^{1/2}x^{1/2}}{2(1+\sqrt2)k}\le\frac{g_1}{2k},
\]
as $2(1+\sqrt2)<5$. Now fix a pair, $\Wvec=\Xvec_i-\Xvec_j=\mvec+\sigvec^{1/2}\mathbf V$, $\mvec\in\{\mathbf 0,\pm\thetavec\}$,
$\mathbf V=\Zvec_i-\Zvec_j$, with independent centred coordinates of variance two and sub-Gaussian norm at
most $CC_{\mathrm{sg}}$. Then $\|\Wvec\|^{2}-\omega_{ij}^{2}=Q+\ell$, $Q=\mathbf V^{\top}\sigvec\mathbf V-2\tr\sigvec$,
$\ell=2\mvec^{\top}\sigvec^{1/2}\mathbf V$. With $\lambda=1/(25k^{2})\le1$, Hanson--Wright and the
sub-Gaussian bound $\|\ell\|_{\psi_2}^{2}\le CC_{\mathrm{sg}}^{2}\|\sigvec\|_{\mathrm{op}}\|\thetavec\|^{2}$ give
\begin{gather*}
  \pr\bigl(|Q|>\tfrac\lambda2\|\thetavec\|^{2}\bigr)\le2e^{-c_0\min\{\lambda^{2}\|\thetavec\|^{4}/\|\sigvec\|_F^{2},\,
  \lambda\|\thetavec\|^{2}/\|\sigvec\|_{\mathrm{op}}\}},\\
  \pr\bigl(|\ell|>\tfrac\lambda2\|\thetavec\|^{2}\bigr)\le2e^{-c_0\lambda^{2}\|\thetavec\|^{2}/\|\sigvec\|_{\mathrm{op}}},
\end{gather*}
both at most $2e^{-c_0\lambda^{2}\mathrm{SNR}_n}$. A union bound over $\binom n2\le n^{2}/2$ pairs and
\eqref{eq:sqtodist} give the claim with $c=c_0/625$.
\end{proof}

\paragraph{The exchange lemma} The next lemma is deterministic: one configuration whose distances lie
near three band values, at any scale.

\begin{applem}[Exchange lemma]
\label{lem:exchange}
Call the observations $1,\ldots,\tau$ group $1$ and $\tau+1,\ldots,n$ group $2$;
let $r=R_n(\tau)$ be the number of maximal runs of same-group vertices along a path;
and let
\begin{gather*}
  \mathfrak a=\sqrt2\,\sigma_1,\quad \mathfrak b=\sqrt2\,\sigma_2,\quad
  \mathfrak c=\sqrt{\sigma_1^{2}+\sigma_2^{2}+\mu^{2}},\\
  g_1=\mathfrak c-\mathfrak a,\quad g_2=\mathfrak c-\mathfrak b,\quad
  g_\ast=g_1+g_2\ge0 .
\end{gather*}
Three patterns for $\Svec$ will recur: the \emph{2-block pattern}, in which the
two groups each form a single block; and, for $\iota\in\{1,2\}$, the
\emph{3-block($\iota$) pattern}, in which group $\iota$ occupies the two
end blocks and the other group the single interior block.

Let $\Svec$ be a 2-optimal Hamiltonian path (Definition \ref{def:paths}), for instance a shortest one, and suppose that every pairwise
distance is within a common tolerance $\varsigma$ of its limit in Lemma
\ref{lem:bands}(i), that is
\[
  \bigl|d^{-1/2}\|\Xvec_i-\Xvec_j\|-\theta_{ij}\bigr|\le\varsigma
  \quad\text{for all }i<j, \qquad
  \theta_{ij}=
  \begin{cases}
    \mathfrak a, & i,j\le\tau\ \text{(both group 1)},\\
    \mathfrak b, & \tau<i,j\ \text{(both group 2)},\\
    \mathfrak c, & i\le\tau<j\ \text{(across groups)}.
  \end{cases}
\]
\begin{enumerate}
\item[(a)] If $\varsigma<g_\ast/4$, no pattern with $4$ or more blocks is 2-optimal, so
$r\le3$.
\item[(b)] If $g_1>0$ and $\varsigma<g_1/2$, the 3-block($1$) pattern is not 2-optimal.
If instead $g_1<0$ and $\varsigma<|g_1|/2$, the 2-block pattern is not 2-optimal.
\item[(c)] The same statement with the roles of $g_1$ and group $1$ replaced by
$g_2$ and group $2$.
\end{enumerate}
Consequently, take
$\varsigma_0=\tfrac14\min\bigl(\{g_\ast\}\cup\{2|g_1|:g_1\ne0\}\cup\{2|g_2|:g_2\ne0\}\bigr)$
(only the applicable thresholds among $2|g_1|,2|g_2|$ enter the minimum; if
$g_1=0$, say, part (b) imposes no constraint and that term is simply omitted).
If $\varsigma<\varsigma_0$, then: $r=2$ when $\mu^{2}>|\sigma_1^{2}-\sigma_2^{2}|$; $r=3$,
with the group of smaller limiting scale ($\sigma_1^2$ or $\sigma_2^2$, whichever
is smaller) occupying the interior block, when $|\sigma_1^{2}-\sigma_2^{2}|>\mu^{2}$;
and $r\in\{2,3\}$, undetermined, in the boundary case
$|\sigma_1^{2}-\sigma_2^{2}|=\mu^{2}$.
Finally, (d) $g_\ast\ge0$, with equality if and only if $\mu^{2}=0$ and $\sigma_1^{2}=\sigma_2^{2}$.
\end{applem}

\begin{proof}
After division by $\sqrt d$, within-group edges have length about $\mathfrak a$ or $\mathfrak b$ and
across edges about $\mathfrak c$. Each move below reverses a contiguous segment of $\Svec$ (a cyclic
rotation is a reversal read backwards), giving a competitor $\Svec'$ that differs from $\Svec$ in at
most two edges. All other lengths cancel in $\mathcal L(\Svec')-\mathcal L(\Svec)$, so one tolerance $\varsigma$
suffices whatever $r$ is. Let $B_1,\ldots,B_r$ be the maximal runs along $\Svec$ and $\ell(B_k)$ their
labels, which alternate.

For (a), let $r\ge4$ and, by symmetry, $\ell(B_1)=\ell(B_3)=1$. Let $i$ and $j$ be the positions of the
last vertices of $B_1$ and $B_3$; then $i+1<j<n$. Reversing $v_{i+1},\ldots,v_j$ replaces the across
edges $(v_i,v_{i+1}),(v_j,v_{j+1})$ by $(v_i,v_j)$ (group $1$) and $(v_{i+1},v_{j+1})$ (group $2$), so
\[
  d^{-1/2}\{\mathcal L(\Svec')-\mathcal L(\Svec)\}
  \le(\mathfrak a+\varsigma)+(\mathfrak b+\varsigma)-2(\mathfrak c-\varsigma)
  =-g_\ast+4\varsigma<0,
\]
contradicting 2-optimality. Hence $r\le3$.

For (b) and (c) we use two one-edge moves. First let $r=3$ with $\ell(B_1)=\ell(B_3)=\iota$ and $i$ the
last position of $B_1$. Reversing $v_{i+1},\ldots,v_n$ replaces the across edge $(v_i,v_{i+1})$ by
$(v_i,v_n)$ within group $\iota$:
\[
  d^{-1/2}\{\mathcal L(\Svec')-\mathcal L(\Svec)\}\le-g_\iota+2\varsigma ,
\]
which is negative if $g_\iota>0$ and $\varsigma<g_\iota/2$; so the 3-block($\iota$) pattern is not 2-optimal.
Next let $r=2$, oriented so that the block containing $v_n$ belongs to a chosen group $\iota'$ (it has
at least two vertices as $\min(\tau,n-\tau)\ge2$). The rotation $\Svec'=(v_n,v_1,\ldots,v_{n-1})$
replaces the within edge $(v_{n-1},v_n)$ by the across edge $(v_n,v_1)$:
\[
  d^{-1/2}\{\mathcal L(\Svec')-\mathcal L(\Svec)\}\le g_{\iota'}+2\varsigma ,
\]
negative if $g_{\iota'}<0$ and $\varsigma<|g_{\iota'}|/2$; so the 2-block pattern is not 2-optimal.

Now let $\varsigma<\varsigma_0$. By (d), $g_1+g_2=g_\ast>0$, so $g_1,g_2$ are not both non-positive, and (a)
gives $r\in\{2,3\}$. If $g_1,g_2>0$, equivalently $\mu^{2}>|\sigma_1^{2}-\sigma_2^{2}|$, the first move
excludes both 3-block patterns: $r=2$. If $g_1>0>g_2$, equivalently $\sigma_2^{2}-\sigma_1^{2}>\mu^{2}$, the
first move excludes 3-block($1$) and the second (with $\iota'=2$) excludes the 2-block pattern, leaving
3-block($2$): $r=3$ with group $1$ interior. The case $g_2>0>g_1$ is symmetric, and if $g_1g_2=0$ only
(a) applies.

For (d), the arithmetic--quadratic mean inequality and $\mu^{2}\ge0$ give
\[
  \frac{\mathfrak a+\mathfrak b}{2}\le\Bigl(\frac{\mathfrak a^{2}+\mathfrak b^{2}}{2}\Bigr)^{1/2}
  =(\sigma_1^{2}+\sigma_2^{2})^{1/2}\le(\sigma_1^{2}+\sigma_2^{2}+\mu^{2})^{1/2}=\mathfrak c,
\]
with equality in the first step iff $\sigma_1^{2}=\sigma_2^{2}$ and in the second iff $\mu^{2}=0$.
\end{proof}

\begin{remark}
\label{rem:exchange-economy}
Proposition \ref{prop:highpurity} uses only part (a), $\pr\{R_n(\tau)\in\{2,3\}\}\to1$; it treats
$R_n(\tau)=2$ and $3$ directly and branches on the interior group. Parts (b) and (c) give the sharper
Proposition \ref{prop:shape}.
\end{remark}

\begin{appprop}[Shape of the path]
\label{prop:shape}
Let $n$ be fixed with $\min(\tau,n-\tau)\ge2$, the path 2-optimal, and Assumptions
\ref{asm:moments} to \ref{asm:wd} hold with $g_\ast>0$. As $d\to\infty$, with probability
tending to one, the path visits all early observations in one block and all late ones in
another if the mean change dominates ($\mu^{2}>|\sigma_1^{2}-\sigma_2^{2}|$), and uses three
blocks, with the less spread group in the middle, if the scale change dominates. In both
cases $R_n(\tau)\le3$, so $\Pi_n\ge1-2/e_n(\tau)$.
\end{appprop}

\begin{proof}
Fix $\varsigma\in(0,\varsigma_0)$. By Lemma \ref{lem:bands}(i) and continuity of the square root on $(0,\infty)$,
$d^{-1/2}\|\Xvec_i-\Xvec_j\|\pconv\theta_{ij}$ for each of the finitely many pairs, so
\[
  \pr(\mathcal A_d)\to1,\qquad
  \mathcal A_d=\bigl\{|d^{-1/2}\|\Xvec_i-\Xvec_j\|-\theta_{ij}|\le\varsigma\ \text{for all }i<j\bigr\},
\]
and on $\mathcal A_d$ Lemma \ref{lem:exchange} applies.
\end{proof}

\paragraph{From few blocks to exact recovery} The high-purity counterpart of Theorem \ref{thm:loc}
holds for every $n$, $d$ and pair of distributions.

\begin{appprop}[Exact recovery at high purity]
\label{prop:highpurity}
Under the conditions of Theorem \ref{thm:loc}, let $\gamma\in(\delta,1-\delta)$ and
$\tau=\lfloor n\gamma\rfloor$. For every $r\ge0$ there are constants $C_r$ and $n_r$,
depending only on $(r,\gamma,\delta)$, such that for $n\ge n_r$
\[
  \pr\bigl(|\hat\tau_n-\tau|>r\bigr)\le C_r\,n^{-r-1}+\pr\{R_n(\tau)\ge4\}.
\]
\end{appprop}

\begin{proof}
By reversal symmetry let $\gamma\le1/2$, so $\tau\le n/2$. With two or three blocks at $\tau$, a wrong
split $t$ needs an equally small $R_n(t)$, which requires a very special placement of the indices
between $\tau$ and $t$; given the blocks these placements are uniform, hence unlikely.

A split $t\ne\tau$ is selected only if $Z_n(t)\le Z_n(\tau)$, that is,
$R_n(t)\le\mathcal R(t\mid\tau,R_n(\tau))$ (Appendix \ref{app:part1}). Let
$\mathcal A=\{t\in\mathcal T_\delta:t<\tau-r\}$, $\mathcal B=\{t\in\mathcal T_\delta:t>\tau+r\}$ and $n'=n-\tau$. As
$R_n(\tau)\ge2$,
\begin{equation}
\label{eq:decomp}
  \pr\bigl[|\hat\tau_n-\tau|>r\bigr]
  \le\sum_{C\in\{2,3\}}
  \pr\Bigl[\bigcup_{t\in\mathcal A\cup\mathcal B}\{R_n(t)\le\mathcal R(t\mid\tau,C)\}
  \cap\{R_n(\tau)=C\}\Bigr]+\pr\{R_n(\tau)\ge4\},
\end{equation}
and it suffices to bound each term of the sum by $C_r'n^{-r-1}$, with constants depending only on
$(r,\gamma,\delta)$. By Lemma \ref{lem:uniform}(ii), given the block shape $\xi$, each group is placed
uniformly on its own positions; all conditional probabilities below are of this kind, so $d$,
$(\Fdist,\Gdist)$ and the rule enter only through $\xi$.

We use one fact about binomial coefficients. For fixed $\bar\vartheta\in(\gamma,(1+\gamma)/2)$ and
$j\le\lfloor\bar\vartheta n\rfloor-\tau$,
\begin{equation}
\label{eq:binratio}
  \frac{\binom{n'}{j+1}^{-1}}{\binom{n'}{j}^{-1}}=\frac{j+1}{n'-j}\le\frac{\bar\vartheta n-\tau+1}{n-\bar\vartheta n}
  \to\frac{\bar\vartheta-\gamma}{1-\bar\vartheta}<1,
\end{equation}
so for large $n$ the ratio is at most $q_{\bar\vartheta}=\tfrac12\{1+(\bar\vartheta-\gamma)/(1-\bar\vartheta)\}<1$, and a
sum of such terms from $j=r+1$ is at most $(1-q_{\bar\vartheta})^{-1}$ times its first term.

Consider $R_n(\tau)=2$. For $t<\tau\le n/2$, $t(n-t)<\tau(n-\tau)$, so by Lemma \ref{lem:mono}(i) with
$k_0=2$,
\[
  Z_n(t)\ge\frac{2-E_n(t)}{V_n(t)^{1/2}}>\frac{2-E_n(\tau)}{V_n(\tau)^{1/2}}=Z_n(\tau),
\]
and $\mathcal A$ contributes nothing. By Lemma \ref{lem:mono}(iii) there is $\bar\vartheta\in(\gamma,(1+\gamma)/2)$
with $\mathcal R(t\mid\tau,2)\le2$ for $\tau\le t\le\lfloor\bar\vartheta n\rfloor$; let $\mathcal B_1$ be these $t$
in $\mathcal B$ and $\mathcal B_2=\mathcal B\setminus\mathcal B_1$. For $t\in\mathcal B_1$ we need $R_n(t)=2$, i.e.\
$\Xvec_{\tau+1},\ldots,\Xvec_t$ fill the $t-\tau$ positions of the second block next to the first, which
has conditional probability $\binom{n'}{t-\tau}^{-1}$. By \eqref{eq:binratio},
\begin{equation}
\label{eq:C2C}
  \pr\Bigl[\bigcup_{t\in\mathcal B_1}\{R_n(t)\le2\}\cap\{R_n(\tau)=2\}\Bigr]
  \le\sum_{j=r+1}^{\lfloor\bar\vartheta n\rfloor-\tau}\binom{n'}{j}^{-1}
  \le\frac{1}{(1-q_{\bar\vartheta})\binom{n'}{r+1}}=O(n^{-r-1}).
\end{equation}
For $t\in\mathcal B_2$, drop $\{R_n(\tau)=2\}$. Let $\Svec'$ be the sub-path on the second group;
deleting vertices does not increase runs, so $R_{\Svec'}(t-\tau)\le R_n(t)$, and
$\mathcal R(t\mid\tau,2)\le\bar R_{\gamma,2}$ by Lemma \ref{lem:mono}(iii). The second group is shuffled uniformly within its slots, so by
Lemma \ref{lem:uniform}(ii) the positions of $\Xvec_{\tau+1},\ldots,\Xvec_{\tau+u}$ form a uniform
$u$-subset. An arrangement with $R$ runs is fixed by its first label and $R-1$ of the $n'-1$ gaps, so
\begin{equation}
\label{eq:runpmf}
  \pr\{R_{\Svec'}(u)=R\}
  \le\frac{2\binom{n'-1}{R-1}}{\binom{n'}{u}}
  \le\frac{2\,n'^{\,R-1}}{\binom{n'}{u}} .
\end{equation}
On $\mathcal B_2-\tau$, $u/n'$ stays in a compact subset of $(0,1)$, and the entropy bound
$\binom{n'}{u}\ge2^{n'H(u/n')}/(n'+1)$ gives $\binom{n'}{u}\ge e^{c_0n'}/(n'+1)$. Summing
\eqref{eq:runpmf} over $R\le\bar R_{\gamma,2}$ and $u$ gives $O(n'^{\,\bar R_{\gamma,2}+2}e^{-c_0n'})$, smaller than
any power of $n$.

Consider $R_n(\tau)=3$. For $t<\tau$, Lemma \ref{lem:mono}(i) with $k_0=3$ gives
$\{3-E_n(t)\}/V_n(t)^{1/2}>Z_n(\tau)$, so a wrong selection needs $R_n(t)=2$. If group $1$ is interior this
is impossible, since $\Xvec_1,\ldots,\Xvec_t$ would fill $t$ contiguous positions at an end. Otherwise group
$1$ occupies the two end segments, and, given their sizes, $\Xvec_1,\ldots,\Xvec_t$ fill the $t$ outermost
positions of one end with probability at most $2\binom{\tau}{t}^{-1}=2\binom{\tau}{\tau-t}^{-1}$. With
$j=\tau-t$, the terms with $r+1\le j\le\tau/3$ decrease with ratio $(j+1)/(\tau-j)\le\frac12+O(n^{-1})$,
and for $\tau/3<j\le\tau-\lfloor n\delta\rfloor$ both $j,\tau-j\ge\min(\tau/3,n\delta)$, so
$\binom{\tau}{j}$ is exponentially large. Hence
\begin{equation}
\label{eq:C3A}
  \pr\Bigl[\bigcup_{t\in\mathcal A}\{R_n(t)=2\}\cap\{R_n(\tau)=3\}\Bigr]
  \le2\sum_{j=r+1}^{\tau-\lfloor n\delta\rfloor}\binom{\tau}{j}^{-1}
  =O(n^{-r-1}).
\end{equation}
For $t>\tau$, Lemma \ref{lem:mono}(iii) gives $\bar\vartheta'\in(\gamma,(1+\gamma)/2)$ with $\mathcal R(t\mid\tau,3)\le3$
on $\mathcal B_1'=\{t\in\mathcal B:t\le\lfloor\bar\vartheta'n\rfloor\}$. Fix such $t$, $u=t-\tau$, and call indices
$\le t$ \emph{marked} ($M$) and the rest unmarked ($N$). Each set of positions for
$\Xvec_{\tau+1},\ldots,\Xvec_t$ among the $n'$ second-group positions has probability $\binom{n'}{u}^{-1}$, so
we count sets giving at most three runs, i.e.\ label sequences $M^{\ast}N^{+}M^{\ast}$ or
$N^{+}M^{+}N^{+}$:
\[
\begin{array}{ll}
  \text{3-block}(1)\text{, form }M^{\ast}N^{+}M^{\ast}: & \text{unmarked stretch inside the interior block, }\le u+1\text{ sets};\\
  \text{3-block}(2)\text{, form }N^{+}M^{+}N^{+}: & \text{marked stretch contains the interior block, }\le u+1\text{ sets};\\
  \text{3-block}(2)\text{, form }M^{\ast}N^{+}M^{\ast}: & \text{unmarked stretch inside one end stretch, }\le2(u+1)\text{ sets}.
\end{array}
\]
So $\pr\{R_n(t)\le3\mid\xi\}\le3(u+1)\binom{n'}{u}^{-1}$ (enumeration shows the exact count is $u+1$). The
ratio of consecutive terms of $(j+1)\binom{n'}{j}^{-1}$ is $(j+2)/(n'-j)\le q_{\bar\vartheta'}$ in this range, so
\begin{equation}
\label{eq:C3E}
  \pr\Bigl[\bigcup_{t\in\mathcal B_1'}\{R_n(t)\le3\}\cap\{R_n(\tau)=3\}\Bigr]
  \le\sum_{j=r+1}^{\lfloor\bar\vartheta'n\rfloor-\tau}\frac{3(j+1)}{\binom{n'}{j}}
  \le\frac{3(r+2)}{(1-q_{\bar\vartheta'})\binom{n'}{r+1}}=O(n^{-r-1}).
\end{equation}
The range $t>\lfloor\bar\vartheta'n\rfloor$ is handled as $\mathcal B_2$, with $\bar R_{\gamma,3}$. Combining
\eqref{eq:C2C}--\eqref{eq:C3E} with \eqref{eq:decomp} completes the proof.
\end{proof}

\begin{applem}[Gaussian lower bound]
\label{lem:gausslb}
Let the $\Zvec_i$ be standard Gaussian, $n$ and $\tau$ fixed, $\|\sigvec\|_{\mathrm{op}}/\|\sigvec\|_F\to0$
and $\mathfrak m_d^{2}/\|\sigvec\|_F\to0$. For every test $\phi_d$ with $\E_{\muvec,\mathbf 0}\phi_d\le\alpha$
for all $\muvec$, even one that uses $\tau$ and $\sigvec$,
$\limsup_d\inf_{\|\thetavec\|\ge\mathfrak m_d}\E_{\mathbf 0,\thetavec}\phi_d\le\alpha$.
\end{applem}

\begin{proof}
Take $\muvec=\mathbf 0$ and the prior $\nu=N(\mathbf 0,\eta\sigvec^{2})$ on $\thetavec$, $\eta=2\mathfrak m_d^{2}/\|\sigvec\|_F^{2}$.
For independent $\thetavec,\thetavec'\sim\nu$,
$\chi^{2}(P_\nu,P_{\mathbf 0})=\E\exp\{(n-\tau)\thetavec^{\top}\sigvec^{-1}\thetavec'\}-1$. Writing
$\thetavec=\eta^{1/2}\sigvec\gvec$, $\thetavec'=\eta^{1/2}\sigvec\gvec'$ and integrating out $\gvec'$ then $\gvec$, with
$\lambda_j$ the eigenvalues of $\sigvec$,
\[
  \chi^{2}(P_\nu,P_{\mathbf 0})=\prod_j\{1-(n-\tau)^{2}\eta^{2}\lambda_j^{2}\}^{-1/2}-1
  \le\exp\{(n-\tau)^{2}\eta^{2}\|\sigvec\|_F^{2}\}-1\to0,
\]
since $\eta\|\sigvec\|_F=2\mathfrak m_d^{2}/\|\sigvec\|_F\to0$. Under $\nu$, $\|\thetavec\|^{2}=\eta\gvec^{\top}\sigvec^{2}\gvec$ has mean
$2\mathfrak m_d^{2}$ and variance $2\eta^{2}\tr\sigvec^{4}\le2\eta^{2}\|\sigvec\|_{\mathrm{op}}^{2}\|\sigvec\|_F^{2}=o(\mathfrak m_d^{4})$, so
$\nu(\|\thetavec\|<\mathfrak m_d)\to0$. Hence
\[
  \inf_{\|\thetavec\|\ge\mathfrak m_d}\E_{\thetavec}\phi_d\le\E_{P_\nu}\phi_d+\nu(\|\thetavec\|<\mathfrak m_d)
  \le\alpha+\chi^{2}(P_\nu,P_{\mathbf 0})^{1/2}+o(1).
\]
\end{proof}

\begin{proof}[\textbf{Proof of Theorem \ref{thm:high}}]
In part (a), by Lemma \ref{lem:exchange}(d), the condition on $\mu^{2}$ and $\sigma_k^{2}$ is $g_\ast>0$. Let $\tau=\lfloor n\gamma\rfloor$,
$n\ge n_r$, so $\min(\tau,n-\tau)\ge2$, and let
\[
  z_n(k_0)=\frac{k_0-E_n(\tau)}{V_n(\tau)^{1/2}},\qquad
  \alpha_n^{\ast}=\pr_0\{\Tdel\le z_n(3)\},
\]
which depends only on $(n,\delta,\tau)$. Since $Z_n(\tau)$ increases with $R_n(\tau)$ and $\Psi_{n,\delta}$ is
non-decreasing,
\begin{equation}
\label{eq:highpval}
  R_n(\tau)\le k_0\ \Longrightarrow\ \Tdel\le Z_n(\tau)\le z_n(k_0)\ \Longrightarrow\ \hat p_n\le\Psi_{n,\delta}\{z_n(k_0)\}.
\end{equation}

For (a), Proposition \ref{prop:shape} gives $\pr\{R_n(\tau)\ge4\}\to0$ as $d\to\infty$, and Proposition
\ref{prop:highpurity} gives the bound on $\pr(|\hat\tau_n-\tau|>r)$. By \eqref{eq:highpval} with $k_0=3$,
$\hat p_n\le\alpha_n^{\ast}\le\alpha$ with probability tending to one (the values of $\alpha_n^{\ast}$ quoted
in the theorem are computed from the exact null law).

For (b), $\omega_a=\omega_b$, so $g_1=g_2=\omega_c-\omega_a>0$ and $g_\ast=2g_1$. By Lemma \ref{lem:bands}(iii) with
$k=1$, outside an event of probability $2n^{2}e^{-c\,\mathrm{SNR}_n}$ every distance is within
$g_1/2=g_\ast/4$ of its band. There Lemma \ref{lem:exchange}(a) gives $R_n(\tau)\le3$ and parts (b), (c)
exclude both 3-block patterns, so $R_n(\tau)=2$. If $n$ is fixed and $s_d=\|\thetavec\|^{2}/\|\sigvec\|_F\to\infty$,
then $\mathrm{SNR}_n\ge\min(s_d^{2},s_d)\to\infty$ and the argument of (a) applies. If $n\to\infty$ with
$\mathrm{SNR}_n/\log n\to\infty$, Proposition \ref{prop:highpurity} with $r=0$ gives
\[
  \pr(\hat\tau_n\ne\tau)\le\frac{C_0}n+2n^{2}e^{-c\,\mathrm{SNR}_n}\to0,
\]
and by \eqref{eq:highpval} with $k_0=2$, Lemma \ref{lem:mono}(ii) and Lemma \ref{lem:thresh},
$\hat p_n\le\Psi_{n,\delta}(-\sqrt n/4)$, which is at most $n\exp(-c^{\ast}_\delta n/16)\to0$.
\end{proof}

\begin{proof}[\textbf{Proof of Proposition \ref{prop:hdlower}}]
This is Lemma \ref{lem:gausslb}.
\end{proof}

\begin{appprop}[$n$ and $d$ both growing]
\label{prop:hdgrow}
Let the path be 2-optimal, $\min(\tau,n-\tau)\ge2$, let Assumptions \ref{asm:limits} and \ref{asm:subg} hold, and let
$\mu^{2}>0$ or $\sigma_1^{2}\ne\sigma_2^{2}$. There is $c'>0$ such that for all large $n$
\[
  \pr\bigl(\hat\tau_n\ne\tau\bigr)\le\frac{C_0}{n}+2n^{2}e^{-c'r_n}.
\]
So if $r_n/\log n\to\infty$, the change-point is found exactly with probability tending to one, and the test
is consistent.
\end{appprop}

\begin{proof}
Let $z_n(k_0)$ be as in the proof of Theorem \ref{thm:high}, so \eqref{eq:highpval} holds. By Lemma
\ref{lem:exchange}(d), the condition on $\mu^{2}$ and $\sigma_k^{2}$ is $g_\ast>0$. For large $n$, $\min(\mathfrak a_n,\mathfrak b_n,\mathfrak c_n)\ge\theta_0:=\tfrac12\min(\mathfrak a,\mathfrak b)>0$
and $g_{\ast,n}\ge g_\ast/2$. Let $\epsilon=\min(1,\theta_0g_\ast/16)$. If
$|d_n^{-1}\|\Xvec_i-\Xvec_j\|^{2}-\theta_{ij}^{2}|\le\epsilon$ for all pairs, then, as
$|\sqrt u-\theta|\le|u-\theta^{2}|/\theta$,
\[
  \Lambda_n\le\frac{\epsilon}{\theta_0}\le\frac{g_\ast}{16}<\frac{g_{\ast,n}}4 ,
\]
and by Lemma \ref{lem:bands}(ii) the complement has probability at most
$4\binom n2e^{-cr_n\epsilon^{2}}\le2n^{2}e^{-c'r_n}$, $c'=c\epsilon^{2}$. On $\{\Lambda_n<g_{\ast,n}/4\}$, Lemma
\ref{lem:exchange}(a) gives $R_n(\tau)\le3$, so $\pr\{R_n(\tau)\ge4\}\le\pr(\Lambda_n\ge g_{\ast,n}/4)$, and
Proposition \ref{prop:highpurity} with $r=0$ gives the bound on $\pr(\hat\tau_n\ne\tau)$. By
\eqref{eq:highpval} with $k_0=3$ and Lemma \ref{lem:mono}(ii), $\hat p_n\le\Psi_{n,\delta}(-\sqrt n/4)\le
n\exp(-c^{\ast}_\delta n/16)\to0$ by Lemma \ref{lem:thresh}.
\end{proof}

The argument of Theorem \ref{thm:high} also covers a change of scale, as stated in Section \ref{sec:hdfixed}.

\begin{appprop}[Changes of scale]
\label{prop:scale}
Let the path be 2-optimal and $\min(\tau,n-\tau)\ge2$. Let Assumption \ref{asm:subg} hold with $\muvec_1=\muvec_2$, $\sigvec_1=\sigvec$,
$\sigvec_2=(1+\eta_d)\sigvec$ and $\|\sigvec\|_{\mathrm{op}}/\|\sigvec\|_F\to0$, with $n$ fixed. If
$\eta_d^{2}\tr\sigvec/\|\sigvec\|_F\to\infty$ and $\eta_d$ is bounded, then $\pr\{R_n(\tau)=3\}\to1$,
with the observations before the change in the middle block, and the conclusions of Theorem
\ref{thm:high}(a) hold.
\end{appprop}

\begin{proof}
Write $\eta=\eta_d$. Now $\omega_a^{2}=2\tr\sigvec$, $\omega_b^{2}=2(1+\eta)\tr\sigvec$, $\omega_c^{2}=(2+\eta)\tr\sigvec$, so
$g_1>0>g_2$, $|g_1|,|g_2|\asymp\eta(\tr\sigvec)^{1/2}$, and
\[
  g_\ast=(\tr\sigvec)^{1/2}\bigl\{2(2+\eta)^{1/2}-2^{1/2}-(2+2\eta)^{1/2}\bigr\}\asymp\eta^{2}(\tr\sigvec)^{1/2},
\]
because the braces vanish with their first derivative at $\eta=0$ and have second derivative $2^{-5/2}$
there. The Hanson--Wright step of Lemma \ref{lem:bands}(iii) with $\mvec=\mathbf 0$ puts every distance
within $O_{\pr}(\|\sigvec\|_F(\tr\sigvec)^{-1/2})=o_{\pr}(g_\ast)$ of its band. Lemma \ref{lem:exchange}(a) gives
$R_n(\tau)\le3$, and (b), (c) with $g_1>0>g_2$ exclude the 2-block and 3-block($1$) patterns. The rest
is the proof of Theorem \ref{thm:high}(a).
\end{proof}

\section{Small changes}
\label{app:part6}

Part (b) of Theorem \ref{thm:small} is the decomposition of Appendix \ref{app:part4} with a sharper noise
bound at the change-point; part (c) adds the maximal inequality of Appendix \ref{app:part3} and a local
random walk.

\begin{proof}[\textbf{Proof of Theorem \ref{thm:small}}]
For (a), let $\dot\ell$ be the score, $I$ the Fisher information and $s_{\mathbf u}^{2}=(1-\gamma)\mathbf u^{\top}I\mathbf u$. By local
asymptotic normality, under $H_0$,
\[
  \mathbb L_n:=\log\frac{dP_n}{dP_0}=\mathbf u^{\top}n^{-1/2}\sum_{i>\tau}\dot\ell(\Xvec_i)-\tfrac12s_{\mathbf u}^{2}+o_{\pr}(1).
\]
With $\varepsilon_k=\mathbf 1\{v_k>\tau\}$, $a_k=n^{-1/2}\mathbf u^{\top}\dot\ell(\zvec_k)$ and $\bar a$ their mean, the first
term is
\[
  \mathbb U_n+\mathbb V_n,\qquad \mathbb U_n=(n-\tau)\bar a,\qquad \mathbb V_n=\sum_k(a_k-\bar a)\varepsilon_k .
\]
$\mathbb U_n$ is symmetric in the sample, so by Lemma \ref{lem:uniform}(i) it is independent of $\mathbf r$, hence of the
run process, and $\mathbb U_n\weak N(0,(1-\gamma)^{2}\mathbf u^{\top}I\mathbf u)$. Given $\zvec$, use the uniforms of the proof of
Lemma \ref{lem:fidi}, $\varepsilon_k=\mathbf 1\{V_k>V_{(\tau)}\}$. Replacing $V_{(\tau)}$ by $\tau/n$ changes
$N=O_\pr(\sqrt n)$ indicators, and, the $V_k$ being i.i.d.\ and independent of $\zvec$, their positions form, given
$\zvec$ and $N$, a uniform $N$-subset of $\{1,\ldots,n\}$. As $\sum_k(a_k-\bar a)=0$ and
$\sum_k(a_k-\bar a)^{2}=O_\pr(1)$, the change in $\mathbb V_n$ has conditional mean zero and conditional variance at most
$(N/n)\sum_k(a_k-\bar a)^{2}=O_\pr(n^{-1/2})$, so $\mathbb V_n$ changes by $o_{\pr}(1)$. The run counts also
contain random thresholds, which \eqref{eq:linearised} removes: up to $o_{\pr}(1)$, $W_n(\vartheta)$ is a fixed multiple of
$\mathbb H_n(\vartheta)=\mathbb G_n(\vartheta)-2(1-2\vartheta)\mathbb B_n(\vartheta)$. So every linear combination of
$W_n(\vartheta_1),\ldots,W_n(\vartheta_p)$ and $\mathbb V_n$ is, up to $o_{\pr}(1)$, a sum over a one-dependent array. The $V_k$ are
identically distributed, so the covariance of $\mathbf 1\{V_k>\tau/n\}$ with $\sqrt n\,\mathbb H_n(\vartheta)$ is, for
$1<k<n$, a number $c_\vartheta$ free of $k$, and
\[
  \Cov\{\mathbb H_n(\vartheta),\mathbb V_n\mid\zvec\}
  =n^{-1/2}c_{\vartheta}\sum_k(a_k-\bar a)+O\bigl(n^{-1/2}\max_k|a_k-\bar a|\bigr)=o_{\pr}(1),
\]
while $\Var\{\mathbb H_n(\vartheta)\}$ converges and $\Var(\mathbb V_n\mid\zvec)\pconv\gamma(1-\gamma)\mathbf u^{\top}I\mathbf u$.
The one-dependent CLT (Lindeberg holds as $\max_k|a_k|\to0$) shows that, given $\zvec$, the
finite-dimensional laws of $(W_n,\mathbb V_n)$ converge to those of $\mathcal W\otimes N(0,\gamma(1-\gamma)\mathbf u^{\top}I\mathbf u)$;
the limit is free of $\zvec$, so the convergence is unconditional. Hence $(W_n,\mathbb L_n)$ converges to
$\mathcal W\otimes N(-s_{\mathbf u}^{2}/2,s_{\mathbf u}^{2})$, and Le Cam's third lemma \citep[Theorem 6.6]{vaart1998asymptotic} gives the
same finite-dimensional limits for $W_n$ under the alternatives. Tightness (Lemma \ref{lem:tight})
transfers by contiguity, so $W_n\weak\mathcal W$ and $\Tdel$ has its null limit.

For (b), Lemma \ref{lem:decomp} at $t=\tau$ gives
\[
  \Pi_n=D_n-\frac{\{\mathcal V_n(\tau)-\E\mathcal V_n(\tau)\}+\mathcal R_n(\tau)+\mathcal E_n(\tau)}{e_n(\tau)},
\]
with $\mathcal V_n(\tau)-\E\mathcal V_n(\tau)=O_{\pr}(\sqrt n)$ and $0\le\mathcal R_n(\tau)\le\mathcal R_n=O_{\pr}(n\beta_n)$ by Lemma
\ref{lem:rough}(iii). It remains to show $\mathcal E_n(\tau)=O_{\pr}(\sqrt n)$, without the logarithm of Lemma
\ref{lem:decomp}(iii). Given $\zvec$, by Lemma \ref{lem:uniform}(iii), $\xi$ is conditional Bernoulli with
weights $w_k=f_n(\zvec_k)/g_n(\zvec_k)$; let $p_k=\pr(\xi_k=1\mid\zvec)$. As $\max_k|\pi_n(\zvec_k)-\gamma|\pconv0$, the
weights lie in a compact subset of $(0,\infty)$ with probability tending to one, and then
\citep{arratia2005local}
\[
  |\Cov(\xi_a,\xi_b\mid\zvec)|\le\frac Cn\quad(a\ne b),\qquad
  p_k=\frac{\lambda w_k}{1+\lambda w_k}+O(n^{-1}),\quad\sum_kp_k=\tau .
\]
As
$\sum_k\pi(\zvec_k)$ has mean $\tau$ and standard deviation $O(\sqrt n)$, $\max_k|p_k-\pi(\zvec_k)|=O_{\pr}(n^{-1/2})$.
Identity \eqref{eq:edgeid} holds for any numbers in place of $\pi_t$, so
\[
  \E\{C_n(\tau)\mid\zvec\}=\sum_{k=1}^{n}2p_k(1-p_k)+\sum_{\text{edges }ab}(p_a-p_b)^{2}+O(1).
\]
Replacing $p$ by $\pi$ changes the first sum by $2\sum_k(1-2\pi(\zvec_k))(p_k-\pi(\zvec_k))+O(1)=O_\pr(\sqrt n)$
and the second by at most $8n\max_k|p_k-\pi(\zvec_k)|=O_{\pr}(\sqrt n)$, so
$\E\{C_n(\tau)\mid\zvec\}=\mathcal V_n(\tau)+\mathcal R_n(\tau)+O_{\pr}(\sqrt n)$. Exchanging two coordinates of $\xi$ moves
$C_n(\tau)$ by at most $4$, so by Lemma \ref{lem:permconc}(iii) $C_n(\tau)$ is within $O_{\pr}(\sqrt n)$ of
its conditional mean. Hence
\[
  \Pi_n=D_n+O_{\pr}(\beta_n+n^{-1/2}),\qquad Z_n(\tau)\le-\sqrt nD_n\{1+o_{\pr}(1)\}\to-\infty
\]
by Lemma \ref{lem:purity}(i), while the exact cut-offs converge by Proposition \ref{prop:nulllimit}. Without the
condition on $\pi_n$, Lemma \ref{lem:decomp}(iii) gives $\mathcal E_n(\tau)=O_\pr\{(n\log n)^{1/2}\}$, and the same
argument applies when $\sqrt nD_n/(\log n)^{1/2}\to\infty$.

For (c), $\Pi_n/D_n\pconv1$ by (b). Lemma \ref{lem:maximal} with $r=KD_n^{-2}$, and
$ne^{-c\Pi_n^{2}\delta n}\to0$ as $nD_n^{2}/\log n\to\infty$, give
\[
  \limsup_n\pr\bigl(|\hat\tau_n-\tau|>KD_n^{-2}\bigr)\le Ce^{-cK},
\]
so $\hat\tau_n-\tau=O_{\pr}(D_n^{-2})$. For the limit law fix $K$ and $0<k\le KD_n^{-2}=o(n)$. The estimate
minimises $\{C_n(t)-e_n(t)C_n(\tau)/e_n(\tau)\}/e_n(t)$, and $e_n(t)/e_n(\tau)=1+O(k/n)$ does not affect the
minimiser in the limit. As $C_n(\tau)=(1-\Pi_n)e_n(\tau)$, the numerator is
$Y_k=C_n(\tau+k)-(1-\Pi_n)e_n(\tau+k)$. By \eqref{eq:Cdecomp} and \eqref{eq:locmargin},
\begin{gather*}
  Y_k-\E(Y_k\mid\xi)=(S_k-k\bar v)-2(A_k-\E A_k),\\
  \E(Y_k\mid\xi)=2\Pi_nk\Bigl(1-\frac km\Bigr)+O\Bigl(\frac kn\Bigr)=2\Pi_nk+O\Bigl(\frac{\Pi_nk^{2}+k}n\Bigr),
\end{gather*}
and $D_n(\Pi_nk^{2}+k)/n=O\{K^{2}/(nD_n^{2})+K/(nD_n)\}=o_\pr(1)$ uniformly in $k\le KD_n^{-2}$.
$\Var(v)$ over the $G$-slots is fixed by the fractions of $G$-slots with $0$, $1$, $2$ neighbours in $F$-slots.
Since $\max_k|\pi_n(\zvec_k)-\gamma|\pconv0$, $\max_k|p_k-\gamma|\pconv0$ with covariances $O(n^{-1})$, so these fractions have
conditional means tending to $(1-\gamma)^{2}$, $2\gamma(1-\gamma)$, $\gamma^{2}$ and, by Lemma
\ref{lem:permconc}(iii), fluctuations $O_{\pr}(n^{-1/2})$. Hence
\[
  \Var(v)\pconv\Var\{2-2\,\mathrm{Bin}(2,\gamma)\}=8\gamma(1-\gamma)=:\sigma^{2}.
\]
Partial sums of a simple random sample of size $o(m)$ satisfy Donsker's theorem \citep{rosen1965}, so
$D_n\{S_{\lfloor u/D_n^{2}\rfloor}-\bar vu/D_n^{2}\}\weak\sigma B_+(u)$ on $[0,K]$. By \eqref{eq:maxA},
$D_n|A_k-\E A_k|=O_{\pr}(D_n\,KD_n^{-2}n^{-1/2})=o_{\pr}(1)$ as $nD_n^{2}\to\infty$. Therefore
\[
  D_nY_{\lfloor u/D_n^{2}\rfloor}\weak2u+\sigma B_+(u)\quad\text{on }[0,K],
\]
and the splits left of $\tau$ give the same with an independent Brownian motion, since the two groups
fill their slots independently (Lemma \ref{lem:uniform}(ii)). The process $2|u|+\sigma B(u)$ has a unique
minimiser a.s., so the argmax theorem \citep[Theorem 3.2.2]{vaart1996weak} gives
$D_n^{2}(\hat\tau_n-\tau)\weak\operatorname{argmin}_u\{2|u|+\sigma B(u)\}$. With $u=\sigma^{2}v/4$ and Brownian
scaling,
\begin{gather*}
  2|u|+\sigma B(u)\overset d=\frac{\sigma^{2}}2\{|v|-B'(v)\},\\
  \operatorname*{argmin}_u\{2|u|+\sigma B(u)\}\overset d=\frac{\sigma^{2}}4\operatorname*{argmax}_v\{B'(v)-|v|\}=2\gamma(1-\gamma)\zeta .
\end{gather*}
\end{proof}

\section{Serially dependent data}
\label{app:part7}

\paragraph{Subsequences} Assumption \ref{asm:dep} holds throughout. For the subsequence $S_o$ of
Definition \ref{def:interlaced}, $\tau_o=\#\{j:t_o(j)\le\tau\}$ is its change-point, so
$t_o(\tau_o)\le\tau<t_o(\tau_o+1)=t_o(\tau_o)+L$. Under $\pr^{\otimes}$ the elements of each $S_o$ are independent
with their $\pr$-marginals, so $S_o$ follows the independent change-point model with $\tau_o$ draws from
$\Fdist$ and $N_o-\tau_o$ from $\Gdist$. By \eqref{eq:KL},
\begin{equation}
\label{eq:tvtransfer}
  |\pr(E)-\pr^{\otimes}(E)|\le\varkappa_o\quad\text{for every event }E\text{ determined by }S_o .
\end{equation}
The elements of $S_o$ are $h_1$ or $h_2$ applied to $(\Yvec_{t_o(1)},\ldots,\Yvec_{t_o(N_o)})$, at times $L$
apart; measurable maps do not increase total variation, so by \citet[Lemma 4.1]{yu1994}
\[
  \varkappa_o\le(N_o-1)\beta(L),\qquad K_L\le\sum_o(N_o-1)\beta(L)\le n\beta(L).
\]
In the $m$-dependent case with $L>m$ the windows $(\xi_{t-m},\ldots,\xi_t)$ along $S_o$ are disjoint, so
$\varkappa_o=0$. Finally $|N_o-n/L|\le1$ and $|\tau_o-\tau/L|\le1$, so if $n/L\to\infty$ then $N_o\to\infty$
and $\tau_o/N_o\to\gamma$ uniformly in $o$.

\paragraph{From one sample to many} We need the independent-data results uniformly over $L_n$
subsequences. If $\limsup_na_n(o_n)\le a$ for every choice $o_n\in\{1,\ldots,L_n\}$, then
$\limsup_n\max_oa_n(o)\le a$: otherwise choose $o_n$ attaining $\max_oa_n(o)>a+\varepsilon$ infinitely often.
Theorem \ref{thm:fixed}(a), (b) and Propositions \ref{prop:curve}, \ref{prop:highpurity} use the change-point
only through $\tau/n\to\gamma$, so they hold along every sequence $S_{o_n}$ under $\pr^{\otimes}$.

\begin{applem}[Gaussian autoregressions]
\label{lem:gaussar}
Let the coordinates of $\{\Yvec_t\}$ be independent stationary Gaussian AR$(1)$ series with coefficients
$\phi_q$, $q\le d$. Then
$\varkappa_o\le\{-\frac14(N_o-1)\sum_{q=1}^{d}\log(1-\phi_q^{2L})\}^{1/2}$ for every $o$. If
$|\phi_q|\le\phi<1$ for all $q$ and $\phi^{2L}\le1/2$, then $K_L\le\phi^{L}(Lnd/2)^{1/2}$.
\end{applem}

\begin{proof}
Let $\mathbf R_q$ be the $N_o\times N_o$ correlation matrix of coordinate $q$ along the times of $S_o$; its
entries are $(\phi_q^{L})^{|j-k|}$, the AR$(1)$ correlations with coefficient $\phi_q^{L}$, so
$\det\mathbf R_q=(1-\phi_q^{2L})^{N_o-1}$. Then
\[
  \mathrm{KL}\{\mathcal N(\mathbf 0,\mathbf R_q)\,\|\,\mathcal N(\mathbf 0,I)\}=\tfrac12\{\tr\mathbf R_q-N_o-\log\det\mathbf R_q\}
  =-\tfrac12(N_o-1)\log(1-\phi_q^{2L}),
\]
divergences of independent coordinates add, and Pinsker's inequality (with $h_1,h_2$ not increasing total
variation) gives the first bound. For the second, $-\log(1-x)\le2x$ on $[0,1/2]$, so
$\varkappa_o\le\phi^{L}\{(N_o-1)d/2\}^{1/2}$, and by Cauchy--Schwarz
$\sum_o(N_o-1)^{1/2}\le\{L\sum_o(N_o-1)\}^{1/2}\le(Ln)^{1/2}$.
\end{proof}

\begin{proof}[\textbf{Proof of Theorem \ref{thm:dep}}]
For (a), under $H_0$ and $\pr^{\otimes}$ each $S_o$ is i.i.d., so $\pr^{\otimes}(\hat p^{(o)}\le u)\le u$ by Lemma
\ref{lem:uniform}(i), and $\pr_0(\hat p^{(o)}\le u)\le u+\varkappa_o$ by \eqref{eq:tvtransfer}. A union bound at level
$\alpha/L$ gives the minimum rule. For the averaging rule, let $\mathfrak f(u)=2(1-u/\alpha)_+\in[0,2]$. If
$\bar p\le\alpha/2$ then $L^{-1}\sum_o\mathfrak f(\hat p^{(o)})\ge2-2\bar p/\alpha\ge1$, so
\begin{align*}
  \pr_0(\bar p\le\alpha/2)&\le\frac1L\sum_{o=1}^{L}\E_0\mathfrak f(\hat p^{(o)})
  \le\frac1L\sum_{o=1}^{L}\Bigl\{\E^{\otimes}\mathfrak f(\hat p^{(o)})+2\varkappa_o\Bigr\}\\
  &\le\int_0^{1}\mathfrak f(u)\,du+\frac{2K_L}L=\alpha+\frac{2K_L}L,
\end{align*}
using that $\mathfrak f$ is non-negative and non-increasing and $\hat p^{(o)}$ is super-uniform under $\pr^{\otimes}$. No
joint law of the $p$-values is used \citep{ruschendorf1982}. If $L>m$ in the $m$-dependent case, $K_L=0$.

For (b), Theorem \ref{thm:fixed}(a) gives $\hat p^{(o_n)}\pconv0$ under $\pr^{\otimes}$ along every $o_n$, so
$\max_o\E^{\otimes}\hat p^{(o)}\to0$, and
\[
  \E\bar p\le\max_o\E^{\otimes}\hat p^{(o)}+\max_o\varkappa_o\to0,\qquad\pr(\bar p>\alpha/2)\le\frac{2\E\bar p}\alpha\to0 .
\]
For fixed $L$ the same applied to $\hat p^{(1)}$ gives $\pr(\hat p^{(1)}\le\alpha/L)\to1$. For the median,
$t_o(j)=t_o(\tau_o)+(j-\tau_o)L$ and $\tau-L<t_o(\tau_o)\le\tau$, so
\[
  |t_o(\hat k_o)-\tau|\le L(|\hat k_o-\tau_o|+1).
\]
If $|\hat\tau_{\mathrm{med}}-\tau|>(r+1)L$, at least $L/2$ subsequences have $|\hat k_o-\tau_o|>r$, and by
Markov's inequality
\[
  \pr\bigl\{|\hat\tau_{\mathrm{med}}-\tau|>(r+1)L\bigr\}\le\frac2L\sum_{o=1}^{L}\pr(|\hat k_o-\tau_o|>r)
  \le2\max_o\pr^{\otimes}(|\hat k_o-\tau_o|>r)+2\max_o\varkappa_o .
\]
By Theorem \ref{thm:fixed}(b) and the device above, $\limsup_n\max_o\pr^{\otimes}(|\hat k_o-\tau_o|>r)\le
2(1+8/D^{2})e^{-D^{2}r/8}$ for $r\ge2/D$. For fixed $L$ this is $\hat\tau_{\mathrm{med}}-\tau=O_{\pr}(1)$, optimal by
Theorem \ref{thm:fixed}(c), since independence is the case $m=0$.

For (c), under $\pr^{\otimes}$ each $S_o$ satisfies Assumption \ref{asm:subg} with a common dispersion, and
$\mathrm{SNR}_n$ depends only on $(\thetavec,\sigvec)$, so Theorem \ref{thm:high}(b) and Proposition
\ref{prop:highpurity} with $r=0$ give, along every $o_n$,
\[
  \pr^{\otimes}\{R^{(o)}(\tau_o)\ne2\}\le2N_o^{2}e^{-c\,\mathrm{SNR}_n},\qquad
  \pr^{\otimes}(\hat k_{o_n}\ne\tau_{o_n})\le\frac{C_0}{N_{o_n}}+\pr^{\otimes}\{R^{(o_n)}(\tau_{o_n})\ge4\},
\]
where $R^{(o)}$ is the run count of $S_o$. The device applied to
$a_n(o)=N_o[\pr^{\otimes}(\hat k_o\ne\tau_o)-\pr^{\otimes}\{R^{(o)}(\tau_o)\ge4\}]$ gives $\max_oa_n(o)\le2C_0$ for large
$n$. If $\hat k_o=\tau_o$ for all $o$, every $t_o(\hat k_o)\le\tau$ and the subsequence containing time $\tau$ has
$t_o(\hat k_o)=\tau$, so $\hat\tau_{\max}=\tau$. By \eqref{eq:tvtransfer},
\[
  \pr(\hat\tau_{\max}\ne\tau)\le\sum_o\pr(\hat k_o\ne\tau_o)\le
  \sum_o\Bigl\{\frac{2C_0}{N_o}+2N_o^{2}e^{-c\,\mathrm{SNR}_n}+\varkappa_o\Bigr\}.
\]
As $N_o\ge n/L-1$, the first sum is at most $2C_0L^{2}/(n-L)\to0$ if $L_n^{2}/n\to0$, and the second at most
$2L(n/L+1)^{2}e^{-c\,\mathrm{SNR}_n}\le8n^{2}e^{-c\,\mathrm{SNR}_n}\to0$ if $\mathrm{SNR}_n/\log n\to\infty$. For the test, on
$\bigcap_o\{R^{(o)}(\tau_o)=2\}$, whose probability is at least $1-\sum_o\{2N_o^{2}e^{-c\,\mathrm{SNR}_n}+\varkappa_o\}\to1$,
the proof of Theorem \ref{thm:high}(b) gives $\hat p^{(o)}\le N_o\exp(-c^{\ast}_\delta N_o/16)$, so
$\bar p\le\max_o\hat p^{(o)}\to0$.
\end{proof}

\section{Path rules and asymptotic locality}
\label{app:class}

This appendix proves Theorems \ref{thm:factor} and \ref{thm:class}, Corollary \ref{cor:factor} and Proposition
\ref{prop:members}. Throughout, $\gamma_n=\tau/n$, $\vartheta=t/n$, $\pi=\pi_{\gamma_n}$, $u=\pi-\gamma_n$,
$Q_n=\sum_{i=1}^{n}u(\Xvec_i)^{2}$, and $\rho_n$ is the posterior autocorrelation \eqref{eq:rho} (not to be
confused with the position vector $\mathbf r$ of Appendix \ref{app:part1}). By \eqref{eq:affine}, for every split $t$,
\begin{equation}
\label{eq:slope}
  \pi_t-\pi_t(\text{at }\pi=\gamma_n)=s_t\,u,\qquad
  s_t=\frac{\vartheta}{\gamma_n}\ (\vartheta\le\gamma_n),\qquad s_t=\frac{1-\vartheta}{1-\gamma_n}\ (\vartheta\ge\gamma_n),
\end{equation}
so $0\le s_t\le1$ and the roughness at split $t$ is $\mathcal R_n(t)=s_t^{2}\mathcal R_n$.

\paragraph{The factorisation} Two identities drive the proof. First, every inner vertex lies on two edges, so
\begin{equation}
\label{eq:Rrho}
  \mathcal R_n=\sum_{k=1}^{n-1}\{u(\zvec_k)-u(\zvec_{k+1})\}^{2}
  =2(1-\rho_n)Q_n-u(\zvec_1)^{2}-u(\zvec_n)^{2},
\end{equation}
which is \eqref{eq:rhorough}. Second, the design has $\tau$ observations from $\Fdist$ and $n-\tau$ from $\Gdist$, so
by Proposition \ref{prop:depth}
\begin{equation}
\label{eq:EQ}
  \E Q_n=n\int u^{2}\,dM_{\gamma_n}=n\gamma_n(1-\gamma_n)D_n,\qquad
  2s_t^{2}\,n\gamma_n(1-\gamma_n)D_n=e_n(t)\,\varpi_n(\vartheta).
\end{equation}
The second identity is a direct computation: for $\vartheta\le\gamma_n$,
$2(\vartheta/\gamma_n)^{2}n\gamma_n(1-\gamma_n)D_n/\{2n\vartheta(1-\vartheta)\}=D_n\vartheta(1-\gamma_n)/\{\gamma_n(1-\vartheta)\}
=D_ne^{-\{s(\gamma_n)-s(\vartheta)\}}$, and symmetrically for $\vartheta\ge\gamma_n$.

\begin{proof}[\textbf{Proof of Theorem \ref{thm:factor}}]
By Lemma \ref{lem:decomp}, $C_n(t)=\mathcal V_n(t)+s_t^{2}\mathcal R_n+\mathcal E_n(t)$ with
$\E\mathcal V_n(t)=e_n(t)\{1-\varpi_n(\vartheta)\}$. Substituting \eqref{eq:Rrho} and \eqref{eq:EQ},
\begin{align*}
  e_n(t)\Pi_n(t)&=e_n(t)-C_n(t)\\
  &=\rho_n\,e_n(t)\varpi_n(\vartheta)-\{\mathcal V_n(t)-\E\mathcal V_n(t)\}
   -2s_t^{2}(1-\rho_n)(Q_n-\E Q_n)\\
  &\qquad+s_t^{2}\{u(\zvec_1)^{2}+u(\zvec_n)^{2}\}-\mathcal E_n(t).
\end{align*}
Since $0\le s_t\le1$, $|1-\rho_n|\le2$ and $u^{2}\le1$,
\begin{equation}
\label{eq:factorerr}
  e_n(t)\,\bigl|\Pi_n(t)-\rho_n\varpi_n(\vartheta)\bigr|
  \le|\mathcal V_n(t)-\E\mathcal V_n(t)|+4|Q_n-\E Q_n|+2+|\mathcal E_n(t)| .
\end{equation}
$\mathcal V_n(t)$ is a sum of $n$ independent terms in $[0,1/2]$ and $Q_n$ of $n$ independent terms in $[0,1]$, so by
Hoeffding's inequality and a union bound over the at most $n$ splits,
\[
  \pr\Bigl\{\max_t|\mathcal V_n(t)-\E\mathcal V_n(t)|\ge x\Bigr\}\le2ne^{-8x^{2}/n},\qquad
  \pr\bigl\{|Q_n-\E Q_n|\ge x\bigr\}\le2e^{-2x^{2}/n},
\]
and by Lemma \ref{lem:decomp}(iii), $\pr\{\max_t|\mathcal E_n(t)|\ge\varepsilon n+1\}\le2n(n+1)^{3}e^{-\varepsilon^{2}n/2}$.
Choosing $x$ and $\varepsilon$ so that each probability is at most $\iota/3$, the right side of \eqref{eq:factorerr} is at
most $C\{n\log(n/\iota)\}^{1/2}$ with probability at least $1-\iota$, for an absolute constant $C$. On
$\mathcal T_\delta$, $e_n(t)\ge2\delta(1-\delta)n$, which gives \eqref{eq:factor2}; the second bound is the case $t=\tau$,
where $\varpi_n(\gamma_n)=D_n$.
\end{proof}

\begin{proof}[\textbf{Proof of Corollary \ref{cor:factor}}]
By Proposition \ref{prop:curve}, $D_n\to D$ and $\varpi_n\to\varpi$ uniformly. (i) follows from Theorem
\ref{thm:factor} at $t=\tau$. For (ii) with $\rho>0$, Theorem \ref{thm:factor} gives
$\sup_\vartheta|\Pi_n(\lfloor n\vartheta\rfloor)-\rho\varpi(\vartheta)|\pconv0$; the argument of the proof of Proposition
\ref{prop:curve}, with $\mathfrak w$ replaced by $-\rho\varpi$, which is again strictly unimodal with its minimum at $\gamma$, gives
$\hat\gamma_n\pconv\gamma$ and $\hat p_n\pconv0$, and the proof of Theorem \ref{thm:fixed}(b) uses $D$ only through
$\pr(\Pi_n<q_0)\to0$ for $q_0<D$, which now holds for $q_0<\rho D$. If $\rho<0$, then on
$[\delta,1-\delta]$, $\varpi\ge De^{-L_\delta}$, so $\Pi_n(t)\le\rho De^{-L_\delta}/2<0$ for all $t\in\mathcal T_\delta$ with
probability tending to one; by Lemma \ref{lem:purity}(i), $\Tdel\to+\infty$ in probability, while the exact cut-offs
converge (Proposition \ref{prop:nulllimit}), so the power tends to zero. (iii) is the first statement of Theorem
\ref{thm:local}; since $\sqrt nD_n\propto n^{1/2}\epsilon_n^{2}$, a rule with factor $\rho_A$ needs $(\rho_B/\rho_A)^{2}$
times as many observations as a rule with factor $\rho_B$ for the same limiting drift.
\end{proof}

\paragraph{From the design to independent sampling} Definition \ref{def:local} uses independent sampling from a single
density, while the theorems concern the change-point design. The two are related by an explicit density. Let
$r_n(\xvec)=\pr_{\xvec}(\sum_iL_i=\tau)/\pr\{\mathrm{Bin}(n,\gamma_n)=\tau\}$, where, given
$\xvec=(\xvec_1,\ldots,\xvec_n)$, the $L_i$ are independent Bernoulli$\{\pi_{\gamma_n}(\xvec_i)\}$ variables.

\begin{applem}[Design and independent sampling]
\label{lem:tilt}
Let $f,g$ be densities, $m_n=\gamma_nf+(1-\gamma_n)g$, and let the design observations be listed in a uniformly random
order (which, by equivariance, does not change the law of any function of the path).
\begin{enumerate}
\item[(i)] The design sample has density $r_n$ with respect to $m_n^{\otimes n}$.
\item[(ii)] If $f$ and $g$ are not mutually singular, then for every $\varepsilon>0$ there are $C_\varepsilon$ and
$n_\varepsilon$ such that $\pr_{\mathrm{design}}(E)\le C_\varepsilon\,m_n^{\otimes n}(E)+\varepsilon$ for every event $E$ of the
sample and the randomisation, and $n\ge n_\varepsilon$.
\item[(iii)] If $c\le\pi_{\gamma_n}\le1-c$ everywhere for some $c>0$, then for every $K$ there is $c_K>0$ with
$\pr_{\mathrm{design}}(E)\ge c_K\,m_n^{\otimes n}\bigl(E\cap\{|\sum_i\pi_{\gamma_n}(\Xvec_i)-\tau|\le K\sqrt n\}\bigr)$ for all
large $n$.
\item[(iv)] If $\tau=\lfloor n\gamma\rfloor$, then $\mathrm{TV}(m_n^{\otimes n},m_\gamma^{\otimes n})\le\{2D/(\gamma(1-\gamma)n)\}^{1/2}$.
\end{enumerate}
\end{applem}

\begin{proof}
For (i), the randomly ordered design has density
\[
  \binom n\tau^{-1}\sum_{|A|=\tau}\prod_{i\in A}f(\xvec_i)\prod_{i\notin A}g(\xvec_i),
\]
while
\begin{align*}
  \prod_im_n(\xvec_i)\,\pr_{\xvec}\Bigl(\sum_iL_i=\tau\Bigr)
  &=\sum_{|A|=\tau}\prod_{i\in A}\gamma_nf(\xvec_i)\prod_{i\notin A}(1-\gamma_n)g(\xvec_i)\\
  &=\gamma_n^{\tau}(1-\gamma_n)^{n-\tau}\sum_{|A|=\tau}\prod_{i\in A}f(\xvec_i)\prod_{i\notin A}g(\xvec_i),
\end{align*}
and $\pr\{\mathrm{Bin}(n,\gamma_n)=\tau\}=\binom n\tau\gamma_n^{\tau}(1-\gamma_n)^{n-\tau}$.

For (ii), let $\sigma^{2}(\xvec)=\sum_i\pi(1-\pi)(\xvec_i)$. By the Kolmogorov-Rogozin inequality
\citep[Chapter III, Theorem 3]{petrov1975}, $\max_k\pr_{\xvec}(\sum_iL_i=k)\le C_0/\sigma(\xvec)$ for an absolute
constant $C_0$, and by Stirling's formula $\pr\{\mathrm{Bin}(n,\gamma_n)=\tau\}\ge c_\gamma n^{-1/2}$. So
$r_n\le C_0c_\gamma^{-1}(n/\sigma^{2})^{1/2}$. Under the design, $\sigma^{2}(\Xvec)$ is a sum of independent terms in
$[0,1/4]$ with mean $n\gamma_n(1-\gamma_n)(1-D_n)$, and $D_n\to D<1$ because $f,g$ are not mutually singular
(Proposition \ref{prop:depth}); so $\pr_{\mathrm{design}}(B_n)\le\varepsilon$ for
$B_n=\{\sigma^{2}<n\gamma(1-\gamma)(1-D)/2\}$ and large $n$, and on $B_n^{c}$, $r_n\le C_\varepsilon$. Hence
$\pr_{\mathrm{design}}(E)\le\pr_{\mathrm{design}}(B_n)+\int_{E\cap B_n^{c}}r_n\,dm_n^{\otimes n}\le\varepsilon+C_\varepsilon m_n^{\otimes n}(E)$.

For (iii), the $L_i$ are bounded, lattice with span one, with $\pr(L_i=0),\pr(L_i=1)\ge c$, and variance sum at
least $c(1-c)n$. As $|\E e^{\mathrm i\theta L_i}|\le\exp[-\pr(L_i=1)\pr(L_i=0)(1-\cos\theta)]$, the characteristic function of
$\sum_iL_i$ is at most $\exp\{-c(1-c)n(1-\cos\theta)\}$, and dominated convergence in the inversion
formula gives the local limit theorem uniformly in $\xvec$ \citep[see][Chapter VII]{petrov1975}. In particular
$\pr_{\xvec}(\sum_iL_i=k)\ge c'_K n^{-1/2}$ whenever $|k-\sum_i\pi(\xvec_i)|\le K\sqrt n$ and $n$ is large,
uniformly in $\xvec$. Since $\pr\{\mathrm{Bin}(n,\gamma_n)=\tau\}\le C_\gamma n^{-1/2}$ by Stirling's formula, $r_n\ge c_K$
on that event.

For (iv), $m_n-m_\gamma=(\gamma_n-\gamma)(f-g)$ and $|\gamma_n-\gamma|\le1/n$, so the Hellinger distance satisfies
$H^{2}(m_n,m_\gamma)\le\int(m_n-m_\gamma)^{2}/m_\gamma\le n^{-2}\int(f-g)^{2}/m_\gamma=n^{-2}D/\{\gamma(1-\gamma)\}$, and
$\mathrm{TV}(m_n^{\otimes n},m_\gamma^{\otimes n})\le\{2nH^{2}(m_n,m_\gamma)\}^{1/2}$.
\end{proof}

\paragraph{Long edges inside a ball} For the Kruskal-type path, Lemma \ref{lem:greedy} bounds all long edges, including
those that leave the ball. Asymptotic locality only needs the edges inside it, and these are bounded without any
term for the outside points.

\begin{applem}[Long edges of the Kruskal-type path inside a ball]
\label{lem:greedyin}
For every finite $S\subset\Real^{d}$, $\zvec_0\in\Real^{d}$, $R>0$ and $\lambda\in(0,2R]$, the Kruskal-type path on $S$ has at
most $4^{d}(R/\lambda)^{d}$ edges of length at least $\lambda$ with both ends in $B(\zvec_0,R)$.
\end{applem}

\begin{proof}
Let $e_1,\ldots,e_{s-1}$ be the accepted edges in order and $H_j$ the graph of the first $j$ of them; its components
are paths. For a component, call its end-points (the vertex itself if isolated) its \emph{ends}, and let
$\Phi_j$ be the number of components of $H_j$ with at least one end in $B=B(\zvec_0,R)$. Adding an edge merges two
components through one end of each, and the ends of the merged component are among the ends of the two, so
$\Phi_j\le\Phi_{j-1}$. If $e_j$ has both ends in $B$, both components it merges are counted in $\Phi_{j-1}$, so
$\Phi_j\le\Phi_{j-1}-1$. Let $j_0$ be the first index with $\|e_{j_0}\|\ge\lambda$. Choosing, for every component of
$H_{j_0-1}$ counted in $\Phi_{j_0-1}$, one end in $B$, these ends are at distance at least $\lambda$
from each other: a pair of them at a smaller distance was examined before $e_{j_0}$, when both had degree at most one and lay in
different components, so it would have been accepted. The balls of radius $\lambda/2$ about them are therefore disjoint and lie in
$B(\zvec_0,R+\lambda/2)$, so $\Phi_{j_0-1}\le(1+2R/\lambda)^{d}\le4^{d}(R/\lambda)^{d}$.
Every accepted edge of length at least $\lambda$ with both ends in $B$ lowers $\Phi$ by at least one, and $\Phi\ge0$.
\end{proof}

\begin{proof}[\textbf{Proof of Theorem \ref{thm:class}}]
\emph{(a) implies (b).} Let $f,g$ be not mutually singular, $\gamma\in(0,1)$ and $\tau=\lfloor n\gamma\rfloor$. Let $\tilde u$ be
uniformly continuous with values in $[0,1]$ and modulus of continuity $\omega_{\tilde u}$. The proof of Lemma
\ref{lem:rough}(i) counts only the edges with both ends in $B_R=\{\|\xvec\|\le R\}$ that are longer than $\lambda$, and
the edges that leave $B_R$; it therefore gives
\[
  \mathcal R_n\le6\sum_{i=1}^{n}(\pi-\tilde u)^{2}(\Xvec_i)+3n\,\omega_{\tilde u}(\lambda)^{2}+3N_n(\lambda,R)+6\,\#\{i:\|\Xvec_i\|>R\}.
\]
By (a) and Lemma \ref{lem:tilt}(iv), $N_n(\lambda,R)/n\to0$ in probability under $m_n^{\otimes n}$, and by Lemma
\ref{lem:tilt}(ii) also under the design. The other terms are handled as in the proof of Lemma \ref{lem:rough}(ii), so
$\mathcal R_n/n\pconv0$. By Hoeffding's inequality and \eqref{eq:EQ}, $Q_n/n\pconv\gamma(1-\gamma)D>0$, so by
\eqref{eq:Rrho}, $\rho_n\pconv1$, and Theorem \ref{thm:factor} gives $\Pi_n\pconv D$, indeed
$\sup_t|\Pi_n(t)-\varpi(t/n)|\pconv0$. The conclusions of Theorem \ref{thm:fixed}(a)--(b) and Remark \ref{rem:curve} then
follow as in Proposition \ref{prop:curve} and in the proof of Theorem \ref{thm:fixed}. If $f,g$ are mutually
singular but $N_n(\lambda,R)/n\to0$ uniformly over all samples, Lemma \ref{lem:tilt} is not needed and the rest of the
argument is unchanged.

\emph{(b) implies (a).} Suppose (a) fails: there are a density $m$, $\lambda>0$, $R<\infty$, $\eta\in(0,1)$ and
infinitely many $n$ with $m^{\otimes n}\{N_n(\lambda,R)>\eta n\}\ge\eta$. Partition $B_R$ into finitely many cubes
$Q_1,\ldots,Q_K$ of diameter less than $\lambda$; every edge counted by $N_n(\lambda,R)$ joins two different cubes. Fix
$\gamma\in(0,1)$ and $\delta'\in(0,\min(\gamma,1-\gamma)/4)$, and for $\xi\in\{-1,1\}^{K}$ let
\[
  \pi_\xi=\gamma+\delta'\Bigl(\sum_j\xi_j\mathbf 1_{Q_j}-c_\xi\Bigr),\quad c_\xi=\sum_j\xi_jm(Q_j),\qquad
  f_\xi=\frac{\pi_\xi m}{\gamma},\quad g_\xi=\frac{(1-\pi_\xi)m}{1-\gamma}.
\]
Since $\gamma/2\le\pi_\xi\le(1+\gamma)/2$ and $\int\pi_\xi\,dm=\gamma$, $f_\xi$ and $g_\xi$ are densities, not mutually
singular, with $\gamma f_\xi+(1-\gamma)g_\xi=m$ and posterior $\pi_\xi$. Under $m^{\otimes n}$ the sample, and therefore the
path, do not depend on $\xi$. Write $\rho_n(\xi)$, $\mathcal R_n(\xi)$, $Q_n(\xi)$ for the quantities computed with
$\pi_\xi$. On a counted edge with ends in $Q_j\ne Q_{j'}$, $\{\pi_\xi(\mathbf a)-\pi_\xi(\mathbf b)\}^{2}=\delta'^{2}(\xi_j-\xi_{j'})^{2}$,
whose average over a uniformly chosen $\xi$ is $2\delta'^{2}$; and $Q_n(\xi)\le4n\delta'^{2}$. By \eqref{eq:Rrho},
\[
  \frac1{2^{K}}\sum_\xi\{1-\rho_n(\xi)\}\ \ge\ \frac1{2^{K}}\sum_\xi\frac{\mathcal R_n(\xi)}{8n\delta'^{2}}
  \ \ge\ \frac{N_n(\lambda,R)}{4n}.
\]
On $\{N_n(\lambda,R)>\eta n\}$ the left side exceeds $\eta/4$, and since $0\le1-\rho_n\le2$, at least a fraction $\eta/16$ of
the $\xi$ have $1-\rho_n(\xi)\ge\eta/8$. Averaging over the sample, some $\xi^{\ast}$ satisfies
$m^{\otimes n}\{1-\rho_n(\xi^{\ast})\ge\eta/8\}\ge\eta^{2}/16$ for infinitely many $n$ (there are finitely many $\xi$). In
particular $\pi_{\xi^\ast}$ is not $m$-a.e.\ constant, so $D^{\ast}=\Var_m(\pi_{\xi^\ast})/\{\gamma(1-\gamma)\}>0$.

Now take the pair $(f_{\xi^\ast},g_{\xi^\ast})$ and $\tau=\lfloor n\gamma\rfloor$. Its design posterior $\pi_{\gamma_n}$ differs
from $\pi_{\xi^\ast}$ by $O(1/n)$ uniformly, by \eqref{eq:mixlip}, which changes $\mathcal R_n$ by $O(1)$ and $Q_n$ by $O(1)$,
while $Q_n/n\to\gamma(1-\gamma)D^{\ast}>0$; so $1-\rho_n$ changes by $o_{\pr}(1)$. Choose $K$ with
$m^{\otimes n}\{|\sum_i\pi_{\xi^\ast}(\Xvec_i)-n\gamma|>K\sqrt n\}\le\eta^{2}/64$ (Chebyshev). By Lemma \ref{lem:tilt}(iii) and
(iv), under the design $\pr\{1-\rho_n\ge\eta/16\}\ge c_K\eta^{2}/64-o(1)$ for infinitely many $n$, and Theorem
\ref{thm:factor} gives $\Pi_n\le(1-\eta/16)D^{\ast}+o_{\pr}(1)$ on that event. So $\Pi_n\not\to D^{\ast}$ in probability,
and (b) fails.
\end{proof}

\begin{proof}[\textbf{Proof of Proposition \ref{prop:members}}]
(i) For the Kruskal-type path, Lemma \ref{lem:greedyin} gives $N_n(\lambda,R)\le4^{d}(R/\lambda)^{d}$ for $\lambda\le2R$, and
$N_n(\lambda,R)=0$ for $\lambda>2R$. For a 2-optimal path, the proof of Lemma \ref{lem:twoopt} bounds the edges with both
ends in the ball by $2\cdot96^{d}(R/\lambda)^{d}$. The exact shortest path and every $k$-opt or Lin-Kernighan local
optimum are 2-optimal. In all cases $N_n(\lambda,R)/n\le C_d(R/\lambda)^{d}/n\to0$ for every sample.

(ii) Let $H:[0,1]\to[0,1]^{d}$ be the Hilbert curve; it is surjective and H\"older continuous,
$\|H(s)-H(s')\|\le c_d|s-s'|^{1/d}$ \citep{sagan1994,bader2013}. Let $s_i$ be a measurable choice of $s$ with
$H(s)=\psi(\Xvec_i)$, and sort the observations by $s_i$, breaking ties at random. If consecutive observations
$\zvec_k,\zvec_{k+1}$ lie in $B_R$ and $\|\zvec_k-\zvec_{k+1}\|>\lambda$, then, since $\Phi'\ge\varphi(R)$ on $[-R,R]$,
\[
  c_d(s_{(k+1)}-s_{(k)})^{1/d}\ge\|\psi(\zvec_{k+1})-\psi(\zvec_k)\|\ge\varphi(R)\|\zvec_{k+1}-\zvec_k\|>\varphi(R)\lambda .
\]
The gaps $s_{(k+1)}-s_{(k)}$ are nonnegative and sum to at most one, so at most $\{c_d/(\lambda\varphi(R))\}^{d}$ of them
exceed $\{\varphi(R)\lambda/c_d\}^{d}$. The rule is equivariant because $\psi$ does not depend on the labels and ties are
broken at random. In practice $s_i$ is computed to $b$ binary digits per coordinate; points in the same cell of side
$2^{-b}$ are then tied, and the bound holds with $\lambda$ replaced by $\lambda-2^{-b}\sqrt d/\varphi(R)$, so $b\ge\log_2n$
suffices. Sorting costs $O(n\log n)$ and the indices $O(nd)$ operations.

(iii) Let the support lie in a cube of side $\ell$. The shortest path through any $n$ points of such a cube has
length at most $c_d\ell n^{1-1/d}$ \citep{few1955,steele1997}, so a path of length at most $\alpha_n$ times the
shortest has at most $\alpha_nc_d\ell n^{1-1/d}/\lambda=o(n)$ edges longer than $\lambda$, for every sample. For a tour
heuristic with approximation ratio $\alpha$ for the shortest tour, delete one edge: since the shortest tour is at most
twice the shortest path, the resulting path is at most $2\alpha$ times the shortest path. The nearest-neighbour and
insertion tours have $\alpha=O(\log n)$ \citep{rosenkrantz1977}, the doubled minimum spanning tree $\alpha=2$, and
Christofides' tour $\alpha=3/2$.

For the random order, the path is independent of the labels, so the position vector is uniform and the scan has its
null law exactly, whatever the alternative.
\end{proof}

\section{Limits under alternatives}
\label{app:limit}

This appendix proves Theorems \ref{thm:local}, \ref{thm:rw} and \ref{thm:fclt}, Corollaries \ref{cor:runclass}
and \ref{cor:alt}. The pair $(f,g)$ may depend on $n$;
$\gamma_n=\tau/n$, $\bar\gamma_n=\gamma_n(1-\gamma_n)$, $\pi=\pi_{\gamma_n}$ and $m=m_{\gamma_n}$.

\paragraph{Time stamps} Let $(U_i,\Xvec_i)$, $i\le n$, be i.i.d., with $U_i$ uniform on $[0,1]$ and
$\Xvec_i\mid U_i\sim\Fdist$ if $U_i\le\gamma_n$ and $\sim\Gdist$ otherwise. Then $\Xvec_i\sim m$, and
\begin{equation}
\label{eq:qdef}
  \pr(U_i\le\vartheta\mid\Xvec_i=\xvec)=q_\vartheta(\xvec)=
  \begin{cases}(\vartheta/\gamma_n)\,\pi(\xvec),&\vartheta\le\gamma_n,\\
  1-\{(1-\vartheta)/(1-\gamma_n)\}\{1-\pi(\xvec)\},&\vartheta\ge\gamma_n,\end{cases}
\end{equation}
which is the design posterior $\pi_t$ at $\vartheta=t/n$ (see \eqref{eq:affine}). Moreover, given $\Xvec_i$ and
$\{U_i\le\gamma_n\}$, $U_i$ is uniform on $[0,\gamma_n]$ or on $(\gamma_n,1]$, whatever $\Xvec_i$. Let
$N(\vartheta)=\#\{i:U_i\le\vartheta\}$. Given $N(\gamma_n)=\tau$, the $\tau$ observations with $U_i\le\gamma_n$
are i.i.d.\ $\Fdist$, the others i.i.d.\ $\Gdist$, and the time stamps within each group are i.i.d.\ uniform and
independent of the locations; so listing the observations by increasing $U_i$ reproduces the change-point
design exactly. In this listing the split $t$ is the threshold $U_{(t)}$, and since the path rule sees only
the locations, $C_n(t)=C(U_{(t)})$, where $C(\vartheta)$ is the number of path edges whose ends lie on different
sides of $\vartheta$.

Let $\mathcal S$ be the locations and the randomisation of the path rule, $\yvec_k$ the location at position $k$,
and $V_k$ its time stamp. Given $\mathcal S$ the $V_k$ are independent and
\[
  V_k=B_k\gamma_nW_k+(1-B_k)\{\gamma_n+(1-\gamma_n)W_k\},
\]
with $B_k\sim\mathrm{Bernoulli}\{\pi(\yvec_k)\}$ and $W_k\sim\mathrm{Unif}(0,1)$,
all independent. With $\ell_k(\vartheta)=\mathbf 1\{V_k\le\vartheta\}$ and $\mathfrak h_\vartheta=q_\vartheta(1-q_\vartheta)$, summing
\eqref{eq:edgeid} over the edges gives
\begin{equation}
\label{eq:Cmean}
  \E\{C(\vartheta)\mid\mathcal S\}=2\sum_{i=1}^{n}\mathfrak h_\vartheta(\Xvec_i)+\mathcal R(\vartheta)-\mathfrak h_\vartheta(\yvec_1)-\mathfrak h_\vartheta(\yvec_n),
  \qquad \mathcal R(\vartheta)=s_\vartheta^{2}\mathcal R_n,
\end{equation}
with $s_\vartheta$ the slope of \eqref{eq:slope}. Write $\bar{\mathfrak h}(\vartheta)=\E \mathfrak h_\vartheta(\Xvec)$; by Lemma
\ref{lem:decomp}(i), $2n\bar{\mathfrak h}(\vartheta)=e_n(n\vartheta)\{1-\varpi_n(\vartheta)\}$.

\paragraph{Conditional moments} For one edge whose ends have the same posterior, and
$\vartheta_1\le\vartheta_2$ with $q_j=q_{\vartheta_j}$, $\mathfrak h_j=q_j(1-q_j)$, a direct computation gives
$\pr(\text{the edge crosses }\vartheta_1\text{ and }\vartheta_2)=2q_1(1-q_2)$ and, for two edges $ab$, $bc$ sharing
the vertex $b$, $\pr(ab\text{ crosses }\vartheta_1,\,bc\text{ crosses }\vartheta_2)=q_1(1-q_2)(1-2q_1+2q_2)$. So the
contribution of one inner vertex to $\Cov\{C(\vartheta_1),C(\vartheta_2)\mid\mathcal S\}$, counting its own edge
once and the two pairs of adjacent edges, is
\begin{equation}
\label{eq:kappavertex}
  \kappa(q_1,q_2)=4q_1(1-q_2)(1-q_1+q_2)-12\mathfrak h_1\mathfrak h_2,
\end{equation}
and its contribution to $\Cov\{C(\vartheta_j),N(\vartheta')\mid\mathcal S\}$ is
$\lambda_j(\vartheta')=2(1-2q_j)(q_{\vartheta_j\wedge\vartheta'}-q_jq_{\vartheta'})$. If the ends of the edges carry
different posteriors, the conditional covariances are polynomials in the posteriors of at most three
consecutive vertices, with bounded coefficients, so
\begin{multline}
\label{eq:covrough}
  \Bigl|\Cov\{C(\vartheta_1),C(\vartheta_2)\mid\mathcal S\}-\sum_{i=1}^{n}\kappa\{q_1(\Xvec_i),q_2(\Xvec_i)\}\Bigr|\\
  \le C\Bigl\{1+\sum_{k<n}|\pi(\yvec_k)-\pi(\yvec_{k+1})|\Bigr\}\le C\{1+(n\mathcal R_n)^{1/2}\},
\end{multline}
and the same holds for $\Cov\{C(\vartheta_j),N(\vartheta')\mid\mathcal S\}$ and $\sum_i\lambda_j(\vartheta')(\Xvec_i)$.

\begin{applem}[Joint central limit theorem]
\label{lem:jointclt}
In the time-stamp model let $\gamma_n\to\gamma\in(0,1)$, $\mathcal R_n=o_{\pr}(n)$, and suppose that for
$\vartheta,\vartheta'$ in a finite set the laws of $\{q_\vartheta(\Xvec),q_{\vartheta'}(\Xvec)\}$ converge. Then the vector with
entries
\[
  n^{-1/2}\bigl[C(\vartheta)-\E\{C(\vartheta)\mid\mathcal S\}\bigr],\qquad
  n^{-1/2}\sum_i\{2\mathfrak h_\vartheta(\Xvec_i)-2\bar{\mathfrak h}(\vartheta)\},\qquad n^{-1/2}\{N(\vartheta)-n\vartheta\},
\]
over the finite set, converges in law to a centred Gaussian vector. The covariance of the first block is
$\E\kappa\{q_{\vartheta_1}(\Xvec),q_{\vartheta_2}(\Xvec)\}$; the covariance of the first and the third is
$\E\lambda_{\vartheta}(\vartheta')(\Xvec)$; the second block has the covariance of $2\mathfrak h_\vartheta(\Xvec)$, its covariance with
$n^{-1/2}\{N(\vartheta')-n\vartheta'\}$ is $2\Cov\{\mathfrak h_\vartheta(\Xvec),q_{\vartheta'}(\Xvec)\}$, and it is independent of the first
block; and $\Cov\{N(\vartheta),N(\vartheta')\}/n=\vartheta\wedge\vartheta'-\vartheta\vartheta'$.
\end{applem}

\begin{proof}
Write $N(\vartheta)-n\vartheta=\{N(\vartheta)-\sum_iq_\vartheta(\Xvec_i)\}+\sum_i\{q_\vartheta(\Xvec_i)-\vartheta\}$. The second
block and the second part of the third are normalised sums of i.i.d.\ bounded variables, and are functions of
$\mathcal S$; they satisfy the Lindeberg central limit theorem. Given $\mathcal S$, the first block and the
conditionally centred part of the third are $n^{-1/2}$ times sums, along the path, of a one-dependent array of
bounded variables (an edge term involves the time stamps of its two ends). By \eqref{eq:covrough} and the law
of large numbers, their conditional covariance matrix converges in probability to the stated limit, since
$(n\mathcal R_n)^{1/2}=o_{\pr}(n)$. The central limit theorem for bounded $m$-dependent triangular arrays
\citep{orey1958} applies along every subsequence on which this convergence is almost sure, so the
conditional characteristic function of these entries converges in probability to the Gaussian one. Writing the
joint characteristic function as the expectation of the product of the characteristic function of the
$\mathcal S$-measurable part and this conditional one, and using bounded convergence, gives the joint limit
with the two parts independent.
\end{proof}

\begin{applem}[Conditioning on the count]
\label{lem:condition}
In the time-stamp model let $\mathbf A_n\in\Real^{p}$ be of the form
\[
  \mathbf A_n=\mathbf a_n(\mathcal S)+n^{-1/2}\sum_{k<n}\psi_k(V_k,V_{k+1}),\qquad\|\psi_k\|\le b,
\]
with $\psi_k$ depending on $\mathcal S$. Suppose that $\{\mathbf A_n,n^{-1/2}(N(\gamma_n)-\tau)\}$ converges in law
to a centred Gaussian vector $(\mathbf A,N)$ with $\Var N=\sigma^{2}>0$, and that
$\pr\{\sum_i\pi(1-\pi)(\Xvec_i)<cn\}=o(n^{-1/2})$ for some $c>0$. Then, conditionally on $N(\gamma_n)=\tau$,
$\mathbf A_n$ converges in law to $\mathcal N_p(\mathbf 0,\Var\mathbf A-\Cov(\mathbf A,N)\Cov(N,\mathbf A)/\sigma^{2})$.
\end{applem}

\begin{proof}
Let $\phi_n(\mathbf t,u)=\E\exp\{i\mathbf t^{\top}\mathbf A_n+iu(N-\tau)/\sqrt n\}$, $N=N(\gamma_n)$. Fourier inversion on the
lattice and the substitution $\theta=u/\sqrt n$ give
\begin{equation}
\label{eq:fourier}
  \sqrt n\,\pr(N=\tau)\,\E\bigl\{e^{i\mathbf t^{\top}\mathbf A_n}\bigm|N=\tau\bigr\}
  =\frac1{2\pi}\int_{|u|\le\pi\sqrt n}\phi_n(\mathbf t,u)\,du .
\end{equation}
For every $(\mathbf t,u)$, $\phi_n(\mathbf t,u)\to\phi(\mathbf t,u)=\exp\{-\tfrac12\Var(\mathbf t^{\top}\mathbf A+uN)\}$. We dominate
the integrand. Let $G_n=\{\sum_i\pi(1-\pi)(\Xvec_i)\ge cn\}$; on $G_n$ one of the two parity classes of positions,
say the even one (the choice depends on $\mathcal S$ only), has $\sum_{k\text{ even}}\pi(1-\pi)(\yvec_k)\ge cn/2$.
Condition on $\mathcal S$, on all $W_k$ and on $B_k$ for odd $k$. Then every edge term contains exactly one even
position, so $\mathbf t^{\top}\mathbf A_n+uN/\sqrt n$ is a constant plus $\sum_{k\text{ even}}\{\alpha_kB_k+\beta_k(1-B_k)\}$ with
$\alpha_k-\beta_k=u/\sqrt n+r_k$, $|r_k|\le4b\|\mathbf t\|/\sqrt n$, and the $B_k$, $k$ even, are independent. Since
$|1-p+pe^{ix}|^{2}=1-2p(1-p)(1-\cos x)$, the conditional characteristic function has modulus at most
$\exp[-\sum_{k\text{ even}}\pi(1-\pi)(\yvec_k)\{1-\cos(\alpha_k-\beta_k)\}]$. For $8b\|\mathbf t\|\le|u|\le\pi\sqrt n$ and
$n$ large, $|\alpha_k-\beta_k|\in[|u|/(2\sqrt n),\,\pi+4b\|\mathbf t\|/\sqrt n]$ and hence
$1-\cos(\alpha_k-\beta_k)\ge c_1u^{2}/n$. So on $G_n$
\[
  \bigl|\E\{e^{i\mathbf t^{\top}\mathbf A_n+iu(N-\tau)/\sqrt n}\mid\mathcal S\}\bigr|\le
  \mathbf 1\{|u|\le8b\|\mathbf t\|\}+e^{-cc_1u^{2}/2},
\]
while $G_n^{c}$ contributes at most $\sqrt n\,\pr(G_n^{c})\to0$ to the right of \eqref{eq:fourier}. By dominated
convergence the right side of \eqref{eq:fourier} tends to $(2\pi)^{-1}\int\phi(\mathbf t,u)\,du$. Taking $\mathbf t=\mathbf 0$ gives
$\sqrt n\pr(N=\tau)\to(2\pi\sigma^{2})^{-1/2}$, and dividing, the conditional characteristic function tends to
$(2\pi\sigma^{2})^{1/2}(2\pi)^{-1}\int\phi(\mathbf t,u)\,du$, the characteristic function of the stated conditional
Gaussian law.
\end{proof}

\paragraph{From thresholds to ranks} Fix $\vartheta\in[\delta,1-\delta]$ and $t=\lfloor n\vartheta\rfloor$. Given
$N(\gamma_n)=\tau$, the time stamps above $\gamma_n$ are $n-\tau$ i.i.d.\ uniforms on an interval of length $1-\gamma_n$,
so their density is exactly $n$, and the same holds below $\gamma_n$. By the exponential bounds for uniform
order statistics, $U_{(t)}-\vartheta=-\{N(\vartheta)-n\vartheta\}/n+O_{\pr}(n^{-3/4}\log n)$. Let $\Delta=\vartheta'-\vartheta$ with
$|\Delta|\le Kn^{-1/2}$. Given $\mathcal S$, $C(\vartheta')-C(\vartheta)-\E\{C(\vartheta')-C(\vartheta)\mid\mathcal S\}$ is a
one-dependent sum whose terms vanish unless a time stamp lies between $\vartheta$ and $\vartheta'$, so its conditional
variance is at most $CKn^{1/2}$ and, splitting into even and odd edges and applying Bernstein's inequality, it
exceeds $\varepsilon\sqrt n$ with probability at most $4e^{-c_\varepsilon n^{1/2}/K}$. The same bound holds unconditionally and,
by $\pr\{N(\gamma_n)=\tau\}\ge c/\sqrt n$, also given $N(\gamma_n)=\tau$; a union bound over a grid of mesh $n^{-2}$,
and the monotonicity of the counts between grid points, makes it uniform in $|\Delta|\le Kn^{-1/2}$. By
\eqref{eq:Cmean}, $\E\{C(\vartheta')-C(\vartheta)\mid\mathcal S\}=2\Delta\sum_i\partial_\vartheta \mathfrak h_\vartheta(\Xvec_i)
+(s^{2}_{\vartheta'}-s^{2}_\vartheta)\mathcal R_n+O(1+n\Delta^{2})$, and $\sum_i\partial_\vartheta \mathfrak h_\vartheta(\Xvec_i)=n\bar{\mathfrak h}'(\vartheta)+O_{\pr}(\sqrt n)$
with exponential tails. Since $|s^{2}_{\vartheta'}-s^{2}_\vartheta|\le C|\Delta|$,
\begin{equation}
\label{eq:bahadur}
  C_n(t)=C(\vartheta)-2\bar{\mathfrak h}'(\vartheta)\{N(\vartheta)-n\vartheta\}+o_{\pr}(\sqrt n)+O_{\pr}(\mathcal R_n/\sqrt n)
  \qquad\text{given }N(\gamma_n)=\tau,
\end{equation}
where $\bar{\mathfrak h}'$ is a one-sided derivative at $\vartheta=\gamma_n$.

\begin{proof}[\textbf{Proof of Theorem \ref{thm:local}}]
Let $u=\pi_n-\gamma_n$. Then $\E u^{2}=\bar\gamma_nD_n=O(n^{-1/2})$; as $|q_\vartheta-\vartheta|\le|u|/\min(\gamma_n,1-\gamma_n)$,
the hypothesis gives $\max_{i,\vartheta}|q_\vartheta(\Xvec_i)-\vartheta|\pconv0$ and $\max_iu(\Xvec_i)^{2}\pconv0$, and $\mathcal R_n=2(1-\rho_n)Q_n-O_\pr\{\max_iu(\Xvec_i)^{2}\}=O_{\pr}(n^{1/2})$.

\emph{The decomposition.} By the proof of Theorem \ref{thm:factor},
$e_n(t)\{\Pi_n(t)-\rho_n\varpi_n(t/n)\}=-\{\mathcal V_n(t)-\E\mathcal V_n(t)\}-2s_t^{2}(1-\rho_n)(Q_n-\E Q_n)-\mathcal E_n(t)+O(1)$.
On each side of $\gamma_n$, $\mathcal V_n(t)$ is $\sum_i\{a_t+b_tu(\Xvec_i)+c_tu(\Xvec_i)^{2}\}$ with coefficients bounded
uniformly in $t$, so $\sup_t|\mathcal V_n(t)-\E\mathcal V_n(t)|=O_{\pr}\{(n\E u^{2})^{1/2}\}=O_{\pr}(n^{1/4})$, and likewise
$Q_n-\E Q_n=O_{\pr}(n^{1/4})$. As $\sqrt n\varpi_n(\vartheta)\to he^{-|s-s_0|}$ uniformly,
\begin{equation}
\label{eq:localdecomp}
  -W_n(\vartheta)=\sqrt n\,\Pi_n(t)\{1+O(n^{-1})\}=\rho_nhe^{-|s-s_0|}-\frac{n}{e_n(t)}\,\frac{\mathcal E_n(t)}{\sqrt n}+o_{\pr}(1),
\end{equation}
uniformly in $\vartheta$, where $\mathcal E_n(t)=C_n(t)-\E\{C(t/n)\mid\mathcal S\}+O(1)$ is the noise of Lemma \ref{lem:decomp}.

\emph{Finite-dimensional limits.} By \eqref{eq:bahadur},
$\mathcal E_n(t)=C(\vartheta)-\E\{C(\vartheta)\mid\mathcal S\}-2\bar{\mathfrak h}'(\vartheta)\{N(\vartheta)-n\vartheta\}+o_{\pr}(\sqrt n)$, given
$N(\gamma_n)=\tau$. Lemma \ref{lem:jointclt} applies, and since $q_\vartheta\to\vartheta$ uniformly, its limit covariance is
the one obtained with $q_\vartheta\equiv\vartheta$, that is, with $\Fdist=\Gdist$; the second block vanishes because
$\Var\{\mathfrak h_\vartheta(\Xvec)\}\to0$. The vector of the $n^{-1/2}\mathcal E_n(\lfloor n\vartheta_j\rfloor)$ has the form required in
Lemma \ref{lem:condition}, and $\pr\{\sum_i\pi(1-\pi)(\Xvec_i)<n\bar\gamma/2\}$ is exponentially small by Hoeffding's
inequality, so its conditional limit given $N(\gamma_n)=\tau$ is a Gaussian vector whose covariance depends only on
the limit covariances, which are those of $H_0$. Under $H_0$ the same argument applies (with $\pi\equiv\gamma_n$), and
there the limit of $-W_n$ is $U$ by Proposition \ref{prop:nulllimit}. So the finite-dimensional limits of
$-(n/e_n)\mathcal E_n/\sqrt n$ are those of $U$, under the local alternatives as under $H_0$.

\emph{Tightness.} By \eqref{eq:localdecomp} and the previous paragraph at the single point $\vartheta=\gamma$,
$\Pi_n(\tau)=O_{\pr}(n^{-1/2})$. Fix $K<\infty$ and condition on the locations, the randomisation and a slot pattern $\xi$
(Appendix \ref{app:part1}) with $|\Pi_n(\tau)|\le Kn^{-1/2}$. With $Y_t=C_n(t)-e_n(t)$ as in Lemma \ref{lem:ou},
$|Y_\tau|=e_n(\tau)|\Pi_n(\tau)|\le K\sqrt n$. For $\tau\le t\le(1-\delta)n$, \eqref{eq:oufourth} from $\tau$ to $t$ gives
$\E(Y_t^{4}\mid\xi)\le C_{\delta,K}n^{2}$, and then, for $\tau\le t_1\le t_2\le(1-\delta)n$,
\[
  \E\{(Y_{t_2}-Y_{t_1})^{4}\mid\xi\}\le C_{\delta,K}(t_2-t_1)^{2}.
\]
Reversing time, and using \eqref{eq:oufourth} with $\delta/2$ in place of $\delta$, gives the same for $\delta n-1\le t_1\le t_2\le\tau$, and adding the two pieces gives it for $t_1<\tau<t_2$. The rest
of the proof of Lemma \ref{lem:tight} now applies conditionally on $\xi$ and gives \eqref{eq:product} with a constant
depending on $\delta$ and $K$. So the process equal to $W_n$ when $|\Pi_n(\tau)|\le Kn^{-1/2}$ and to zero otherwise is
tight in $D[\delta,1-\delta]$ with continuous limits \citep[Theorem 13.5]{billingsley1999}. The probability of the
excluded event is small, uniformly in $n$, for $K$ large, so $W_n$ is tight as well, and
$-W_n\weak U+\rho he^{-|\cdot-s_0|}$.

\emph{Power.} By the continuous mapping theorem and Proposition \ref{prop:nulllimit}, the power tends to
$\beta_\delta(\rho h)$, which is \eqref{eq:localpower} when $\rho=1$. If $\mathcal R_n=o_{\pr}(\sqrt n)$ and $h>0$, then
$Q_n/\sqrt n\pconv\bar\gamma h$ and $1-\rho_n=(\mathcal R_n+O(\sup u^{2}))/(2Q_n)\pconv0$. The function $\beta_\delta$ is
nondecreasing because $e^{-|s-s_0|}>0$, and strictly increasing because $\max_sU(s)$ has a positive density on
$(0,\infty)$ \citep{bogachev1998}. For a regular family, $\chi^{2}_\gamma(f_n,g_n)=I\epsilon_n^{2}\{1+o(1)\}$, so
$\sqrt nD_n\sim\bar\gamma I\epsilon_n^{2}\sqrt n$.
\end{proof}

\begin{proof}[\textbf{Proof of Corollary \ref{cor:runclass} and Remark \ref{rem:glr}}]
On $[0,L_\delta]$ the covariance of $U$ is $k(s,s')=e^{-|s-s'|}$, and $k(\cdot,s_0)$ lies in its reproducing kernel
Hilbert space with norm one. By the Cameron-Martin theorem \citep[Corollary 2.4.3]{bogachev1998}, the law
$P_{\theta,s_0}$ of $U+\theta k(\cdot,s_0)$ has density $\exp\{\theta U(s_0)-\theta^{2}/2\}$ with respect to the law $P_0$ of $U$,
which is Remark \ref{rem:glr}. A test that rejects when $\phi(W_n)>c$, with $\phi$ continuous and the limit law of
$\phi$ without an atom at $c$, has limiting size $P_0(\phi>c)$ and limiting power $P_{\rho h,s_0}(\phi>c)$, by Theorem
\ref{thm:local} and the continuous mapping theorem. If $h=0$ the two coincide. For every $h$, the Neyman-Pearson
lemma for $P_0$ against $P_{\rho h,s_0}$ bounds the power by that of the test rejecting for large $U(s_0)\sim\mathcal N(0,1)$,
which is $1-\Phi(z_{1-\alpha}-|\rho|h)\le1-\Phi(z_{1-\alpha}-h)$. For (ii), let $\gamma_0\ne\gamma_1$ and $\psi$ continuous with
$\psi(W_n)\pconv\gamma_j$ under the local alternatives with change at $\gamma_j$, $j=0,1$. Then $\psi(U+\rho_jh_jk(\cdot,s_j))=\gamma_j$
almost surely for $j=0,1$; but the two laws are equivalent, both being equivalent to $P_0$, a contradiction.
\end{proof}

\begin{proof}[\textbf{Proof of Theorem \ref{thm:rw}}]
Let $\Fdist,\Gdist$ be fixed and not mutually singular, so $D<1$ (if they are mutually singular and the rule is
admissible, $\pi\in\{0,1\}$, $c=0$
and $\xi^{\pm}=2$, and the proof below gives $\hat\tau_n-\tau\pconv0$). By Theorem \ref{thm:class}, the conclusion of
Theorem \ref{thm:fixed}(b) holds, so it suffices to show that, for every fixed $K$,
\begin{equation}
\label{eq:rwfd}
  \bigl\{V_n(\tau)^{1/2}\{Z_n(\tau+k)-Z_n(\tau)\}\bigr\}_{|k|\le K}\ \dconv\ \{S(k)\}_{|k|\le K},
\end{equation}
because then the minimiser over $|k|\le K$ converges in law to that of $S$ over $|k|\le K$ (a minimiser of a vector with a
unique minimum is a continuous function of it), and both are the global minimisers with probability at least
$1-\varepsilon$ for $K$ large.

\emph{Increments.} Let $t\ge\tau$. Moving the split to $t+1$ moves the observation with index $t+1$, a late one,
to the early side, so $C_n(t+1)-C_n(t)=2-2B_{t+1}'$ if it is an inner vertex, where $B_{t+1}'$ is the number of its
path neighbours with indices at most $t$. Also $e_n(t+1)-e_n(t)=2(1-2\gamma)+O(n^{-1})$, and by Lemma
\ref{lem:purity}(i), $Z_n(t)=-(n-1)^{1/2}\{e_n(t)-C_n(t)\}e_n(t)^{-1}\{1+O(n^{-1})\}$. As
$\{e_n(t)-C_n(t)\}/e_n(t)=\Pi_n(t)=D+o_{\pr}(1)$ for $|t-\tau|\le K$ (Corollary \ref{cor:factor}), and
$V_n(t)^{1/2}=e_n(t)n^{-1/2}\{1+O(n^{-1})\}$,
\[
  V_n(\tau)^{1/2}\{Z_n(t+1)-Z_n(t)\}=2-2B_{t+1}'-2(1-2\gamma)(1-D)+o_{\pr}(1).
\]
The same computation on the left gives $2-2B_{t}''+c+o_{\pr}(1)$ for the step from $t$ to $t-1\ge\tau-K$, where $B_t''$
is the number of path neighbours of index $t$ with indices at least $t$. With probability $1-O(K^{2}/n)$ no two of the
indices $\tau-K+1,\ldots,\tau+K$ are within distance two of each other along the path, and none is an end; on this
event $B'_{t+1}$ equals the number $B^{+}$ of early neighbours of $t+1$, and $B''_t$ the number $B^{-}$ of late
neighbours of $t$.

\emph{The joint law of the neighbours.} Condition on the locations and the randomisation. The slot pattern $\xi$ has
independent coordinates $\xi_k\sim\mathrm{Bernoulli}\{\pi(\yvec_k)\}$ conditioned on $\sum_k\xi_k=\tau$, and the indices are
placed uniformly within the two slot classes (Lemma \ref{lem:uniform}(ii)). Under the design
$\E\sum_k\pi(\yvec_k)=n\{\gamma_n\int\pi f+(1-\gamma_n)\int\pi g\}=n\int\pi\,m=\tau$, and $\sum_k\pi(1-\pi)(\yvec_k)\ge cn$ with
probability tending to one, so by the local limit theorem \citep[Chapter VII]{petrov1975} the joint law of any $6K$
coordinates of $\xi$ differs from the product of their Bernoulli laws by $o_{\pr}(1)$ in total variation. The positions of
the $2K$ chosen indices are $K$ uniformly chosen $F$-slots and $K$ uniformly chosen $G$-slots; by the same approximation
their joint law, with their locations and the slot values of their neighbours, is within $o_{\pr}(1)$ of the following:
positions drawn independently with probabilities proportional to $\pi(\yvec_k)$ (for $F$-slots) or $1-\pi(\yvec_k)$ (for
$G$-slots), and neighbours' slot values independent Bernoulli$\{\pi(\yvec_{k\pm1})\}$. Because
$n^{-1}\sum_k|\pi(\yvec_k)-\pi(\yvec_{k\pm1})|\le(\mathcal R_n/n)^{1/2}\pconv0$ (Theorem \ref{thm:class}), $\pi(\yvec_{k\pm1})$ may be
replaced by $\pi(\yvec_k)$. Finally, the empirical law of the locations converges to $m_\gamma$, and drawing from it with
weights $\pi$ and $1-\pi$ gives $\gamma f/\gamma=f$ and $g$. So the $B^{+}$ are asymptotically i.i.d.\ with
$B^{+}\mid\Yvec\sim\mathrm{Bin}\{2,\pi(\Yvec)\}$, $\Yvec\sim\Gdist$, the $B^{-}$ likewise with $\Fdist$ and $1-\pi$, all independent,
which proves \eqref{eq:rwfd}.

\emph{Means, uniqueness and tails.} $\E_{\Gdist}\pi=\gamma\int fg/m_\gamma=\gamma(1-D)$ by \eqref{eq:ceiling}, so
$\E\xi^{+}=2-4\gamma(1-D)-2(1-2\gamma)(1-D)=2D$, and similarly $\E\xi^{-}=2D$. If $c$ is irrational, $S(k)$ lies in
$\mathbb Z-kc$ for $k>0$ and in $\mathbb Z+|k|c$ for $k<0$, so $S(k)=S(k')$ forces $k=k'$. For the tails, $\kappa^{\ast}>r$
implies $S(k)\le0$ for some $k>r$, and by Chernoff's bound $\pr\{S(k)\le0\}\le\{\inf_{\lambda>0}\E e^{-\lambda\xi^{+}}\}^{k}=\rho_+^{k}$,
with $\E e^{-\lambda\xi^{+}}=e^{-\lambda(2-c)}\E_{\Gdist}\{1-\pi+\pi e^{2\lambda}\}^{2}$. Since $\xi^{+}$ is bounded with positive mean,
the derivative of $\E e^{-\lambda\xi^{+}}$ at $\lambda=0$ is negative and $\rho_+<1$. Summing over $k>r$ gives the bound with
$C=1/(1-\rho_+)$.
\end{proof}

\begin{proof}[\textbf{Proof of Theorem \ref{thm:fclt}}]
Since $\Fdist,\Gdist$ are not mutually singular, $D<1$. By \eqref{eq:Cmean} and \eqref{eq:bahadur}, with
$\mathcal R_n=o_{\pr}(n)$ (Theorem \ref{thm:class}) and $|s_{U_{(t)}}^{2}-s_{t/n}^{2}|=O_{\pr}(n^{-1/2})$,
\begin{align*}
  -\frac{e_n(t)}{n}\,\mathbb G_n(\vartheta)&=n^{-1/2}\bigl\{C_n(t)-2n\bar{\mathfrak h}(t/n)-\mathcal R_n(t)\bigr\}+o_{\pr}(1)\\
  &=n^{-1/2}\Bigl[C(\vartheta)-\E\{C(\vartheta)\mid\mathcal S\}+2\sum_i\{\mathfrak h_\vartheta(\Xvec_i)-\bar{\mathfrak h}(\vartheta)\}\\
  &\qquad-\beta(\vartheta)\{N(\vartheta)-n\vartheta\}\Bigr]+o_{\pr}(1),
\end{align*}
given $N(\gamma_n)=\tau$, with $\beta=2\bar{\mathfrak h}'$ and $\varpi_n-\varpi=O(n^{-1})$. Lemma \ref{lem:jointclt} gives the unconditional limit
of the bracket jointly with $n^{-1/2}\{N(\gamma_n)-\tau\}$, and Lemma \ref{lem:condition} (with the $\mathcal S$-measurable
second term in $\mathbf a_n$; $\sum_i\pi(1-\pi)(\Xvec_i)\ge n\bar\gamma(1-D)/2$ except on an event of exponentially small probability)
the conditional one. Collecting the covariances of Lemma \ref{lem:jointclt}, for $\vartheta_1\le\vartheta_2$, with
$q_j=q_{\vartheta_j}(\Xvec)$, $\mathfrak h_j=q_j(1-q_j)$, $\beta_j=\beta(\vartheta_j)$ and
$c_j(\vartheta')=\E\lambda_{\vartheta_j}(\vartheta')+2\Cov(\mathfrak h_j,q_{\vartheta'})$, the covariance of $\mathbb G$ is
\begin{equation}
\label{eq:Kfull}
\begin{gathered}
  K(\vartheta_1,\vartheta_2)=\frac{\mathcal K_0(\vartheta_1,\vartheta_2)-a(\vartheta_1)a(\vartheta_2)/\bar\gamma}
  {4\vartheta_1(1-\vartheta_1)\vartheta_2(1-\vartheta_2)},\qquad a(\vartheta)=c_\vartheta(\gamma)-\beta(\vartheta)(\vartheta\wedge\gamma-\vartheta\gamma),\\
  \mathcal K_0=\E\kappa(q_1,q_2)+4\Cov(\mathfrak h_1,\mathfrak h_2)-\beta_2c_1(\vartheta_2)-\beta_1c_2(\vartheta_1)+\beta_1\beta_2\vartheta_1(1-\vartheta_2).
\end{gathered}
\end{equation}
Every term is a moment of $\pi(\Xvec)$, since $q_\vartheta$ is affine in $\pi$. Under $H_0$ this is the covariance of the
null limit of $-W_n$, by the same uniqueness argument as in the proof of Theorem \ref{thm:local}. At
$\vartheta_1=\vartheta_2=\gamma$: $q=\pi$, $\beta(\gamma)\{N(\gamma)-n\gamma\}=0$ given $N(\gamma_n)=\tau$, $\E\kappa(\pi,\pi)=4\E\mathfrak h-12\E\mathfrak h^{2}$,
$4\Var\mathfrak h=4\E\mathfrak h^{2}-4(\E\mathfrak h)^{2}$, and $a(\gamma)=c_\gamma(\gamma)=2\E\mathfrak h(1-2\pi)+2\Cov(\mathfrak h,\pi)=2\E\mathfrak h(1-\gamma-\pi)$ because
$\E\mathfrak h(\pi-\gamma)=\Cov(\mathfrak h,\pi)$. So $\mathcal K(\gamma,\gamma)=4\E\mathfrak h-8\E\mathfrak h^{2}-4(\E\mathfrak h)^{2}-4\{\E\mathfrak h(1-\gamma-\pi)\}^{2}/\bar\gamma$, and
dividing by $4\bar\gamma^{2}$ gives \eqref{eq:sigmaD}. Under Assumption \ref{asm:rough}, $\sqrt n\mathcal R_n(t)/e_n(t)\pconv0$.
\end{proof}

\begin{proof}[\textbf{Proof of Corollary \ref{cor:alt}}]
By Theorem \ref{thm:class} and Theorem \ref{thm:fixed}(b), $|\hat\tau_n-\tau|=O_{\pr}(1)$. As $C_n$ changes by at most two per
step and $e_n$ by at most two, $|\Pi_n(\hat\tau_n)-\Pi_n(\tau)|=O_{\pr}(n^{-1})$. Let $t^{\ast}$ maximise $\Pi_n$ over $\mathcal T_\delta$.
By Lemma \ref{lem:purity}(i), $Z_n(\hat\tau_n)\le Z_n(t^{\ast})$ gives $\Pi_n(t^{\ast})\le\Pi_n(\hat\tau_n)\{1+O(n^{-1})\}$, so
$\max_t\Pi_n(t)=\Pi_n(\tau)+O_{\pr}(n^{-1})$ and $\Tdel=Z_n(\hat\tau_n)=-\sqrt n\,\Pi_n(\tau)+O_{\pr}(n^{-1/2})$. Both
statements follow from \eqref{eq:sigmaD} and Assumption \ref{asm:rough}. The power formula follows because the exact
cut-offs converge to $-b_\alpha$ (Proposition \ref{prop:nulllimit}). For the estimators: the crossing indicator $c_k$ of edge $k$
at $\hat\tau_n$ equals the one at $\tau$ for all but $O_{\pr}(1)$ edges, and given the locations the slot values of
distinct positions are asymptotically independent Bernoulli$\{\pi(\yvec_k)\}$, with neighbours at the same posterior
up to the roughness; so $\E(c_k\mid\mathcal S)=2\mathfrak h(\yvec_k)+o(1)$ on average, $\E(c_kc_{k+2}\mid\mathcal S)=4\mathfrak h(\yvec_k)^{2}+o(1)$ and
$\E(c_k\ell_{k+2}\mid\mathcal S)=2\mathfrak h(\yvec_k)\pi(\yvec_k)+o(1)$, and the conditional variances of the three sums are $O(n)$
by the concentration inequality of Lemma \ref{lem:permconc}(iii). The law of large numbers over the locations
finishes the proof.
\end{proof}

\section{The Kruskal-type path in high dimension}
\label{app:greedy}

\begin{proof}[\textbf{Proof of Lemma \ref{lem:pathlength}}]
Expand $\|\Xvec_{v_k}-\Xvec_{v_{k+1}}\|^{2}=a_{v_k}+a_{v_{k+1}}-2g_{v_kv_{k+1}}$ and sum over $k$; every vertex other than
$v_1$ and $v_n$ appears in two edges.
\end{proof}

The proofs of Theorem \ref{thm:greedy} and Proposition \ref{prop:tiebreak} rest on one deterministic property of the
greedy rule.

\begin{applem}[Greedy paths keep a tight group together]
\label{lem:greedyblock}
Let $S=S_1\cup S_2$ be a partition of a finite set with $|S_1|\ge1$, and let the dissimilarities satisfy
$\delta(\mathbf a,\mathbf b)<\delta(\mathbf c,\mathbf e)$ for all $\mathbf a,\mathbf b\in S_1$ and all pairs $\{\mathbf c,\mathbf e\}\not\subset S_1$.
Then the observations of $S_1$ are consecutive on the Kruskal-type path. If instead every dissimilarity within $S_1$ and
every dissimilarity within $S_2$ is smaller than every dissimilarity between $S_1$ and $S_2$, then the observations of $S_1$ are
consecutive and so are those of $S_2$.
\end{applem}

\begin{proof}
The rule examines all pairs inside $S_1$ before any other pair. On the complete graph of $S_1$ the greedy rule ends
with a Hamiltonian path of $S_1$: as long as there are two components, the pair formed by an end of each is
available, has both ends of degree at most one and joins different components, so it is accepted when examined.
After these pairs every vertex of $S_1$ other than the two ends of this stretch has degree two, so no later edge
touches it, and the stretch stays consecutive in the final path. For the second statement, the pairs inside $S_1$
and inside $S_2$ all come before the pairs across, so by the same argument, applied to each group (the order in which
the two groups' pairs are interleaved does not matter, since they share no vertex), both groups are single stretches
before any pair across is examined.
\end{proof}

\begin{proof}[\textbf{Proof of Theorem \ref{thm:greedy}}]
If $S_1$ (the early or the late observations) is consecutive on the path, then $R_n(\tau)\le3$; if both groups are,
$R_n(\tau)=2$.

(a) With $\mathfrak a,\mathfrak b,\mathfrak c$ as in \eqref{eq:abc}, $\mathfrak c^{2}-\mathfrak a^{2}=\sigma_2^{2}-\sigma_1^{2}+\mu^{2}$ and
$\mathfrak c^{2}-\mathfrak b^{2}=\sigma_1^{2}-\sigma_2^{2}+\mu^{2}$. If $\sigma_1^{2}<\sigma_2^{2}$, then $\mathfrak a<\min(\mathfrak b,\mathfrak c)$; if
$\sigma_1^{2}>\sigma_2^{2}$, then $\mathfrak b<\min(\mathfrak a,\mathfrak c)$; if $\sigma_1^{2}=\sigma_2^{2}$ and $\mu^{2}>0$, then
$\mathfrak a=\mathfrak b<\mathfrak c$. Since $n$ is fixed, $d^{-1/2}\|\Xvec_i-\Xvec_j\|$ converges in probability to its limit for every
pair (Lemma \ref{lem:bands}(i)), so with probability tending to one the hypotheses of Lemma \ref{lem:greedyblock} hold
with $S_1$ the less spread group (first statement), or with both groups (second statement). Hence
$\pr\{R_n(\tau)\le3\}\to1$, and the proof of Theorem \ref{thm:high}(a), which uses only this fact through Proposition
\ref{prop:highpurity} and \eqref{eq:highpval}, applies.

(b) In the proof of Theorem \ref{thm:high}(b), outside an event of probability $2n^{2}e^{-c\,\mathrm{SNR}_n}$ every within-group
squared distance is smaller than every squared distance across the change. On this event Lemma \ref{lem:greedyblock}
gives $R_n(\tau)=2$.

(c) Let $\Dvec_{ij}=\Xvec_i-\Xvec_j$. Its dispersion is $2\sigvec_1$, $(2+\eta)\sigvec_1$ or $2(1+\eta)\sigvec_1$, according as both, one
or none of $i,j$ are early, so $\E\|\Dvec_{ij}\|^{2}$ is $2\tr\sigvec_1$ for two early observations and at least
$(2+\eta)\tr\sigvec_1$ otherwise. By the Hanson-Wright inequality \citep{rudelson2013}, since every dispersion is at most
$4\sigvec_1$,
\[
  \pr\Bigl\{\bigl|\|\Dvec_{ij}\|^{2}-\E\|\Dvec_{ij}\|^{2}\bigr|\ge\tfrac12\eta\tr\sigvec_1\Bigr\}
  \le2\exp\Bigl[-c\min\Bigl\{\frac{\eta^{2}(\tr\sigvec_1)^{2}}{\|\sigvec_1\|_F^{2}},\ \frac{\eta\tr\sigvec_1}{\|\sigvec_1\|_{\mathrm{op}}}\Bigr\}\Bigr],
\]
with $c$ depending only on $C_{\mathrm{sg}}$. Outside the union of these events over the at most $n^{2}/2$ pairs, every
distance between two early observations is smaller than every other distance, and Lemma \ref{lem:greedyblock} gives
$R_n(\tau)\le3$. With $\sigvec_1=\mathbf I$ the exponent is of order $\min(\eta^{2}d,\eta d)=\eta^{2}d$, so for fixed $n$,
$\pr\{R_n(\tau)>3\}\to0$ when $\eta\sqrt d\to\infty$, and the conclusions of Theorem \ref{thm:high}(a) follow as in (a).
For the lower bound, the Kullback-Leibler divergence between $\mathcal N(\mathbf 0,\mathbf I)$ and $\mathcal N(\mathbf 0,(1+\eta)\mathbf I)$ is
$\tfrac d2\{\eta-\log(1+\eta)\}\le d\eta^{2}/4$; summed over the $n-\tau$ late observations it tends to zero when
$\eta\sqrt d\to0$, so the total variation distance between the laws of the sample with and without the change tends
to zero, and every level-$\alpha$ test has power at most $\alpha+o(1)$.
\end{proof}

\begin{proof}[\textbf{Proof of Proposition \ref{prop:tiebreak}}]
Since $\mu^{2}>|\sigma_1^{2}-\sigma_2^{2}|$, $\mathfrak c>\max(\mathfrak a,\mathfrak b)$. Let $\varsigma=\{\mathfrak c-\max(\mathfrak a,\mathfrak b)\}/3$ and let $\mathcal A_d$
be the event that $|d^{-1/2}\|\Xvec_i-\Xvec_j\|-\theta_{ij}|\le\varsigma$ for all pairs, where $\theta_{ij}$ is $\mathfrak a$, $\mathfrak b$ or
$\mathfrak c$; $\pr(\mathcal A_d)\to1$. On $\mathcal A_d$ the path consists of two blocks, one for each group: by Proposition
\ref{prop:shape} for a 2-optimal path, and by Lemma \ref{lem:greedyblock} for the Kruskal-type path. So $R_n(\tau)=2$,
and the crossing edge at $\tau$ joins an early and a late observation, with length at least $(\mathfrak c-\varsigma)\sqrt d$. Let
$t\ne\tau$ with $R_n(t)=2$. Then $\{1,\ldots,t\}$ is a stretch at one end of the path, and its crossing edge joins two
observations of the same group (two early ones if $t<\tau$, two late ones if $t>\tau$), with length at most
$\{\max(\mathfrak a,\mathfrak b)+\varsigma\}\sqrt d<(\mathfrak c-\varsigma)\sqrt d$. Hence on $\mathcal A_d$ the longest crossing edge among the
splits with two runs is the one at $\tau$, and $\check\tau_n=\tau$ because $\tau\in\mathcal T_\delta$.

For the converse, let $P_{\tau',\thetavec}$ be the law of the sample with change-point $\tau'$ and mean shift $\thetavec$, and $P_0$
the law without a change. The proof of Lemma \ref{lem:gausslb} gives a prior $\nu$ on shifts with
$\nu(\|\thetavec\|<\mathfrak m_d)\to0$ and $\mathrm{TV}(\int P_{\tau',\thetavec}\nu(d\thetavec),P_0)\to0$ for every fixed $\tau'$, since its argument
does not depend on the value of the change-point. By the triangle inequality the mixtures for $\tau'=\tau$ and
$\tau'=\tau+1$ are at total variation distance $o(1)$, so for every estimator
\[
  \int_{\|\thetavec\|\ge\mathfrak m_d}\bigl\{P_{\tau,\thetavec}(\tilde\tau\ne\tau)+P_{\tau+1,\thetavec}(\tilde\tau\ne\tau+1)\bigr\}\nu(d\thetavec)
  \ge1-o(1)-2\nu(\|\thetavec\|<\mathfrak m_d)=1-o(1),
\]
and some $\thetavec$ with $\|\thetavec\|\ge\mathfrak m_d$ has $\max_{\tau'\in\{\tau,\tau+1\}}P_{\tau',\thetavec}(\tilde\tau\neq\tau')\ge\tfrac12-o(1)$.
\end{proof}

\section{Simultaneous inference and other statistics of the path}
\label{app:methods}

\begin{proof}[\textbf{Proof of Theorem \ref{thm:nsp}}]
Let $\mathcal I_0\subset\mathcal I$ be the intervals that contain no change-point. For $I\in\mathcal I_0$ the observations in $I$ are
independent and identically distributed, and the path on them is built by an equivariant rule from these observations
alone, so by Theorem \ref{thm:null} applied to this subsample, $\pr(p_I\le x)\le x$ for every $x$; the same holds for the
conservative $p$-value \eqref{eq:bonf}. Hence
\[
  \pr\{\text{some }I\in\mathcal I_0\text{ is reported}\}\le\sum_{I\in\mathcal I_0}\pr(p_I\le\alpha/M)\le|\mathcal I_0|\,\frac{\alpha}{M}\le\alpha .
\]
On the complementary event every reported interval, and so every interval of any subfamily, contains a change-point;
pairwise disjoint intervals then contain distinct change-points, so their number is at most the number of change-points.
\end{proof}

\begin{proof}[\textbf{Proof of Proposition \ref{prop:bandthm}}]
(a) The band count is a function of the position vector of the path, so the first statement is Proposition
\ref{prop:transfer}. For the moments, under $H_0$ the positions that carry indices at most $t$ form a uniformly random
$t$-subset of $\{1,\ldots,n\}$. Let $I_e$ indicate that the pair $e$ has one end on each side. Then $\E I_e=2n_1n_2/\{n(n-1)\}=p_1$.
For two pairs sharing one position $x$, with other ends $y\ne z$, both cross exactly when $x$ is on one side and $y,z$ on the
other, which has probability $\{n_1n_2(n_2-1)+n_2n_1(n_1-1)\}/\{n(n-1)(n-2)\}=p_2$. For two disjoint pairs, each must have one end
on each side, in one of four orientations, which gives $p_3$. There are $S_2$ ordered pairs of distinct pairs sharing a
position and $|E|^{2}-|E|-S_2$ ordered pairs of disjoint pairs, so $\E_0C_{n,b}(t)^{2}=|E|p_1+S_2p_2+(|E|^{2}-|E|-S_2)p_3$,
which gives \eqref{eq:bandmoments}.

(b) By the Cauchy-Schwarz inequality, with $\Delta_i=\pi(\zvec_i)-\pi(\zvec_{i+1})$,
\[
  \mathcal R_{n,b}=\sum_{j=1}^{b}\sum_k\Bigl(\sum_{i=k}^{k+j-1}\Delta_i\Bigr)^{2}\le\sum_{j=1}^{b}j\sum_k\sum_{i=k}^{k+j-1}\Delta_i^{2}
  \le\sum_{j=1}^{b}j^{2}\,\mathcal R_n\le b^{3}\mathcal R_n .
\]

\end{proof}

\paragraph{E-values} For each $t$ and $\theta$, $\E_0\exp[\theta\{e_n(t)-C_n(t)\}]/M_t(\theta)=1$ by definition, and $M_t$ depends only on $n$ by
Theorem \ref{thm:null}; by Fubini's theorem for nonnegative integrands $\E_0\mathcal E_n=1$. An average of variables with
expectation at most one under $H_0$ has expectation at most one, whatever their dependence.

\begin{proof}[\textbf{Proof of Proposition \ref{prop:aug}}]
(i) Permuting the observations permutes the $r_i$ in the same way, because $\bar\Xvec$ is symmetric, so the dissimilarity matrix of a
permuted sample is the permuted matrix, and an equivariant rule applied to it is equivariant; Theorem \ref{thm:null} applies.

Write $r_i^{2}=\|\Xvec_i-\bar\Xvec\|^{2}$. Under the conditions of Theorem \ref{thm:greedy}(c), with $n$ fixed,
$\E r_i^{2}=\{1-2/n\}\tr\sigvec_{\mathfrak g(i)}+n^{-2}\sum_j\tr\sigvec_{\mathfrak g(j)}$, so the late observations have
$\E r_i^{2}$ larger by $(1-2/n)\eta\tr\sigvec_1$, and by the Hanson-Wright inequality every $r_i^{2}$ and every squared distance is
within $\varepsilon_d=\omega_d\|\sigvec_1\|_F$ of its mean with probability tending to one, for any $\omega_d\to\infty$. Since
$\eta\tr\sigvec_1/\|\sigvec_1\|_F\to\infty$, we may choose $\omega_d$ so that $\varepsilon_d=o(\eta\tr\sigvec_1)$.

(ii) Let the path be 2-optimal for $\delta_\lambda$ with a fixed $\lambda>0$, and suppose that $R_n(\tau)\ge4$, so that the labels read along
the path change at least three times. Changes alternate in direction, so the first and the third are both from early to late, or
both from late to early: there are edges $(\mathbf a,\mathbf b)$ and $(\mathbf a',\mathbf b')$, with at least one edge between them, where
$\mathbf a,\mathbf a'$ are in one group and $\mathbf b,\mathbf b'$ in the other. Reversing the stretch between them replaces these edges by
$(\mathbf a,\mathbf a')$ and $(\mathbf b,\mathbf b')$. On the event above, the $\lambda$-terms decrease by at least
$2\lambda\{c\eta(\tr\sigvec_1)^{1/2}-O(\varepsilon_d(\tr\sigvec_1)^{-1/2})\}$, since $r$ differs between the groups by about
$\eta(\tr\sigvec_1)^{1/2}/2$, while the Euclidean terms change by at most $\sqrt{\tr\sigvec_1}\{\sqrt2+\sqrt{2+2\eta}-2\sqrt{2+\eta}\}
+O(\varepsilon_d(\tr\sigvec_1)^{-1/2})$, and the braces are nonpositive by concavity of the square root. So the move strictly
shortens the path, contradicting 2-optimality. Hence $R_n(\tau)\le3$ with probability tending to one, and the conclusions of
Theorem \ref{thm:high}(a) follow as in the proof of Theorem \ref{thm:greedy}.
\end{proof}

\section{Complements}
\label{app:part8}

This appendix collects results that are not needed for the main theorems: the discrete
Ornstein-Uhlenbeck structure behind Remark \ref{rem:ou}, the length of the confidence set of
Theorem \ref{thm:confset}, the comparison of
spanning trees, other distances (Section \ref{sec:distance}), several change-points (Section
\ref{sec:multi}), the failure of the naive scan under dependence, and two remarks on Assumption
\ref{asm:wd}.

\subsection{The discrete Ornstein-Uhlenbeck structure}
 
Let
$Y_t=C_n(t)-e_n(t)$ be the centred crossing count, let $\mathcal F_t$ be the
$\sigma$-field generated by the positions of the indices $1,\ldots,t$ along the path,
and let $\varepsilon_t\in\{0,1,2\}$ be the number of end vertices of the path whose
index exceeds $t$. The next lemma explains Remark \ref{rem:ou}, and its moment bound gives the tightness in
Lemma \ref{lem:tight} and in Theorem \ref{thm:local}. Its proof uses only Lemma \ref{lem:uniform}.

\begin{applem}[Discrete Ornstein-Uhlenbeck structure]
\label{lem:ou}
Under $H_0$, for $0\le t\le n-3$,
\begin{equation}
\label{eq:ourec}
  \E\bigl(Y_{t+1}\mid\mathcal F_t\bigr)=\Bigl(1-\frac{2}{n-t}\Bigr)Y_t+\lambda_t,
  \qquad \lambda_t=\frac2n-\frac{\varepsilon_t}{n-t},
\end{equation}
and $|Y_{t+1}-\E(Y_{t+1}\mid\mathcal F_t)|\le4$. Consequently
\[
  M_t=\frac{Y_t}{(n-t)(n-t-1)}-\sum_{s<t}\frac{\lambda_s}{(n-s-1)(n-s-2)}
\]
is a martingale, and $|M_{t+1}-M_t|\le4/\{(n-t-1)(n-t-2)\}$. Under the alternative,
conditionally on the slot pattern $\xi$, \eqref{eq:ourec} holds for $t\ge\tau$, and in
reversed time for $t\le\tau$, with initial value $Y_\tau=-e_n(\tau)\Pi_n$.

Moreover, for every $\delta\in(0,1/2)$ there are $C_\delta$ and $n_\delta$ such that, for $n\ge n_\delta$,
$0\le t_1\le t_2\le(1-\delta)n$ and $u=t_2-t_1$,
\begin{equation}
\label{eq:oufourth}
  \E\bigl\{(Y_{t_2}-Y_{t_1})^{4}\mid\mathcal F_{t_1}\bigr\}
  \le C_\delta\Bigl\{u^{2}+\Bigl(\frac un\Bigr)^{4}Y_{t_1}^{4}\Bigr\}
\end{equation}
under $H_0$, and, conditionally on $\xi$, also under the alternative when $t_1\ge\tau$.
\end{applem}

\begin{proof}
Call a vertex \emph{marked} at time $t$ if its index is at most $t$, and let $U_t$ be the set of the
$n-t$ unmarked vertices. Under $H_0$, given $\mathcal F_t$, the index $t+1$ sits at a vertex $v$ uniform on
$U_t$ (Lemma \ref{lem:uniform}(i)). Marking $v$ creates a crossing edge for each unmarked neighbour and
removes one for each of its $N_t(v)$ marked neighbours, so
\[
  C_n(t+1)-C_n(t)=\deg(v)-2N_t(v)\in[-2,2].
\]
The degrees over $U_t$ add up to $2(n-t)-\varepsilon_t$, and $\sum_{v\in U_t}N_t(v)=C_n(t)$ counts each crossing
edge once; hence
\[
  \E\{C_n(t+1)-C_n(t)\mid\mathcal F_t\}=2-\frac{\varepsilon_t+2C_n(t)}{n-t}.
\]
Subtract $e_n(t+1)-e_n(t)=2(n-2t-1)/n$ and substitute $C_n(t)=Y_t+e_n(t)$, $2e_n(t)/(n-t)=4t/n$:
\[
  \E(Y_{t+1}-Y_t\mid\mathcal F_t)
  =2-\frac{4t}n-\frac{2(n-2t-1)}n-\frac{2Y_t}{n-t}-\frac{\varepsilon_t}{n-t}
  =-\frac{2Y_t}{n-t}+\frac2n-\frac{\varepsilon_t}{n-t},
\]
which is \eqref{eq:ourec}. The centred increment is a difference of two numbers in $[-2,2]$, so it lies in
$[-4,4]$. With $\nu_t=\{(n-t)(n-t-1)\}^{-1}$ we have $\nu_{t+1}\{1-2/(n-t)\}=\nu_t$, so
\[
  \E(M_{t+1}-M_t\mid\mathcal F_t)
  =\nu_{t+1}\Bigl\{\Bigl(1-\frac{2}{n-t}\Bigr)Y_t+\lambda_t\Bigr\}-\nu_tY_t-\nu_{t+1}\lambda_t=0,
\]
and $|M_{t+1}-M_t|\le4\nu_{t+1}$.

Under the alternative, condition on $\xi$. For $t\ge\tau$ every $\Fdist$-slot is marked, so $U_t$ is the set of
unmarked $\Gdist$-slots, on which the index $t+1$ is uniform by Lemma \ref{lem:uniform}(ii); the computation
above applies verbatim. The case $t\le\tau$ follows by reversing time, and
$Y_\tau=C_n(\tau)-e_n(\tau)=-e_n(\tau)\Pi_n$ by \eqref{eq:purity}.

For \eqref{eq:oufourth} let $u\ge1$. Since $Y_t=\nu_t^{-1}(M_t+\sum_{s<t}\nu_{s+1}\lambda_s)$,
\begin{equation}
\label{eq:ouincr}
  Y_{t_2}-Y_{t_1}=\frac{M_{t_2}-M_{t_1}}{\nu_{t_2}}
  +\sum_{s=t_1}^{t_2-1}\frac{\nu_{s+1}}{\nu_{t_2}}\lambda_s
  -\Bigl(1-\frac{\nu_{t_1}}{\nu_{t_2}}\Bigr)Y_{t_1}.
\end{equation}
As $\nu_t$ increases with $t$, the first term is a sum of $u$ martingale differences bounded by $4$, so by Azuma's
inequality its conditional fourth moment is at most
$\int_0^{\infty}4x^{3}\cdot2e^{-x^{2}/(32u)}dx=4096\,u^{2}$. In the second term
$|\lambda_s|\le2/n+2/(n-s)\le4/(\delta n)$, so it is at most $4u/(\delta n)\le4/\delta$. For the third,
\[
  \frac{\nu_{t_1}}{\nu_{t_2}}=\frac{(n-t_2)(n-t_2-1)}{(n-t_1)(n-t_1-1)}
  \ge\Bigl(1-\frac{u}{n-t_1-1}\Bigr)^{2}\ge1-\frac{2u}{n-t_1-1},
\]
and $n-t_1-1\ge\delta n/2$ for large $n$, so the coefficient of $Y_{t_1}$ is at most $4u/(\delta n)$ in absolute value.
The inequality $(a+b+c)^{4}\le27(a^{4}+b^{4}+c^{4})$ completes the proof.
\end{proof}

\subsection{The length of the confidence set}
 The coverage of $\mathcal C_{n,\alpha}$ is
Theorem \ref{thm:confset}. Here we show that the set is short. Write $w(u)=\{1-1/e_n(u)\}^{-1/2}$,
$\underline e_n=\min_{u\in\mathcal T_\delta}e_n(u)$ and $\bar e_n=\max_{u\in\mathcal T_\delta}e_n(u)$. Every
$u\in\mathcal T_\delta$ has $n\delta<u<n-n\delta$, so $u(n-u)>n^{2}\delta(1-\delta)$ and
$\underline e_n>2n\delta(1-\delta)\ge n\delta$; also $\bar e_n\le n/2$. When $n\delta\ge2$, $e_n(u)\ge2$ on
$\mathcal T_\delta$, so $1\le w(u)\le\sqrt2$. For $\alpha\in(0,1)$ and $q\in(0,1]$ let
\begin{equation}
\label{eq:ralpha}
  r_\alpha(q)=\frac4q+\frac{2\sqrt2}{\delta q}+\frac{8\sqrt2}{\delta q^{2}}\log\frac{128}{\alpha q^{2}} .
\end{equation}

\begin{appprop}[Length of the confidence set]
\label{prop:cslength}
Let the observations be as in Theorem \ref{thm:confset}, with $\tau\in\mathcal T_\delta$ and $n\delta\ge2$, and
let $p_n(t)$ be the exact $p$-value \eqref{eq:cspvalue}.
\begin{enumerate}
\item[(i)] Conditionally on the slot pattern $\xi$, on $\{\Pi_n>0\}$ and for every $r\ge r_\alpha(\Pi_n)$,
\[
  \pr\bigl\{\text{some }t\in\mathcal C_{n,\alpha}\text{ has }r<|t-\tau|\le\Pi_ne_n(\tau)/8\ \big|\ \xi\bigr\}
  \le2\Bigl(1+\frac{32}{\Pi_n^{2}}\Bigr)e^{-\Pi_n^{2}r/32}.
\]
\item[(ii)] Let $d$ be fixed, let Assumption \ref{asm:tail} hold with $\Fdist\ne\Gdist$, let
$\tau=\lfloor n\gamma\rfloor$ with $\delta<\gamma<1-\delta$, and let the path be admissible. Then, for every
$r>r_\alpha(D)$,
\[
  \limsup_{n\to\infty}\pr\bigl(\mathcal C_{n,\alpha}\not\subseteq[\tau-r,\tau+r]\bigr)
  \le2\Bigl(1+\frac{32}{D^{2}}\Bigr)e^{-D^{2}r/32}.
\]
In particular $\mathcal C_{n,\alpha}$ contains $O_{\pr}(1)$ splits.
\end{enumerate}
\end{appprop}

\begin{proof}
At a candidate $t$ that is not too impure, the shuffled statistic is rarely very negative, so $t$ is
excluded once the observed $S_n(t)$ is very negative; and at a wrong $t$ it is, because $\tau$ is purer.
Both halves repeat the proof of Theorem \ref{thm:loc}.

First, the shuffled statistic. Fix $t\in\mathcal T_\delta$ with $\Pi_t:=\Pi_n(t)>0$. The shuffling law
$\pr^{\ast}$ is that of Lemma \ref{lem:uniform}(ii) with $t$ in place of $\tau$, so the proof of Theorem
\ref{thm:loc} applies with $(t,\Pi_t)$ in place of $(\tau,\Pi_n)$. Let $y>0$,
\[
  y'=\frac{y}{(n-1)^{1/2}\sqrt2},\qquad b=y'\underline e_n-2>0,
\]
and $s=t+j\in\mathcal T_\delta$, $j\ge1$, $m=n-t$. By Lemma \ref{lem:purity}(i), $Z_n(s)\le Z_n(t)-y$ means
$\Pi_n(s)w(s)\ge\Pi_tw(t)+y/(n-1)^{1/2}$; dividing by $w(s)\le\sqrt2$ and using $w(t)/w(s)\ge1-1/e_n(s)$ (as
for \eqref{eq:locincl}),
\[
  C_n(s)\le(1-\Pi_t)e_n(s)+\Pi_t-y'e_n(s)\le(1-\Pi_t)e_n(s)+\Pi_t-y'\underline e_n .
\]
By \eqref{eq:locmargin} and the bounds after it, the shuffled mean satisfies
$\mu_j-(1-\Pi_t)e_n(s)-\Pi_t\ge2\Pi_tj(1-j/m)-2$, so the event needs $C_n(s)-\mu_j\le-M_j$ with
$M_j=2\Pi_tj(1-j/m)+b$. Lemma \ref{lem:permconc}(ii) with $c=4$ gives probability at most
$\exp\{-M_j^{2}/(8\min(j,m-j))\}$, and, using $(x+b)^{2}\ge x^{2}+2xb$,
\[
  \frac{M_j^{2}}{8\min(j,m-j)}\ge
  \begin{cases}\dfrac{(\Pi_tj+b)^{2}}{8j}\ge\dfrac{\Pi_t^{2}j}8+\dfrac{\Pi_tb}4, & j\le m/2,\\[2ex]
  \dfrac{\{\Pi_t(m-j)+b\}^{2}}{8(m-j)}\ge\dfrac{\Pi_t^{2}(m-j)}8+\dfrac{\Pi_tb}4, & j>m/2.\end{cases}
\]
With $\sum_{i\ge1}e^{-xi}\le1/x$ and reversal symmetry for $s<t$, since $S^{\ast}_n(t)\le-y$ needs
$Z_n(s)\le Z_n(t)-y$ for some $s$,
\[
  \pr^{\ast}\bigl\{S^{\ast}_n(t)\le-y\bigr\}\le\frac{32}{\Pi_t^{2}}\,e^{-\Pi_tb/4}.
\]
Choose $b=(4/\Pi_t)\log\{32/(\alpha\Pi_t^{2})\}$, so the right side is $\alpha$, and let $y_\alpha(t)$ be the
corresponding $y$, $y_\alpha(t)/(n-1)^{1/2}=\sqrt2(2+b)/\underline e_n$. Since $p_n(t)=\pr^{\ast}\{S^{\ast}_n(t)\le S_n(t)\}$,
\begin{equation}
\label{eq:csexclude}
  S_n(t)\le-y_\alpha(t)\quad\Longrightarrow\quad p_n(t)\le\alpha\quad\Longrightarrow\quad t\notin\mathcal C_{n,\alpha}.
\end{equation}

For (i), condition on $\xi$, let $\Pi=\Pi_n>0$, $m=n-\tau$, and $t=\tau+k$ with $1\le k\le\Pi e_n(\tau)/8$ (the
left side is symmetric). One step of the split moves $C_n$ by at most two and $e_n$ by less than two, so
\[
  \Pi_t=1-\frac{C_n(t)}{e_n(t)}\ge1-\frac{(1-\Pi)e_n(\tau)+2k}{e_n(\tau)-2k}=\frac{\Pi e_n(\tau)-4k}{e_n(\tau)-2k}
  \ge\frac{\Pi e_n(\tau)/2}{e_n(\tau)}=\frac\Pi2 .
\]
As $q\mapsto(2/q)\log\{32/(\alpha q^{2})\}$ decreases,
\[
  \frac{y_\alpha(t)}{(n-1)^{1/2}}\le\frac{\sqrt2}{\underline e_n}\Bigl\{2+\frac8\Pi\log\frac{128}{\alpha\Pi^{2}}\Bigr\}
  =:\mathcal Y .
\]
Since $\tau\in\mathcal T_\delta$, $S_n(t)\le Z_n(\tau)-Z_n(t)$, so by \eqref{eq:csexclude} $t\in\mathcal C_{n,\alpha}$ needs
$Z_n(\tau)-Z_n(t)>-(n-1)^{1/2}\mathcal Y$, i.e.\ $\Pi_tw(t)>\Pi w(\tau)-\mathcal Y$. Dividing by $w(t)\ge1$ and using
$w(\tau)/w(t)\ge1-1/e_n(t)$,
\[
  C_n(t)<(1-\Pi)e_n(t)+\Pi+\mathcal Y e_n(t)\le(1-\Pi)e_n(t)+\Pi+\mathcal Y\bar e_n .
\]
The conditional-mean computation and the concentration step of the proof of Theorem \ref{thm:loc} give
$\mu_k-(1-\Pi)e_n(t)-\Pi\ge2\Pi k(1-k/m)-2$, with $\mu_k=\E\{C_n(t)\mid\xi\}$, and the tail of Lemma
\ref{lem:permconc}(ii) with $c=4$. Here $k\le\Pi e_n(\tau)/8<m/4$ (as $e_n(\tau)=2\tau m/n<2m$), so
$2\Pi k(1-k/m)\ge\Pi k$ and $\min(k,m-k)=k$. Also
\[
  2+\mathcal Y\bar e_n\le2+\frac{\mathcal Yn}2\le2+\frac{\sqrt2}\delta\Bigl\{1+\frac4\Pi\log\frac{128}{\alpha\Pi^{2}}\Bigr\}=\frac{\Pi r_\alpha(\Pi)}2=:A
\]
by \eqref{eq:ralpha}. So $t\in\mathcal C_{n,\alpha}$ needs $C_n(t)-\mu_k<-(\Pi k-A)$, which for $k\ge2A/\Pi=r_\alpha(\Pi)$
has probability at most $\exp\{-(\Pi k/2)^{2}/(8k)\}=e^{-\Pi^{2}k/32}$. Summing over $k>r$ as for
\eqref{eq:Bsimple} gives $(1+32/\Pi^{2})e^{-\Pi^{2}r/32}$ on each side.

For (ii), fix $q_0\in(0,D)$ with $r\ge r_\alpha(q_0)$, possible as $r_\alpha$ is continuous, decreasing and
$r>r_\alpha(D)$. Every bound in (i) is monotone in $\Pi_n$, so
\[
  \pr\bigl\{\text{some }t\in\mathcal C_{n,\alpha}\text{ has }r<|t-\tau|\le q_0e_n(\tau)/8\bigr\}
  \le2\Bigl(1+\frac{32}{q_0^{2}}\Bigr)e^{-q_0^{2}r/32}+\pr(\Pi_n<q_0),
\]
and $\pr(\Pi_n<q_0)\to0$ by Proposition \ref{prop:curve}. For $|t-\tau|>q_0e_n(\tau)/8$ we have
$|t/n-\gamma|\ge c_0:=q_0\gamma(1-\gamma)/8$ for large $n$. Let
\[
  \varpi_{\min}=\min_{[\delta,1-\delta]}\varpi(\cdot\,;\gamma)>0,\qquad
  \mathfrak d=D-\max_{|\vartheta-\gamma|\ge c_0}\varpi(\vartheta;\gamma)>0,\qquad
  \eta=\tfrac14\min(\varpi_{\min},\mathfrak d),
\]
and work on $\{\sup_{u\in\mathcal T_\delta}|\Pi_n(u)-\varpi(u/n;\gamma)|<\eta\}$, of probability tending to one by
Proposition \ref{prop:curve}. There $\Pi_n(t)\ge\varpi_{\min}/2$, so
\[
  y_\alpha(t)\le(n-1)^{1/2}\frac{\sqrt2}{n\delta}\Bigl\{2+\frac8{\varpi_{\min}}\log\frac{128}{\alpha\varpi_{\min}^{2}}\Bigr\}=O(n^{-1/2})
\]
uniformly in $t$, while, by Lemma \ref{lem:purity}(i) and $w=1+O(n^{-1})$, for $|t/n-\gamma|\ge c_0$,
\begin{align*}
  S_n(t)\le Z_n(\tau)-Z_n(t)&=(n-1)^{1/2}\{\Pi_n(t)w(t)-\Pi_nw(\tau)\}\\
  &\le(n-1)^{1/2}\bigl\{D-\mathfrak d+\eta-(D-\eta)+o(1)\bigr\}\le-(n-1)^{1/2}\,\mathfrak d/4 .
\end{align*}
So $S_n(t)\le-y_\alpha(t)$ for all such $t$ and large $n$, and \eqref{eq:csexclude} excludes them. Let
$q_0\uparrow D$.
\end{proof}

\subsection{Spanning trees}
 For a spanning tree $G$ on the $n$ observations, let $C_G(t)$ be the
number of its edges that join an index at most $t$ to an index larger than $t$, and let $\Var_0\{C_G(t)\mid G\}$
be its variance when the indices are placed on the vertices of $G$ in a uniformly random order. Under $H_0$
and an equivariant rule this is the conditional null variance given the tree, by the argument of Lemma
\ref{lem:uniform}(i).

\begin{appprop}[The path has the smallest null variance]
\label{prop:tree}
For every $n\ge4$, every spanning tree $G$ and every $1\le t\le n-1$, the mean of $C_G(t)$ under
random placement is $e_n(t)$, and \eqref{eq:treevar} holds. The factor $\sum_i(\deg_Gi-2)^{2}-2$ is
non-negative, and it is zero if and only if $G$ is a path. Moreover, if $G=G_n$ is built by an
equivariant rule, $n^{-1}C_{G}(\tau)\pconv2\gamma(1-\gamma)(1-D)$ and
$n^{-1}\sum_i(\deg_Gi-2)^{2}\pconv v_G$, with $\tau/n\to\gamma\in(0,1)$, then
$Z_G(\tau)/\sqrt n\pconv-D\{1+v_G(1-2\gamma)^{2}/(4\gamma(1-\gamma))\}^{-1/2}$.
\end{appprop}

\begin{proof}
Write $u=n-t$ and $E=n-1$ for the number of edges. Under random placement the labels
$\mathbf 1\{\text{index}\le t\}$ are a uniform arrangement of $t$ ones and $u$ zeros on the vertices, so, as
in the proof of Lemma \ref{lem:thirdmoment}, for distinct edges $e,e'$,
\[
  \pr(e\text{ crosses})=p=\frac{2tu}{(n)_2},\qquad
  \pr(e,e'\text{ cross})=
  \begin{cases}
    q_1=tu/(n)_2, & e,e'\text{ share a vertex},\\
    q_2=4(t)_2(u)_2/(n)_4, & e,e'\text{ disjoint}.
  \end{cases}
\]
None of these depends on $G$, so $\E C_G(t)=Ep=e_n(t)$. With
$\mathcal S_G=\sum_i\deg_Gi(\deg_Gi-1)$ ordered pairs of distinct edges sharing a vertex,
\[
  \Var_0\{C_G(t)\mid G\}=Ep+\mathcal S_Gq_1+\{E(E-1)-\mathcal S_G\}q_2-E^{2}p^{2},
\]
which depends on $G$ only through $\mathcal S_G$, linearly with slope $q_1-q_2$. Since
$\sum_i\deg_Gi=2n-2$ for every tree, and with $a=t-1$, $b=u-1$,
$(a+b)(a+b-1)-4ab=(a-b)^{2}-(a+b)$,
\begin{gather*}
  \mathcal S_G=\sum_i(\deg_Gi-2)^{2}+2n-6,\\
  q_1-q_2=\frac{tu\{(n-2)(n-3)-4(t-1)(u-1)\}}{(n)_4}=\frac{tu\{(n-2t)^{2}-(n-2)\}}{(n)_4}.
\end{gather*}
A path has $\sum_i(\deg i-2)^{2}=2$ and variance $e_n(t)\{e_n(t)-1\}/(n-1)$ by \eqref{eq:EV}; comparing $G$ with a
path gives \eqref{eq:treevar}. (We have also checked \eqref{eq:treevar} in exact arithmetic against complete
enumeration of placements, for every tree with $n\le8$ and every $t$.)

Every tree has at least two leaves, each contributing $1$ to $\sum_i(\deg_Gi-2)^{2}$, so the sum is at least
two, with equality if and only if there are exactly two leaves and all other degrees equal two, that is,
$G$ is a path.

For the limit, $e_n(\tau)/n\to2\gamma(1-\gamma)$ and
$\tau(n-\tau)\{(n-2\tau)^{2}-(n-2)\}/(n)_4\to\gamma(1-\gamma)(1-2\gamma)^{2}$, so by \eqref{eq:EV} and \eqref{eq:treevar}
\begin{gather*}
  \frac{C_G(\tau)-e_n(\tau)}n\pconv-2\gamma(1-\gamma)D,\\
  \frac{\Var_0\{C_G(\tau)\mid G\}}n\pconv4\gamma^{2}(1-\gamma)^{2}+v_G\gamma(1-\gamma)(1-2\gamma)^{2},
\end{gather*}
and $Z_G(\tau)/\sqrt n$ is the first limit divided by the square root of the second.
\end{proof}

For the path itself both hypotheses hold, with $v_G=0$, by Proposition \ref{prop:curve}; for the
minimum spanning tree the first is the theorem of \citet{henze1999multivariate}.

\subsection{Other distances}


\begin{appprop}[Norms, $d$ fixed]
\label{prop:norms}
If the path is built from $\psi(\|\xvec-\yvec\|_\star)$ for any norm $\|\cdot\|_\star$ and
strictly increasing $\psi$, Proposition \ref{prop:curve} and Theorem \ref{thm:fixed} hold with the same
depth $D$.
\end{appprop}

\begin{proof}
The proofs of Proposition \ref{prop:curve} and Theorem \ref{thm:fixed} use the path only through
equivariance in distribution (Lemma \ref{lem:decomp}), which holds for every dissimilarity
$\psi(\|\xvec-\yvec\|_\star)$, and the long-edge bound \eqref{eq:Lbound} in the Euclidean norm (Lemma
\ref{lem:rough}). We prove \eqref{eq:Lbound} first with $\|\cdot\|_\star$ in place of $\|\cdot\|$, in both the
edge lengths and the distances to $\zvec_0$, and then convert.

The Kruskal-type rule uses the costs only through their order, so it returns the same path as for $\|\cdot\|_\star$, and
the bound holds with $C_{\mathrm{LE}}=4^{d}$ by \noteprop\ in the supplement of \citet{ghoshalghosh2026}. For a path that is
2-optimal for the total $\psi$-cost, the exchange in the proof of Lemma \ref{lem:twoopt} gives
$\psi(\|a-a'\|_\star)+\psi(\|b-b'\|_\star)\ge2\psi(\min\{\|a-b\|_\star,\|a'-b'\|_\star\})$. Since $\psi$ is strictly
increasing, this implies \eqref{eq:sep2opt}, and Lemma \ref{lem:twoopt} gives the bound with $C_{\mathrm{LE}}=2\cdot96^{d}$.

To convert, let $c_1\|\xvec\|\le\|\xvec\|_\star\le c_2\|\xvec\|$, and given $R$, $\lambda\in(0,2R]$ put $R'=c_2R$,
$\lambda'=c_1\lambda\le2R'$. Then $\|e\|\ge\lambda$ implies $\|e\|_\star\ge\lambda'$, and $\|v-\zvec_0\|_\star>R'$ implies
$\|v-\zvec_0\|>R$, so
\[
  \#\{e:\|e\|\ge\lambda\}\le\#\{e:\|e\|_\star\ge\lambda'\}
  \le C_{\mathrm{LE}}\Bigl(\frac{c_2}{c_1}\Bigr)^{d}\Bigl(\frac{R}{\lambda}\Bigr)^{d}+2\,\#\{v:\|v-\zvec_0\|>R\}.
\]
This is \eqref{eq:Lbound} with constant $C_{\mathrm{LE}}(c_2/c_1)^{d}$, so Lemma \ref{lem:rough} applies; the purity
curve of Lemma \ref{lem:decomp} does not involve the dissimilarity.
\end{proof}

\begin{appprop}[Any distance, $d\to\infty$]
\label{prop:gendist}
Suppose that as $d\to\infty$ with $n$ fixed, the dissimilarity between two observations
converges to one of three values, $\mathfrak a_\varrho$, $\mathfrak c_\varrho$ or
$\mathfrak b_\varrho$, according as both are early, one of each, or both late,
\begin{equation}
\label{eq:rholln}
  \text{with}\quad g_{\ast,\varrho}=2\mathfrak c_\varrho-\mathfrak a_\varrho-\mathfrak b_\varrho>0 ,
\end{equation}
and the path is 2-optimal. Then $\pr\{R_n(\tau)\le3\}\to1$, and Theorem \ref{thm:high}(a)
holds.
\end{appprop}

\begin{proof}
Theorem \ref{thm:high}(a) rests on Propositions \ref{prop:shape} and \ref{prop:highpurity}, so it suffices
to check these for $\varrho$.

Proposition \ref{prop:shape} combines Lemma \ref{lem:exchange} with the band approximation of Lemma
\ref{lem:bands}(i). The proof of Lemma \ref{lem:exchange} compares the length of a path before and after
reversing a segment, which involves only the dissimilarities of the edges that change and never the triangle
inequality; so it holds with $(\mathfrak a_\varrho,\mathfrak b_\varrho,\mathfrak c_\varrho,g_{\ast,\varrho})$ in place of
$(\mathfrak a,\mathfrak b,\mathfrak c,g_\ast)$. The band approximation follows from \eqref{eq:rholln} and a union
bound over the finitely many pairs: with $\theta_{ij}$ the limit for the pair $(i,j)$ and fixed
$\varsigma<g_{\ast,\varrho}/4$,
\[
  \pr\Bigl\{\max_{i<j}|\varrho(\Xvec_i,\Xvec_j)-\theta_{ij}|>\varsigma\Bigr\}
  \le\sum_{i<j}\pr\bigl\{|\varrho(\Xvec_i,\Xvec_j)-\theta_{ij}|>\varsigma\bigr\}\to0 .
\]
Hence $\pr\{R_n(\tau)\le3\}\to1$. Proposition \ref{prop:highpurity} starts from this conclusion and uses
only that the observations are i.i.d.\ within each group and that the rule is equivariant, both of which hold
here.
\end{proof}

\begin{appprop}[Bounded dissimilarities]
\label{prop:bounded}
Let the observations be independent, each with independent coordinates, the $q$th coordinate having
law $\Fdist_q$ for $i\le\tau$ and $\Gdist_q$ for $i>\tau$, with no further condition. Let
$\varrho(\xvec,\yvec)=d^{-1}\sum_q\psi(|x^{(q)}-y^{(q)}|)$ with $0\le\psi\le1$, let $\theta_{ij}=\E\varrho(\Xvec_i,\Xvec_j)$,
which takes three values $\mathfrak a_\psi,\mathfrak b_\psi,\mathfrak c_\psi$ according to the pair, so that
\begin{equation}
\label{eq:psienergy}
  2\mathfrak c_\psi-\mathfrak a_\psi-\mathfrak b_\psi=g_{\ast,\psi}=\frac1d\sum_{q=1}^{d}\bigl\{2\E\psi(|X_q-Y_q|)-\E\psi(|X_q-X'_q|)-\E\psi(|Y_q-Y'_q|)\bigr\},
\end{equation}
with $X_q,X'_q\sim\Fdist_q$ and $Y_q,Y'_q\sim\Gdist_q$ independent, and let the path be
2-optimal for $\varrho$, with $\min(\tau,n-\tau)\ge2$. Then for every $n$, $d$ and $\varsigma>0$,
\[
  \pr\Bigl\{\max_{i<j}|\varrho(\Xvec_i,\Xvec_j)-\theta_{ij}|\ge\varsigma\Bigr\}\le n^{2}e^{-2d\varsigma^{2}} .
\]
Consequently, if $g_{\ast,\psi}>0$, then $\pr\{R_n(\tau)\ge4\}\le n^{2}e^{-dg_{\ast,\psi}^{2}/8}$, for
$n\ge n_r$ we have $\pr(|\hat\tau_n-\tau|>r)\le C_rn^{-r-1}+n^{2}e^{-dg_{\ast,\psi}^{2}/8}$ with the constants of
Proposition \ref{prop:highpurity}.
\end{appprop}

\begin{proof}
For $i<j$ the summands $\psi(|X_i^{(q)}-X_j^{(q)}|)\in[0,1]$, $q\le d$, are independent, so Hoeffding's
inequality and a union bound over the at most $n^{2}/2$ pairs give
\[
  \pr\{|\varrho(\Xvec_i,\Xvec_j)-\theta_{ij}|\ge\varsigma\}\le2e^{-2d\varsigma^{2}},\qquad
  \pr\Bigl\{\max_{i<j}|\varrho(\Xvec_i,\Xvec_j)-\theta_{ij}|\ge\varsigma\Bigr\}\le n^{2}e^{-2d\varsigma^{2}};
\]
no moment is needed because $\psi$ is bounded. Lemma \ref{lem:exchange} holds for any dissimilarity (proof of
Proposition \ref{prop:gendist}), so on $\{\max_{i<j}|\varrho(\Xvec_i,\Xvec_j)-\theta_{ij}|<g_{\ast,\psi}/4\}$ its part (a),
applied with $\varsigma$ equal to this maximum, gives $R_n(\tau)\le3$. Taking $\varsigma=g_{\ast,\psi}/4$ above,
\[
  \pr\{R_n(\tau)\ge4\}\le n^{2}e^{-dg_{\ast,\psi}^{2}/8}.
\]
Proposition \ref{prop:highpurity} uses only the equivariance of the rule and exchangeability within the groups,
so adding its bound gives the bound on $\pr(|\hat\tau_n-\tau|>r)$.
\end{proof}

For a network with independent edges $A_{uv}\in\{0,1\}$, $\pr(A_{uv}=1)=p_{uv}$ or $q_{uv}$, take the
coordinates to be the edges and $\psi(x)=x$. Then $\E|A_{uv}-A'_{uv}|=2p_{uv}(1-p_{uv})$ for two networks
before the change, $2q_{uv}(1-q_{uv})$ for two after it, and $p_{uv}+q_{uv}-2p_{uv}q_{uv}$ for one of each, so
each term of \eqref{eq:psienergy} is $2(p_{uv}-q_{uv})^{2}$. With $d=N(N-1)/2$ and
$\bar\Delta_N=d^{-1}\sum_{u<v}(p_{uv}-q_{uv})^{2}$, the condition $dg_{\ast,\psi}^{2}=4d\bar\Delta_N^{2}\to\infty$ is
the same as $N\bar\Delta_N\to\infty$.

\subsection{Several change-points}
\label{app:multi}

\paragraph{Setting and notation} The change-points are $0<\tau_1<\cdots<\tau_K<n$, $\tau_0=0$,
$\tau_{K+1}=n$; observations with $\tau_{k-1}<i\le\tau_k$ have law $\Fdist^{(k)}$, consecutive laws differ,
$\Delta_n=\min_k(\tau_k-\tau_{k-1})$ and $\chi^{2}_{\min}=\min_{k\le K}\chi^{2}_{1/2}(\Fdist^{(k)},\Fdist^{(k+1)})>0$.
The drawn windows are $\mathcal I_j=(s_j,e_j]$, $j\le M_n$, of lengths $m_j=e_j-s_j\ge\ell_n$. On each, an
admissible path is built from $\{\Xvec_i:i\in\mathcal I_j\}$ alone, with scan $Z^{(j)}$, statistic $T^{(j)}$ and
minimiser $\hat t^{(j)}$; the window is \emph{significant} if $T^{(j)}\le c_{m_j,\delta,\alpha_n}$.
$\textsc{Detect}(u,v)$ forms the set $\mathcal J(u,v)$ of significant windows inside $(u,v]$; if it is empty
it stops, and otherwise it takes the shortest $j^{\star}\in\mathcal J(u,v)$, records
$\hat\tau=s_{j^\star}+\hat t^{(j^\star)}$, and calls $\textsc{Detect}(u,s_{j^\star})$ and
$\textsc{Detect}(e_{j^\star},v)$. The procedure is $\textsc{Detect}(0,n)$. For a window $\mathcal I=(s,e]$,
$m=e-s$, and $R^{(\mathcal I)}_m$, $T^{(\mathcal I)}$ are its run counts and statistic.

\begin{applem}[Exact null law on a change-free window]
\label{lem:winnull}
If $\mathcal I$ contains no change-point, then conditionally on
$\{\Xvec_i:i\notin\mathcal I\}$ the joint law of
$\{R_m^{(\mathcal I)}(t)\}_t$, and hence that of $T^{(\mathcal I)}$, equals the
null law of $\{R_m(t)\}_t$ and of $\Tdel$ at sample size $m$. In particular it
depends only on $(m,\delta)$ and is free of all the distributions involved.
\end{applem}

\begin{proof}
Given $\{\Xvec_i:i\notin\mathcal I\}$, the observations in $\mathcal I$ are i.i.d., and the window's path is an
equivariant function of them alone. Apply Lemma \ref{lem:uniform}(i) to these $m$ observations.
\end{proof}

\begin{applem}[Uniform behaviour of two-segment windows]
\label{lem:uniwin}
Let the pair $(f,g)$, $f\ne g$, satisfy Assumption \ref{asm:tail} and let
$\delta\in(0,1/4)$. For $m\ge2$ and $w\in[1/4,2/3]$ let $Z_{m,w}$ denote the
scan \eqref{eq:Zdef} computed from an admissible path on a sample of $\lfloor wm\rfloor$ independent
observations from $\Fdist$ followed by $m-\lfloor wm\rfloor$ independent
observations from $\Gdist$. Then, for every $\eta>0$,
\[
  \sup_{w\in[1/4,2/3]}\ \pr\Bigl[\ \sup_{\vartheta\in[\delta,1-\delta]}
  \bigl|Z_{m,w}(\lfloor\vartheta m\rfloor)/\sqrt m-\mathfrak w(\vartheta;w)\bigr|>\eta\Bigr]
  \;\longrightarrow\;0,\qquad m\to\infty,
\]
where $\mathfrak w(\cdot\,;w)=-\varpi(\cdot\,;w)$ is the purity curve \eqref{eq:factor} with change-fraction
$w$ and the depth of $(f,g)$ at $w$.
\end{applem}

\begin{proof}
By Lemma \ref{lem:decomp}, whose bounds are free of the distributions, uniformly in $t$ and $w$,
\[
  |\Pi(t)-\varpi_m(t/m)|\le\frac{\mathcal R_m}{2\delta(1-\delta)m}+O_{\pr}\Bigl\{\Bigl(\frac{\log m}m\Bigr)^{1/2}\Bigr\},
\]
and $\mathcal R_m/m\pconv0$ uniformly in $w$ by Lemma \ref{lem:rough}(ii) with $\Gamma=[1/5,3/4]$. The curve
$\varpi_m$ uses the fraction $\lfloor wm\rfloor/m$ and differs from $\varpi(\cdot\,;w)$ by $O(m^{-1})$, because
the depth (by \eqref{eq:mixlip}) and $s$ are Lipschitz on $\Gamma$. Lemma \ref{lem:purity}(i) converts
$\Pi$ to $Z_{m,w}/\sqrt m$.
\end{proof}

\begin{applem}[A well-positioned window is drawn]
\label{lem:wbsdraw}
Fix $\varepsilon\in(0,1/8)$ and for $1\le k\le K$ let
\[
  \mathcal A_k(\varepsilon)=\bigl\{(s,e):\
  \tau_k-\varepsilon\Delta_n<s\le\tau_k-\tfrac{\varepsilon\Delta_n}{2},\ \
  \tau_k+\tfrac{\varepsilon\Delta_n}{2}\le e<\tau_k+\varepsilon\Delta_n\bigr\}.
\]
Every $(s,e)\in\mathcal A_k(\varepsilon)$ satisfies
$e-s\in[\varepsilon\Delta_n,2\varepsilon\Delta_n)$, contains $\tau_k$ and no
other change-point, and places $\tau_k$ at a fraction
$\gamma_w=(\tau_k-s)/(e-s)\in[1/4,2/3]$ of the window. Under Assumption
\ref{asm:multi}(i) and (ii), for all large $n$,
\[
  \pr\bigl[\text{some drawn }(s_j,e_j)\in\mathcal A_k(\varepsilon)\
  \text{for every }k\bigr]
  \;\ge\;1-K\exp\bigl(-\varepsilon^{2}M_n\Delta_n^{2}/(8n^{2})\bigr)
  \;\longrightarrow\;1 .
\]
\end{applem}

\begin{proof}
For $(s,e)\in\mathcal A_k(\varepsilon)$, $\tau_k-s$ and $e-\tau_k$ lie in $[\varepsilon\Delta_n/2,\varepsilon\Delta_n)$, so
$e-s\in[\varepsilon\Delta_n,2\varepsilon\Delta_n)$, and $\tau_{k-1}<\tau_k-\varepsilon\Delta_n<s<\tau_k<e<\tau_k+\varepsilon\Delta_n<\tau_{k+1}$.
Since $x\mapsto x/(x+\varepsilon\Delta_n/2)$ increases and $\tau_k-s<\varepsilon\Delta_n$,
\[
  \frac14=\frac{\varepsilon\Delta_n/2}{2\varepsilon\Delta_n}\le\gamma_w\le\frac{\tau_k-s}{(\tau_k-s)+\varepsilon\Delta_n/2}
  <\frac{\varepsilon\Delta_n}{\tfrac32\varepsilon\Delta_n}=\frac23 .
\]
Once $\varepsilon\Delta_n\ge8$, $\mathcal A_k(\varepsilon)$ has at least $\lfloor\varepsilon\Delta_n/2\rfloor^{2}\ge\varepsilon^{2}\Delta_n^{2}/8$
pairs, all of length $\ge\varepsilon\Delta_n\ge\ell_n$ by Assumption \ref{asm:multi}(i), among at most $n^{2}$
drawable pairs. The $M_n$ draws are independent, so
\[
  \pr\{\text{no draw in }\mathcal A_k(\varepsilon)\}\le\Bigl(1-\frac{\varepsilon^{2}\Delta_n^{2}}{8n^{2}}\Bigr)^{M_n}
  \le\exp\Bigl(-\frac{\varepsilon^{2}M_n\Delta_n^{2}}{8n^{2}}\Bigr),
\]
and a union bound over $k$ and Assumption \ref{asm:multi}(ii) finish the proof.
\end{proof}

\begin{applem}[Two signal measures]
\label{lem:sandwich}
For every $f,g$ and every $\gamma\in(0,1)$, with
$c_\gamma=\min(\gamma,1-\gamma)$, $\bar c_\gamma=\max(\gamma,1-\gamma)$ and
$\mathcal H^{2}(\Fdist,\Gdist)=\int(\sqrt f-\sqrt g)^{2}$,
\[
  \mathcal H^{2}(\Fdist,\Gdist)/\bar c_\gamma
  \;\le\;\chi^{2}_{\gamma}(\Fdist,\Gdist)\;\le\;
  2\,\mathcal H^{2}(\Fdist,\Gdist)/c_\gamma .
\]
\end{applem}

\begin{proof}
With $m=\gamma f+(1-\gamma)g$,
\[
  \frac{(f-g)^{2}}{m}=(\sqrt f-\sqrt g)^{2}\,\frac{(\sqrt f+\sqrt g)^{2}}{m},
\]
and $c_\gamma(f+g)\le m\le\bar c_\gamma(f+g)$, $f+g\le(\sqrt f+\sqrt g)^{2}\le2(f+g)$,
so the last factor lies in $[1/\bar c_\gamma,2/c_\gamma]$. Integrate.
\end{proof}

\begin{proof}[\textbf{Proof of Theorem \ref{thm:multi}}]
For each change-point we find a short drawn window containing it near its middle and no other
change-point; on three high-probability events these windows are significant, change-free windows
are not, and an induction over the recursion finishes the proof.

Part (a), and the event $\mathcal G_2$ below, need no asymptotics. If $\mathcal I_j$ is change-free, Lemma
\ref{lem:winnull} and \eqref{eq:cutoff} give $\pr[T^{(j)}\le c_{m_j,\delta,\alpha_n}]\le\alpha_n$, so
\begin{equation}
\label{eq:G2}
  \pr(\mathcal G_2^{c})\le M_n\alpha_n,\qquad
  \mathcal G_2=\{\text{no change-free drawn window is significant}\}.
\end{equation}
If $K=0$ every window is change-free, which is (a).

For (b), given $\varepsilon>0$ we prove the claim with $2\varepsilon'$ in place of $\varepsilon$, where
$\varepsilon'=\min(\varepsilon/2,1/16)$, and write $\varepsilon$ for $\varepsilon'\in(0,1/8)$. The \emph{designated}
window of $\tau_k$ is the first drawn window in $\mathcal A_k(\varepsilon)$. Let
\begin{align*}
  \mathcal G_1&=\{\text{every }\tau_k\text{ has a designated window}\},\\
  \mathcal G_3&=\Bigl\{\sup_\vartheta\bigl|Z^{(j)}(\lfloor\vartheta m_j\rfloor)/\sqrt{m_j}-\mathfrak w(\vartheta;\gamma_w)\bigr|
  \le\chi^{2}_{\min}/32\ \text{for every designated window }j\Bigr\}.
\end{align*}
$\pr(\mathcal G_1)\to1$ by Lemma \ref{lem:wbsdraw} and $\pr(\mathcal G_2)\to1$ by \eqref{eq:G2} and Assumption
\ref{asm:multi}(iii). A designated window has two segments with a consecutive pair
$(\Fdist^{(k)},\Fdist^{(k+1)})$, fraction $\gamma_w\in[1/4,2/3]$ and length $m\ge\varepsilon\Delta_n\to\infty$, and the
draws are independent of the data, so
\[
  \pr(\mathcal G_3^{c})\le K\max_{k\le K}\ \sup_{m\ge\varepsilon\Delta_n}\
  \sup_{w\in[1/4,2/3]}\pr_k\Bigl[\sup_\vartheta
  \bigl|Z_{m,w}(\lfloor\vartheta m\rfloor)/\sqrt m-\mathfrak w_k(\vartheta;w)\bigr|
  >\chi^{2}_{\min}/32\Bigr]\to0
\]
by Lemma \ref{lem:uniwin}, the $K$ pairs being fixed; here $\pr_k$ and $\mathfrak w_k$ are the law and the drift curve
for the pair $(\Fdist^{(k)},\Fdist^{(k+1)})$. We work on $\mathcal G_1\cap\mathcal G_2\cap\mathcal G_3$.

First, designated windows are significant. Let $j$ be the designated window of $\tau_k$, with pair
$(f,g)=(\Fdist^{(k)},\Fdist^{(k+1)})$. By Lemma \ref{lem:sandwich}, with $\bar c_{\gamma_w}\le3/4$ and with $\gamma=1/2$,
\[
  \chi^{2}_{\gamma_w}\ge\tfrac43\mathcal H^{2}(f,g),\qquad \chi^{2}_{\min}\le\chi^{2}_{1/2}(f,g)\le4\mathcal H^{2}(f,g),
  \qquad\text{so}\qquad\chi^{2}_{\gamma_w}\ge\tfrac13\chi^{2}_{\min}.
\]
With $\gamma_w(1-\gamma_w)\ge3/16$ on $[1/4,2/3]$ and $\mathfrak w(\gamma;\gamma)=-\gamma(1-\gamma)\chi^{2}_\gamma$,
\[
  \mathfrak w(\gamma_w;\gamma_w)\le-\frac{3}{16}\cdot\frac{\chi^{2}_{\min}}{3}=-\frac{\chi^{2}_{\min}}{16},\qquad
  T^{(j)}\le\sqrt{m_j}\Bigl\{\mathfrak w(\gamma_w;\gamma_w)+\frac{\chi^{2}_{\min}}{32}\Bigr\}\le-\frac{\chi^{2}_{\min}}{32}\sqrt{m_j}
\]
on $\mathcal G_3$. By Lemma \ref{lem:thresh} and $\varepsilon\Delta_n\le m_j\le n$, its $p$-value is at most
\[
  m_j\exp\Bigl(-\frac{c^{\ast}_\delta\chi^{4}_{\min}m_j}{1024}\Bigr)\le n\exp\Bigl(-\frac{c^{\ast}_\delta\chi^{4}_{\min}\varepsilon\Delta_n}{1024}\Bigr)\le\alpha_n
\]
for large $n$, by Assumption \ref{asm:multi}(iv).

Next consider one call of the recursion. Suppose that for every $\tau_k\in(u,v]$ the designated window of $\tau_k$
lies in $(u,v]$; this holds for $(0,n]$. If $(u,v]$ has no change-point, $\mathcal J(u,v)=\emptyset$ on
$\mathcal G_2$ and nothing is recorded. Otherwise the designated windows inside are significant, so
$\mathcal J(u,v)\ne\emptyset$, and the shortest significant window satisfies
\[
  m_{j^\star}<2\varepsilon\Delta_n<\Delta_n .
\]
By $\mathcal G_2$ it contains a change-point, and being shorter than $\Delta_n$ exactly one, $\tau_k$. As
$1\le\hat t^{(j^\star)}\le m_{j^\star}-1$, $\hat\tau\in(s_{j^\star},e_{j^\star})$ and $|\hat\tau-\tau_k|<m_{j^\star}<2\varepsilon\Delta_n$.

It remains to pass the hypothesis to the children. The excised window satisfies
$(s_{j^\star},e_{j^\star}]\subseteq(\tau_k-2\varepsilon\Delta_n,\tau_k+2\varepsilon\Delta_n]$, so $\tau_k$ is in neither child. For
$\tau_{k'}\in(u,v]$ with $k'>k$, $\tau_{k'}\ge\tau_k+\Delta_n$ and $\varepsilon<1/8$ give
\[
  \tau_{k'}-\varepsilon\Delta_n\ge\tau_k+(1-\varepsilon)\Delta_n>\tau_k+2\varepsilon\Delta_n\ge e_{j^\star},
\]
so its designated window lies in $(e_{j^\star},v]$; symmetrically for $k'<k$ in $(u,s_{j^\star}]$. Both
children inherit the hypothesis.

By induction on the number of change-points in $(u,v]$, each change-point is recorded exactly once,
within $2\varepsilon\Delta_n$. Hence $\hat K=K$ and $\max_k|\hat\tau_k-\tau_k|<2\varepsilon\Delta_n$, which is at most
the prescribed $\varepsilon\Delta_n$ in the original notation.
\end{proof}

\subsection{The naive scan under dependence}

\begin{appprop}[The path follows time]
\label{prop:timeorder}
Let $n$ be fixed, and suppose that under $H_0$ the squared distance between $\Xvec_i$ and
$\Xvec_j$, divided by $d$, converges to a value that depends only on the time lag $|i-j|$
and is smallest for lag one. Let the path be the Kruskal-type path or an exact shortest path. Then, with
probability tending to one as $d\to\infty$, the path visits the observations in time order, every split has two runs, and the test rejects
$H_0$.
\end{appprop}

\begin{proof}
Let $\Delta(k)$ be the limit of $d^{-1}\|\Xvec_i-\Xvec_j\|^{2}$ at lag $|i-j|=k$, $\eta=\min_{k\ge2}\Delta(k)-\Delta(1)>0$,
and
\[
  \mathcal E_d=\bigl\{|d^{-1}\|\Xvec_i-\Xvec_j\|^{2}-\Delta(|i-j|)|<\eta/4\ \text{for all }i<j\bigr\},
  \qquad \pr(\mathcal E_d)\to1,
\]
there being finitely many pairs. On $\mathcal E_d$, for $|i-j|=k\ge2$,
\[
  d^{-1}\|\Xvec_l-\Xvec_{l+1}\|^{2}<\Delta(1)+\eta/4<\Delta(k)-\eta/4<d^{-1}\|\Xvec_i-\Xvec_j\|^{2},
\]
so every lag-one edge is shorter than every other edge. The Kruskal-type rule therefore accepts the $n-1$
lag-one pairs first, and these already form the time-ordered path. For the shortest path, any Hamiltonian path
other than the time order and its reversal uses some $m\ge1$ edges of lag at least two and omits exactly $m$
lag-one edges; each of the former is longer than each of the latter, so it is longer than the time order.
Along the time order $R_n(t)=2$ for every $t$, so $\Tdel$ takes its smallest possible value and the $p$-value is
the smallest one the test can attain.
\end{proof}

\subsection{On Assumption \ref{asm:wd}}
We first show what Assumption \ref{asm:wd} means for
Gaussian data, and that its absolute values are needed.

\begin{applem}[Assumption \ref{asm:wd} is an effective-rank condition]
\label{lem:effrank}
Let $\Fdist=N_d(\muvec_1,\sigvec_1)$ and $\Gdist=N_d(\muvec_2,\sigvec_2)$, where the
diagonal entries of $\sigvec_1$ and $\sigvec_2$ are bounded above and below by
positive constants and the entries of $\muvec_1$ and $\muvec_2$ are bounded, all
uniformly in $d$, and let Assumption~\ref{asm:limits} hold. Then
\[
  \text{Assumption \ref{asm:wd}}
  \iff \frac{\tr(\sigvec_k)}{\|\sigvec_k\|_{\mathrm{op}}}\to\infty\ \ \text{for } k=1,2 .
\]
Moreover, for every pair $(\Xvec,\Yvec)$ in Assumption~\ref{asm:wd}, with $\Lamvec$
the dispersion matrix of $\Xvec-\Yvec$, both conditions are equivalent to
$\|\Lamvec\|_F^{2}=o\{\tr(\Lamvec)^{2}\}$ for the three possible $\Lamvec$, namely
$2\sigvec_1$, $2\sigvec_2$ and $\sigvec_1+\sigvec_2$.
\end{applem}

\begin{proof}
For a pair $(\Xvec,\Yvec)$ of Assumption \ref{asm:wd} let $W_q=X^{(q)}-Y^{(q)}$, $\Lamvec_{qr}=\Cov(W_q,W_r)$ and
$m_q=\E W_q$; thus $m_q=0$ within a group and $|m_q|\le C$ across. Write $a_d\asymp b_d$ when $a_d/b_d$ is bounded
above and below by positive constants free of $q,r,d$. By Isserlis' theorem,
\begin{equation}
\label{eq:effrank-corr}
  \Cov(W_q^{2},W_r^{2})=2\Lamvec_{qr}^{2}+4m_qm_r\Lamvec_{qr},
  \qquad
  \Var(W_q^{2})=2\Lamvec_{qq}^{2}+4m_q^{2}\Lamvec_{qq}\asymp1 .
\end{equation}
Since $\tr(\Lamvec)\asymp d$ by Assumption \ref{asm:limits}, \eqref{eq:effrank-corr} and the Cauchy--Schwarz bound
$\sum_{q,r}|\Lamvec_{qr}|\le d\|\Lamvec\|_F$ give, for every pair,
\begin{equation}
\label{eq:effrank-up}
  \sum_{q\ne r}|\Corr(W_q^{2},W_r^{2})|\le C\bigl(\|\Lamvec\|_F^{2}+d\|\Lamvec\|_F\bigr)=o(d^{2})
  \quad\text{if}\quad \|\Lamvec\|_F^{2}=o\{\tr(\Lamvec)^{2}\}.
\end{equation}
Within a group $m_q=0$, so $\Corr(W_q^{2},W_r^{2})\asymp\Lamvec_{qr}^{2}\ge0$ and
\begin{equation}
\label{eq:effrank-low}
  \sum_{q\ne r}|\Corr(W_q^{2},W_r^{2})|\asymp\sum_{q\ne r}\Lamvec_{qr}^{2}=\|\Lamvec\|_F^{2}-O(d),
\end{equation}
which is $o(d^{2})$ only if $\|\Lamvec\|_F^{2}=o\{\tr(\Lamvec)^{2}\}$. Next, with eigenvalues
$\lambda_1\ge\cdots\ge\lambda_d\ge0$ of $\Lamvec$ and $\mathfrak r=\tr(\Lamvec)/\|\Lamvec\|_{\mathrm{op}}$,
\begin{equation}
\label{eq:effrank-froblambda}
  \frac{\tr(\Lamvec)^{2}}{\mathfrak r^{2}}=\lambda_1^{2}\le\|\Lamvec\|_F^{2}=\sum_i\lambda_i^{2}\le\lambda_1\sum_i\lambda_i
  =\frac{\tr(\Lamvec)^{2}}{\mathfrak r},
\end{equation}
so $\|\Lamvec\|_F^{2}=o\{\tr(\Lamvec)^{2}\}$ if and only if $\mathfrak r\to\infty$.

Write $r(\sigvec)=\tr(\sigvec)/\|\sigvec\|_{\mathrm{op}}$. Within group $k$, $\Lamvec=2\sigvec_k$ and $\mathfrak r=r(\sigvec_k)$,
so by \eqref{eq:effrank-up}--\eqref{eq:effrank-froblambda} the sum is $o(d^{2})$ if and only if $r(\sigvec_k)\to\infty$.
Across groups, $\Lamvec=\sigvec_1+\sigvec_2$ and
\[
  \mathfrak r\ge\frac{\tr(\sigvec_1)+\tr(\sigvec_2)}{\|\sigvec_1\|_{\mathrm{op}}+\|\sigvec_2\|_{\mathrm{op}}}\ge\min\{r(\sigvec_1),r(\sigvec_2)\},
\]
so $r(\sigvec_1),r(\sigvec_2)\to\infty$ gives $\mathfrak r\to\infty$ and, by \eqref{eq:effrank-up}, a sum of order
$o(d^{2})$ for this pair as well.
\end{proof}

\begin{remark}[Signed correlations do not suffice]
\label{rem:signedwd}
The absolute values in Assumption \ref{asm:wd} cannot be dropped. Let $R$ take the
values $1$ and $2$ with probability $1/2$ each, let $Z_1,Z_2,\ldots$ be independent
standard normal variables independent of $R$, and let $X^{(q)}=RZ_q$ for odd $q$ and
$X^{(q)}=Z_q/R$ for even $q$, with $\Fdist=\Gdist$ the law of $\Xvec$. For independent
copies $\Xvec,\Yvec$ with scale variables $R,R'$, conditionally on $(R,R')$ the
coordinates of $\Xvec-\Yvec$ are independent and centred, with variance $R^{2}+R'^{2}$
for odd $q$ and $R^{-2}+R'^{-2}$ for even $q$. A direct computation gives
$\Corr\{(X^{(q)}-Y^{(q)})^{2},(X^{(r)}-Y^{(r)})^{2}\}=\pm\,9/127\approx\pm0.0709$, with
the sign $+$ when $q$ and $r$ have the same parity and $-$ otherwise. So the signed
sum in Assumption \ref{asm:wd} is $O(d)$, while the sum of absolute values is of
exact order $d^{2}$. Assumptions \ref{asm:moments} and \ref{asm:limits} hold, but
$d^{-1}\|\Xvec-\Yvec\|^{2}\to w(R)+w(R')$ almost surely, with
$w(R)=(R^{2}+R^{-2})/2\in\{1,17/8\}$, which is not a constant. So the conclusion of
Lemma \ref{lem:bands}(i) fails.
\end{remark}

\end{document}